\documentclass[12pt]{article}

\usepackage{txfonts}

\usepackage{graphicx}

\usepackage[letterpaper,margin=1in]{geometry}

\renewenvironment{abstract}
	{\quotation}
	{\endquotation}

\date{}

\makeatletter
\renewcommand{\fnum@figure}{\textbf{Figure \thefigure}}
\renewcommand{\fnum@table}{\textbf{Table \thetable}}
\makeatother

\usepackage{scicite}

\usepackage{url}

\def\scititle{
	High-impact technologies build on improbable discoveries that science discounts
}
\title{\bfseries \boldmath \scititle}

\author{
	Dawoon Jeong$^{1,2}$,
	James Evans$^{1,2,3\ast}$\and
	\small$^{1}$Department of Sociology, University of Chicago, Chicago, IL, USA.\and
	\small$^{2}$Knowledge Lab, University of Chicago, Chicago, IL, USA.\and
	\small$^{3}$Santa Fe Institute, Santa Fe, NM, USA.\\
	\small$^\ast$Corresponding author. Email: jevans@uchicago.edu
}

\begin{document} 

\maketitle

\begin{abstract} \bfseries \boldmath
Must science recognize a discovery before invention builds upon it?
Using 245,874 patent--paper pairs from 1980 to 2020 reporting the same discovery, we traced how each community built on it.
Papers introducing knowledge more improbable given what scientists knew at the time drew fewer scientific citations and less often became foundations for later science.
Their paired patents drew more citations and more often became foundations for later inventions.
From the least to most improbable decile, these highly selected papers' chance of reaching the top 5\% by citations fell from 46.0\% to 34.6\%, and their patents' rose from 7.1\% to 10.3\%.
An improbable discovery can show inventors what to test next before scientists connect it to existing knowledge.
Scientific attention alone systematically misses many such discoveries.
\end{abstract}

\noindent\textbf{One-sentence summary:} The less a discovery reflects the science of its time, the fewer papers cite it and the more patents build on it.

\clearpage

\noindent
In 1986, Edward Haluska and colleagues described an implantable defibrillator that classified dangerously fast heart rhythms and escalated therapy in steps when a rhythm persisted~\cite{haluska1986}. They filed a patent on the design the same year~\cite{haluska1989}. Nine papers have cited the paper, placing it well below the median for its field and year. The paired patent, by contrast, has 626 patent citations, placing it in the top 0.53\% of its cohort (Figs.~\ref{fig:1}C and \ref{fig:2}A and supplementary text S5.8). Had we followed the paper alone, how much of the design's imprint on later invention would we have seen?

The ``linear model of innovation'' embodies Vannevar Bush's idea that basic research supplies knowledge for practical application~\cite{bush1945,godin2006linear}. In this contested picture, knowledge recognized by science becomes the foundation for invention, and a paper's citation count is widely used as the signal of a discovery's value~\cite{wang2017}. Yet scientists and inventors treat discoveries differently. Scientists connect new observations to evidence and theory their community shares~\cite{bazerman1988,shi2023surprising,chu2021}. Inventors can build on a working design even before fully explaining why it works~\cite{stokes1997,fleming2001,rosenberg1982}. A discovery difficult to place in the scientific literature of its time may therefore give inventors a starting point for their next design.

Discoveries at the dual frontier of science and technology are highly cited in both domains~\cite{narin1985,ahmadpoor2017}, and team size~\cite{wu2019} and combination novelty~\cite{uzzi2013,kim2016} relate to outcomes similarly in both. These and related findings on science-guided search~\cite{fleming2004} suggest that scientific recognition and technological value are aligned. Yet the trajectories of science and technology can also diverge~\cite{chae2026}. In biotechnology firms, research that earned academic recognition and led to influential patents passed through different selection processes~\cite{gittelman2003}. Moreover, papers that tried new combinations of journals were recognized late in science~\cite{wang2017} yet cited by patents across more technology fields~\cite{veugelers2019}. Still, patent citations to papers miss knowledge that spreads through patents themselves. When the same creators record a discovery in both a paper and a patent, later inventors can inherit the discovery-based design by citing the patent without citing the paper.

To follow one discovery through both communities, we used patent--paper pairs~\cite{marx2024} recording the same discovery. We measured the improbability of each abstract using large language models~\cite{zhang2025,devlin2019}, or how difficult it was to predict from the prior literature in its domain (Fig.~\ref{fig:1}A), then traced later citations to the paper or patent (Fig.~\ref{fig:1}, B--C). Because the comparison holds the discovery fixed, differences in how the two communities respond can be separated from differences between discoveries.

With this data and research design, we find that the more improbable a discovery given the scientific knowledge of its time, the fewer citations its paper receives from later papers. The paired patent, by contrast, draws more citations from later patents (Fig.~\ref{fig:1}, D--E). These discoveries serve as stronger foundations for invention in the sense that their patents accumulate more Foundational citations~\cite{fang2026} and more often reach the top 5\% by that count (Fig.~\ref{fig:1}, F--G). A paper's citation record alone can understate the influence of the same discovery on later invention. For improbable discoveries, the two come apart, and technology rewards what science discounts.

\subsection*{How a discovery becomes a foundation for later work}

Consider two papers referencing the same experiment. One also cites the earlier studies on which the experiment drew. The other cites studies that already cited the experiment. Each adds one citation to the experiment, but only the second links the discovery to a scientific lineage that grew from it.

We classified each citation according to what the citing document references alongside the focal work~\cite{fang2026} (Fig.~\ref{fig:1}B). A citation is a Foundation citation when the citing document references more of the focal work's earlier citers than of its references. It is an Extension citation when the reverse holds. And it is a Generalization citation when it cites neither group, but is referenced in isolation from its geneology of influence.

In the Haluska pair, the longest line of descent reached generation 1 for the paper and generation 33 for the patent (Fig.~\ref{fig:1}C). Each patent citing the original design could be cited alongside that design by a later patent. The Foundation count measures how often later papers and patents link a discovery to its previous citers as citations accumulate.

How early can citations reveal emerging foundations? The first citation to a paper or patent must be an Extension or Generalization citation. A Foundation citation requires an intervening work that cites the original and is later referenced alongside it. Over 20 years, Foundation citations accumulated later than Extension and Generalization citations in both science and technology. Their cumulative trajectories were convex, rising slowly at first and more steeply later (fig.~S7B). Even when counting only citations after the focal work's first 20 citations, Foundation citations still accumulated later than Extension citations (fig.~S8D).

The pace of citation accumulation also varied by field. All three citation types accumulated earlier in scientific subfields with more publications and patent subclasses with more filings (fig.~S7, C to E, and table~S20). In large scientific fields, citations also flow disproportionately to already widely cited papers~\cite{chu2021}. Where attention reinforces established lineages, discoveries that were improbable for their time may struggle to attract the early citations from which lineages of their own could grow.

Although Foundation citations took time to accumulate and their timing varied by field, differences among discoveries were visible within five years. Documents ranking high in Foundation share at five years tended to rank high at ten years as well (table~S24). For papers and their paired patents, associations between paper improbability and Foundation citation count rank retained their direction across three-, five-, and ten-year windows (table~S58). We therefore use each document's first five years of citations to compare how later work cites discoveries of differing improbability.

\subsection*{Improbable papers draw fewer citations, while improbable patents draw more}

How do scientists respond to knowledge improbable given what their field already knows? We scored each year's paper and patent abstracts using separate language models trained cumulatively on abstracts from their respective domains through the preceding year~\cite{devlin2019,salazar2020,dong2026} (Fig.~\ref{fig:1}A). The harder an abstract's words were to predict from context, the higher its improbability and the surprise of its reception~\cite{zhang2025}. We compared papers within publication year and scientific field, and patents within filing year and CPC section. The scores captured changes in what was predictable over time. Terms such as \textit{deep learning}, \textit{graphene}, and \textit{CRISPR} were initially improbable, but became more probable as their use spread (supplementary text S5.9 and table~S25). More improbable papers also cited less conventional journal combinations, and results retained their direction after accounting for abstract length and vocabulary (fig.~S6 and supplementary text S2.13).

The Haluska paper and patent describe the same defibrillator design, yet different aspects appeared improbable given each domain's knowledge by 1985. In the paper, \textit{rate stability} stood out among criteria for distinguishing arrhythmias. In the patent, improbable expressions included \textit{backup capabilities} and \textit{hierarchical detection algorithms} (Fig.~\ref{fig:2}A). About one-third of the 7,444 shared words were probable in only one domain. For example, \textit{theory} was probable only in papers and \textit{configured} only in patents (Fig.~\ref{fig:2}, B and K).

Papers in improbability deciles 8 to 10 ranked 13.4 percentile points lower in five-year citations than those in deciles 1 to 3 (Fig.~\ref{fig:2}C). This difference held across ten scientific fields (table~S21). Citation rank peaked in the second decile (fig.~S12), consistent with high-impact papers often adding a few unusual combinations to conventional ones~\cite{uzzi2013}. Beyond that point, greater improbability generally accompanied less scientific attention. Papers in the three highest deciles were about twice as likely as those in the three lowest to go uncited for five years and less likely to reach the top 5\% in citations (table~S22). To allow for delayed recognition~\cite{ke2015}, we followed papers published from 1980 to 1991 for 34 to 45 years. Yet the citation gap narrowed only slightly (fig.~S15 and table~S46).

Papers in the three highest improbability deciles ranked 3.1 percentile points lower on average in Foundation share than those in the three lowest (Fig.~\ref{fig:2}D). The upper tail showed a different pattern. Within each of four five-year citation-count groups, more improbable papers were more likely to reach their field-year cohort's top 5\% by Foundation share (fig.~S19).

For patents, the overall association between improbability and citation rank was positive but small. Patents in improbability deciles 8 to 10 ranked 0.3 percentile points higher in five-year citations and 0.9 points higher in Foundation share than those in deciles 1 to 3 (Fig.~\ref{fig:2}, G and H). The citation advantage was largest in physics and electricity and smaller in chemistry and metallurgy. In the other five patent sections, more improbable patents ranked lower (table~S21). 

These comparisons show how papers and patents fare when judged against the prior literature of their own domains. We now return to the patent--paper pairs, ordering the pairs by the improbability of the paper to trace how both communities responded to the same discovery.

\subsection*{Two citation lineages diverge from the same discovery}

A paper and patent describing the same discovery can differ in improbability relative to their domains' prior literature. Across 332,819 pairs with improbability deciles for both documents, paper and patent improbability were weakly correlated (Spearman's $\rho = 0.08$, Fig.~\ref{fig:3}A). Improbability is relative to each domain's prior literature by design, so a discovery expected in one domain can surprise the other. In both domains, paired documents received more citations and had higher Foundation shares than unpaired documents (Fig.~\ref{fig:3}B). Their citation advantage is consistent with findings that work at the science-technology frontier is more highly cited within each domain~\cite{ahmadpoor2017}.

How did both communities respond to discoveries that were particularly improbable in science? We examined 245,874 patent--paper pairs from 1980 to 2020 in which both documents were cited within five years (Table~\ref{tab:samples}).
From the lowest to the highest decile of paper improbability, citation rank fell by 2.7 percentile points for papers and rose by 4.9 for paired patents (Fig.~\ref{fig:3}C).
The model-estimated probability of reaching the top 5\% by citation count fell from 46.0\% to 34.6\% for papers and rose from 7.1\% to 10.3\% for paired patents (fig.~S50 and table~S48). The high baseline for papers reflects selection: across these pairs, the paper's citation percentile within its field and year averaged 89.9 (table~S57).
Unadjusted rates followed the same pattern (Fig.~\ref{fig:1}E).
Including uncited documents widened the citation-rank gap (fig.~S52 and table~S52).

We have compared total and Foundation citations (Fig.~\ref{fig:1}, D to G). The shares of Foundation, Extension, and Generalization citations show how that attention was distributed across citation types. As paper improbability increased, papers ranked lower in Foundation share and higher in Generalization share, while their paired patents ranked higher in Foundation share and lower in Generalization share (Fig.~\ref{fig:3}C).

Would the two citation histories also diverge if we ordered the same pairs by the patent's own improbability? Between the highest and lowest patent-improbability deciles, the difference in patent citation rank was not statistically significant. Nor did Foundation-share rank differ significantly between those deciles for either papers or their paired patents (Fig.~\ref{fig:3}D). The divergence was clearest when we ordered the pairs by how improbable the discovery was in light of prior scientific knowledge (Fig.~\ref{fig:3}, C and D).

An improbable paper might simply be one written in the language of engineering. Such a paper would draw fewer citations from papers, and its paired patent more from patents, for reasons unrelated to surprise. To test this alternative, we scored each paper and patent abstract against both the scientific and the patent literatures. Total citation ranks still diverged. With both documents' cross-domain scores held fixed, a one-standard-deviation increase in scientific improbability was associated with citation ranks 1.02 percentile points lower for papers and 1.38 points higher for paired patents (table~S29). The divergence therefore does not reduce to how familiar a paper's language is to technology. The association between scientific improbability and patent citation rank was strongest among papers most familiar to technology (supplementary text S6.4, table~S30 and figs.~S34 to S36). The pattern persisted across specifications varying temporal ordering, filing time, team size, abstract style, improbability measurement, and patent families (tables~S33 and S50 and figs.~S32, S38, S39, S48, and S49).

Foundation-share associations persisted with assignee and inventor fixed effects and controls for paper authors' sector. Five-year citer counts and reference size affect co-citation opportunities. With fixed effects for both, differences in Foundation-share rank were small. Citer counts are themselves an outcome of improbability, so this specification removes one path by which a discovery becomes a foundation. We therefore treat total citations as the primary result and Foundation citations as supporting evidence. Paired patents retained their total citation-rank advantage across self-citation checks and models with assignee, inventor, and author-sector controls (table~S55).

\subsection*{Who produces and uses improbable knowledge}

Who produced the discoveries whose citation histories we traced? Across the full samples of papers and patents, early-career teams reported more improbable knowledge than mid-career teams. At a given team size, the difference was 0.114 standard deviations for papers and 0.075 for patents. Senior teams also reported slightly more improbable knowledge than mid-career teams (Fig.~\ref{fig:4}, A and D, and table~S34).

\begin{figure} 
    \centering
    \includegraphics[width=\linewidth,height=0.62\textheight,keepaspectratio]{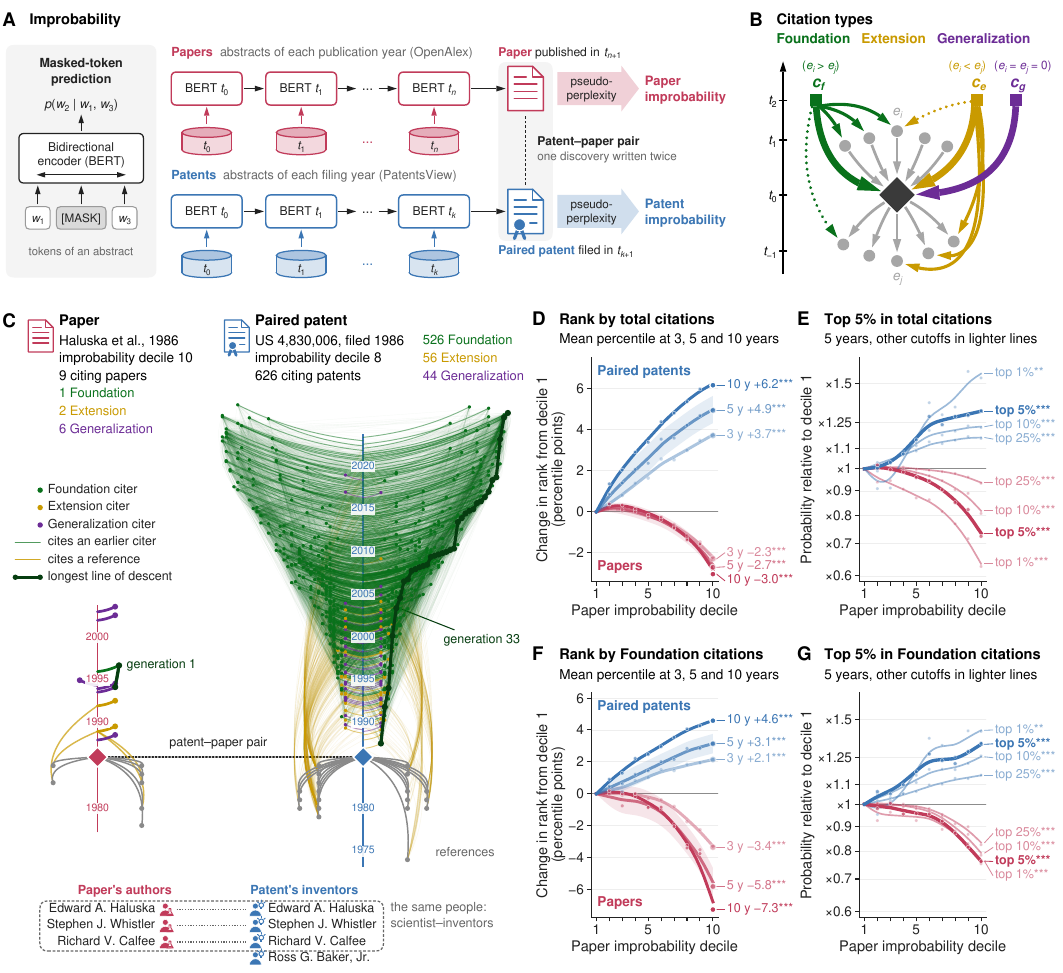}
    \begingroup
    \linespread{1}\selectfont
    \footnotesize
    \caption{\textbf{Scientific improbability and divergent citation histories.}
        (\textbf{A}) Each paper--patent pair reports one discovery. Domain-specific masked language models trained cumulatively through the preceding year yield abstract improbability (log pseudo-perplexity), standardized by publication year and OpenAlex field for papers or filing year and CPC section for patents.
        (\textbf{B}) Foundation, Extension, and Generalization citations.
        (\textbf{C}) The longest paths (dark green) reach generation 1 for the Haluska paper (9 citing papers) and 33 for its patent (626 citing patents). Generation 0 cites no earlier citer. Dotted lines below the trees identify three author--inventor matches.
        (\textbf{D} to \textbf{G}) Outcomes by paper-improbability decile for pairs with both documents cited within 3 years (206,856 pairs), 5 years (245,874), or 10 years (224,895). Papers are red and patents blue.
        (\textbf{D}, \textbf{F}) Adjusted percentile-point differences from decile 1 for total citations (D, all cohort documents) and Foundation counts (F, cited cohort documents). Lighter lines indicate shorter windows. Shading shows 5-year 95\% CIs.
        (\textbf{E}, \textbf{G}) Corresponding unadjusted 5-year probabilities of reaching the top 25\%, 10\%, 5\% (heavy line), or 1\%, relative to decile 1. End labels compare deciles 10 and 1.
        $^{*}P<0.05$, $^{**}P<0.01$, $^{***}P<0.001$. n.s., not significant (supplementary text S10.13 and table~S58).}
    \label{fig:1}
    \endgroup
\end{figure}

Smaller teams reported more improbable knowledge in both domains (Fig.~\ref{fig:4}, B and E). Team composition also mattered. Three authors of the Haluska defibrillator paper were also named as inventors on the paired patent (Fig.~\ref{fig:1}C). We identified such scientist--inventors across the two domains by linking authors of papers to inventors on patents~\cite{scharfmann2025}. Among teams of comparable size, those with three or more scientist--inventors produced more improbable papers and patents on average than those with one or two (Fig.~\ref{fig:4}, C and F, and table~S34). Institutional settings also differed. University-owned patents were more improbable than corporate-owned patents, and papers supported by funders with exploratory mandates reported more improbable discoveries than those supported by the NIH or NSF~\cite{boudreau2016,azoulay2011,azoulay2019} (figs.~S42 and S43 and table~S36).

Scientists' use of prior knowledge varies with career age~\cite{cui2026}. In our data, career stage also distinguished the teams that cited these discoveries. As the improbability of the focal paper or patent increased, early-career teams accounted for a larger share of the teams citing it within five years, and mid-career teams accounted for a smaller share (Fig.~\ref{fig:4}, G and H). The tendency of mid-career teams both to report and to cite more familiar work is consistent with middle-status conformity~\cite{phillips2001}, if we consider career age a proxy for status.

Who supplied the additional citations to improbable patents? Both applicants and examiners add prior-art references to patent records~\cite{alcacer2006,alcacer2009,thompson2006,lampe2023}. The examiner share rose with the improbability of the patent itself (Fig.~\ref{fig:4}I). Among paired patents, examiners supplied 24.1\% of citations with a recorded source in the lowest decile of patent improbability and 33.1\% in the highest. Among unpaired patents with no recorded citations to scientific papers, the corresponding share changed little, from 38.8\% to 39.2\% (table~S40). When both improbability scores entered the same model, the examiner share rose with the patent's own improbability, while its association with the paired paper's improbability was not statistically significant (table~S41). Examiners therefore did not supply a disproportionate share of the additional citations to patents paired with improbable papers.

\subsection*{Discussion}

The more improbable a discovery was in light of the scientific literature of its time, the fewer citations its paper tended to receive and the more Foundation citations its paired patent accumulated. What might an inventor see in a finding that is difficult to place within the scientific literature? One possibility is that observing the conditions under which a phenomenon occurs can suggest how to control it and what to test next, even before one can explain why it occurs~\cite{rosenberg1982}. We call this \textit{indexical knowledge}: it points to where the next step in the search should go. A scientist who meets an unexpected phenomenon asks whether existing theory can explain it~\cite{bazerman1988,foster2015}. An inventor who envisions a device around the same effect asks whether the effect persists when conditions change. Until the scientist's question is answered, the discovery remains hard to connect with contemporary understanding. The inventor's question does not wait for an answer.

Fleming and Sorenson argued that science can serve as a map for technological search when components are highly interdependent~\cite{fleming2004}. Our results suggest that guidance can begin before the map is fully drawn. Knowing the conditions under which an effect appears and where it disappears, an inventor can decide what to keep and what to vary in the next design. A later patent on a dual-chamber defibrillator that senses both atrial and ventricular beats~\cite{murphy1995} is an example. Its inventors noted that the Haluska device responds sensitively to dangerous ventricular tachycardia but can also initiate therapy when atrial fibrillation speeds the ventricular rate. They proposed a method for distinguishing the two rhythms. What set the task for the later invention was where the design worked and where it reached its limit.

Technical and scientific communities also admit new work through opposite tests. Peer review asks whether a claim connects to accepted evidence and theory. Patent examination asks whether a claim departs from prior art, and claims far from earlier patents can be built upon without encumbrance~\cite{shi2023surprising}. Distance from prior knowledge can therefore cost a paper credibility while it gains a patent territory. Consistent with this account, examiners cited improbable patents against later applications more often (Fig.~\ref{fig:4}I). Yet patents improbable relative to earlier patents drew only slightly more citations overall, and fewer in five of eight sections (table~S21). Distance from prior technology alone was not rewarded. Distance from prior science was.

Waiting for scientific recognition will not reveal the technical value of such discoveries. Across all papers, the citation penalty for improbable knowledge narrowed only slightly over three to four decades (fig.~S15), yet paired patents were already cited more within 5 years of filing. Evaluations that gauge a discovery's value by its paper's citation count will miss signals of technical significance. The technological lineage that grows from a discovery offers an early clue to valuable knowledge that science cannot yet explain.

Who produced the improbable discoveries on which invention built? Early-career teams (Fig.~\ref{fig:4}, A and D), small teams (Fig.~\ref{fig:4}, B and E), and teams in which several scientist--inventors carried the discovery from paper to patent (Fig.~\ref{fig:4}, C and F). The age pattern accords with evidence that scientists move from disruptive contributions toward the recombination of older work as their careers advance~\cite{cui2026}. Early-career teams were also the readiest audience for improbable work. Their share among the teams citing a paper or patent rose with its improbability, and the mid-career share fell (Fig.~\ref{fig:4}, G and H). Newcomers have the most to gain and the least to lose from unfamiliar ideas and components, and so may take them up more readily. Established teams, practiced at recombining what their field already knows, may be less inclined or poised to produce and build on what it does not expect. The team-size pattern accords with evidence that small teams disrupt science and technology while large teams develop them~\cite{wu2019}.

The scientist--inventor pattern suggests how improbable knowledge crosses from science to technology. Familiar information can pass through a single contact. Unproven or contested practices spread only when several sources reinforce one another, so they travel across wide bridges, where many ties join groups, and stall on narrow ones~\cite{centola2007,guilbeault2021}. A discovery that science does not yet expect may behave the same way. One scientist--inventor who carries it into a patent stands alone as its advocate. Several who cross together corroborate one another and bring more of the tacit knowledge needed to make the discovery work as a design. Who crosses also shapes what crosses. Biomedical patents by women focus more often on women's health, yet few women come to invent, which implies that many discoveries serving women go uncommercialized~\cite{koning2021}. A wider bridge between paper and patent may likewise carry a wider range of discoveries into invention, including those science discounts.

Our analysis has natural limits. The comparison captures only the traces of innovation that papers and patents record. The improbability of an abstract reflects both concepts and their articulation~\cite{lee2026people} and cannot be equated with researchers' own understanding. The sample consists of discoveries for which both a paper and a patent exist, so we cannot speak to discoveries that did not lead to a patent. Such discoveries sit close to application, as the Haluska device design does, and the pattern may differ for basic findings that reach invention only through later work. The patent sample is limited to granted U.S. utility patents, with grant-stage abstracts assigned to the filing year. Patent citations do not show that a product was made or sold. They do indicate whether later inventions built on a discovery, the question our analysis asks. Nor do we observe when invention poses new questions to science. Reading later patents alongside the papers that cite the same discovery, in chronological order, could show when a condition revealed in redesign became a scientific problem and when a new explanation entered the next design.

Nine papers cite Haluska's defibrillator report. Six hundred twenty-six patents cite its twin. Across a quarter-million patent--paper pairs the pattern holds: the less science expected a discovery, the less science used it and the more invention built on it. A paper's citations therefore record how readily a discovery fits what scientists already know more than what it makes possible. Funders and evaluators who rely on scientific attention alone will pass over the discoveries that science is least prepared to explain and inventors are most ready to use. The value of a discovery is written in both literatures, but for the most improbable discoveries, inventors write first.



\begin{figure}
    \centering
    \linespread{1}\selectfont
    \footnotesize\setlength{\abovecaptionskip}{5pt}
    \includegraphics[width=\linewidth,height=0.72\textheight,keepaspectratio]{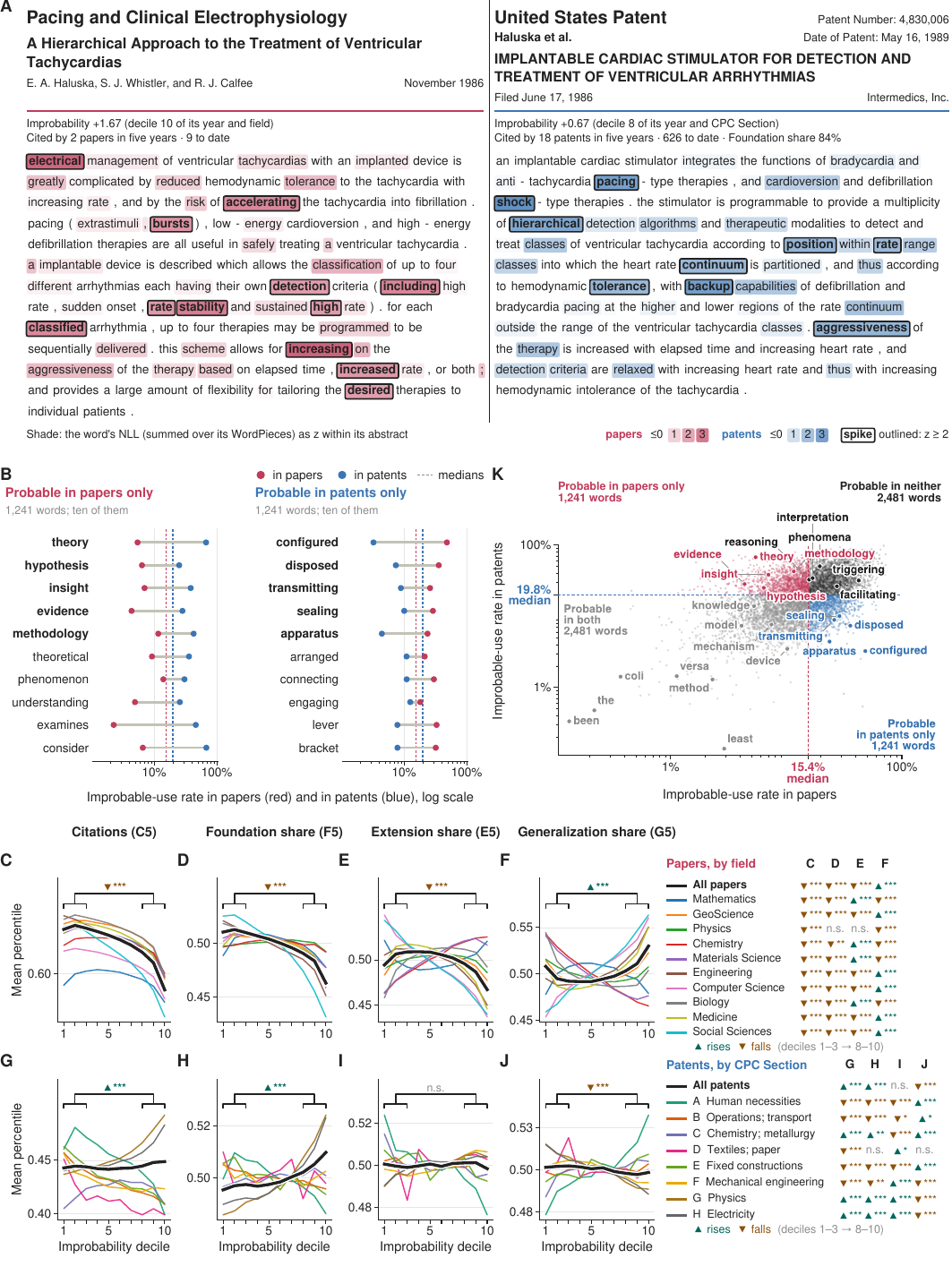}
    \caption{\textbf{Citation ranks are lower for improbable papers and slightly higher overall for improbable patents.}
        (\textbf{A}) Abstracts of the Haluska paper (left) and patent (right) on the same implantable defibrillator. Shading shows word-level negative log-likelihood, summed over tokens and standardized within each abstract. Outlines mark improbable uses ($z\geq 2$).
        (\textbf{B} and \textbf{K}) For each of 7,444 shared words, (K) shows the fraction of its occurrences classified as improbable in papers and in patents. A word is classified as probable in a domain if this fraction is at or below the domain median (15.4\% for papers, 19.8\% for patents). Panel B shows selected words probable in only one domain.
        (\textbf{C} to \textbf{J}) Mean percentile ranks by each document's own improbability decile for papers (C to F) and patents (G to J). Outcomes are five-year citation counts (C, G) and the shares of Foundation (D, H), Extension (E, I), and Generalization citations (F, J). Black lines show pooled means and colored lines show scientific fields or patent sections. Triangles indicate the direction of the difference between deciles 8--10 and 1--3 (table~S21).}
    \label{fig:2}
\end{figure}

\begin{figure}
    \centering
    \includegraphics[width=\linewidth,height=0.62\textheight,keepaspectratio]{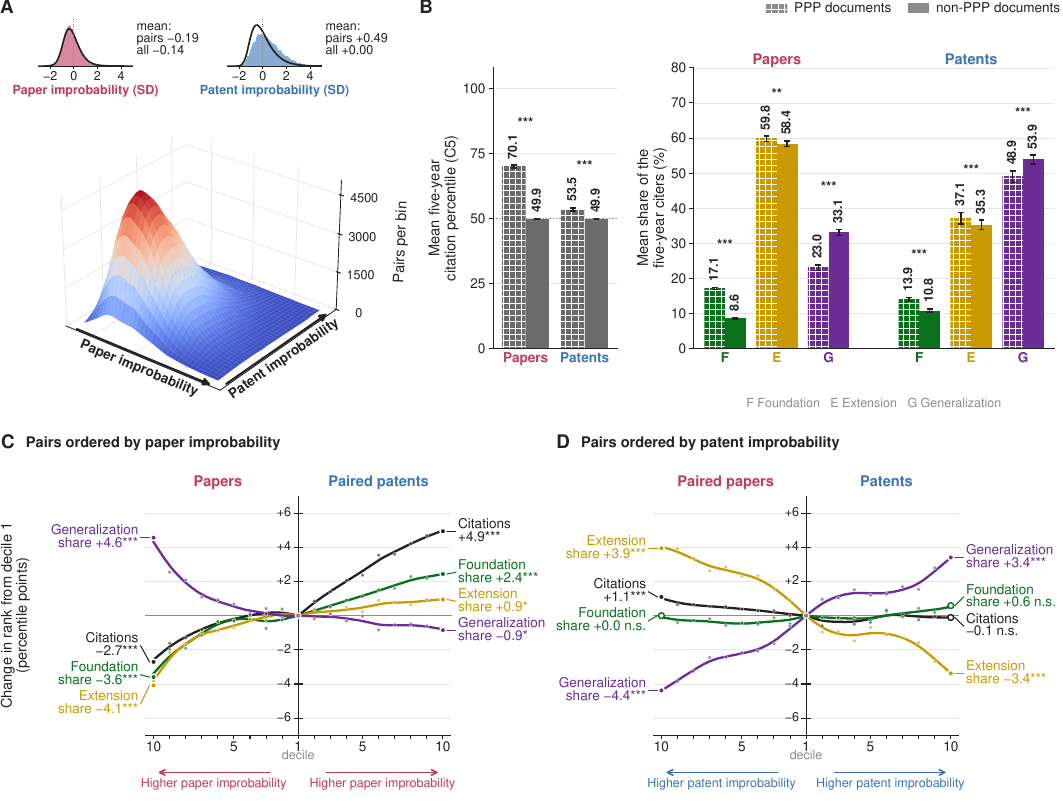}
    \begingroup
    \linespread{1}\selectfont
    \footnotesize\setlength{\abovecaptionskip}{5pt}
    \caption{\textbf{As paper improbability rises, citation ranks fall for papers and rise for their paired patents.}
        (\textbf{A}) Of 335,401 scored pairs, 328,749 fall within the central 99\% of log pseudo-perplexity in both domains and are shown. Insets compare paired documents with all documents in each domain.
        (\textbf{B}) Five-year citation-count percentiles and Foundation, Extension, and Generalization shares for paired and unpaired documents.
        (\textbf{C} and \textbf{D}) Adjusted percentile differences from decile 1 for citation count and each citation share among 245,874 pairs with both documents cited within five years. Deciles are defined by paper (C) or patent (D) improbability. Read from the center outward, with papers on the left and paired patents on the right. n.s., not significant.}
    \label{fig:3}
    \endgroup
\end{figure}

\begin{figure}
    \centering
    \includegraphics[width=\linewidth,height=0.62\textheight,keepaspectratio]{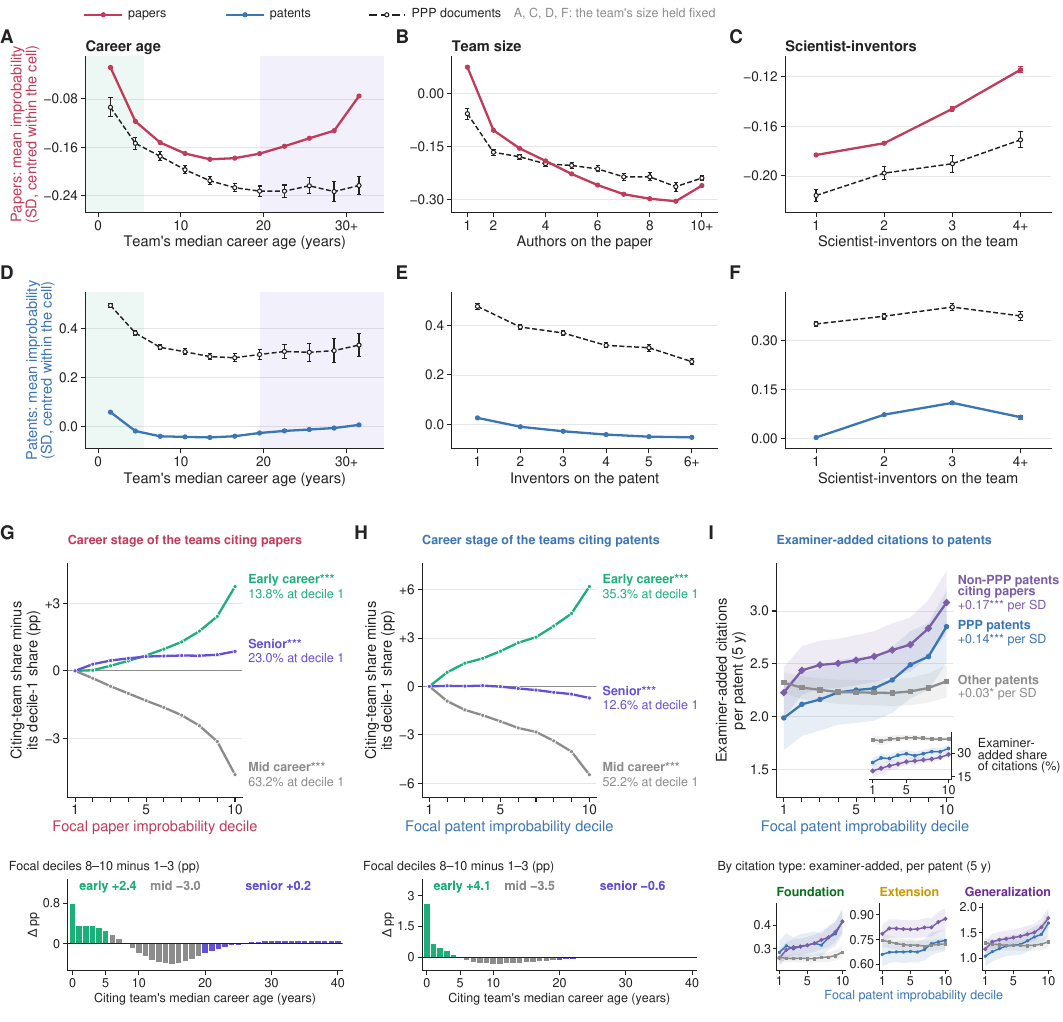}
    \begingroup
    \linespread{1}\selectfont
    \footnotesize\setlength{\abovecaptionskip}{5pt}
    \caption{\textbf{Team characteristics and sources of citations to improbable papers and patents.}
        (\textbf{A} to \textbf{F}) Mean improbability by the team's median career age (A, D), size (B, E), and number of scientist--inventors (C, F). Solid lines show all analyzed papers (red) or patents (blue). Black dashed lines show the subset belonging to patent--paper pairs. Panels A, C, D, and F adjust for team size.
        (\textbf{G} and \textbf{H}) Career stages of teams citing papers (G) or patents (H) within five years. Upper panels show percentage-point differences in each stage's share relative to the lowest improbability decile. Lower panels compare the career-age distributions of citing teams for focal documents in deciles 8--10 and 1--3.
        (\textbf{I}) Five-year examiner-added citations per patent by the patent's own improbability, shown separately for paired patents, unpaired patents citing scientific papers, and other unpaired patents. The inset shows the examiner-added share of citations with a recorded source. Lower panels show examiner-added counts by citation type.}
    \label{fig:4}
    \endgroup
\end{figure}


\begin{table} 
	\centering
	{\small\caption{\textbf{Analysis samples by figure panel.}}
	\label{tab:samples} 
	}
	\linespread{1.1}\selectfont\small\setlength{\tabcolsep}{4pt}
	\begin{tabular}{@{}p{0.11\textwidth}p{0.27\textwidth}p{0.56\textwidth}@{}}
\hline
\raggedright \textbf{Panel} & \raggedright \textbf{Observations} & \raggedright \textbf{Sample and observation window}\tabularnewline
\hline
\raggedright 1A, B & \raggedright Schematics & \raggedright Measurement of improbability and classification of citation types.\tabularnewline
\raggedright 1C & \raggedright One patent--paper pair & \raggedright The pair of Fig.~\ref{fig:2}A: every document that cited the paper (9) and the patent (626) through 2025.\tabularnewline
\raggedright 1D--G & \raggedright 245,874 pairs at 5 years & \raggedright Both documents were cited within the window. Panels D and F also use 206,856 pairs at 3 years and 224,895 at 10 years.\tabularnewline
\raggedright 2A & \raggedright One implantable-defibrillator patent--paper pair & \raggedright Paper published and patent filed in 1986. Each abstract scored with the 1985 checkpoint of its domain.\tabularnewline
\raggedright 2B, K & \raggedright 7,444 single-WordPiece words & \raggedright Words occurring at least once per million words in each corpus over 1980--2020; 11,517 words before the token filter.\tabularnewline
\raggedright 2C, G & \raggedright 45,727,472 papers / 6,803,225 patents & \raggedright Five-year citation percentiles, uncited documents included.\tabularnewline
\raggedright 2D--F, H--J & \raggedright 30,238,126 papers / 3,527,855 patents & \raggedright Five-year citation types. At least five references and at least five documents citing the focal document or its references. Papers are non-retracted journal articles. Shares require at least one citation to the focal document.\tabularnewline
\raggedright 3A & \raggedright 328,749 of 335,401 eligible pairs shown & \raggedright Central 99\% of each domain's log pseudo-perplexity distribution. Insets: 335,251 paper-side and 334,379 patent-side pair observations. The correlation uses 332,819 pairs with both deciles.\tabularnewline
\raggedright 3B, ranks & \raggedright Papers: 263,752 / 67,130,351; patents: 254,018 / 6,559,521 & \raggedright PPP / non-PPP documents published or filed in 1980--2020. Each document counted once. Five-year citation counts.\tabularnewline
\raggedright 3B, shares & \raggedright Papers: 244,636 / 49,572,405; patents: 201,843 / 5,188,006 & \raggedright Those PPP / non-PPP documents that were cited within 5 years.\tabularnewline
\raggedright 3C, D & \raggedright 245,874 pairs & \raggedright 155,643 papers and 152,604 patents. Pairs in which both documents were cited within 5 years.\tabularnewline
\raggedright 4A--F & \raggedright 44,324,554 papers / 6,471,417 patents & \raggedright Documents for which the career age of at least one team member is known. PPP subsamples: 245,155 papers and 250,093 patents. C and F also require at least one scientist--inventor.\tabularnewline
\raggedright 4G, H & \raggedright 37,098,378 papers / 5,303,820 patents & \raggedright At least one team with known career age among the teams citing within 5 years.\tabularnewline
\raggedright 4I & \raggedright 4,578,279 patents (counts); 3,601,169 patents (shares) & \raggedright Applications of 2001--2020 followed for 5 years. Shares require at least one citation with a recorded source.\tabularnewline
\hline

	\end{tabular}
\end{table}


\clearpage 


\section*{Acknowledgments}

\paragraph*{Funding:}
This research is supported by the National Science Foundation under Cooperative Agreement No.~2404109. Any opinions, findings, and conclusions or recommendations expressed in this material are those of the author(s) and do not necessarily reflect the views of the National Science Foundation.

\paragraph*{Author contributions:}
D.J. and J.E. conceived and designed the study. D.J. curated the data, developed the software, performed the analyses, prepared the figures, and wrote the first draft. J.E. supervised the research. Both authors interpreted the results and revised the manuscript.

\paragraph*{Competing interests:}
The authors declare that they have no competing interests.

\paragraph*{Data and materials availability:}
Patent--paper pairs come from the public dataset of Marx and Scharfmann~\cite{marx2024}, built on the Reliance on Science infrastructure~\cite{marx2020,marx2022}. Scientist--inventor links come from Scharfmann \textit{et al.}~\cite{scharfmann2025}, scholarly records from OpenAlex~\cite{priem2022}, and patent records from PatentsView. The code and data needed to reproduce the analyses are available at \url{https://github.com/Dawoon-Jeong0523/improbable-discoveries-replication}.


\subsection*{Supplementary materials}
Materials and Methods\\
Supplementary Text, sections S1 to S10\\
Figs. S1 to S61\\
Tables S1 to S61\\


\newpage


\renewcommand{\thefigure}{S\arabic{figure}}
\renewcommand{\thetable}{S\arabic{table}}
\renewcommand{\theequation}{S\arabic{equation}}
\renewcommand{\thepage}{S\arabic{page}}
\renewcommand{\thesection}{S\arabic{section}}
\setcounter{figure}{0}
\setcounter{table}{0}
\setcounter{equation}{0}
\setcounter{page}{1} 


\begin{center}
\section*{Supplementary Materials for\\ \scititle}

Dawoon Jeong,
James Evans$^{\ast}$\\ 
\small$^\ast$Corresponding author. Email: jevans@uchicago.edu
\end{center}

\subsubsection*{This PDF file includes:}
Materials and Methods\\
Supplementary Text\\
Figures S1 to S61\\
Tables S1 to S61

\newpage


\subsection*{Materials and Methods}

\subsubsection*{Data and analysis samples}

Paper abstracts and publication cohorts came from the March 2024 release of OpenAlex, and citation and author records from the release of 23 September 2026~\cite{priem2022}. For patents we used the PatentsView release of 21 May 2026, which contains U.S. utility patents granted through 30 December 2025. Patent--paper pairs (PPPs) and the papers cited by patents were identified with the August 2026 release of Reliance on Science~\cite{marx2024,marx2020,marx2022}. Scientist--inventor identity links used the September 2026 data of Scharfmann \textit{et al.}~\cite{scharfmann2025}. Table~\ref{tab:samples} gives the samples for Figs.~\ref{fig:1} to~\ref{fig:4}.

ChemInform records were excluded from the analysis samples, the standardization groups, and the reference populations that define citation ranks (supplementary text S1.2 and S5.1). Every analyzed document has at least one reference, and focal patents cite at least one granted U.S. patent. The full-population analyses of Figs.~\ref{fig:2} and~\ref{fig:4} use papers of 41 publication years (1980--2020) and patents filed in 1980--2020. Fig.~\ref{fig:3} covers pairs whose paper was published and whose patent was filed in 1980--2020.

\subsubsection*{Citation types and lineages (Fig.~\ref{fig:1}, B and C)}

Let $p$ be the focal document and $q$ a document that cites it. $R_{p}$ and $R_{q}$ are their reference sets, and $C_{p}(W)$ is the set of documents that have cited $p$ by observation time $W$. The number of references shared by $q$ and $p$, and the number of other documents citing $p$ that $q$ also cites, are~\cite{fang2026}
\begin{equation}
	e_{qp}^{-}=| R_{q}\cap R_{p}|,\qquad e_{qp}^{+}(W)=| R_{q}\cap C_{p}(W)| .
	\label{eq:overlap}
\end{equation}
These two numbers determine the Foundation ($F$), Extension ($E$), and Generalization ($G$) weights at that observation time:
\begin{equation}
	\bigl(w_{qp}^{F},w_{qp}^{E},w_{qp}^{G}\bigr)(W)=
	\left\{\begin{array}{ll}
		(1,0,0), & e_{qp}^{+}(W)>e_{qp}^{-},\\
		(0,1,0), & e_{qp}^{+}(W)<e_{qp}^{-},\\
		(0,0,1), & e_{qp}^{+}(W)=e_{qp}^{-}=0,\\
		(1/2,1/2,0), & e_{qp}^{+}(W)=e_{qp}^{-}>0.
	\end{array}\right.
	\label{eq:weights}
\end{equation}
The citations accumulated up to each observation time are reclassified at that time. When another document cited by $q$ enters $C_p(W)$, the type of an existing citation can change. For each type $K$, we summed the citation weights. For a cited document, its share of type $K$ is $K_p(W)/C_p^{\mathrm{count}}(W)$, where
\begin{equation}
	K_{p}(W)=\sum_{q\in C_{p}(W)} w_{qp}^{K}(W),\quad K\in\{F,E,G\},\qquad
	C_{p}^{\mathrm{count}}(W)=F_{p}(W)+E_{p}(W)+G_{p}(W).
	\label{eq:counts}
\end{equation}
Patent reference sets contain U.S. utility patents granted since 1976, which limits coverage of Extension citations in early cohorts. We attributed citations to published applications to the subsequently granted patent and dated each citing patent by its filing year. Fig.~\ref{fig:1}C shows all documents citing the Haluska paper or its paired patent through 2025, classified at that date. A citing document is generation 0 if it cites no earlier citer. Otherwise, its generation is one plus the highest generation among the earlier citers it cites. Leaf length is proportional to generation on the same scale for both trees. We excluded links in which a paper appeared to cite a later paper. The author--inventor crosswalk identified Haluska and Whistler on both bylines. We manually linked R.~J.~Calfee on the paper to R.~V.~Calfee on the patent (supplementary text S5.8).

For the timing comparison reported in the main text, we expressed each citation type's cumulative count as a fraction of its 20-year total. We compared the resulting trajectories across types and related their curvature to the numbers of publications in scientific subfields and filings in patent subclasses (fig.~S7 and table~S20).

\subsubsection*{Document-level improbability}

Starting from BERT-base~\cite{devlin2019}, we updated separate paper and patent models in chronological order. Each eligible annual corpus $D_t^{(a)}$ was used for one epoch, with dynamic masking of 15\% of tokens and inputs limited to 256 tokens. Training began with the cohorts of 1976--1979. For each subsequent cohort, we scored abstracts using the checkpoint through the preceding training-corpus year (supplementary text S2.1, S2.7, and S2.11). For years with at least 100 abstracts, the update was
\begin{equation}
	M_{t}^{(a)}=\mathrm{Update}\bigl(M_{t-1}^{(a)},D_{t}^{(a)}\bigr),\qquad M_{1975}^{(a)}=\mbox{BERT-base}.
	\label{eq:update}
\end{equation}
The 2025 paper corpus contained 31 abstracts, so its checkpoint was carried forward from 2024 (supplementary text S2.4). We used the publication year in the 2024 OpenAlex release for scoring and forming paper improbability cohorts, and the year in the 2026 release for citation windows and reference populations. For patents, we used the filing year and the abstract as of grant. A filing-year cohort can therefore include documents that became public after the focal patent was filed.

In each abstract $d$, tokens other than special tokens were masked one at a time and scored by the model of the preceding year. For abstracts longer than 254 WordPieces, a 256-token window was applied with a stride of 127 tokens. For token $j$, $d_{-j}$ is the unmasked context in the window. The pseudo-perplexity (PPPL) is the exponential of the mean surprisal of the $n_{d}$ scored tokens~\cite{salazar2020}:
\begin{equation}
	\begin{array}{r@{}l}\displaystyle s_{dj} & \displaystyle {}= -\log p\bigl(w_{j}\mid d_{-j};M_{t-1}^{(a)}\bigr),\\
\displaystyle \mathrm{PPPL}_{d} & \displaystyle {}= \exp\Bigl(\frac{1}{n_{d}}\sum_{j}s_{dj}\Bigr).\end{array}
	\label{eq:pppl}
\end{equation}
The higher the log PPPL, the harder the wording of the abstract is to predict with the language model of its domain. Improbability is this value standardized within the comparison group $g(d)$:
\begin{equation}
	I_{d}\equiv\mathrm{Improbability}_{d}=\frac{\log\mathrm{PPPL}_{d}-\mu_{g(d)}}{\sigma_{g(d)}}.
	\label{eq:Improbability}
\end{equation}
We defined comparison groups by publication year and OpenAlex field for papers, and by filing year and primary CPC section for patents. Fig.~\ref{fig:2} displays ten scientific groups drawn from eleven OpenAlex fields. We excluded abstracts with PPPL below 1.0001 and those whose combination of token count and mean token surprisal occurred in at least 20 documents. We calculated group means and standard deviations over the remaining scored documents and defined deciles among documents with references. Mean paper improbability in this latter sample was $-0.14$ standard deviations. For Fig.~\ref{fig:3}, C and D, we recomputed standardized improbability and deciles within cohorts of paired documents (supplementary text S2.8 and S6.3). We checked the paired estimates with encoders initialized from SciBERT~\cite{beltagy2019} and BERT for Patents~\cite{srebrovic2020} (fig.~S49).

\subsubsection*{Word-level improbability (Fig.~\ref{fig:2}, A, B, and K)}

At each position $o$ where a word occurs, the negative log-likelihoods (NLLs) of the WordPieces that make up the word were summed to give the word's surprisal. This was standardized against all word occurrences in the same abstract. Occurrences with $z_{o}\ge 2$ were classified as improbable uses:
\begin{equation}
	s_{o}=\sum_{j\in o}s_{dj},\qquad z_{o}=\frac{s_{o}-\bar{s}_{d}}{\mathrm{sd}_{d}}.
	\label{eq:wordz}
\end{equation}
With $O_{w}^{(a)}$ the set of all occurrences of word $w$ in domain $a$ across the comparison cohorts, the improbable-use rate is
\begin{equation}
	r_{w}^{(a)}=\frac{1}{| O_{w}^{(a)}|}\sum_{o\in O_{w}^{(a)}}\mathbf{1}[z_{o}\ge 2].
	\label{eq:userate}
\end{equation}
A word was defined as probable in a domain if its improbable-use rate was at or below the median of that domain. Fig.~\ref{fig:2}B gives examples of words that are probable in only one of the two domains (supplementary text S5.7).

\subsubsection*{Citation outcomes and differences between deciles (Fig.~\ref{fig:2}, C to J)}

The 5-year citation count sums the citations of the base year and the five calendar years that follow. For a document's citation percentile $\pi_{d}$, documents tied within the reference population $r(d)$ of size $N_{r(d)}$ are assigned the lowest of the ranks they occupy, $R_{d}$:
\begin{equation}
	\pi_{d}=\frac{R_{d}}{N_{r(d)}}.
	\label{eq:percentile}
\end{equation}
Citation ranks of papers are defined against all OpenAlex works of the same field and publication year in the citation data. For patents, the reference is the CPC section and the filing year. Percentiles of the type shares are computed within the improbability comparison groups, with ties assigned their mean rank. The proportion of documents that meet the requirements for the type-level analysis differs across deciles (supplementary text S5.3).

We compare the document-weighted means of improbability deciles 8 to 10 and deciles 1 to 3:
\begin{equation}
	\Delta y=\bar{y}_{8\mbox{\scriptsize --}10}-\bar{y}_{1\mbox{\scriptsize --}3},\qquad
	z=\frac{\Delta y}{\sqrt{\mathrm{se}^{2}(\bar{y}_{8\mbox{\scriptsize --}10})+\mathrm{se}^{2}(\bar{y}_{1\mbox{\scriptsize --}3})}}.
	\label{eq:contrast}
\end{equation}
For the comparison of uncited and highly cited papers reported in the text, we divided the observed number in each improbability group by the number expected from its constituent cohorts. Documents tied at the top-5\% threshold shared the remaining places equally (table~S22).

\subsubsection*{Comparison of patent--paper pairs (Fig.~\ref{fig:1}, D to G, and Fig.~\ref{fig:3})}

The unit of observation in Fig.~\ref{fig:3}A is the patent--paper pair. The insets use improbability standardized over all documents. The Spearman correlation is computed, for pairs in which deciles could be obtained for both documents, from improbability calculated within the pair sample. In Fig.~\ref{fig:3}B, each document is counted once. A document is classified as a PPP document if it has at least one pair in the source data. PPP and non-PPP documents are pooled and ranked on 5-year citation counts within publication year--field groups for papers and filing year--CPC groups for patents. A document's percentile is $100\,(n_{<}+n_{=}/2)/N$, where $n_{<}$ and $n_{=}$ are the numbers of observations with lower and with equal values in a group of size $N$. The mean percentile over each whole group is 50. Panel B shows mean percentiles and the means of document-level citation-type shares by pair status (supplementary text S6.1 and S6.2).

Citation percentiles in Fig.~\ref{fig:3}, C and D, follow Eq.~\ref{eq:percentile}. Percentiles of the type shares are defined against all documents of the same comparison group that have at least one reference and were cited. Unpaired documents are included in this reference, and each pair has a weight of 1 in the analysis. For each of the eight outcomes, we include publication year--field fixed effects for the paper and filing year--CPC fixed effects for the patent and estimate the effects of the combinations of paper and patent deciles:
\begin{equation}
	y_{i}=\sum_{a=1}^{10}\sum_{b=1}^{10}\alpha_{ab}\,\mathbf{1}[D_{i}^{P}=a,\,D_{i}^{T}=b]+\mu_{c(p(i))}+\nu_{c(q(i))}+\varepsilon_{i}.
	\label{eq:pairmodel}
\end{equation}
Averages give equal weight to each of the 10 deciles of the counterpart document:
\begin{equation}
	m_{y}^{P}(a)=\frac{1}{10}\sum_{b=1}^{10}\hat{\alpha}_{ab},\qquad
	m_{y}^{T}(b)=\frac{1}{10}\sum_{a=1}^{10}\hat{\alpha}_{ab}.
	\label{eq:margins}
\end{equation}
Each point in Fig.~\ref{fig:3}, C and D, is $100\,[m_y(k)-m_y(1)]$ in percentile points. We connected the decile estimates with a cubic smoothing spline. The endpoint contrast is decile 10 minus decile 1.
Because a document can belong to several pairs, standard errors were two-way clustered by paper and by patent~\cite{cameron2011} (supplementary text S6.3).

Panels D and F of Fig.~\ref{fig:1} apply Eq.~\ref{eq:pairmodel} to total citation rank and Foundation count rank, respectively, at three, five, and ten years. Each window includes pairs in which both documents were cited. Total citations are ranked among all papers in the same field and publication year or all patents in the same CPC section and filing year. Foundation counts are ranked among cited papers in the same field and publication year or cited patents in the same CPC section and filing year.

Panels E and G show unadjusted five-year probabilities of reaching the top 25\%, 10\%, 5\%, or 1\% by total citations and Foundation count, respectively. Each probability is divided by the observed probability in the lowest paper-improbability decile (table~S58). For the absolute top-5\% probabilities in the abstract, we fitted Eq.~\ref{eq:pairmodel} with top-5\% membership by total citations as the outcome and averaged over the counterpart's deciles (fig.~S50 and table~S48). Ties at the cutoff share the remaining places.

For the cross-domain comparison reported in the text, each abstract was scored by both language models. The joint model included both documents' own-domain and cross-domain scores, cohort fixed effects, abstract lengths and cross-checkpoint ages (table~S29). To assess opportunities for co-citation, we also compared Foundation-share ranks at fixed five-year citer and reference counts. The self-citation check excluded citing patents that shared an inventor or assignee with the focal patent (table~S55).

\subsubsection*{Career stage, team composition, and funders (Fig.~\ref{fig:4}, A to H)}

An author's career is counted from the start of the current period of publishing, with a gap of more than ten years starting a new period, and an inventor's career from the first observed patent filing. Because the record of granted patents begins in 1976, inventor careers that began earlier are only partially observed. Teams are classified by the median career age of the members whose career age is known as early-career (5 years or less), mid-career (more than 5 and less than 20 years), or senior (20 years or more).

Fig.~\ref{fig:4}, A to F, summarizes all papers, paired papers, all patents, and paired patents separately. Within each population we centered improbability in the document's cohort and added back the population mean ($\tilde I_d=I_d-\bar I_{g(d)}+\bar I$). For panels A, C, D, and F, we also subtracted the team-size mean and added back the overall mean before binning. The plotted points are bin means. Table~S34 reports regression contrasts between groups $j$ with cohort fixed effects, holding team size fixed for the career-age and scientist--inventor contrasts:
\begin{equation}
    \tilde I_d=\sum_j\theta_j\,\mathbf{1}[d\in j]+\lambda_{g(d)}+T_d+\varepsilon_d,
	\label{eq:teammodel}
\end{equation}
where $T_d$ denotes the team-size adjustment in the career-age and scientist--inventor contrasts and is omitted for the team-size contrast. In Fig.~\ref{fig:4}, G and H, each focal document contributes the fraction of its five-year citing teams in each career stage among teams with known career age. The upper panels plot cohort-centered mean shares relative to decile 1. The lower panels compare the uncentered age distributions for deciles 8--10 and 1--3. The reported senior-team contrast in the lower panels covers career ages 20--40.
For the funding comparisons in the text, we used papers or patents supported by only one of the funders being compared. We identified funders from OpenAlex funding records and the government-interest statements in PatentsView (table~S36).

\subsubsection*{Examiner-added citations (Fig.~\ref{fig:4}I)}

Patents are divided into PPP patents, patents that are unpaired but cite scientific papers, and all other patents. Whether a patent cites papers is determined from both front-page and in-text references~\cite{marx2020,marx2022}. The source of a citation is recorded when the citing patent was granted in 2002 or later. For focal patent $d$, $X_{d}$ is the number of examiner-added citations over 5 years, set to 0 for uncited patents:
\begin{equation}
	\begin{array}{r@{}l}\displaystyle X_{d} & \displaystyle {}= \sum_{s}\bigl(\beta_{s}I_{d}+\delta_{s}\bigr)\,\mathbf{1}[s(d)=s]+\lambda_{g(d)}+\varepsilon_{d},\\
\displaystyle  & \displaystyle {}\qquad s\in\{\mathrm{PPP},\ \mbox{citing papers},\ \mathrm{other}\}.\end{array}
	\label{eq:examiner}
\end{equation}
Here $I_{d}$ is the patent's improbability and $\delta_{\mathrm{other}}=0$. Group-specific slopes are estimated with filing year--CPC fixed effects. The same model is fitted for each citation type to test differences in slopes between groups. Analyses of the examiner-added share weight each patent by its number of citations with a recorded source (supplementary text S8).

\subsubsection*{Statistical inference}

We fitted linear models by ordinary least squares with the specified fixed effects. All tests were two-sided. For the Fig.~\ref{fig:2} decile contrasts and the Fig.~\ref{fig:4}, A to F, bin means, standard errors assume independence across documents. We used the delta method for the 95\% intervals of the unadjusted probability ratios in Fig.~\ref{fig:1}, E and G. Standard errors were clustered by cohort for Fig.~\ref{fig:3}B and for the career, funding, and examiner regressions, and by both paper and patent for the pair models. Stars denote unadjusted $P$ values below 0.05, 0.01, and 0.001. Table~S27 reports Holm-adjusted $P$ values for the 16 endpoint contrasts in Fig.~\ref{fig:3}, C and D.

D.J.\ used Claude Code (Anthropic) with Claude Fable~5.2
(\texttt{claude-fable-5-2}) and Claude Opus~5.5 to help write the
analysis scripts. D.J.\ reviewed and validated the resulting code.


\subsection*{Supplementary Text}
\noindent Sections~\ref{si:data} to~\ref{si:scisci_measures} document the data and how we measure the improbability of a discovery,
sections~\ref{si:timing} to~\ref{si:examiners} the analyses behind the main figures, and sections~\ref{si:encoders}
and~\ref{si:robustness} robustness checks. In the figures, C5, F5, E5 and G5 denote five-year citations and the Foundation,
Extension and Generalization shares of the five-year citers. Stars mark two-sided tests without adjustment for multiple
comparisons ($^{*}P<0.05$, $^{**}P<0.01$, $^{***}P<0.001$).

\section{Data}\label{si:data}

\subsection{Sources}\label{si:sources}
We calculated citation measures from OpenAlex works~\cite{priem2022} and PatentsView U.S.\ utility patents. The March 2024 OpenAlex snapshot supplied the training and scoring abstracts, and the September 2026 snapshot supplied references, citations and authorships. SciSciNet~\cite{lin2023,sciscinetv2} provides an independent comparison. Table~\ref{tab:sources} lists the source versions and linkage files. Focal documents have at least one reference. Papers are grouped by publication year and first recorded OpenAlex field. Patents are grouped by filing year and primary CPC section for improbability, citation-type shares, and total citation percentiles.

\begin{table}[!htbp]
\centering
{\small\caption{\textbf{Data sources.}}
\label{tab:sources}}
\footnotesize
\renewcommand{\arraystretch}{1.25}
\begin{tabular}{@{}p{0.17\textwidth}p{0.40\textwidth}p{0.35\textwidth}@{}}\hline
\raggedright \textbf{Source} & \raggedright \textbf{Records used} & \raggedright \textbf{Used for}\tabularnewline
\hline
\raggedright OpenAlex \cite{priem2022} & \raggedright Works with their abstracts, publication years, document types, fields, references and
authorships. March 2024 version (works dump of 25 March 2024) for the training corpus and the scored abstracts (work
identifiers attached by normalized title and year); snapshot of 23 September 2026 for metadata, citations and career
histories, whose observation windows run through 2025 & \raggedright Paper language
models and paper improbability; paper citation outcomes (Figures~1--4); authors' career ages (Figure~4)\tabularnewline
\raggedright PatentsView & \raggedright U.S.\ utility patents granted from 1976 through 30 December 2025 (bulk tables dated 21 May 2026; tables of
pre-grant publications dated 5 June 2026): abstracts, filing and grant dates,
CPC classes, disambiguated inventors and assignees, citations of granted patents and of published
applications, and who added each citation & \raggedright Patent language models and patent improbability; patent citation outcomes
(Figures~1--4); inventors' career ages; examiner-added citations (Figure~4I)\tabularnewline
\raggedright Reliance on Science \cite{marx2024,marx2020,marx2022} & \raggedright OpenAlex-based files retrieved in August 2026: patent--paper pairs with their linkage scores (548,315 pairs; patents filed through 2022); patent citations to
papers on the front page and in the text & \raggedright The paired sample (Figures~1C--G and~3); patents that cite papers
(Figure~4I)\tabularnewline
\raggedright Scientist--inventor links \cite{scharfmann2025} & \raggedright Files retrieved in September 2026:
author--inventor identity links (1,269,726 candidate links; those with a confidence of at least 0.5 are used) &
\raggedright Team composition (Figure~4C,F) and two author--inventor matches in Figure~1C\tabularnewline
\raggedright SciSciNet v2 \cite{lin2023} & \raggedright Its paper table: five-year citations, disruption, journal-pair z-scores, sleeping-beauty
coefficient, team size and links to patents, news, clinical trials and grants & \raggedright Validation only
(sections~\ref{si:citation_measures} and~\ref{si:scisci_measures})\tabularnewline
\raggedright Kogan et al.\ \cite{kogan2017} & \raggedright Stock-market value of the patents of listed firms & \raggedright Validation only
(section~\ref{si:scisci_measures})\tabularnewline
\hline
\end{tabular}
\end{table}

\subsection{The data behind each main figure}\label{si:figure_data}
Table~\ref{tab:figure_data} gives sample sizes and eligibility by panel. Both domains use 1980--2005 cohorts for twenty-year windows and 1980--2020 cohorts for five-year windows. Patent citations enter the record at grant, leaving incomplete windows for patents filed after 1998 and 2013, respectively (sections~\ref{si:filing_windows} and~\ref{si:complete_windows}). Figure~4I uses filings from 2001 because citation source is recorded for citing patents granted from 2002. We excluded ChemInform reprints before drawing samples, standardizing scores or ranking citations. These comprised 835,129 records, including 376,318 scored papers, and accounted for 5,152 excluded pairs (section~\ref{si:fig2_contrasts}).

\begin{table}[!htbp]
\centering
{\small\caption{\textbf{The data behind each panel of the main figures.} Observations are documents unless stated; windows run from
the publication year (papers) or the filing year (patents). A patent's window counts the citing patents granted by 2025; it is
complete for the patents filed through 2013 (five years) and through 1998 (twenty years).}\label{tab:figure_data}}
\footnotesize\renewcommand{\arraystretch}{1.2}
\begin{tabular}{@{}p{0.135\textwidth}p{0.255\textwidth}p{0.19\textwidth}p{0.34\textwidth}@{}}\hline
\raggedright \textbf{Panel} & \raggedright \textbf{Observations} & \raggedright \textbf{Cohorts; window} & \raggedright \textbf{Source and eligibility}\tabularnewline
\hline
\raggedright \textbf{Figure 1} \tabularnewline[1pt]
\raggedright c & \raggedright one pair: 9 citing papers and 626 citing patents & \raggedright paper published and patent filed in 1986; every citing year through 2025 & \raggedright the pair of Figure~2A; a paper's citations of papers dated after it are left out \tabularnewline
\raggedright d--g & \raggedright 245,874 pairs (206,856 and 224,895 on the three- and ten-year windows) & \raggedright papers published and patents filed 1980--2020; 3, 5 and 10 years & \raggedright the pairs of Figure~3C; both documents cited within the window \tabularnewline
\raggedright \textbf{Figure~\ref{fig:SI_citation_timing}} \tabularnewline[1pt]
\raggedright b, d, e (papers) & \raggedright 16,908,207 articles; 619,547,678 citers & \raggedright published 1980--2005; 20 years & \raggedright OpenAlex articles with $\geq 1$ reference (articles with a citing year of $\geq$100,000 citations left out); each citer typed $F$, $E$ or $G$ \tabularnewline
\raggedright b, d, e (patents) & \raggedright 3,227,736 patents; 79,960,934 citers & \raggedright filed 1980--2005; 20 years & \raggedright PatentsView utility patents with $\geq 1$ reference; citers dated by filing year, citations to published applications included \tabularnewline
\raggedright c & \raggedright 475, 479 and 531 groups for $F$, $E$ and $G$ & \raggedright as b, d, e & \raggedright OpenAlex subfields and CPC subclasses with at least 1,000 documents cited by the type; curvature exponent $\gamma$ of the group's pooled trajectory; size = documents of the group, cited or not \tabularnewline
\hline
\end{tabular}
\end{table}

\begin{table}[!htbp]
\centering
\addtocounter{table}{-1}
{\small\caption{continued.}}
\footnotesize\renewcommand{\arraystretch}{1.2}
\begin{tabular}{@{}p{0.135\textwidth}p{0.255\textwidth}p{0.19\textwidth}p{0.34\textwidth}@{}}\hline
\raggedright \textbf{Panel} & \raggedright \textbf{Observations} & \raggedright \textbf{Cohorts; window} & \raggedright \textbf{Source and eligibility}\tabularnewline
\hline
\raggedright \textbf{Figure 2} \tabularnewline[1pt]
\raggedright a & \raggedright 1 pair & \raggedright paper 1986, patent filed 1986 & \raggedright Haluska, Whistler and Calfee; word-level NLL under the checkpoints of 1985 \tabularnewline
\raggedright b, k & \raggedright 7,444 words (of 11,517 shared words) & \raggedright papers published and patents filed in 1980--2020 & \raggedright words with $\geq 1$ use per million words in each corpus; the 7,444 are those written as a single WordPiece \tabularnewline
\raggedright c & \raggedright 45,727,472 papers & \raggedright published 1980--2020; 5 years & \raggedright scored papers with $\geq 1$ reference and a citation percentile \tabularnewline
\raggedright d--f & \raggedright 30,238,126 papers & \raggedright as c & \raggedright articles with $\geq 5$ references and $\geq 5$ documents citing them or their references \tabularnewline
\raggedright g & \raggedright 6,803,225 patents & \raggedright filed 1980--2020; 5 years & \raggedright scored patents with $\geq 1$ reference and a citation percentile on the filing clock \tabularnewline
\raggedright h--j & \raggedright 3,527,855 patents & \raggedright as g & \raggedright patents with $\geq 5$ references and $\geq 5$ patents citing them or their references \tabularnewline
\hline
\end{tabular}
\end{table}
\begin{table}[!htbp]
\centering
\addtocounter{table}{-1}
{\small\caption{continued.}}
\footnotesize\renewcommand{\arraystretch}{1.2}
\begin{tabular}{@{}p{0.135\textwidth}p{0.255\textwidth}p{0.19\textwidth}p{0.34\textwidth}@{}}\hline
\raggedright \textbf{Panel} & \raggedright \textbf{Observations} & \raggedright \textbf{Cohorts; window} & \raggedright \textbf{Source and eligibility}\tabularnewline
\hline
\raggedright \textbf{Figure 3} \tabularnewline[1pt]
\raggedright a (surface) & \raggedright 328,749 pairs (of 335,401) & \raggedright paper 1980--2020, patent filed 1980--2020 & \raggedright Reliance on Science pairs, both documents with $\geq 1$ reference; the central 99\% of each side's log PPPL \tabularnewline
\raggedright a (insets) & \raggedright 335,251 paper-side and 334,379 patent-side pair observations & \raggedright papers 1980--2020; patents filed 1980--2020 & \raggedright corpus-wide improbability; reference distributions: 45,732,326 papers and 6,803,225 patents \tabularnewline
\raggedright b (percentiles) & \raggedright 263,752 PPP and 67,130,351 other papers; 254,018 PPP and 6,559,521 other patents & \raggedright papers 1980--2020, patents filed 1980--2020; 5 years & \raggedright every document with $\geq 1$ reference and a five-year window, each once \tabularnewline
\raggedright b (shares) & \raggedright 244,636 and 49,572,405 papers; 201,843 and 5,188,006 patents & \raggedright as b (percentiles) & \raggedright the documents of the row above with a citer in the window \tabularnewline
\raggedright c, d & \raggedright 245,874 pairs (155,643 papers, 152,604 patents) & \raggedright paper 1980--2020, patent filed 1980--2020; 5 years & \raggedright pairs with both documents cited within five years; improbability deciles within the paired documents \tabularnewline
\raggedright \textbf{Figure 4} \tabularnewline[1pt]
\raggedright a--c & \raggedright 44,324,554 papers, of which 245,155 PPP papers & \raggedright published 1980--2020 & \raggedright scored papers with $\geq 1$ reference and an author with a career age \tabularnewline
\raggedright d--f & \raggedright 6,471,417 patents, of which 250,093 PPP patents & \raggedright filed 1980--2020 & \raggedright scored patents with $\geq 1$ reference and an inventor with a career age \tabularnewline
\raggedright g & \raggedright 37,098,378 papers & \raggedright published 1980--2020; 5 years & \raggedright papers with $\geq 1$ reference and a citing team with a career age \tabularnewline
\raggedright h & \raggedright 5,303,820 patents & \raggedright filed 1980--2020; 5 years & \raggedright patents with $\geq 1$ reference and a citing team with a career age \tabularnewline
\raggedright i (counts) & \raggedright 4,578,279 patents: 173,810 PPP, 1,284,909 non-PPP citing papers, 3,119,560 other & \raggedright filed 2001--2020; 5 years & \raggedright patents with $\geq 1$ reference, cited or not; citations whose source is recorded (citing grants from 2002) \tabularnewline
\raggedright i (shares) & \raggedright 3,601,169 patents: 138,253, 1,031,179 and 2,431,737 & \raggedright as i (counts) & \raggedright the patents of the row above with at least one citation of recorded source \tabularnewline
\hline
\end{tabular}
\end{table}

\subsection{Citation measures and their comparison with SciSciNet}\label{si:citation_measures}
All citation measures were computed in this study. A patent's citations are counted by the years between the two filing
years and include citations of published applications; the percentile ranks a count within field or primary CPC section
and year.

\begin{figure}[!htbp]
\centering
\includegraphics[width=\textwidth]{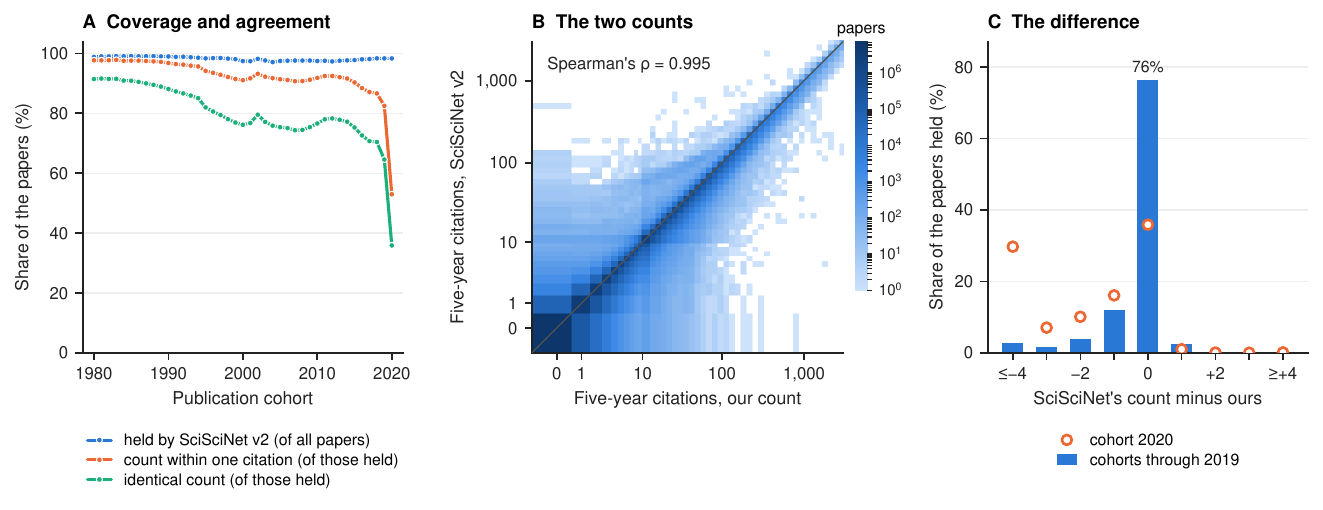}
{\small\caption{\textbf{Our five-year citation counts against SciSciNet's.} \textbf{(A)} By publication cohort (a line joins
consecutive cohorts): the share of the
papers of Figure~2C that SciSciNet v2 holds, and among those the share whose two counts are identical or within one citation.
SciSciNet's citation table ends with the citing year 2024, which truncates the window of the 2020 cohort. \textbf{(B)} The joint
distribution of the two counts over the papers SciSciNet holds (one cell per count up to 9, logarithmic cells beyond; the
line marks equality). \textbf{(C)} The distribution of SciSciNet's count minus ours, for the cohorts through 2019 (bars) and
for the cohort of 2020 (circles).}
\label{fig:SI_Robustness_SciSci_agreement}}
\end{figure}

Fig.~\ref{fig:SI_Robustness_SciSci_agreement} shows that our five-year counts agree with
those of SciSciNet \cite{lin2023}, which holds 98.0\% of the papers of Figure~2C (rank correlation of the two counts 0.995),
less closely in the cohort of 2020, whose window SciSciNet's citation table truncates. Table~\ref{tab:ssn_summary} repeats the paper citation results of the main figures with
SciSciNet's count. Sign and significance are kept (pooled contrast of Figure~2C: $-13.4$ percentile points with our count,
$-13.7$ with SciSciNet's), in every field, each negative under both counts (Chemistry: $-5.7$ points with ours,
$-6.1$ with SciSciNet's). Table~\ref{tab:ssn_agreement} compares the other measures computed in this study with their counterparts in SciSciNet: they
agree in rank, from $\rho=0.99$ for the reference counts to $\rho=0.59$ for the sleeping-beauty coefficient \cite{ke2015},
without being interchangeable in value.

\begin{table}[!htbp]
\centering
{\small\caption{\textbf{The paper citation results of the main figures with our counts and with SciSciNet's.} Differences in the
five-year citation rank are in percentile points; the rows of Figure~3B are mean percentiles. Our estimates use all documents of the respective
figure, SciSciNet's the documents it holds; in the row of the cohorts before 2020 both use the papers SciSciNet holds.}
\label{tab:ssn_summary}}
\footnotesize
\begin{tabular}{@{}lrr@{}}\hline
Result & Our count & SciSciNet v2\\
\hline
Fig.~2C: deciles 8--10 minus 1--3, all papers & $-13.4$\ensuremath{^{***}} & $-13.7$\ensuremath{^{***}} \\
\quad cohorts before 2020 (SciSciNet windows complete) & $-13.6$\ensuremath{^{***}} & $-13.8$\ensuremath{^{***}} \\
\quad Mathematics & $-4.1$\ensuremath{^{***}} & $-4.3$\ensuremath{^{***}} \\
\quad GeoScience & $-11.0$\ensuremath{^{***}} & $-11.6$\ensuremath{^{***}} \\
\quad Physics & $-9.9$\ensuremath{^{***}} & $-9.7$\ensuremath{^{***}} \\
\quad Chemistry & $-5.7$\ensuremath{^{***}} & $-6.1$\ensuremath{^{***}} \\
\quad Materials Science & $-9.7$\ensuremath{^{***}} & $-10.0$\ensuremath{^{***}} \\
\quad Engineering & $-16.1$\ensuremath{^{***}} & $-16.4$\ensuremath{^{***}} \\
\quad Computer Science & $-10.3$\ensuremath{^{***}} & $-10.5$\ensuremath{^{***}} \\
\quad Biology & $-11.9$\ensuremath{^{***}} & $-12.5$\ensuremath{^{***}} \\
\quad Medicine & $-12.1$\ensuremath{^{***}} & $-12.3$\ensuremath{^{***}} \\
\quad Social Sciences & $-21.9$\ensuremath{^{***}} & $-22.4$\ensuremath{^{***}} \\
Fig.~3B: mean percentile, PPP papers & 70.1 & 69.7 \\
Fig.~3B: mean percentile, non-PPP papers & 49.9 & 49.9 \\
Fig.~3C: paper's rank along paper improbability, decile 1 to 10 (linear) & $-2.6$\ensuremath{^{***}} & $-3.3$\ensuremath{^{***}} \\
Fig.~3D: paper's rank along patent improbability, decile 1 to 10 (linear) & $+0.9$\ensuremath{^{***}} & $+1.2$\ensuremath{^{***}} \\
Fig.~3C: deciles 8--10 minus 1--3 along paper improbability & $-2.0$\ensuremath{^{***}} & $-2.6$\ensuremath{^{***}} \\
Fig.~3D: deciles 8--10 minus 1--3 along patent improbability & $+0.7$\ensuremath{^{***}} & $+0.9$\ensuremath{^{***}} \\
Without the citation requirement: along paper improbability & $-6.7$\ensuremath{^{***}} & $-7.1$\ensuremath{^{***}} \\
Without the citation requirement: along patent improbability & $+1.0$\ensuremath{^{***}} & $+1.3$\ensuremath{^{***}} \\
\hline
\end{tabular}
\end{table}

\begin{table}[!htbp]
\centering
{\small\caption{\textbf{Agreement with SciSciNet for the papers in Figure~2.} Papers that have the measure in both sources.
$\rho$: Spearman's correlation between the two sources, with observations ranked within publication year $\times$ field. Equal and within one are
given for counts, the share of papers on the same side of zero for signed indices.}
\label{tab:ssn_agreement}}
\footnotesize
\begin{tabular}{@{}lrrrrr@{}}\hline
Measure & Papers & $\rho$ within cells & Equal (\%) & Within one (\%) & Same sign (\%)\\
\hline
Five-year citations & 44,790,109 & 0.995 & 73.8 & 88.5 & -- \\
CD index (disruption) & 39,728,464 & 0.774 & -- & -- & 79.9 \\
Journal-pair z-score, median & 30,593,189 & 0.696 & -- & -- & 98.1 \\
Journal-pair z-score, 10th percentile & 30,593,189 & 0.687 & -- & -- & 77.2 \\
Sleeping-beauty coefficient & 39,342,168 & 0.593 & -- & -- & 65.5 \\
Authors & 44,571,193 & 0.840 & 84.9 & 91.7 & -- \\
References & 44,794,947 & 0.991 & 43.5 & 68.7 & -- \\
\hline
\end{tabular}
\end{table}

\subsection{Patent--paper pairs}\label{si:ppp}
Patent--paper pairs are single discoveries written down twice, as a paper and as a granted patent
\cite{murray2002,marx2024}; the main text uses 335,401 pairs. They sample science-linked inventions and their
papers and are not a random sample of either literature. Table~\ref{tab:ppp_funnel} shows how the 245,874 pairs of
Figure~3C,D follow from them: both documents cited within five years (185,493 with a complete patent window).
Table~\ref{tab:ppp_composition} shows
that pairs are concentrated where science and invention overlap; paired patents are more improbable than the patents of their
filing year and section in every section (mean improbability between $+0.23$ and $+0.53$), whereas paired papers are, in most
fields, slightly less improbable than the papers of their field and year. Table~\ref{tab:ppp_examples} gives two pairs from
each corner of the joint distribution of the two improbability scores.

\paragraph{The two abstracts of a pair.} The paper and the patent of a pair describe one discovery in two genres, and their
abstracts are far closer to each other than to unrelated documents. On a random sample of 400 pairs whose paper
abstract is the corpus abstract, the TF-IDF cosine between the paper's abstract and the paired patent's abstract averages
0.25, against 0.01 between the same paper abstracts and the patent abstracts of other sampled pairs
(English stop words removed, sublinear term frequencies): the abstracts of a pair are about 20 times as similar
as those of unrelated papers and patents. The similarity is that of two descriptions of one discovery written for different
readers, not of duplicated text, and the two language models read the two texts differently (section~\ref{si:cross}).

\begin{table}[!htbp]
\centering
{\small\caption{\textbf{From the pair population to the sample of Figure~3C,D.} Each row adds a condition to the row above; the last
row counts the pairs of the sample whose patent has a complete five-year window on the filing clock
(section~\ref{si:complete_windows}).}
\label{tab:ppp_funnel}}
\footnotesize
\begin{tabular}{@{}lrrr@{}}\hline
Condition & Pairs & Papers & Patents\\
\hline
Pairs published and filed 1980--2020, both documents with $\geq 1$ reference & 335,401 & 205,305 & 205,409 \\
Both documents with an improbability decile & 332,819 & 204,094 & 203,755 \\
Paper's five-year window closed (published by 2020) & 332,819 & 204,094 & 203,755 \\
Patent's five-year window observed (filed by 2020) & 332,819 & 204,094 & 203,755 \\
Both five-year citation percentiles observed & 332,815 & 204,091 & 203,753 \\
Paper cited within its window & 311,086 & 189,072 & 192,463 \\
Patent cited within its window: the sample of Figure~3C,D & 245,874 & 155,643 & 152,604 \\
\quad of which the patent's window is complete (filed by 2013) & 185,493 & 122,516 & 115,758 \\
\hline
\end{tabular}
\end{table}

\begin{table}[!htbp]
\centering
{\small\caption{\textbf{The paired documents by field and by CPC section.} Documents of Figure~2's population (scored, at least one
reference). Share: of the paired documents and of all documents of the side (percent). Improbability: the mean within-cell
z-score, standardized over all scored documents.}\label{tab:ppp_composition}}
\footnotesize
\begin{tabular}{@{}p{0.42\textwidth}rrrrr@{}}\hline
 & \multicolumn{3}{c}{Documents} & \multicolumn{2}{c}{Mean improbability}\tabularnewline
\cline{2-4}\cline{5-6}
 & Paired & Share, paired & Share, all & Paired & All\tabularnewline
\hline
\multicolumn{6}{@{}l}{\emph{Papers, by field}} \tabularnewline
\raggedright \quad Engineering & 60,160 & 24.3 & 15.2 & $-0.28$ & $-0.18$ \tabularnewline
\raggedright \quad Medicine & 47,548 & 19.2 & 20.1 & $-0.17$ & $-0.12$ \tabularnewline
\raggedright \quad Biochemistry, Genetics and Molecular Biology & 35,987 & 14.5 & 8.1 & $-0.16$ & $-0.07$ \tabularnewline
\raggedright \quad Computer Science & 32,042 & 12.9 & 7.6 & $-0.24$ & $-0.17$ \tabularnewline
\raggedright \quad Materials Science & 16,712 & 6.8 & 4.7 & $-0.04$ & $-0.08$ \tabularnewline
\raggedright \quad Physics and Astronomy & 11,689 & 4.7 & 5.4 & $-0.17$ & $-0.09$ \tabularnewline
\raggedright \quad Chemistry & 10,607 & 4.3 & 3.0 & $+0.04$ & $-0.02$ \tabularnewline
\raggedright \quad Immunology and Microbiology & 8,789 & 3.5 & 1.5 & $-0.16$ & $-0.09$ \tabularnewline
\hline
\end{tabular}
\end{table}

\begin{table}[!htbp]
\centering
\addtocounter{table}{-1}
{\small\caption{continued.}}
\footnotesize
\begin{tabular}{@{}p{0.42\textwidth}rrrrr@{}}\hline
 & \multicolumn{3}{c}{Documents} & \multicolumn{2}{c}{Mean improbability}\tabularnewline
\cline{2-4}\cline{5-6}
 & Paired & Share, paired & Share, all & Paired & All\tabularnewline
\hline
\raggedright \quad Neuroscience & 5,641 & 2.3 & 2.5 & $-0.16$ & $-0.07$ \tabularnewline
\raggedright \quad Agricultural and Biological Sciences & 5,383 & 2.2 & 4.3 & $-0.51$ & $-0.14$ \tabularnewline
\raggedright \quad Environmental Science & 3,218 & 1.3 & 4.5 & $-0.43$ & $-0.14$ \tabularnewline
\raggedright \quad Chemical Engineering & 1,735 & 0.7 & 0.4 & $-0.04$ & $-0.07$ \tabularnewline
\raggedright \quad Pharmacology, Toxicology and Pharmaceutics & 1,357 & 0.5 & 0.5 & $-0.17$ & $-0.11$ \tabularnewline
\raggedright \quad Energy & 1,334 & 0.5 & 0.7 & $-0.30$ & $-0.20$ \tabularnewline
\raggedright \quad Earth and Planetary Sciences & 1,211 & 0.5 & 2.1 & $-0.18$ & $-0.12$ \tabularnewline
\raggedright \quad Nursing & 971 & 0.4 & 0.5 & $-0.35$ & $-0.16$ \tabularnewline
\raggedright \quad Decision Sciences & 554 & 0.2 & 1.0 & $-0.14$ & $-0.15$ \tabularnewline
\hline
\end{tabular}
\end{table}
\begin{table}[!htbp]
\centering
\addtocounter{table}{-1}
{\small\caption{continued.}}
\footnotesize
\begin{tabular}{@{}p{0.42\textwidth}rrrrr@{}}\hline
 & \multicolumn{3}{c}{Documents} & \multicolumn{2}{c}{Mean improbability}\tabularnewline
\cline{2-4}\cline{5-6}
 & Paired & Share, paired & Share, all & Paired & All\tabularnewline
\hline
\raggedright \quad Social Sciences & 534 & 0.2 & 5.9 & $-0.40$ & $-0.24$ \tabularnewline
\raggedright \quad Dentistry & 522 & 0.2 & 0.5 & $-0.24$ & $-0.09$ \tabularnewline
\raggedright \quad Psychology & 496 & 0.2 & 2.6 & $-0.32$ & $-0.16$ \tabularnewline
\raggedright \quad Health Professions & 310 & 0.1 & 1.5 & $-0.46$ & $-0.24$ \tabularnewline
\raggedright \quad Business, Management and Accounting & 277 & 0.1 & 2.0 & $-0.27$ & $-0.23$ \tabularnewline
\raggedright \quad Veterinary & 215 & 0.1 & 0.2 & $-0.37$ & $-0.11$ \tabularnewline
\raggedright \quad Mathematics & 171 & 0.1 & 1.9 & $-0.08$ & $-0.06$ \tabularnewline
\raggedright \quad Economics, Econometrics and Finance & 69 & 0.0 & 1.9 & $-0.09$ & $-0.22$ \tabularnewline
\raggedright \quad Arts and Humanities & 50 & 0.0 & 1.5 & $-0.66$ & $-0.19$ \tabularnewline
\multicolumn{6}{@{}l}{\emph{Patents, by CPC section}} \tabularnewline
\raggedright \quad C Chemistry; metallurgy & 79,790 & 31.5 & 9.9 & $+0.23$ & $-0.01$ \tabularnewline
\raggedright \quad G Physics & 70,419 & 27.8 & 26.5 & $+0.49$ & $+0.01$ \tabularnewline
\raggedright \quad H Electricity & 45,369 & 17.9 & 24.4 & $+0.53$ & $+0.01$ \tabularnewline
\raggedright \quad A Human necessities & 39,316 & 15.5 & 13.4 & $+0.23$ & $-0.01$ \tabularnewline
\raggedright \quad B Operations; transport & 11,425 & 4.5 & 14.5 & $+0.35$ & $+0.01$ \tabularnewline
\raggedright \quad F Mechanical engineering & 4,517 & 1.8 & 7.6 & $+0.31$ & $+0.00$ \tabularnewline
\raggedright \quad E Fixed constructions & 1,435 & 0.6 & 2.8 & $+0.45$ & $-0.00$ \tabularnewline
\raggedright \quad D Textiles; paper & 780 & 0.3 & 0.9 & $+0.23$ & $+0.00$ \tabularnewline
\hline
\end{tabular}
\end{table}

\begin{table}[!htbp]
\centering
{\small\caption{\textbf{Patent--paper pairs from the four corners of the joint distribution of improbability.} Paper (left: venue, year,
field, improbability and its decile, five-year citation percentile C5 on a 0--1 scale, OpenAlex identifier, the first sentence of
the abstract) and patent (right: first assignee, filing year, CPC section, improbability, C5 on the filing clock, patent number,
the first sentence of the abstract). A corner is deciles 1--2 or 9--10 of each improbability; its two pairs are those with the
highest sum of the two citation percentiles among the pairs whose paper is scored on its abstract in the training corpus, whose two
documents have a five-year citation percentile and whose two abstracts have at least 40 words each and belong to no other
document.}\label{tab:ppp_examples}}
\footnotesize
\begin{tabular}{@{}p{0.485\textwidth}p{0.485\textwidth}@{}}\hline
Paper & Patent\\
\hline
\multicolumn{2}{@{}l}{\textbf{Both probable}}\\
*[2pt]
\emph{ACM Transactions on Information Systems} (2005), Computer Science; improbability $-1.25$ (decile 1),
C5 1.00; \texttt{W2112430581}.\newline ``The article presents a multidimensional (MD) approach to recommender systems that can provide recommendations based on additional contextual information besides the typical information on users and items used in most of the ...'' &
New York University, filed 2009, CPC G;
improbability $-1.23$ (decile 1), C5 1.00; US 8,103,611.\newline ``Exemplary non-transitory computer-readable medium, method and system for providing at least one recommendation to users and applications using multidimensional data.''\\
\hline
\emph{Genome Research} (1995), Biochemistry, Genetics and Molecular Biology; improbability $-1.29$ (decile 1),
C5 1.00; \texttt{W1994091239}.\newline ``The 5' nuclease PCR assay detects the accumulation of specific PCR product by hybridization and cleavage of a double-labeled fluorogenic probe during the amplification reaction.'' &
Applied Biosystems Division, Perkin-Elmer Corp., filed 1994, CPC C;
improbability $-1.18$ (decile 1), C5 1.00; US 5,538,848.\newline ``A method is provided for monitoring the progress of nucleic acid amplifications that rely on a nucleic acid polymerase having $5'\to3'$ exonuclease activity.''\\
\hline
\end{tabular}
\end{table}

\begin{table}[!htbp]
\centering
\addtocounter{table}{-1}
{\small\caption{continued.}}
\footnotesize
\begin{tabular}{@{}p{0.485\textwidth}p{0.485\textwidth}@{}}\hline
Paper & Patent\\
\hline \hline
\multicolumn{2}{@{}l}{\textbf{Paper improbable, patent probable}}\\
*[2pt]
\emph{Annals of Physics} (2007), Engineering; improbability $+1.28$ (decile 9),
C5 1.00; \texttt{W2081198853}.\newline ``We investigate whether, and to what extent, the physical phenomenon of long-lifetime resonant electromagnetic states with localized slowly-evanescent field patterns can be used to transfer energy efficiently over non-negligible distances, even in ...'' &
Massachusetts Institute Of Technology, filed 2009, CPC B;
improbability $-1.26$ (decile 1), C5 1.00; US 8,400,024.\newline ``Described herein are embodiments of transferring electromagnetic energy that includes a first electromagnetic resonator receiving energy from an external power supply, said first resonator having a resonant frequency $\omega$1, an intrinsic loss ...''\\
\hline
\emph{IBM Journal of Research and Development} (2008), Materials Science; improbability $+0.90$ (decile 9),
C5 1.00; \texttt{W1987201308}.\newline ``Nonvolatile RAM using resistance contrast in phase-change materials [or phase-change RAM (PCRAM)] is a promising technology for future storage-class memory.'' &
Macronix International Co., Ltd., filed 2006, CPC H;
improbability $-1.03$ (decile 2), C5 1.00; US 8,237,140.\newline ``An integrated circuit with an embedded memory comprises a substrate and a plurality of conductor layers arranged for interconnecting components of the integrated circuit.''\\
\hline
\end{tabular}
\end{table}
\begin{table}[!htbp]
\centering
\addtocounter{table}{-1}
{\small\caption{continued.}}
\footnotesize
\begin{tabular}{@{}p{0.485\textwidth}p{0.485\textwidth}@{}}\hline
Paper & Patent\\
\hline
 \hline
\multicolumn{2}{@{}l}{\textbf{Paper probable, patent improbable}}\\
*[2pt]
\emph{Nature Biotechnology} (2014), Biochemistry, Genetics and Molecular Biology; improbability $-1.21$ (decile 1),
C5 1.00; \texttt{W2108038398}.\newline ``Guide RNAs with shorter regions of complementarity to target sites reduce off-target effects.'' &
The General Hospital Corporation, filed 2014, CPC C;
improbability $+1.89$ (decile 10), C5 1.00; US 10,119,133.\newline ``Crispr-cas genome editing uses a guide rna, which includes both a complementarity region, which binds the target dna by base-pairing, and a cas9-binding region, to direct a cas9 nuclease to a target ...''\\
\hline
\emph{Proceedings of the National Academy of Sciences} (2006), Engineering; improbability $-1.37$ (decile 1),
C5 1.00; \texttt{W2119708685}.\newline ``Microscale technologies are emerging as powerful tools for tissue engineering and biological studies.'' &
The General Hospital Corporation, filed 2002, CPC A;
improbability $+1.04$ (decile 9), C5 1.00; US 7,371,400.\newline ``The invention provides for translating two-dimensional microfabrication technology into the third dimension.''\\
\hline
\multicolumn{2}{@{}l}{\textbf{Both improbable}}\\
*[2pt]
\emph{venue not recorded} (2009), Computer Science; improbability $+1.53$ (decile 10),
C5 1.00; \texttt{W2157614013}.\newline ``To be agile and cost effective, data centers should allow dynamic resource allocation across large server pools.'' &
Microsoft Corporation, filed 2009, CPC H;
improbability $+1.88$ (decile 10), C5 1.00; US 8,160,063.\newline ``A system for commoditizing data center networking is disclosed.''\\
\hline
\emph{Proceedings of the National Academy of Sciences} (1990), Medicine; improbability $+1.14$ (decile 9),
C5 1.00; \texttt{W1983488739}.\newline ``Additional mutations in the cystic fibrosis (CF) gene were identified in the regions corresponding to the two putative nucleotide (ATP)-binding folds (NBFs) of the predicted polypeptide.'' &
The Regents Of The University Of Michigan, filed 1990, CPC C;
improbability $+1.80$ (decile 10), C5 1.00; US 5,240,846.\newline ``The present invention comprises gene therapy for treating cystic fibrosis(cf).''\\
\hline
\end{tabular}
\end{table}

\begingroup
\paragraph{The publication year of the paired papers.} A paper's publication year is that of the OpenAlex
release of 2026, which also dates its citations; its score is that of the cohort in which the training corpus, built from
the release of 2024, places it, read by the checkpoint of the year before that cohort. For 4.9\% of the papers of the
pairs of Figure~3C,D the two years differ: for 4.8\% the scoring model had been trained through the paper's publication
year or later, and for 0.1\% it had stopped more than one year before it. Fitted on the pairs whose paper is scored
by the checkpoint of the year before its publication year (95.2\% of the pairs), the model of Figure~3C,D gives contrasts
between the tenth and the first decile that differ from those of the figure by at most 0.20 percentile points.
\endgroup

\section{Measuring improbability}\label{si:atypicality}
\begin{figure}[!htbp]
\centering
\includegraphics[width=0.9\textwidth]{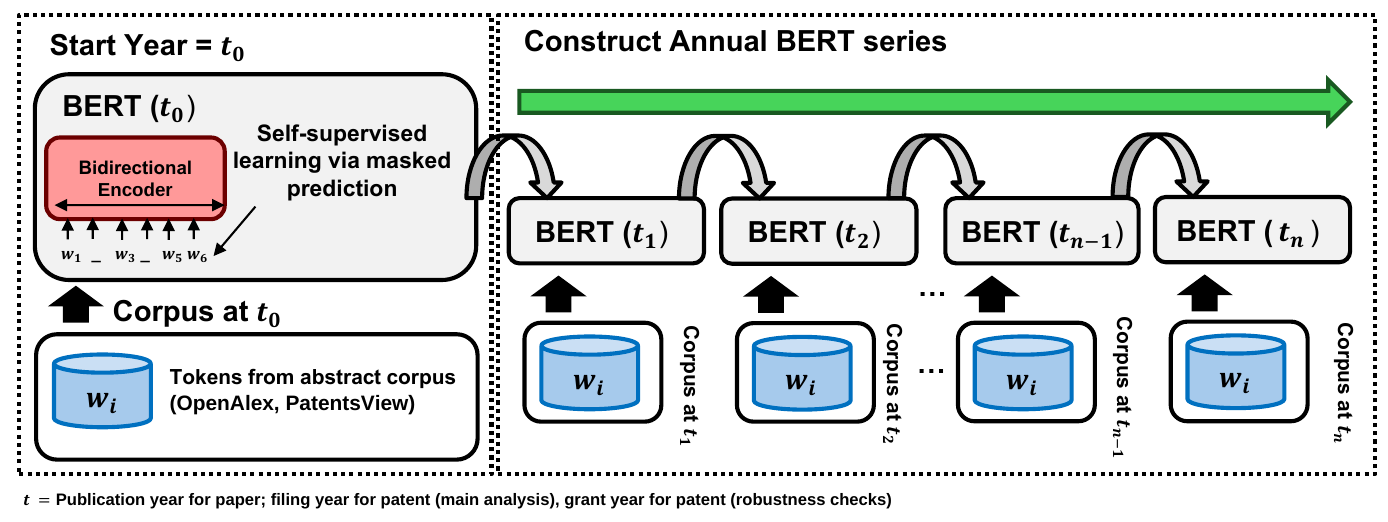}
{\small\caption{\textbf{Cumulative Model Training Framework}
Annual masked language model chains: each year's encoder inherits the previous year's weights and updates its weights using that year's corpus.}
\label{fig:Cumulative Model Training}}
\end{figure}

We use a document's abstract to estimate how improbable the knowledge it reports was in light of prior work in its domain. We score each abstract with the domain's masked language model trained through the preceding year. The two primary chains, PaperBERT (OA\_BERT in the figure labels) and
PatentBERT (Pat\_BERT\_filing), start from the general-English \texttt{bert-base-uncased} encoder \cite{devlin2019}; chains
initialized from SciBERT \cite{beltagy2019} and from BERT for Patents \cite{srebrovic2020} serve as robustness
specifications (section~\ref{si:encoders}). Fig.~\ref{fig:Cumulative Model Training} shows how a chain is built: each year's
encoder inherits the previous year's weights and updates them on that year's corpus.

\subsection{Purpose and design of the continual training strategy}\label{si:strategy}
For improbability to be ex ante, the model that scores a document must encode its community's accumulated discourse and
predate the document. One checkpoint was built per year and domain: the checkpoint of year $t$ (written $M_t$ in the tables), trained through $t$, scored
the documents arriving in $t{+}1$ before their cohort entered any update (the lag-one rule). Each chain made one pass through each annual cohort in chronological order, retaining the preceding year's weights.
The volume of training text therefore varies by year. Comparing scores for the same documents across checkpoints
reveals how predictions change as the model learns from later cohorts.

\subsection{Training corpora}\label{si:corpora}
The two corpora used to estimate historical language distributions are kept separate from the patent--paper pairs used in
Figure~3. The pairs train neither model (section~\ref{si:ppp}), so a pair document's appearance in a later annual corpus is
not, by itself, evidence of leakage.

\subsubsection{The OpenAlex paper corpus}
The annual paper files hold the English OpenAlex records from 1970 onward whose abstract can be reconstructed; titles are
not used. Document type is not filtered (articles are about 93\% of the records of 2000), so the paper-side chains are scholarly-document language
models, not strictly journal-article models; for claims about journal articles, article-only focal samples and type--year
controls serve as robustness checks. The terminal snapshot is incomplete: the last reliable paper-stock checkpoint is that
of 2023. Table~\ref{tab:openalex_corpus} gives the composition of the corpus (about 98 million records for 1976--2025; 7,942
in 2024 and 31 in 2025) and the methodological implication of each choice.

\begin{table}[!htbp]
\centering
{\small\caption{\textbf{Composition of the OpenAlex training corpus.}
Implementation choices and their methodological implications for the
paper-side models.}
\label{tab:openalex_corpus}}
\footnotesize
\renewcommand{\arraystretch}{1.2}
\begin{tabular}{@{}p{0.12\textwidth}p{0.42\textwidth}p{0.34\textwidth}@{}}\hline
\textbf{Item} & \textbf{Implementation} & \textbf{Methodological
implication}\\
\hline
Source and filters & Full OpenAlex works dump; \texttt{language = "en"};
\texttt{publication\_year} ${}\ge{}$ 1970; successfully reconstructed
abstract & The estimand is conditional on English documents with available
abstracts\\
Document types & No type filter. In 2000: 1,273,954 articles, 42,456 book
chapters, 24,130 books, 11,508 reports, 6,627 dissertations, and others &
Articles are about 93\%, but this is not a pure journal-article model;
changing type composition can enter trends\\
Scale & About 98 million records for 1976--2025; 365,036 in 1976 and
5,226,616 in 2021 & Natural-volume exposure rises sharply, producing many
more updates in recent years\\
Training text & Abstract only; lowercased; \texttt{max\_length}${}=256$;
15\% MLM masking & Title information is excluded and long abstracts are
truncated\\
Identifiers & \texttt{openalex\_id} attached through normalized
title--year matching & Average coverage is about 90\%; same-year duplicate
titles were dropped, inducing linkage selection\\
Terminal years & 7,942 records in 2024 and 31 in 2025 & Snapshot-truncated,
not complete annual corpora\\
\hline
\end{tabular}
\end{table}

\subsubsection{The USPTO patent corpus}
The annual patent corpus holds the U.S.\ utility patents of PatentsView with a nonempty abstract, grouped by filing year, so
the training stock and the scoring clock are aligned. Filing cohorts from 2021 on lack the filings not yet granted by the
snapshot (section~\ref{si:analysis_window}). Table~\ref{tab:uspto_corpus} gives the composition of the corpus (8,414,327
records filed 1976--2025) and the methodological implication of each choice.

\begin{table}[!htbp]
\centering
{\small\caption{\textbf{Composition of the USPTO patent training corpus.}
Implementation choices and their methodological implications for the
patent-side models.}
\label{tab:uspto_corpus}}
\footnotesize
\renewcommand{\arraystretch}{1.2}
\begin{tabular}{@{}p{0.12\textwidth}p{0.42\textwidth}p{0.34\textwidth}@{}}\hline
\textbf{Item} & \textbf{Implementation} & \textbf{Methodological
implication}\\
\hline
Annual event & \texttt{year} is the application's filing year &
$M_t^{\mathrm{patent}}$ adapts to the technical solutions filed through $t$
that were later granted\\
Training fields & The annual training files contain \texttt{patent\_id}, \texttt{year} and \texttt{abstract}; the trainer reads the abstract &
The patents behind every checkpoint can be listed by identifier\\
Scale & 8,414,327 records filed 1976--2025; 65,791 in 1976, 351,015 in
2019, 329,036 in 2020 & Broad coverage of the U.S.\ granted-patent stock by
filing year\\
Filter & Nonempty abstracts only & The corpus is conditional on grants with
abstract text\\
Preprocessing & Lowercased upstream; abstract only;
\texttt{max\_length}${}=256$; 15\% MLM & Consistent with the uncased
tokenizers of both patent-side initializations\\
Terminal years & Filing cohorts from 2021 on are incomplete: 51,104 records
filed in 2024 and 5,064 in 2025 & Filings not yet granted by the snapshot
are missing; these cohorts are not comparable with complete years\\
\hline
\end{tabular}
\end{table}

\subsection{Two institutional clocks}\label{si:dual_clock}
\label{eq:paper_update}
\label{eq:patent_update}
Arrival and stock entry are dated by the same event: a paper enters the training stock in its publication year and a granted
patent in its filing year, and grant decides only which filings enter. The patent stock thus records what had been filed, not
only what was public at the time: some filings were granted, and their texts published, only after the focal filing.
Table~\ref{tab:institutional_clocks} gives the arrival event, the stock-entry event, the training corpus through year $t$
and the cohort scored in $t{+}1$; within-year information is ignored.

\begin{table}[!htbp]
\centering
{\small\caption{\textbf{Institutional clocks for papers and patents.}
For papers, publication is simultaneously the observed arrival event and the
model-stock entry event; for patents, arrival is the filing of a newly
codified solution, and the model stock is dated by filing too, among the
patents granted by the end of the data, so training and scoring run on the
same clock.}
\label{tab:institutional_clocks}}
\small
\renewcommand{\arraystretch}{1.15}
\begin{tabular}{@{}lp{0.15\textwidth}p{0.15\textwidth}p{0.24\textwidth}p{0.19\textwidth}@{}}\hline
\textbf{Domain} & \textbf{Observed arrival event} & \textbf{Model-stock entry
event} & \textbf{Training corpus for $M_t$} & \textbf{Cohort scored in
$t{+}1$}\\
\hline
Papers  & Publication year & Publication year & Abstracts published through
$t$ & Papers published in $t{+}1$\\
Patents & Filing year & Filing year (granted patents) & Abstracts of granted
patents filed through $t$ & Patents filed in $t{+}1$\\
\hline
\end{tabular}
\end{table}

\subsection{Model families and training configuration}
\label{si:model_families}
\label{si:training_protocol}
All six chains were trained with the same annual protocol and hyperparameters and differ only in domain corpus, the year
that dates a patent in it (filing or grant), initialization and tokenizer. Continued pretraining does not erase later knowledge embedded in an initialization, so an early
checkpoint is not a blank model of its year. One epoch per year gives more gradient steps to years with more documents, so
annual mean levels are not compared across years. Table~\ref{tab:model_families} lists the chains: the generic-BERT chains
of papers and of patents by filing year are the primary specifications, and the domain-initialized chains and the two chains
of patents by grant year the robustness specifications (section~\ref{si:encoders}). The paper chains were not updated on the
cohort of 2025, whose 31 abstracts are fewer than the 100 that an update requires, so their checkpoint of 2025 is that of 2024.
Table~\ref{tab:training_args} gives the shared configuration, fixed for the whole historical run.

\begin{table}[!htbp]
\centering
{\small\caption{\textbf{Six implemented model chains.}
The same chronological continual-pretraining logic is run over two domain
corpora and two initializations per domain, with the patents cohorted by filing year and by grant year; the generic-BERT
chains of papers and of patents by filing year are the primary specifications and the other four the robustness
specifications.}
\label{tab:model_families}}
\footnotesize
\renewcommand{\arraystretch}{1.2}
\begin{tabular}{@{}p{0.22\textwidth}p{0.28\textwidth}p{0.20\textwidth}p{0.20\textwidth}@{}}\hline
\textbf{Model family} & \textbf{Domain corpus} & \textbf{Initialization} &
\textbf{Role}\\
\hline
PaperBERT & English OpenAlex scholarly-document abstracts by publication
year (type unfiltered) & \texttt{bert-base-\allowbreak uncased} & Primary
paper-side chain\\
PaperBERT (SciBERT initialization) & Same corpus &
\texttt{allenai/\allowbreak scibert\allowbreak\_scivocab\allowbreak\_uncased}
& Scientific-domain robustness\\
PatentBERT & U.S.\ granted-patent abstracts by filing year &
\texttt{bert-base-\allowbreak uncased} & Primary patent-side
chain\\
PatentBERT (BERT for Patents initialization) & Same corpus & BERT for Patents (BERT-large) &
Patent-domain robustness\\
PatentBERT on grant years & U.S.~granted-patent abstracts by grant year &
\texttt{{bert-base-\allowbreak} uncased} & Robustness to the year that dates a patent (section~\ref{si:encoders})\\
PatentBERT on grant years (BERT for Patents initialization) & Same corpus as the row above & BERT for Patents (BERT-large) &
Patent-domain robustness on grant years (section~\ref{si:encoders})\\
\hline
\end{tabular}
\end{table}

\begin{table}[!htbp]
\centering
{\small\caption{\textbf{Shared annual training configuration.} Settings common
to all six model chains and their interpretation.}
\label{tab:training_args}}
\small
\renewcommand{\arraystretch}{1.15}
\begin{tabular}{@{}llp{0.55\textwidth}@{}}\hline
\textbf{Setting} & \textbf{Value} & \textbf{Interpretation}\\
\hline
Sequence length & 256 & Maximum subword length in training, with truncation
(scoring covers every token; section~\ref{si:scoring_protocol})\\
Masking & 15\% dynamic & MLM targets re-drawn stochastically each batch\\
Epochs & 1 & One pass over each annual corpus; limits memorization\\
Batch size & 32/device & Per-device batch size\\
Learning rate & \texttt{1e-4} & Annual update strength, held fixed across
years\\
Warmup ratio & 0.02 & Warmup and linear decay restart with each annual cohort\\
Weight decay & 0.01 & Standard regularization\\
Precision & bf16 & Mixed precision for throughput and stability\\
\texttt{group\_by\_length} & True & Reduces padding waste\\
\texttt{load\_best\_model\_at\_end} & False & No validation loss; the annual
checkpoint is the end of its epoch\\
Save/logging & Epoch & One annual save; evaluation switched off\\
Validation split & None & Each annual corpus is used in full (100\%)\\
Seeds & 42 & All chains use the same seed, so between-seed variation is unknown\\
\hline
\end{tabular}
\end{table}

\subsection{From token-level negative log-likelihood to PPPL}\label{si:definitions}
\label{eq:pll}
\label{eq:npll}
Each eligible token of a document is masked in turn, and the checkpoint's log-likelihood of recovering it from the remaining
context is recorded; the sum over tokens is the document's pseudo-log-likelihood \cite{salazar2020}. NPLL is the negative of
that sum averaged over the scored tokens, and PPPL is the exponential of NPLL: higher values mean that the checkpoint
assigned lower conditional probability to the document's tokens. PPPL is the headline measure of the main text; NPLL, its
logarithm, is the primary regression variable, because exponentiation right-skews extreme values.

\subsection{Deterministic scoring protocol}\label{si:scoring_protocol}
Each checkpoint was run in evaluation mode and scored every token of the abstract, special tokens excepted, exactly once: the
entire abstract was covered in windows of 256 tokens (254 content tokens) that moved by 127 tokens. Masking one token at a time leaves the other pieces of a split word visible. These pieces can make the masked token easier to predict.

\subsection{Scoring clocks and the lag-one rule}\label{si:scoring_clocks}
\label{eq:paper_score}
\label{eq:patent_score}
Each document was scored by the last checkpoint that predates its focal event (publication for papers, filing for patents),
so no focal document influenced the model that scored it and the score is prior-stock surprise, not within-cohort rarity.
Patents were scored at filing, when a discovery is first formally codified; scoring at grant would entangle the measure
with prosecution lag and with institutional selection. The patent score describes the wording of the grant-stage abstract indexed by filing year, as in the training corpus.

\subsection{Standardization}\label{si:standardization}
\label{eq:zscore}
Improbability is the $z$-score of the logarithm of PPPL within a cell (publication year $\times$ first recorded OpenAlex field for
papers, filing year $\times$ CPC section for patents), after abstracts classified as placeholders (PPPL below 1.0001) and boilerplate (the same
combination of token count and mean token surprisal in 20 or more documents, the mark of a repeated text) were excluded. Deciles were cut within the same cells among the documents
with at least one reference, the population of the analyses; the standardization also includes documents without references,
so this population's mean improbability need not be zero ($-0.14$ for papers, $0.00$ for patents). Raw PPPL is not a common
scale across decades or between the two chains, so documents are compared within cells only; Figure~3C,D recompute
improbability and its deciles among the paired documents of each cell.

\subsection{Why raw scores are compared within field and year}\label{si:raw_pppl_cells}
\begin{figure}[!htbp]
\centering
\includegraphics[width=0.941\textwidth]{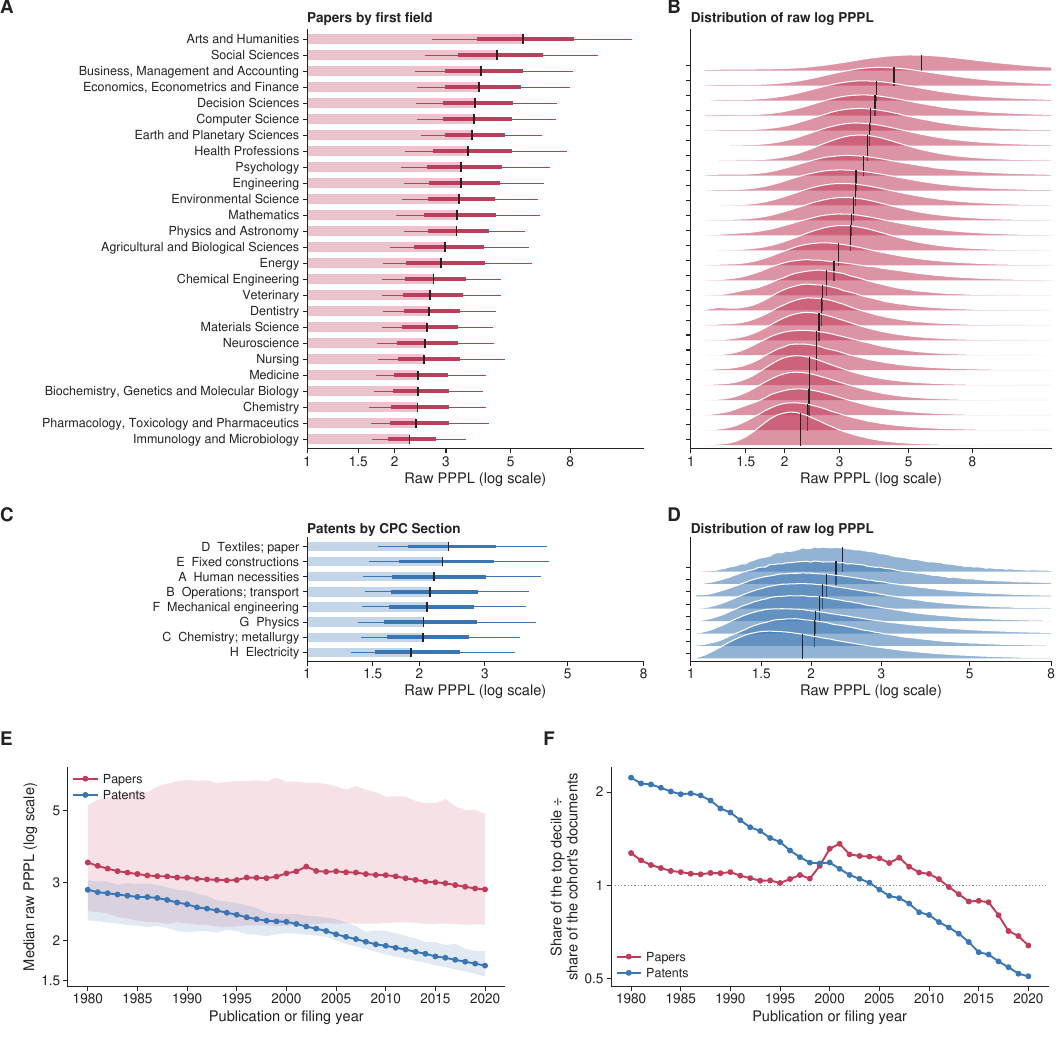}
{\small\caption{\textbf{Raw scores by field, CPC section and cohort.} \textbf{(A, C)} Raw PPPL of the papers by first field
and of the patents by CPC section: bars to the median, thick lines the interquartile range, thin lines the 10th to
90th percentiles (log scale). \textbf{(B, D)} The distribution of raw log PPPL in each field (section), in the order and
on the axis of (A, C): the ridges share one vertical scale (the share of the documents per unit of log PPPL); vertical
lines, the medians. \textbf{(E)} The median raw PPPL by publication or filing year, with the range of the medians of the
year's fields (sections). \textbf{(F)} Each cohort's share of the top decile of the raw score pooled over the cells, over its
share of the documents. The documents
of the standardization: 71,333,225 papers published in 1980--2020 and 7,397,683 patents filed in 1980--2020.}
\label{fig:SI_raw_pppl_cells}}
\end{figure}

Raw PPPL is not a common scale across fields or cohorts (Fig.~\ref{fig:SI_raw_pppl_cells}). Among papers, the median
raw PPPL of a first field ranges from 2.25 (Immunology and Microbiology) to 5.50
(Arts and Humanities); the field holds 16.8\% of the variance of log PPPL, the cohort
0.6\% and their cells 18.0\%. Among patents the order is the reverse: the CPC
section holds 1.3\% and the filing year 10.1\%, as the median falls from
2.85 for the filings of 1980 to 1.67 for those of 2020; each cohort is scored by another
checkpoint of its chain. The spread differs too: the standard deviation of log PPPL within a cell runs from
0.346 to 0.833, so the cells are scaled as well as centered. A raw score pooled over the cells would
therefore sort documents by field and cohort: in its top decile the papers of Arts and Humanities would be 3.9
times as frequent as among all papers and those of Immunology and Microbiology 0.15 times, and the patents filed in
1980 2.2 times as frequent as among all patents and those of 2020 0.51 times. Standardizing
within the cohort alone leaves the fields as unequal (Arts and Humanities, 4.0 times), and within the field
or section alone leaves the cohorts unequal (0.50 to 2.20 times among patents, 0.61 to
1.70 among papers). Within the cell, which is improbability, every field, section and cohort holds between
0.84 and 1.14 times its share of the top decile.

\subsection{Raw scores against $\Delta$: what a checkpoint knows about a document's own year}\label{si:raw_scores}\label{si:yearmatrix}
\begin{figure}[!htbp]
\centering
\includegraphics[width=\textwidth]{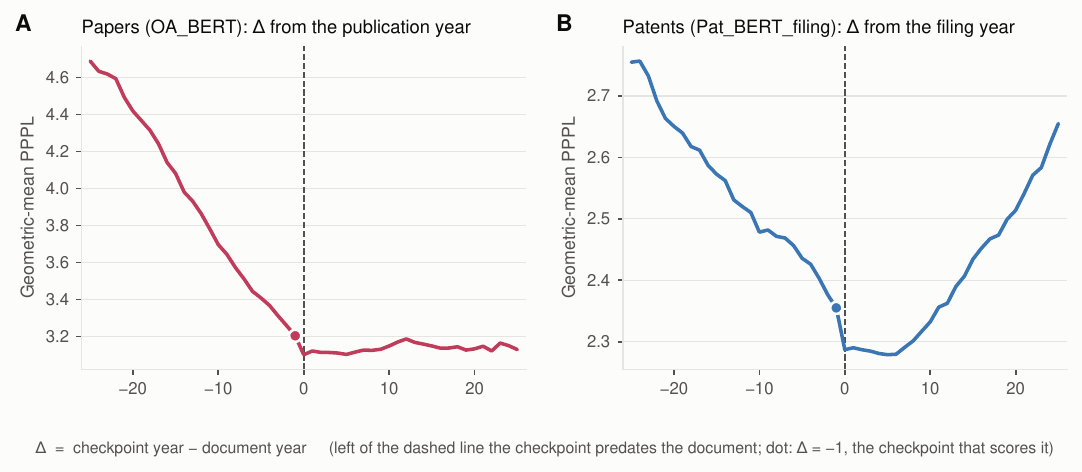}
{\small\caption{\textbf{Raw scores against $\Delta$ for the two primary chains.} Geometric-mean PPPL (the exponential of the mean log
PPPL) of 1{,}000 sampled documents per domain, 1980--2020, scored by every annual checkpoint, by $\Delta$, the checkpoint year
minus the document year. \textbf{(A)} Papers under PaperBERT (OA\_BERT), $\Delta$ from the publication year. \textbf{(B)}
Patents under PatentBERT (Pat\_BERT\_filing), $\Delta$ from the filing year. Left of the dashed line the checkpoint predates the
document's cohort; the dot marks $\Delta=-1$, the checkpoint used to score each document. The two chains read
different genres, so their levels are not compared and each panel has its own scale. On this raw scale part of the fall before
$\Delta=0$ is the chain improving from one checkpoint to the next; Fig.~\ref{fig:SI_delta_main} removes it.
The chains initialized from domain models are shown in Fig.~\ref{fig:SI_raw_scores_domain_init}.}
\label{fig:SI_raw_scores_main}}
\end{figure}

\begin{figure}[!htbp]
\centering
\includegraphics[width=0.92\textwidth]{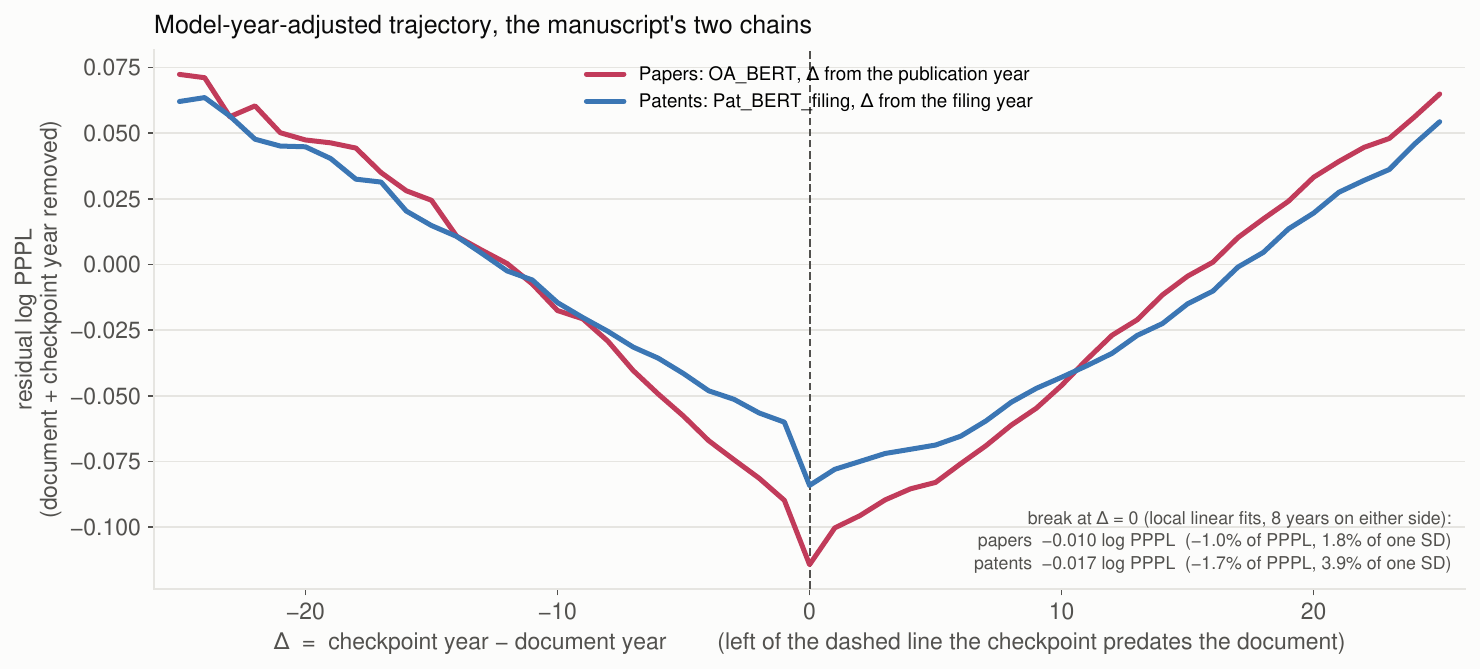}
{\small\caption{\textbf{Adjusted scores against $\Delta$ for the two primary chains.} Mean residual log PPPL (document and
checkpoint-year effects removed) of the sampled documents of Fig.~\ref{fig:SI_raw_scores_main}, by $\Delta$: papers under
PaperBERT (OA\_BERT; red) and patents under PatentBERT (Pat\_BERT\_filing; blue). Only the shape is identified: the linear part
of each profile is absorbed with the checkpoint-year effects. The break at $\Delta=0$ is the gap between straight lines fitted
over the eight years on either side.}
\label{fig:SI_delta_main}}
\end{figure}

A sample of 1{,}000 papers and 1{,}000 patents of 1980--2020, drawn at random in equal numbers from every cohort year (24 or 25
documents a year; the papers of a year from one part of its file, itself taken at random), was scored by every annual checkpoint
on the first 254 word pieces of the abstract and aligned on
$\Delta$, the checkpoint year minus the document year. Net of document and checkpoint-year effects, the score has a break at
$\Delta=0$, when the document's own cohort enters training. The estimated break is $-0.0101$ log PPPL for papers and $-0.0168$ for patents (Tables~\ref{tab:main_chains} and~\ref{tab:si_contamination_breaks}). Every score in the paper is read at
$\Delta=-1$, before the break, so this same-year familiarity never enters improbability, and the size of the break bounds what
a misaligned checkpoint would have done. Fig.~\ref{fig:SI_raw_scores_main} shows the raw PPPL of the two primary chains
along $\Delta$: it falls as the checkpoint approaches the document's year, steps down at $\Delta=0$, then stays flat for
papers and rises again for patents, whose later checkpoints partly forget earlier text. Fig.~\ref{fig:SI_delta_main} shows
the adjusted scores, on which the break is estimated, and Table~\ref{tab:main_chains} gives the levels and the break of both
chains.

\begin{table}[!htbp]
\centering
{\small\caption{\textbf{The two primary chains along $\Delta$.} PaperBERT on the publication clock and PatentBERT on the filing
clock. Geometric-mean PPPL of the sampled documents at four values of
$\Delta$; the mean yearly change of PPPL over $\Delta=-9,\dots,-1$; and the break at $\Delta=0$ of the adjusted score
(document and checkpoint-year effects removed). Separate local linear fits give the break in log PPPL and the percentage change in PPPL. Table~\ref{tab:si_contamination_breaks} reports the standardized breaks.}
\label{tab:main_chains}}
\footnotesize
\setlength{\tabcolsep}{5pt}
\begin{tabular}{@{}lrrrrrrr@{}}\hline
 & \multicolumn{4}{c}{Geometric-mean PPPL at $\Delta$} & Yearly change & \multicolumn{2}{c}{Break at $\Delta=0$}\\
\cline{2-5}\cline{7-8}
Chain & $-25$ & $-1$ & $0$ & $+25$ & before & log PPPL & PPPL\\
\hline
PaperBERT (OA\_BERT) & 4.69 & 3.20 & 3.10 & 3.13 & $-1.54$\% & $-0.0101$ & $-1.0$\% \\
PatentBERT (Pat\_BERT\_filing) & 2.75 & 2.36 & 2.29 & 2.66 & $-0.65$\% & $-0.0168$ & $-1.7$\% \\
\hline
\end{tabular}
\end{table}

\subsection{Reliable analysis window}\label{si:analysis_window}
Both chains were trained from the cohort of 1976, and every analysis uses documents from 1980 onward: the cohorts of
1976--1979 serve only as a burn-in, because the checkpoints that would score earlier documents remain close to the initial
encoder, whose pretraining text ends in 2018. The last reliable paper checkpoint is that of 2023; patent checkpoints from
2021 on are not reliable historical stocks, because recent filing-year cohorts hold only the patents granted by the 2025
snapshot. The main pair window ends with filings of 2020, scored by checkpoints through 2019, and is not directly affected.

\subsection{Threats to the measurement and how they are handled}\label{si:taxonomy}
\label{si:leakage}
We verified that each scoring checkpoint predates the focal document's publication or filing year by one year. This
excludes the focal cohort from annual training. A related patent, however, can have a nearly identical abstract in a prior
filing cohort. Pretraining is a separate source of exposure: the annual cutoff cannot establish whether an encoder
encountered a focal document during pretraining. We examine papers published after BERT-base's release
(section~\ref{si:reception}) and compare alternative pretrained encoders (section~\ref{si:encoders}).
Table~\ref{tab:contamination_taxonomy} distinguishes these sources of exposure from limits imposed by the data and scoring protocol.

\begin{table}[!htbp]
\centering
{\small\caption{\textbf{Sources of measurement bias and their implications.} Timing refers to publication year for papers and filing year for patents unless otherwise specified.}
\label{tab:contamination_taxonomy}}
\footnotesize
\renewcommand{\arraystretch}{1.19}
\begin{tabular}{@{}p{0.25\textwidth}p{0.69\textwidth}@{}}\hline
\raggedright \textbf{Source} & \raggedright \textbf{What the design establishes}\tabularnewline
\hline
\raggedright Foundation-model pretraining & \raggedright A pretrained encoder or its vocabulary can reflect later texts. Post-release cohorts and alternative encoders provide checks, but the pretraining exposure of an individual document is unknown.\tabularnewline
\raggedright Direct self-inclusion & \raggedright Each focal document is scored with the checkpoint from the preceding year, before its own record enters the annual updates.\tabularnewline
\raggedright Same-year exposure & \raggedright The entire publication or filing cohort is held out until all its scores have been defined against the preceding year's checkpoint.\tabularnewline
\raggedright Patent families and continuations & \raggedright A prior filing in the same family can make a focal abstract more predictable. The one-patent-per-family check (section~\ref{si:families}) restricts the outcome sample. Family members remain eligible for annual training.\tabularnewline
\raggedright Grant-stage wording & \raggedright The filing-year score uses the grant abstract. Wording present at grant can differ from the wording first filed.\tabularnewline
\raggedright Public availability & \raggedright The patent corpus includes filings that ultimately receive a grant. Some were unpublished at filing, and published applications that never received a grant are outside the corpus.\tabularnewline
\raggedright Selection into grant & \raggedright Patent-side estimates describe applications that ultimately received U.S. utility patents.\tabularnewline
\raggedright Right censoring & \raggedright Recent filing cohorts disproportionately contain patents granted quickly. Section~\ref{si:filing_windows} documents grant lags and identifies cohorts with complete citation windows.\tabularnewline
\hline
\end{tabular}
\end{table}

\begin{table}[!htbp]
\centering
\addtocounter{table}{-1}
{\small\caption{continued.}}
\footnotesize\renewcommand{\arraystretch}{1.19}
\begin{tabular}{@{}p{0.25\textwidth}p{0.69\textwidth}@{}}\hline
\raggedright \textbf{Source} & \raggedright \textbf{What the design establishes}\tabularnewline
\hline
\raggedright Repeated abstracts & \raggedright The boilerplate filter excludes abstracts shared verbatim by at least 20 documents. Less frequent duplicates and near duplicates can remain.\tabularnewline
\raggedright Subword cues & \raggedright Scoring masks one token at a time. Visible pieces of the same word can make the masked piece easier to predict.\tabularnewline
\raggedright Changes across checkpoints & \raggedright Annual updates use each cohort once. Scores of the same documents across checkpoints show how predictions for past cohorts change.\tabularnewline
\raggedright Annual optimizer reset & \raggedright The optimizer and learning-rate schedule restart each year. Their contribution to temporal drift is not separately identified.\tabularnewline
\raggedright Paper publication lag & \raggedright Publication dates identify formal entry into the literature. The underlying discovery can predate publication.\tabularnewline
\raggedright Cross-domain scale & \raggedright Raw scores depend on the corpus and tokenizer. Improbability is standardized within year and field for papers and within filing year and CPC section for patents.\tabularnewline
\raggedright Subsequent corpus membership & \raggedright A focal document can enter a later cohort only after its score has been fixed. Exposure during pretraining or through earlier duplicate text remains possible.\tabularnewline
\hline
\end{tabular}
\end{table}

\subsection{Construct validation}\label{si:construct_results}
On the population of Figure~2, the length, vocabulary and characters of an abstract go with 33.1\% of the within-cell
variance of improbability for papers (21.6\% without the papers that have any unreadable piece) and 22.5\% for patents. With
the journal added, the share is 54.1\% among the papers in a journal (49.8\% adjusted), and with the CPC subclass 25.2\% for
patents; these shares bound what can be read off the surface of a text and its venue.

With improbability replaced by its residual from these text features, the contrasts of Figure~2 keep their sign except the
patents' Generalization contrast, which changes sign ($+0.005$ against $-0.004$), and their Extension contrast, which is not
significant with improbability: Generalization is the one significant contrast whose sign depends on the text features.

\subsection{Interpretation and scope of the measure}\label{si:interpretation}
We interpret improbability as a property of the knowledge a paper or patent reports, relative to earlier work in the same domain. The abstract provides an observable proxy. A high score may reflect a previously rare relation between concepts, a new application, material or
process, or imported language, but also merely rare wording, malformed text, boilerplate variation or unusual subword
segmentation. The score does not directly measure correctness, technical performance, economic value, legal strength or later
citation: these outcomes are related to it in the analyses, not built into its definition.
Table~\ref{tab:robustness_suite} identifies the measurement choices that are held fixed and the comparisons that assess sensitivity to the encoder, tokenizer and standardization.

\begin{table}[!htbp]
\centering
{\small\caption{\textbf{Measurement specifications and sensitivity checks.} Encoder comparisons vary the pretrained weights and their associated tokenizer together.}
\label{tab:robustness_suite}}
\small
\renewcommand{\arraystretch}{1.15}
\begin{tabular}{@{}p{0.20\textwidth}p{0.73\textwidth}@{}}\hline
\raggedright \textbf{Dimension} & \raggedright \textbf{Specification and scope}\tabularnewline
\hline
\raggedright Base model & \raggedright Both primary chains start from BERT-base. Sensitivity analyses use SciBERT for papers and BERT for Patents for patents (section~\ref{si:encoders}).\tabularnewline
\raggedright Tokenizer & \raggedright Each chain uses its encoder's tokenizer. Comparisons of score ranks therefore reflect both the encoder and its vocabulary.\tabularnewline
\raggedright Scoring & \raggedright Token-wise pseudo-log-likelihood measures predictability with the remaining subword pieces visible.\tabularnewline
\raggedright Length & \raggedright Training sequences contain at most 256 tokens. Overlapping 256-token windows advance by 127 tokens to score each eligible token once.\tabularnewline
\raggedright Annual exposure & \raggedright Each chain makes one pass over the available abstracts in each year's corpus. The number of tokens varies across years.\tabularnewline
\raggedright Forgetting & \raggedright There is no replay of past cohorts. Scores across checkpoints describe changes in predictions for the same documents.\tabularnewline
\raggedright Patent text stage & \raggedright Grant abstracts are assigned to filing cohorts. The score describes the wording observed at grant.\tabularnewline
\raggedright Time resolution & \raggedright Annual checkpoints define the cutoff. Within-year order is unresolved.\tabularnewline
\raggedright Standardization & \raggedright Section~\ref{si:fig2_checks} compares the primary year-by-field or year-by-CPC-section specification with year-only standardization.\tabularnewline
\raggedright Historical prior & \raggedright All chains start from pretrained encoders. The annual updates establish a historical sequence conditional on that initialization.\tabularnewline
\raggedright Randomness & \raggedright All chains use seed 42. Comparisons across encoders are conditional on this seed.\tabularnewline
\hline
\end{tabular}
\end{table}

\section{Construct validity: improbability and established science-of-science measures}\label{si:scisci_measures}
Improbability is related to reference-based novelty and to disruption~\cite{funk2017} in the expected direction, in papers and, for novelty,
in patents (convergent validity), yet no established measure shares more than 4\% of the variance of the improbability rank
among papers (discriminant validity). It adds a text-based reading of unfamiliarity to the citation-based indicators.

\begin{figure}[!htbp]
\centering
\includegraphics[width=\textwidth]{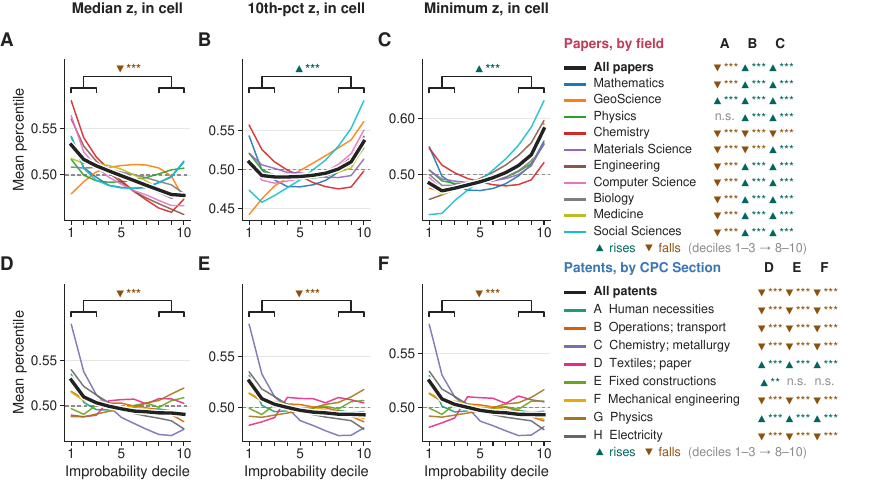}
{\small\caption{\textbf{Novelty of the referenced combinations along the improbability deciles.} Mean percentile, within the cell, of
three statistics of a document's pair z-scores (Uzzi et al.\ \cite{uzzi2013}: referenced journal pairs for papers; CPC
subclass pairs of the patent itself for patents): the median (\textbf{A, D}), the 10th percentile (\textbf{B, E}) and the minimum
(\textbf{C, F}). A lower z-score is a less probable pair. Black: all documents; colours: fields and CPC sections. Brackets
and the legend give the test of deciles 8--10 against deciles 1--3 ($\blacktriangle$ rises, $\blacktriangledown$ falls;
$^{*}P<0.05$, $^{**}P<0.01$, $^{***}P<0.001$).}
\label{fig:SI_Figure2_yaxis_novelty_z}}
\end{figure}

Tables~\ref{tab:scisci_papers} and~\ref{tab:scisci_patents} give the within-cell rank correlations: among papers the largest are with five-year
citations ($\rho=-0.18$) and the number of references ($-0.18$), among patents with the abstract's length ($-0.16$).
Fig.~\ref{fig:SI_Figure2_yaxis_novelty_z} shows that the median z-score of the papers' referenced journal pairs
falls along the improbability deciles in eight of the ten fields, unlike the 10th percentile and the minimum, and that the
z-scores of the patents' CPC-subclass pairs \cite{kim2016} fall in five of the eight sections.

\begin{table}[!htbp]
\centering
{\small\caption{\textbf{Papers: Spearman's correlation of improbability with other measures, within publication year $\times$ field.}
$\rho^2$ is the share of the variance of one rank that goes with the other (percent). Range: the correlation within each cohort
year, smallest to largest.}\label{tab:scisci_papers}}
\footnotesize\setlength{\tabcolsep}{4pt}
\begin{tabular}{@{}p{0.17\textwidth}p{0.27\textwidth}lrrrr@{}}\hline
\raggedright Family & \raggedright Measure & Source & Papers & $\rho$ & $\rho^2$ (\%) & Range\tabularnewline
\hline
\raggedright Citation impact & \raggedright Five-year citations & ours & 45,727,472 & $-0.183$ & 3.33 & $-0.21$ to $-0.13$ \tabularnewline
\raggedright Citation context & \raggedright Foundation share of the citers & ours & 30,238,126 & $-0.044$ & 0.19 & $-0.06$ to $-0.02$ \tabularnewline
& \raggedright Extension share of the citers & ours & 30,238,126 & $-0.021$ & 0.05 & $-0.03$ to $-0.01$ \tabularnewline
& \raggedright Generalization share of the citers & ours & 30,238,126 & $+0.017$ & 0.03 & $+0.01$ to $+0.03$ \tabularnewline
\raggedright Disruption & \raggedright CD index (disruption) & ours & 40,430,275 & $+0.081$ & 0.66 & $+0.03$ to $+0.10$ \tabularnewline
\raggedright Novelty of the references & \raggedright Journal-pair z-score, median & ours & 34,456,791 & $-0.057$ & 0.33 & $-0.10$ to $+0.01$ \tabularnewline
& \raggedright Journal-pair z-score, 10th percentile & ours & 34,456,791 & $+0.020$ & 0.04 & $-0.03$ to $+0.09$ \tabularnewline
& \raggedright Journal-pair z-score, minimum & ours & 34,456,791 & $+0.089$ & 0.78 & $+0.08$ to $+0.12$ \tabularnewline
\raggedright Delayed recognition & \raggedright Sleeping-beauty coefficient & ours & 40,486,092 & $+0.029$ & 0.08 & $+0.01$ to $+0.07$ \tabularnewline
\raggedright Team & \raggedright Authors & ours & 45,486,504 & $-0.162$ & 2.63 & $-0.18$ to $-0.11$ \tabularnewline
& \raggedright Institutions & SciSciNet & 44,794,947 & $-0.137$ & 1.89 & $-0.17$ to $-0.07$ \tabularnewline
\raggedright Document & \raggedright References & ours & 45,732,326 & $-0.183$ & 3.36 & $-0.21$ to $-0.12$ \tabularnewline
& \raggedright Abstract length (WordPieces) & ours & 45,732,326 & $-0.156$ & 2.44 & $-0.22$ to $-0.14$ \tabularnewline
\raggedright Links outside science & \raggedright Citing patents & SciSciNet & 44,794,947 & $-0.058$ & 0.33 & $-0.08$ to $-0.03$ \tabularnewline
& \raggedright News mentions & SciSciNet & 44,794,947 & $+0.005$ & 0.00 & $+0.00$ to $+0.01$ \tabularnewline
& \raggedright Citing clinical trials & SciSciNet & 44,794,947 & $-0.009$ & 0.01 & $-0.01$ to $+0.00$ \tabularnewline
& \raggedright NIH grants & SciSciNet & 44,794,947 & $-0.011$ & 0.01 & $-0.02$ to $+0.00$ \tabularnewline
& \raggedright NSF grants & SciSciNet & 44,794,947 & $-0.004$ & 0.00 & $-0.01$ to $+0.00$ \tabularnewline
\hline
\end{tabular}
\end{table}

\begin{table}[!htbp]
\centering
{\small\caption{\textbf{Patents: Spearman's correlation of improbability with other measures, within filing year $\times$ CPC section.}
Columns as in Table~\ref{tab:scisci_papers}. The stock-market value is that of Kogan et al.\ \cite{kogan2017}, for the patents
of listed firms.}
\label{tab:scisci_patents}}
\footnotesize
\setlength{\tabcolsep}{4pt}
\begin{tabular}{@{}p{0.17\textwidth}p{0.27\textwidth}lrrrr@{}}\hline
\raggedright Family & \raggedright Measure & Source & Patents & $\rho$ & $\rho^2$ (\%) & Range\tabularnewline
\hline
\raggedright Citation impact & \raggedright Five-year citations & ours & 6,803,225 & $+0.005$ & 0.00 & $-0.02$ to $+0.03$ \tabularnewline
& \raggedright Stock-market value (KPSS) & Kogan et al. & 2,623,718 & $+0.093$ & 0.87 & $+0.04$ to $+0.15$ \tabularnewline
\raggedright Citation context & \raggedright Foundation share of the citers & ours & 3,527,855 & $+0.016$ & 0.03 & $-0.01$ to $+0.04$ \tabularnewline
& \raggedright Extension share of the citers & ours & 3,527,855 & $+0.000$ & 0.00 & $-0.01$ to $+0.01$ \tabularnewline
& \raggedright Generalization share of the citers & ours & 3,527,855 & $-0.005$ & 0.00 & $-0.02$ to $+0.01$ \tabularnewline
\raggedright Disruption & \raggedright CD index (disruption) & ours & 6,033,118 & $-0.016$ & 0.03 & $-0.03$ to $+0.00$ \tabularnewline
\raggedright Novelty of the classes & \raggedright CPC-pair z-score, median & ours & 3,229,296 & $-0.032$ & 0.10 & $-0.08$ to $-0.01$ \tabularnewline
& \raggedright CPC-pair z-score, 10th percentile & ours & 3,229,296 & $-0.029$ & 0.08 & $-0.07$ to $-0.01$ \tabularnewline
& \raggedright CPC-pair z-score, minimum & ours & 3,229,296 & $-0.027$ & 0.07 & $-0.06$ to $-0.01$ \tabularnewline
\raggedright Delayed recognition & \raggedright Sleeping-beauty coefficient & ours & 5,246,258 & $+0.036$ & 0.13 & $+0.00$ to $+0.06$ \tabularnewline
\raggedright Team & \raggedright Inventors & ours & 6,802,601 & $-0.035$ & 0.13 & $-0.07$ to $-0.01$ \tabularnewline
\raggedright Document & \raggedright References (US patents) & ours & 6,803,225 & $+0.031$ & 0.10 & $+0.00$ to $+0.05$ \tabularnewline
& \raggedright Abstract length (WordPieces) & ours & 6,803,225 & $-0.164$ & 2.68 & $-0.25$ to $-0.13$ \tabularnewline
\hline
\end{tabular}
\end{table}

\section{Citation contexts and the timing of lineages (Figure~\ref{fig:SI_citation_timing})}\label{si:timing}
Figure~\ref{fig:SI_citation_timing} follows the citations of 16,908,207 articles published in 1980--2005 and 3,227,736 patents filed in 1980--2005
over twenty years (Table~\ref{tab:figure_data}); the windows of the patents filed after 1998 are incompletely observed
(section~\ref{si:filing_windows}; complete cohorts in section~\ref{si:complete_windows}). The trajectory of a citation
type (Foundation, Extension or
Generalization, as Fang and Evans~\cite{fang2026} define them; see the main Materials and Methods subsection on citation types and lineages) is its citations pooled over documents and divided by its twenty-year
total. This section gives the curvature of every trajectory, what it moves with across fields, how much of Foundation's
late arrival follows from its definition, and the trajectories under other windows, samples and patent clocks.

\begingroup
\begin{figure}[!htbp]

\centering
\includegraphics[width=0.970\textwidth,height=0.776\textheight,keepaspectratio]{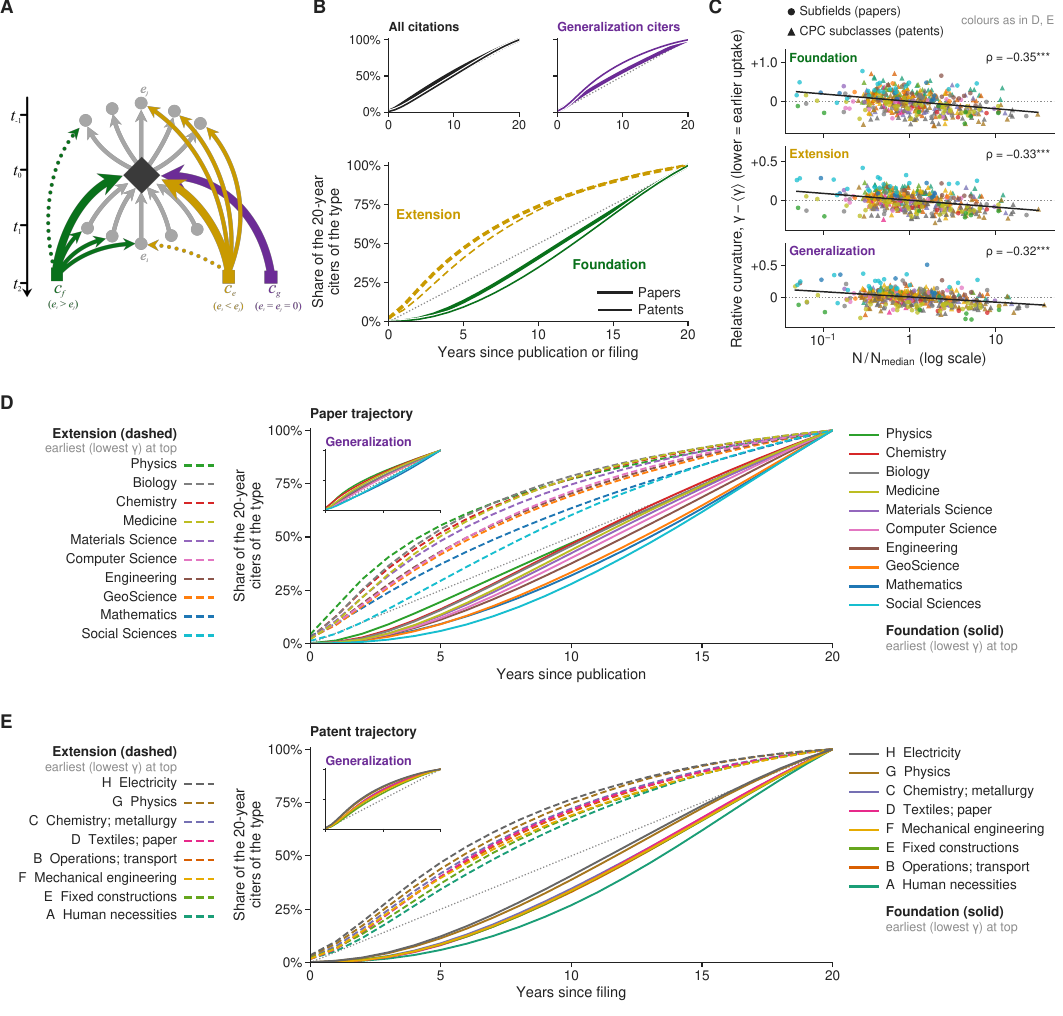}
{\small\caption{\textbf{The pace at which citations accumulate depends on citation type and field size.} \textbf{(A)}
Classification of citations as Foundation, Extension, or Generalization according to the documents cited alongside the
focal document. \textbf{(B)} Cumulative citations by years since publication or filing, divided by the 20-year total. Insets
show all citations and Generalization citations. \textbf{(C)} Output of scientific subfields (circles) and patent subclasses
(triangles) relative to the median of each domain, and curvature relative to the mean of each domain. Lower curvature
indicates earlier accumulation. The curve was fitted to the two domains combined. \textbf{(D, E)} Citation trajectories by
scientific field and by patent section. Solid lines, Foundation; dashed lines, Extension; insets, Generalization. Cohorts of
1980--2005 followed for 20 years.}
\label{fig:SI_citation_timing}}
\end{figure}
\endgroup

\subsection{Curvature by field and sector}\label{si:curvature}
Pooled over all documents, the curvature exponent $\gamma$ ($\gamma<1$: concave, citations arrive early; $\gamma>1$:
convex) is 1.42 for Foundation, 0.61 for Extension and 0.93 for Generalization among papers, and 1.61, 0.68 and 0.73
among patents. Table~\ref{tab:gamma} gives the exponent of every field and CPC section. Foundation trajectories are convex
and Extension trajectories concave in all of them. Generalization trajectories are concave except in mathematics and the social sciences
($\gamma=1.25$ and $1.19$).

\begin{table}[!htbp]
\centering
{\small\caption{\textbf{Curvature exponents of the trajectories of Figure~\ref{fig:SI_citation_timing}D,E.} $N$: documents of the twenty-year sample, cited or
not, the measure of field or section size in Table~\ref{tab:gamma_rho}. $\gamma<1$: concave; $\gamma>1$: convex. Fields and sections are ordered by size.}
\label{tab:gamma}}
\footnotesize
\begin{tabular}{@{}lrrrr@{}}\hline
 & $N$ & $\gamma$, Foundation & $\gamma$, Extension & $\gamma$, Generalization\\
\hline
\multicolumn{5}{@{}l}{\emph{Scientific fields}} \\
\quad Medicine & 3,805,786 & 1.34 & 0.57 & 0.83 \\
\quad Biology & 2,510,919 & 1.28 & 0.53 & 0.90 \\
\quad Engineering & 1,830,538 & 1.54 & 0.67 & 0.95 \\
\quad Physics & 1,232,562 & 1.22 & 0.52 & 0.73 \\
\quad Social Sciences & 875,490 & 1.93 & 0.89 & 1.19 \\
\quad Materials Science & 789,766 & 1.38 & 0.60 & 0.93 \\
\quad Chemistry & 724,969 & 1.25 & 0.55 & 0.77 \\
\quad Computer Science & 609,273 & 1.45 & 0.66 & 0.99 \\
\quad GeoScience & 429,033 & 1.71 & 0.69 & 0.97 \\
\quad Mathematics & 404,485 & 1.76 & 0.78 & 1.25 \\
\multicolumn{5}{@{}l}{\emph{CPC sections}} \\
\quad G Physics & 757,089 & 1.46 & 0.63 & 0.70 \\
\quad H Electricity & 690,374 & 1.41 & 0.60 & 0.67 \\
\quad B Operations; transport & 541,949 & 1.69 & 0.70 & 0.80 \\
\quad A Human necessities & 425,731 & 1.95 & 0.78 & 0.82 \\
\quad C Chemistry; metallurgy & 404,731 & 1.64 & 0.67 & 0.78 \\
\quad F Mechanical engineering & 266,576 & 1.67 & 0.71 & 0.82 \\
\quad E Fixed constructions & 96,342 & 1.69 & 0.74 & 0.88 \\
\quad D Textiles; paper & 43,434 & 1.66 & 0.69 & 0.78 \\
\hline
\end{tabular}
\end{table}

\subsection{Field size and curvature}\label{si:size_density}
Across OpenAlex subfields and CPC subclasses with at least 1,000 documents cited by a given type, larger groups accumulate citations earlier. Pooled correlations of group size with curvature range from $-0.35$ to $-0.32$ across the three citation types (all $P<0.001$) and are negative within each domain (Fig.~\ref{fig:SI_citation_timing}C, Table~\ref{tab:gamma_rho_sub}). Alternative classification levels give similar pooled correlations. Across the ten broad fields and eight sections, only Extension and Generalization show significant pooled associations, and none is significant within either domain (Table~\ref{tab:gamma_rho}).

\begin{table}[!htbp]
\centering
{\small\caption{\textbf{Size and curvature.} Spearman's $\rho$ of the curvature exponent $\gamma$ with the number of documents $N$
(two-sided $P$ in parentheses; for the pooled correlation, on 15 degrees of freedom, one mean per domain removed).}
\label{tab:gamma_rho}}
\footnotesize
\begin{tabular}{@{}lrrrr@{}}\hline
 & Groups & Foundation & Extension & Generalization\\
\hline
Across the 10 fields & 10 & $-0.44$ (0.200) & $-0.50$ (0.138) & $-0.56$ (0.090) \\
Across the 8 CPC sections & 8 & $-0.33$ (0.420) & $-0.50$ (0.207) & $-0.57$ (0.139) \\
Ranked within domain, pooled & 18 & $-0.41$ (0.106) & $-0.50$ (0.040) & $-0.57$ (0.018) \\
\hline
\end{tabular}
\end{table}

\begin{table}[!htbp]
\centering
{\small\caption{\textbf{Size and curvature below the fields and sections.} Spearman's $\rho$ of the curvature exponent $\gamma$
with the number of documents $N$ across the OpenAlex subfields and CPC subclasses in which at least 1,000 documents are cited
by the type within twenty years, with the CPC classes in place of the subclasses, and one level further down across the
OpenAlex topics and CPC main groups (two-sided $P$ in parentheses; for the pooled correlations, on $n-3$ degrees of freedom,
one mean per domain removed). Groups: the subfields, subclasses, classes, topics or main groups of the three types.}
\label{tab:gamma_rho_sub}}
\footnotesize
\begin{tabular}{@{}lrrrr@{}}\hline
 & Groups & Foundation & Extension & Generalization\\
\hline
Across the subfields (papers) & 147--150 & $-0.33$ ($<0.001$) & $-0.35$ ($<0.001$) & $-0.36$ ($<0.001$) \\
Across the CPC subclasses (patents) & 328--381 & $-0.35$ ($<0.001$) & $-0.33$ ($<0.001$) & $-0.32$ ($<0.001$) \\
Ranked within domain, pooled (Fig.~\ref{fig:SI_citation_timing}C) & 475--531 & $-0.35$ ($<0.001$) & $-0.33$ ($<0.001$) & $-0.32$ ($<0.001$) \\
\multicolumn{5}{@{}l}{\emph{With the CPC classes in place of the subclasses}} \\
\quad Across the CPC classes (patents) & 110--116 & $-0.29$ (0.002) & $-0.30$ (0.001) & $-0.32$ ($<0.001$) \\
\quad Ranked within domain, pooled & 257--266 & $-0.32$ ($<0.001$) & $-0.34$ ($<0.001$) & $-0.35$ ($<0.001$) \\
\multicolumn{5}{@{}l}{\emph{One level further down: OpenAlex topics and CPC main groups}} \\
\quad Across the topics (papers) & 1,745--1,935 & $-0.34$ ($<0.001$) & $-0.35$ ($<0.001$) & $-0.34$ ($<0.001$) \\
\quad Across the CPC main groups (patents) & 441--601 & $-0.31$ ($<0.001$) & $-0.32$ ($<0.001$) & $-0.38$ ($<0.001$) \\
\quad Ranked within domain, pooled & 2,200--2,536 & $-0.34$ ($<0.001$) & $-0.35$ ($<0.001$) & $-0.34$ ($<0.001$) \\
\hline
\end{tabular}
\end{table}

\subsection{How much of Foundation's late arrival follows from its definition}\label{si:foundation_delay}
\begin{figure}[!htbp]
\centering
\includegraphics[width=0.913\textwidth,height=0.712\textheight,keepaspectratio]{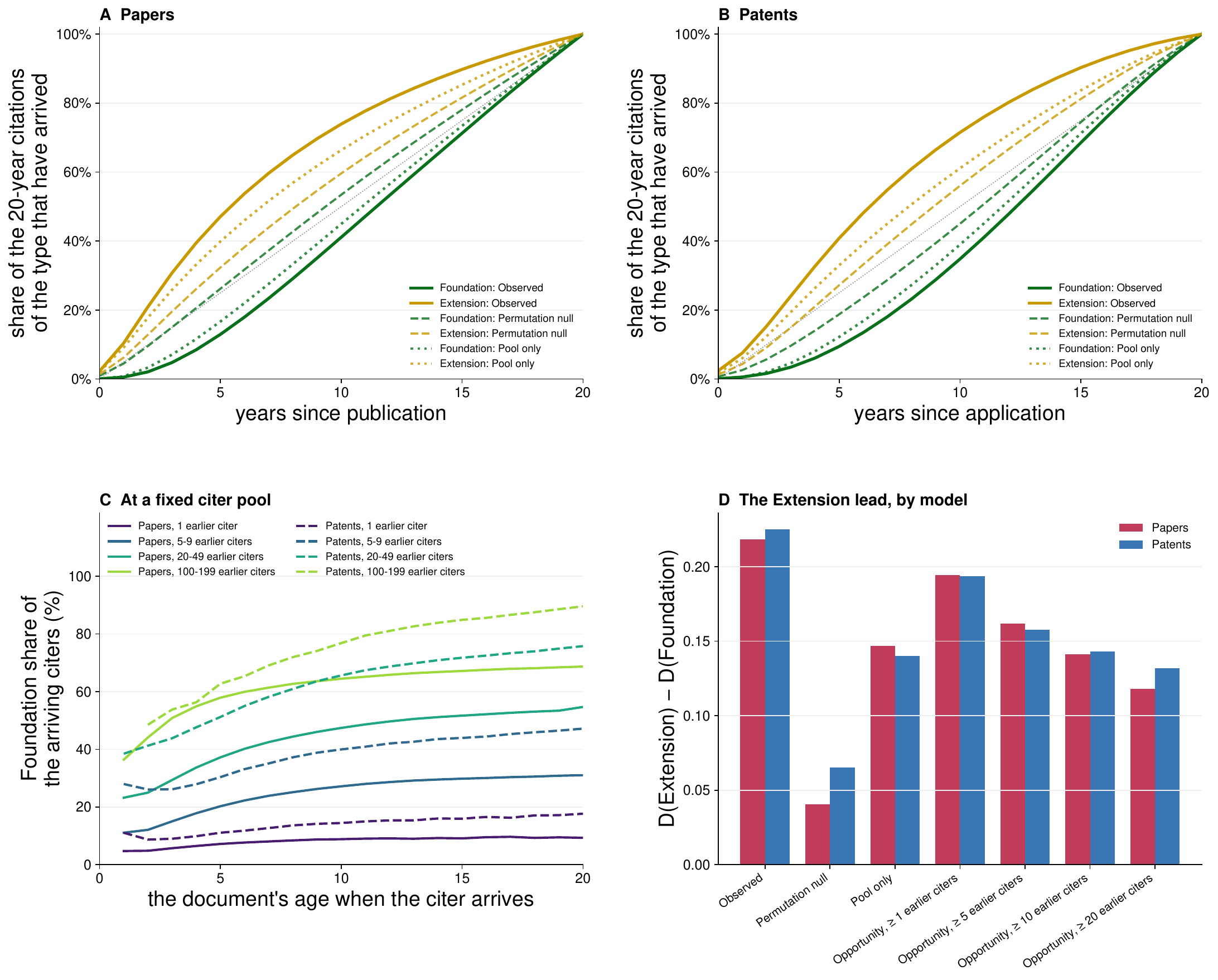}
{\small\caption{\textbf{How much of the Foundation delay the definition makes.} A Foundation citer cites more of a document's later
citers than of its references, so a citer arriving before the document has other citers cannot be one. (\textbf{A}, \textbf{B}) The
pooled Foundation and Extension paths of Figure \ref{fig:SI_citation_timing}B (solid) against a within-document permutation null — every document keeps its
yearly citers and its totals of each type, the types assigned at random (dashed; expectation) — and a pool-only model in which
an arriving citer's type depends only on the document's number of earlier citers (dotted). (\textbf{C}) The Foundation share of
the arriving citers by the document's age, at a fixed number of earlier citers: papers (solid) and patents (dashed). (\textbf{D})
$D$(Extension) $-$ $D$(Foundation) under every model, and counting only the citers that arrive once the document has at least 1,
5, 10 or 20 citers. Of the observed lead (0.218 papers, 0.225 patents), the permutation null keeps
18\% and 29\% (which documents have which citers), the citer pool adds
at most 49\% and 33\% (the definition's part, at most), and
33\% and 38\% is timing at a fixed pool; counting the citers that arrive once
the document has 20 citers keeps 54\% and 59\% of the lead.}
\label{fig:SI_Figure1_fe_null}}
\end{figure}

Fig.~\ref{fig:SI_Figure1_fe_null} measures how much of Foundation's late arrival follows from its definition, which
requires earlier citers: at most 49\% (papers) and 33\% (patents) of Extension's lead over Foundation. The lead, 0.218
and 0.225, is the difference in $D$, a trajectory's mean height above the diagonal $t/20$; 18\% and 29\% of it reflect
which documents receive which citations, and 33\% and 38\% remain as timing at a fixed number of earlier citers. Counting
only the citations that arrive once a document already has 20 citers keeps 54\% and 59\% of the lead.

\subsection{Other windows, samples and patent clocks}\label{si:timing_checks}
\begin{figure}[!htbp]
\centering
\includegraphics[width=\textwidth,height=0.78\textheight,keepaspectratio]{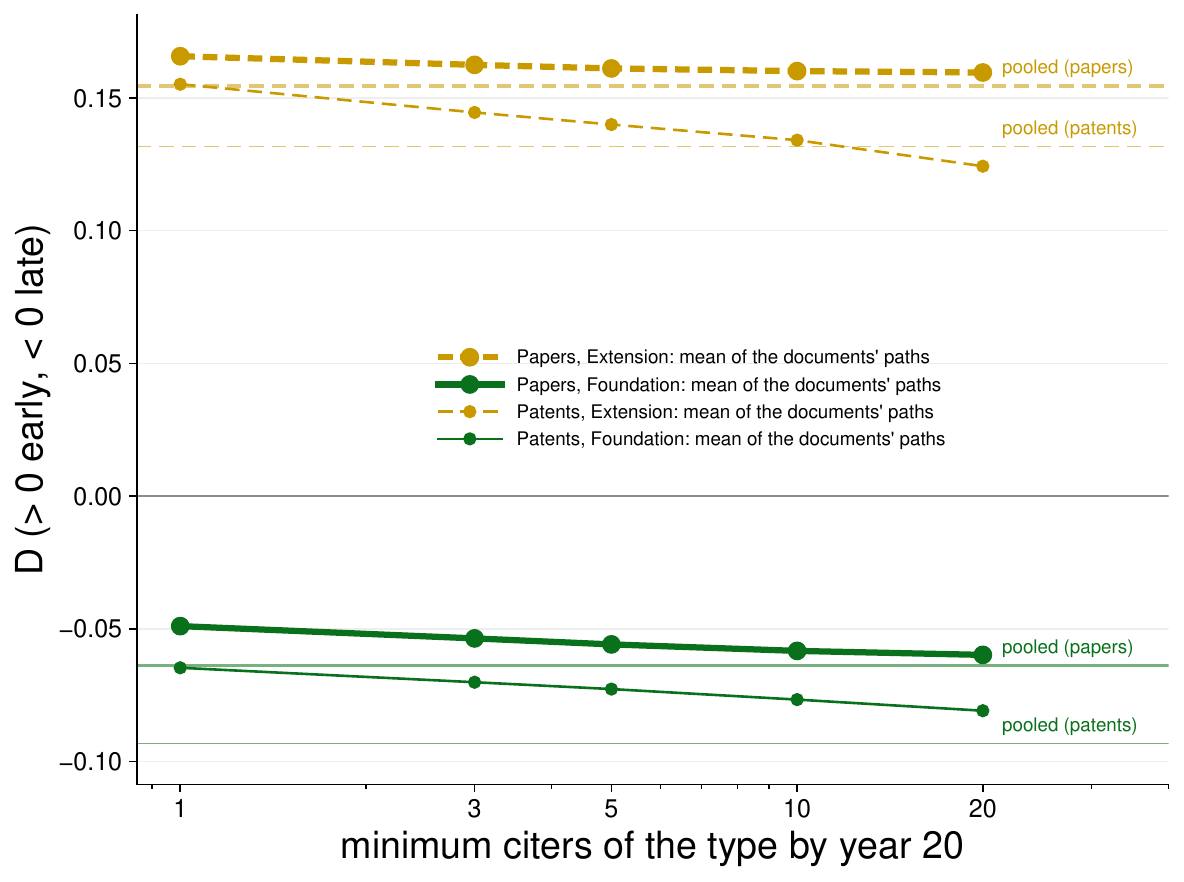}
{\small\caption{\textbf{The arrival paths: pooled, and averaged over documents under every citation minimum.} $D$, the mean height of
the path above the line $s_t = t/20$, of the Foundation and Extension paths of Figure \ref{fig:SI_citation_timing}B. Lines: the mean of the documents' own
paths $C_{ik}(t)/C_{ik}(20)$ over the documents with at least 1 to 20 citers of the type by year 20,
papers (thick lines) and patents (thin lines), Foundation solid and Extension dashed; horizontal: Figure \ref{fig:SI_citation_timing}'s paths, each type's
citations pooled over every document with at least
one reference. By year ten, Extension citations have arrived to 74\%
(papers) and 71\% (patents) on the pooled paths,
Foundation citations to 41\% and
35\%
(75\%,
73\%,
43\% and
39\% as the mean of the documents' paths with five citers).}
\label{fig:SI_Figure1_citation_minimum}}
\end{figure}

\begin{figure}[!htbp]
\centering
\includegraphics[width=\textwidth,height=0.78\textheight,keepaspectratio]{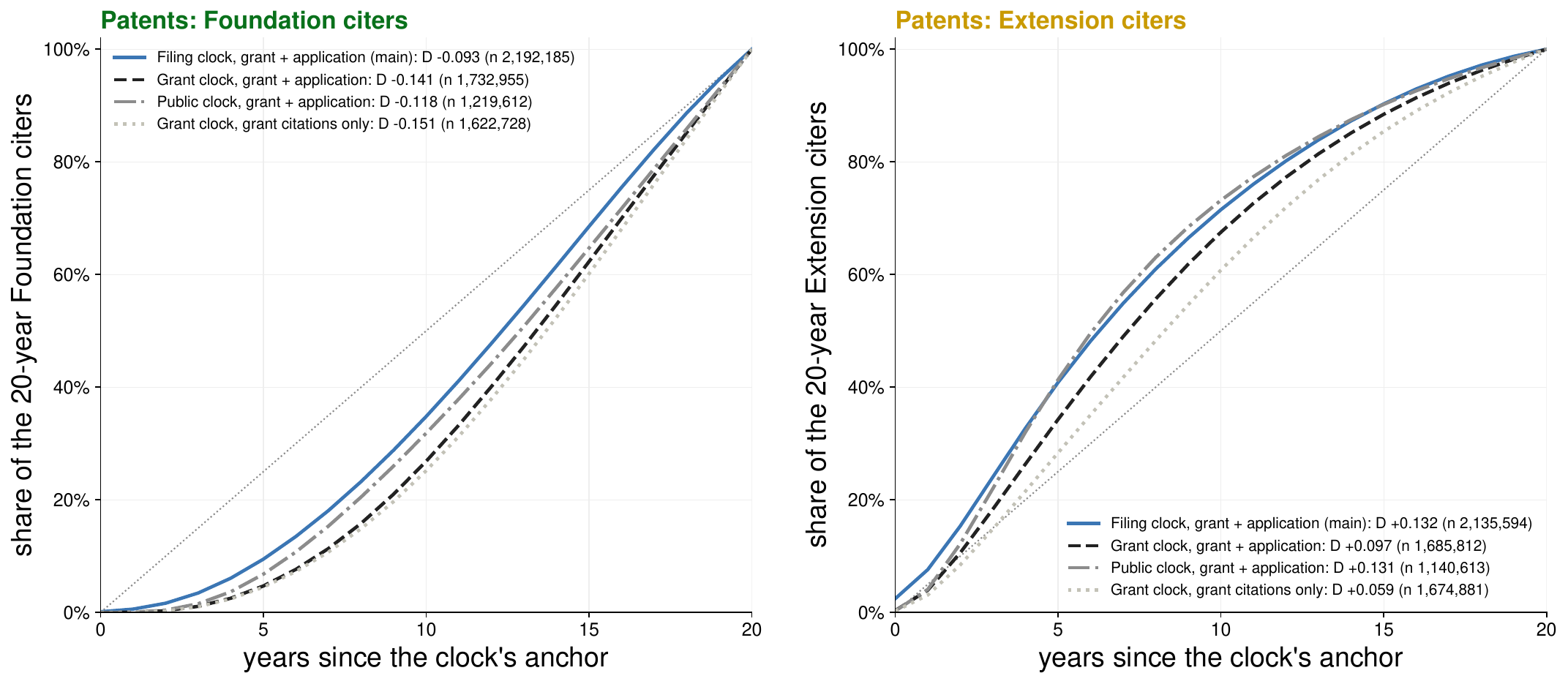}
{\small\caption{\textbf{When patents' Foundation and Extension citers arrive, on every clock.} Figure \ref{fig:SI_citation_timing}B's paths of the patents'
Foundation (left) and Extension (right) citers on the filing clock (main; years since application), the grant and public clocks
(grant and application citations) and the grant clock with grant citations only; each line's $D$, the mean
height of the path above the line $s_t = t/20$, and documents in the legend.}
\label{fig:SI_Figure1_clocks}}
\end{figure}

The ordering of the three types does not depend on the twenty-year window, on pooling, or on the patent clock: it holds on
a ten-year window, when the documents' own trajectories are averaged instead of
pooling their citations (Fig.~\ref{fig:SI_Figure1_citation_minimum}), and with patent citations dated by filing, by grant
or by first publication (Fig.~\ref{fig:SI_Figure1_clocks}). Patent-side levels depend on the citation record (citations to
published applications enter it for applications filed from 29 November 2000), so Figure~\ref{fig:SI_citation_timing} compares arrival times within
the cohorts filed in 1980--2005 and not levels across cohorts.

\subsection{The citation types over the cohorts}\label{si:feg_cohorts}
\begin{figure}[!htbp]
\centering
\includegraphics[width=\textwidth]{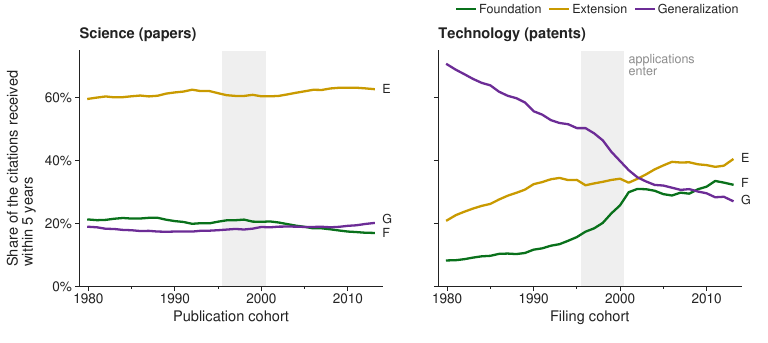}
{\small\caption{\textbf{The citation types year by year.} The shares of Foundation, Extension and Generalization among the citations
received within five years, pooled over the papers of each publication cohort (left) and the patents of each filing cohort
(right), 1980--2013. Grey band: the patent cohorts of 1996--2000, whose five-year windows begin to include citations of
published applications (the American Inventors Protection Act; applications filed from 29 November 2000 are published).}
\label{fig:SI_Figure1_cohort_shares}}
\end{figure}

Among papers, the five-year Foundation share fell from 21.3\% in 1980 to 17.0\% in 2013, while Generalization rose and Extension remained near 60\% (Fig.~\ref{fig:SI_Figure1_cohort_shares}). The first two trends also appear in the document-level indices of Fang and Evans~\cite{fang2026}. Their Extension index declined, whereas the share of individual citations classified as Extension remained stable.

Among patents, the Foundation share rose from 15.7\% for the 1995 filing cohort to 31.0\% for 2002 and leveled off at 32.4\% in 2013. The transition coincides with publication of pending applications under the American Inventors Protection Act. Among October and December 2000 filings, 0.1\% and 79\%, respectively, were published before grant. Changes in fifteen filing characteristics at the cutoff were comparable to those at eight placebo dates (largest jump, 0.09 SD). Links observed only in the application-citation records account for 91\% of the rise. Of those links, 97\% were attributed to applicants or other non-examiner sources and 68\% led to an application of the citing patent's own first assignee. As published applications became citable, these links entered successive cohorts' five-year windows. Figure~\ref{fig:SI_citation_timing} compares arrival times within cohorts.

\section{The reception of improbable discoveries in science and technology (Figure~2)}\label{si:reception}
Papers reporting the most improbable discoveries (upper three deciles) are cited less than those reporting the most probable discoveries (lower three deciles), in all ten fields and under every check, and more often remain uncited
without a compensating chance of a hit; the patents' pooled contrasts are
small, and patents describing more improbable inventions have a higher chance of a hit. The familiarity of words is partly shared by papers and patents
and partly specific to each community.

\subsection{The contrasts of Figure~2C--J by field and sector}\label{si:fig2_contrasts}
Pooled, the mean percentile of improbability deciles 8--10 minus that of deciles 1--3 is $-13.4$, $-3.1$, $-1.8$ and $+1.5$
points for the papers' citations, Foundation, Extension and Generalization, and $+0.3$, $+0.9$, $+0.1$ (not significant) and
$-0.4$ for patents. Table~\ref{tab:fig2_fields} gives every contrast by field and CPC section. The papers' citation contrast
is negative in all ten fields. Chemistry's ($-5.7$ points) would be positive ($+3.3$) with the records of an abstract
service, which are hardly ever cited, read as probable and are left out of every analysis. The patents' small positive citation contrast averages sections that move in
opposite directions. In mathematics, chemistry, materials science and biology the Extension contrast is positive and the Generalization contrast
negative, the reverse of the pooled pattern.

\begin{table}[!htbp]
\centering
{\small\caption{\textbf{Figure~2C--J: deciles 8--10 minus deciles 1--3, in percentile points.} Documents: those of the two tails in
the citation panel; the citation-type contrasts use the documents with at least five references and five citing or co-citing
documents. $^{*}P<0.05$, $^{**}P<0.01$, $^{***}P<0.001$.}\label{tab:fig2_fields}}
\footnotesize
\begin{tabular}{@{}lrrrrr@{}}\hline
 & Documents & Citations & Foundation & Extension & Generalization\\
\hline
\multicolumn{6}{@{}l}{\emph{Papers}} \\
\quad All papers & 27,436,988 & $-13.4$\ensuremath{^{***}} & $-3.1$\ensuremath{^{***}} & $-1.8$\ensuremath{^{***}} & $+1.5$\ensuremath{^{***}} \\
\quad Mathematics & 519,962 & $-4.1$\ensuremath{^{***}} & $-1.2$\ensuremath{^{***}} & $+0.5$\ensuremath{^{***}} & $-0.4$\ensuremath{^{***}} \\
\quad GeoScience & 575,094 & $-11.0$\ensuremath{^{***}} & $-2.3$\ensuremath{^{***}} & $-0.6$\ensuremath{^{***}} & $+0.6$\ensuremath{^{***}} \\
\quad Physics & 1,474,115 & $-9.9$\ensuremath{^{***}} & $+0.0$ & $+0.1$ & $-1.0$\ensuremath{^{***}} \\
\quad Chemistry & 815,752 & $-5.7$\ensuremath{^{***}} & $-0.2$\ensuremath{^{**}} & $+4.8$\ensuremath{^{***}} & $-5.9$\ensuremath{^{***}} \\
\quad Materials Science & 1,281,172 & $-9.7$\ensuremath{^{***}} & $-2.0$\ensuremath{^{***}} & $+4.4$\ensuremath{^{***}} & $-5.2$\ensuremath{^{***}} \\
\quad Engineering & 4,183,084 & $-16.1$\ensuremath{^{***}} & $-4.3$\ensuremath{^{***}} & $-3.8$\ensuremath{^{***}} & $+3.8$\ensuremath{^{***}} \\
\quad Computer Science & 2,084,569 & $-10.3$\ensuremath{^{***}} & $-2.8$\ensuremath{^{***}} & $-7.4$\ensuremath{^{***}} & $+6.9$\ensuremath{^{***}} \\
\quad Biology & 3,407,268 & $-11.9$\ensuremath{^{***}} & $-3.5$\ensuremath{^{***}} & $+2.3$\ensuremath{^{***}} & $-2.8$\ensuremath{^{***}} \\
\quad Medicine & 5,506,185 & $-12.1$\ensuremath{^{***}} & $-2.1$\ensuremath{^{***}} & $-3.7$\ensuremath{^{***}} & $+3.3$\ensuremath{^{***}} \\
\quad Social Sciences & 1,623,262 & $-21.9$\ensuremath{^{***}} & $-6.8$\ensuremath{^{***}} & $-7.4$\ensuremath{^{***}} & $+7.6$\ensuremath{^{***}} \\
\hline
\multicolumn{6}{@{}l}{\emph{Patents}} \\
\quad All patents & 4,082,084 & $+0.3$\ensuremath{^{***}} & $+0.9$\ensuremath{^{***}} & $+0.1$ & $-0.4$\ensuremath{^{***}} \\
\quad A Human necessities & 548,827 & $-4.9$\ensuremath{^{***}} & $-1.3$\ensuremath{^{***}} & $-2.6$\ensuremath{^{***}} & $+3.5$\ensuremath{^{***}} \\
\quad B Operations; transport & 593,938 & $-3.2$\ensuremath{^{***}} & $-0.6$\ensuremath{^{***}} & $-0.2$\ensuremath{^{*}} & $+0.2$\ensuremath{^{*}} \\
\quad C Chemistry; metallurgy & 404,877 & $+0.6$\ensuremath{^{***}} & $+0.4$\ensuremath{^{**}} & $-0.9$\ensuremath{^{***}} & $+1.0$\ensuremath{^{***}} \\
\quad D Textiles; paper & 37,012 & $-3.0$\ensuremath{^{***}} & $-0.4$ & $+0.9$\ensuremath{^{*}} & $-0.8$ \\
\quad E Fixed constructions & 112,454 & $-3.7$\ensuremath{^{***}} & $-0.9$\ensuremath{^{***}} & $-0.8$\ensuremath{^{***}} & $+0.8$\ensuremath{^{***}} \\
\quad F Mechanical engineering & 309,839 & $-2.0$\ensuremath{^{***}} & $-0.3$\ensuremath{^{**}} & $+0.9$\ensuremath{^{***}} & $-1.0$\ensuremath{^{***}} \\
\quad G Physics & 1,080,990 & $+3.9$\ensuremath{^{***}} & $+2.8$\ensuremath{^{***}} & $+1.1$\ensuremath{^{***}} & $-2.1$\ensuremath{^{***}} \\
\quad H Electricity & 994,147 & $+2.7$\ensuremath{^{***}} & $+2.2$\ensuremath{^{***}} & $+0.9$\ensuremath{^{***}} & $-2.0$\ensuremath{^{***}} \\
\hline
\end{tabular}
\end{table}

\subsection{The peak of the citation profile and the probability of a hit}\label{si:hits}
\begin{figure}[!htbp]
\centering
\includegraphics[width=\textwidth]{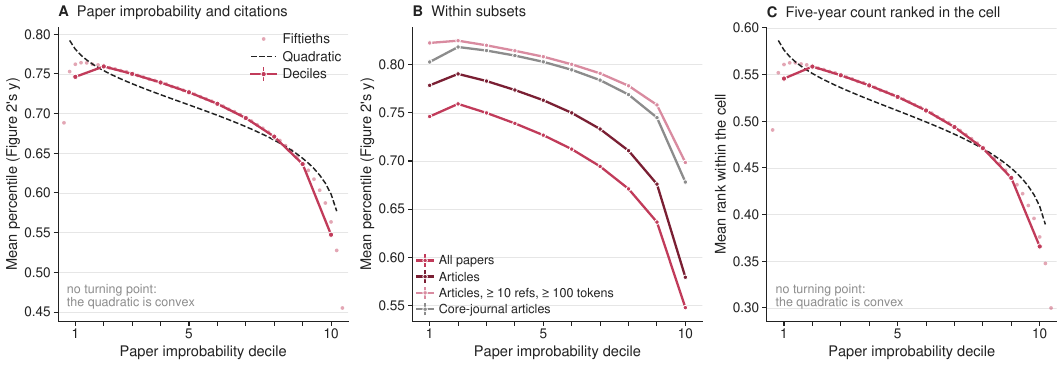}
{\small\caption{\textbf{The citation profile at its high-probability end.} \textbf{(A)} Mean five-year citation percentile of papers
(the ordinate of Figure~2C) by improbability decile (line) and by fiftieth (dots), with the quadratic in improbability fitted
within cells (dashed). \textbf{(B)} The same by decile for all papers, for articles, for articles with at least ten references
and one hundred tokens, and for articles in core journals. \textbf{(C)} The five-year citation count ranked within the cell
in place of the percentile used in Figure~2C.}
\label{fig:SI_Figure2_risk_mean}}
\end{figure}

\begin{figure}[!htbp]
\centering
\includegraphics[width=\textwidth]{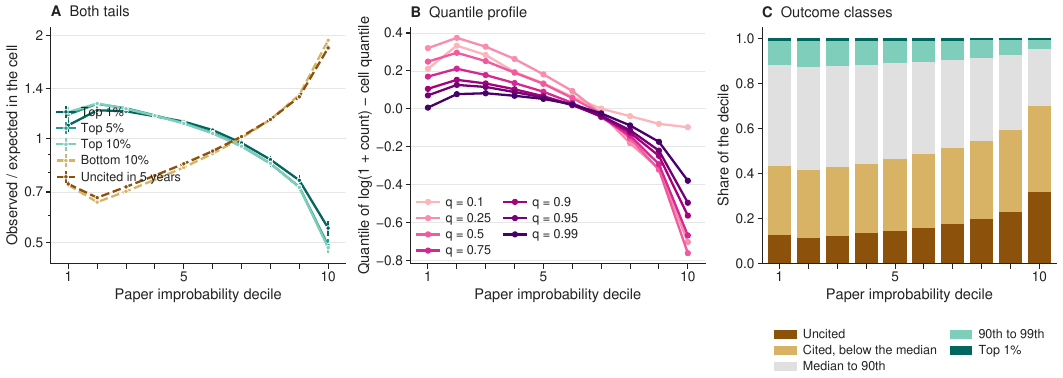}
{\small\caption{\textbf{Papers: both tails of the citation distribution.} \textbf{(A)} Observed over expected rates by improbability
decile for the top 1\%, 5\% and 10\% of the cell, for the bottom 10\% and for papers uncited in five years. \textbf{(B)} The
quantiles 0.1 to 0.99 of $\log(1+\mathrm{citations})$ in each decile minus the same quantile of the cell, pooled over the
cells. \textbf{(C)} The share of each decile's papers in five outcome classes.}
\label{fig:SI_Figure2_risk_tails}}
\end{figure}

\begin{figure}[!htbp]
\centering
\includegraphics[width=\textwidth]{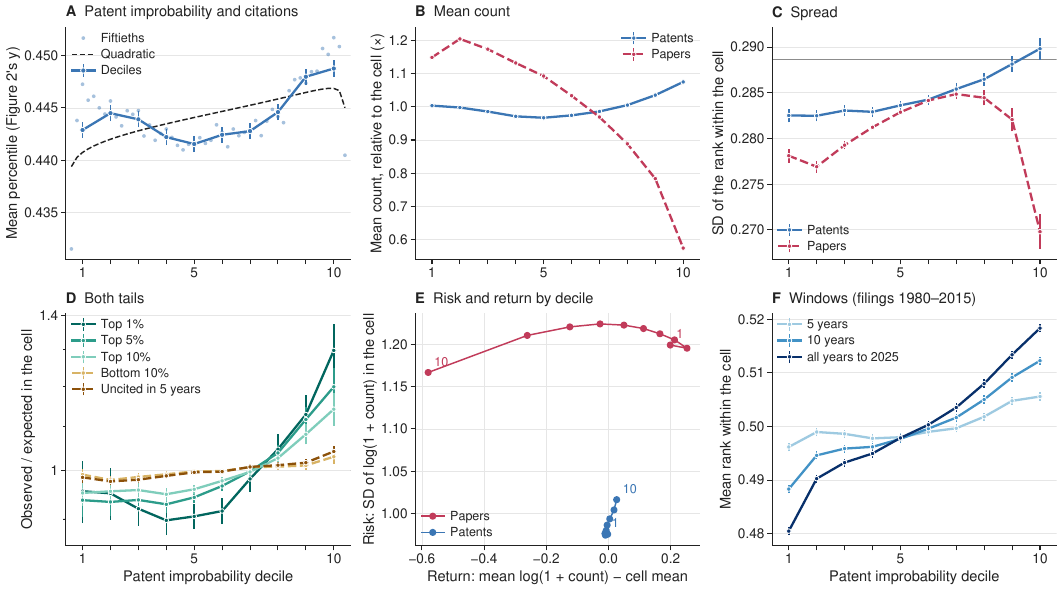}
{\small\caption{\textbf{Patents: mean, spread and tails.} \textbf{(A)} Mean five-year citation percentile of patents (the ordinate
of Figure~2G) by improbability decile and fiftieth, with the quadratic fitted within cells. \textbf{(B)} Mean citation count
relative to the cell's mean, for patents and for papers. \textbf{(C)} Standard deviation of the rank within the cell (grey
line: a uniform rank). \textbf{(D)} Observed over expected rates of hits and failures. \textbf{(E)} Mean against standard
deviation of $\log(1+\mathrm{citations})$ relative to the cell, one point per decile. \textbf{(F)} Mean rank within the cell on
windows of five and ten years and of all years to 2025, for the patents filed in 1980--2015.}
\label{fig:SI_Figure2_risk_patents}}
\end{figure}

\begin{figure}[!htbp]
\centering
\includegraphics[width=\textwidth]{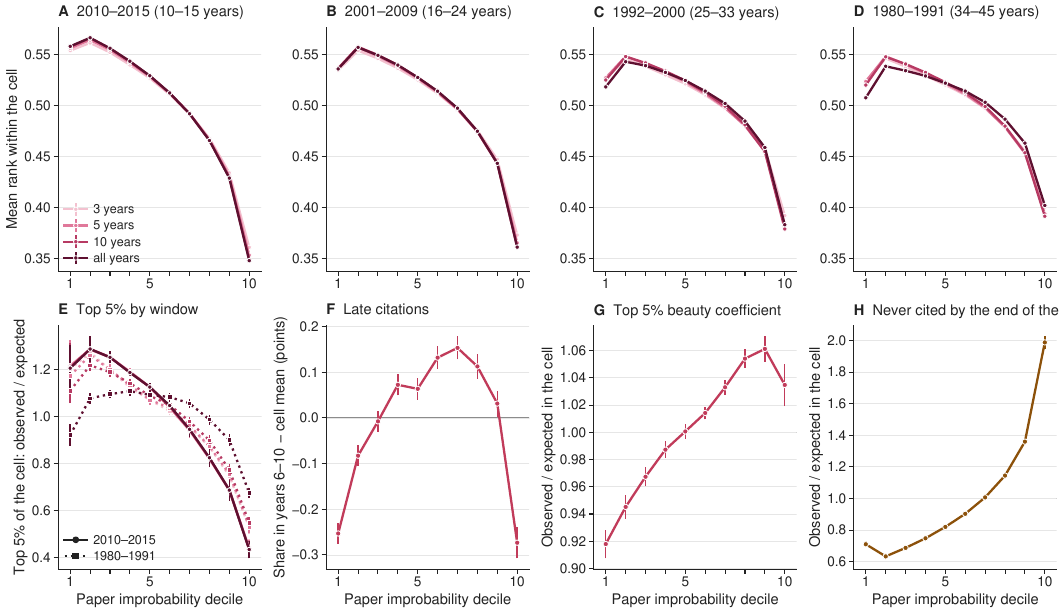}
{\small\caption{\textbf{Papers over longer windows.} \textbf{(A--D)} Mean rank within the cell of the citations of the first three,
five and ten years and of all years, by improbability decile, for the cohorts of 2010--2015, of 2001--2009,
of 1992--2000 and of 1980--1991, with the years over which their citations are observed. \textbf{(E)} The top-5\% rate,
observed over expected, on the same windows, for the cohorts of 2010--2015 (solid) and of 1980--1991 (dotted).
\textbf{(F)} The share of the first ten years' citations that arrive in years 6--10, relative to the cell. \textbf{(G)} Papers
in the top 5\% of the cell by sleeping-beauty coefficient \cite{ke2015}, observed over expected. \textbf{(H)} Papers never
cited by the end of the data, observed over expected.}
\label{fig:SI_Figure2_risk_windows}}
\end{figure}

The most cited papers are not the most probable: the mean five-year citation percentile is 74.6 in decile 1, 75.9 in
decile 2 and 54.7 in decile 10 (Fig.~\ref{fig:SI_Figure2_risk_mean}). Table~\ref{tab:hits} gives hits and uncited
documents by decile as rates observed over expected. The papers' top-5\% rate is 1.26 in decile 2 and 0.49 in decile 10,
and their deciles 8--10 remain uncited 2.0 times as often as deciles 1--3 (Fig.~\ref{fig:SI_Figure2_risk_tails}). The
patents' top-5\% rate rises from 0.94 in decile 1 to 1.20 in decile 10 while the rate left uncited barely changes, and
their advantage grows with the window (Fig.~\ref{fig:SI_Figure2_risk_patents}). Fig.~\ref{fig:SI_Figure2_risk_windows}
shows that the papers' decline does not close with time (it narrows in the cohorts of 1980--1991, observed longest) and
that delayed recognition does not offset it. Improbable papers
thus carry more risk of failure without a compensating chance of a hit: they show the fewer short-term citations that
Zhang and Evans \cite{zhang2025} report for papers surprising to large language models, but not a larger upper tail; the
high-return side of improbable work appears in technology.

\begin{table}[!htbp]
\centering
{\small\caption{\textbf{Hits and failures by improbability decile, observed over expected.} A hit: the five-year citation count in the
top 1\%, 5\% or 10\% of the document's cell. Uncited: no citation within five years. Each rate is the decile's count over the
count expected from the rates of its documents' cells (1 = the cell's rate). Papers: the population of Figure~2C; patents:
that of Figure~2G.}
\label{tab:hits}}
\footnotesize
\begin{tabular}{@{}rrrrrrrrr@{}}\hline
 & \multicolumn{4}{c}{Papers} & \multicolumn{4}{c}{Patents}\\
\cline{2-5}\cline{6-9}
Decile & Top 1\% & Top 5\% & Top 10\% & Uncited & Top 1\% & Top 5\% & Top 10\% & Uncited\\
\hline
1 & 1.09 & 1.18 & 1.20 & 0.74 & 0.96 & 0.94 & 0.95 & 0.98 \\
2 & 1.21 & 1.26 & 1.27 & 0.67 & 0.95 & 0.93 & 0.96 & 0.98 \\
3 & 1.20 & 1.23 & 1.22 & 0.72 & 0.92 & 0.94 & 0.96 & 0.98 \\
4 & 1.16 & 1.17 & 1.17 & 0.78 & 0.90 & 0.93 & 0.95 & 0.99 \\
5 & 1.12 & 1.11 & 1.11 & 0.85 & 0.91 & 0.94 & 0.96 & 1.00 \\
6 & 1.06 & 1.04 & 1.04 & 0.92 & 0.92 & 0.97 & 0.98 & 1.00 \\
7 & 0.97 & 0.95 & 0.95 & 1.01 & 0.98 & 1.00 & 1.00 & 1.01 \\
8 & 0.87 & 0.85 & 0.85 & 1.14 & 1.05 & 1.04 & 1.03 & 1.01 \\
9 & 0.76 & 0.72 & 0.72 & 1.32 & 1.13 & 1.12 & 1.08 & 1.02 \\
10 & 0.55 & 0.49 & 0.48 & 1.84 & 1.30 & 1.20 & 1.14 & 1.04 \\
\hline
\end{tabular}
\end{table}

\subsection{Samples, clocks and summary statistics}\label{si:fig2_checks}
\begin{figure}[!htbp]
\centering
\includegraphics[width=\textwidth,height=0.78\textheight,keepaspectratio]{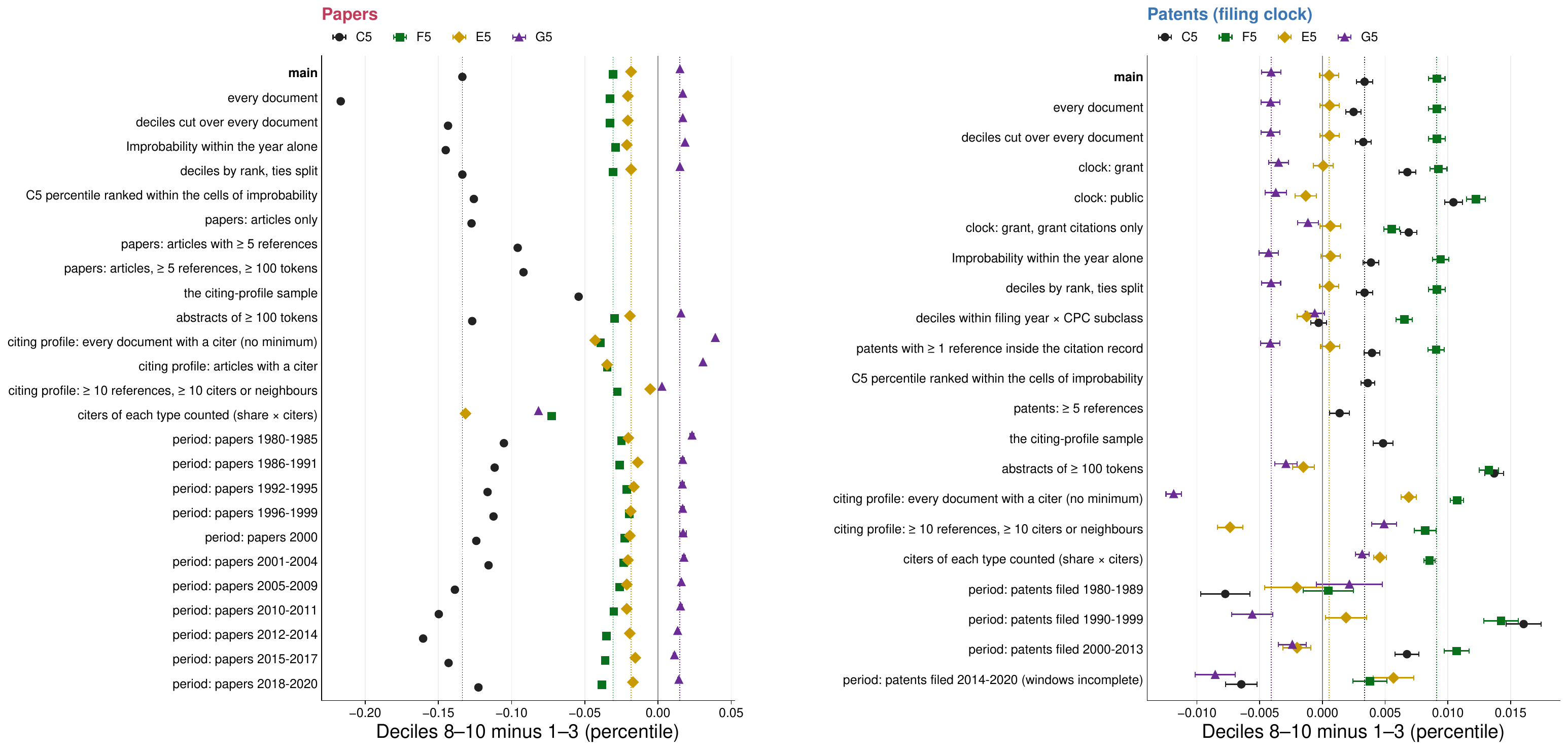}
{\small\caption{\textbf{What improbability predicts, under every check.} The difference between the mean percentile of improbability
deciles 8--10 and that of deciles 1--3 (pooled, 95\% intervals) for the 5-year citations (C5) and the Foundation, Extension and
Generalization shares of the citers (F5, E5, G5), papers (left) and patents (right; filing clock). First row, Figure 2's
estimate; dotted, its value. The checks: the patents' grant and public clocks and the grant clock with grant citations only; improbability within the
year alone; deciles by rank; deciles within filing year $\times$ CPC subclass; the citation percentile re-ranked within improbability's
cells; the samples by document type, references, abstract length and citing profile; citers counted rather than shared; and the
periods; second row, every document. The papers' C5 decline is $-$0.134 over the papers with at
least one reference (Figure 2C), $-$0.217 over every paper and
$-$0.054 in the citing-profile sample; the patents' C5 rise is +0.003 within
filing year $\times$ Section and absent within CPC subclass ($-$0.000).}
\label{fig:SI_Figure2_tail_checks}}
\end{figure}

\begin{figure}[!htbp]
\centering
\includegraphics[width=\textwidth,height=0.78\textheight,keepaspectratio]{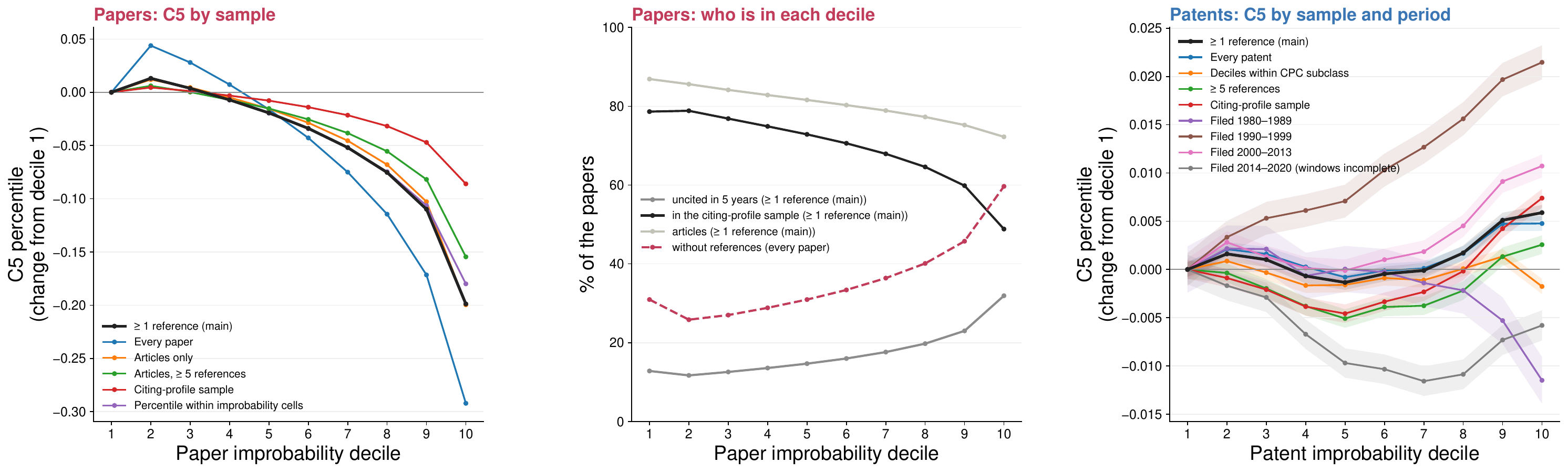}
{\small\caption{\textbf{The citation profiles by sample.} Left, the change from improbability decile 1 of the papers' 5-year citation percentile
for the papers with at least one reference (Figure 2C), every paper, articles only, articles with at
least five references, the citing-profile sample, and with the percentile re-ranked within improbability's cells. Middle, the share of
each paper decile uncited in five years, in the citing-profile sample, and articles, among the papers with at least one
reference (solid), and the share of every paper without references (dashed). Right, the patents' C5 with at least one
reference (Figure 2G), every patent, deciles within CPC subclass, at least five references, the citing-profile sample, and by
filing period (the windows of the filings of 2014--2020 are incompletely observed). Bands, 95\% intervals.}
\label{fig:SI_Figure2_citation_samples}}
\end{figure}

\begin{figure}[!htbp]
\centering
\includegraphics[width=\textwidth,height=0.78\textheight,keepaspectratio]{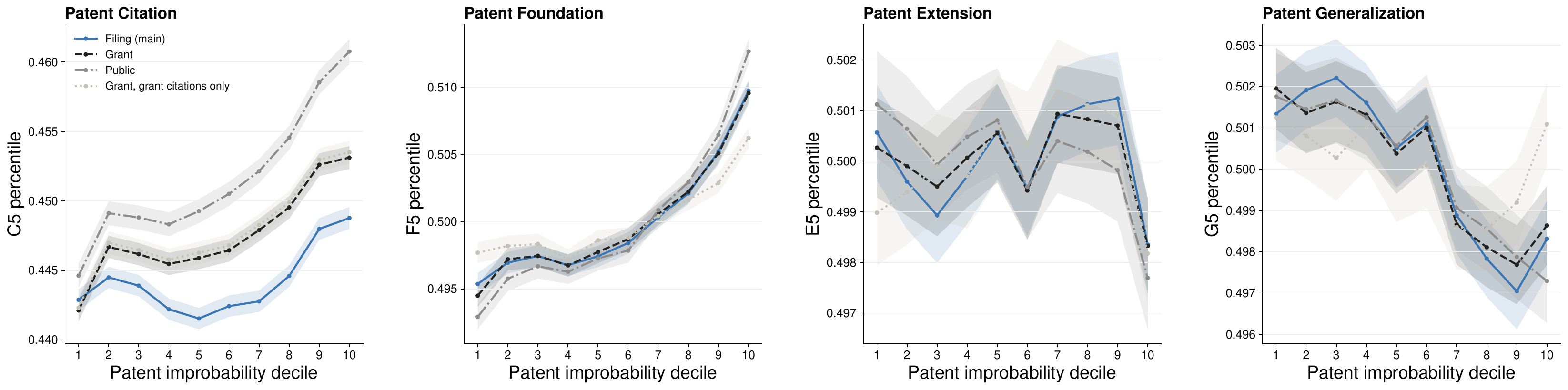}
{\small\caption{\textbf{The patent panels on every clock.} Figure 2G--J's pooled profiles by patent improbability decile on the filing clock
(main; years since application), the grant clock and the public clock, each with grant and application citations, and on the
grant clock with grant citations only (the grant-only citation graph for F5, E5, G5); bands, 95\% intervals.}
\label{fig:SI_Figure2_patent_clocks}}
\end{figure}

The papers' contrasts keep their signs under every check (with citers counted rather than shared, every citation type
falls with citations); the patents' Foundation contrast stays positive and their citation contrast is positive except within
CPC subclass and in two filing periods, while their Extension and Generalization contrasts are close to zero and change sign
under some checks.
Fig.~\ref{fig:SI_Figure2_tail_checks} repeats the eight pooled contrasts under every check,
Fig.~\ref{fig:SI_Figure2_citation_samples} shows the citation profiles behind the
sample checks, and Fig.~\ref{fig:SI_Figure2_patent_clocks} the patent panels on every clock.
With the median in place of the mean, the pooled lines keep their
direction in seven of the eight panels (the patents' Extension line, which rises without significance on the mean, falls on the median), and of the 80 pooled, field and Section lines, 73 are significant under both the mean and
the median and all of these have the same direction. When improbability is computed from
percentiles of each abstract's token-level negative log-likelihoods in place of their mean, the papers' four profiles keep
their shape, and among patents only the Extension and Generalization contrasts, which are close to zero, change sign with the
statistic.

\subsection{Hit probabilities by citation type}\label{si:hit_types}
Figure~2C--J follows the mean percentile of each outcome; Table~\ref{tab:hit_types}
follows the hit probability, the share of documents in the top 5\% of their cell on the outcome (a tie at the cut shared at
random). For papers the two summaries part on the citation types. The hit probability of citations falls from
5.9\% in improbability decile~1 to 2.4\% in decile~10, while those of the three citation types
rise: Foundation from 4.6\% to 5.7\% ($+0.7$ percentage points from deciles 1--3
to 8--10), although the mean Foundation rank falls (Figure~2D), Extension from 4.4\% to 6.5\% and
Generalization from 4.2\% to 9.5\%. A document's three shares sum to one, so a decile can raise
its hit probability on all three only if its shares spread toward the extremes, and the improbable papers' shares rest on fewer
citations (a median of 11 five-year citations in decile~1 and 6 in decile~10).

\begin{figure}[!htbp]
\centering
\includegraphics[width=\textwidth,height=0.72\textheight,keepaspectratio]{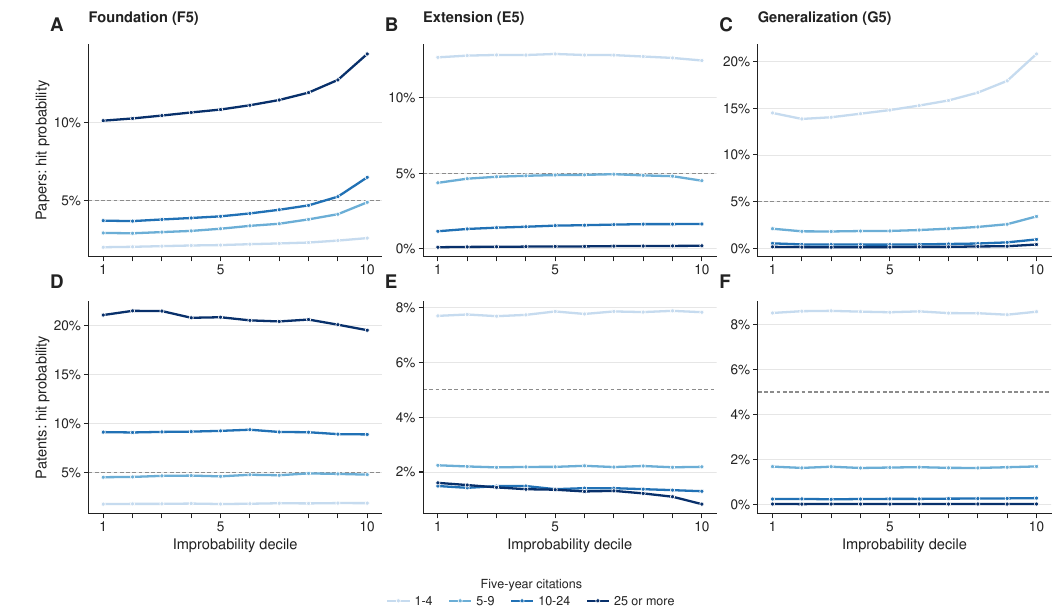}
{\small\caption{\textbf{The citation-type hits at equal citation counts.} The hit probability of the Foundation, Extension and
Generalization shares by improbability decile among the documents with 1--4, 5--9, 10--24 and 25 or more five-year citations
(light to dark), papers \textbf{(A--C)} and patents \textbf{(D--F)}; the hits are ranked in the whole cell, so each stratum
has its own level, and the slope within a stratum compares documents whose shares rest on as many citations. Dashed, 5\%.}
\label{fig:SI_Figure2_hit_types_by_citations}}
\end{figure}

Within strata of five-year citations, which compare papers whose shares rest on as many citations
(Fig.~\ref{fig:SI_Figure2_hit_types_by_citations}), the two readings separate. The Generalization hit rises steeply only among
the papers with one to four citations ($+4.3$ points from deciles 1--3 to 8--10; at most $+0.8$ in
the other strata), the mark of small denominators. The Foundation hit rises in every stratum, and the more the more cited the
papers: $+0.4$, $+1.3$, $+1.6$ and $+2.5$ points among the papers with 1--4, 5--9,
10--24 and 25 or more citations (all $P<0.001$). Among cited papers, then, improbable work more often becomes a foundation that
its citers build on, although improbable papers are cited less on the whole: the upside lies in the Foundation share of their
citations, not in their citation counts (section~\ref{si:hits}). Among patents the Foundation hit rises slightly
($+0.3$ points) while the Extension and Generalization hits fall a little, and among the most cited patents the
Foundation hit falls ($-1.3$ points).

\begin{table}[!htbp]
\centering
{\small\caption{\textbf{Hit probabilities along improbability.} The share of documents (\%) in the top 5\% of their publication
year $\times$ field or filing year $\times$ CPC section on each five-year outcome, in deciles 1 and 10 and in deciles 1--3 and
8--10, and the difference of the last two (percentage points; $z$-test, documents independent).}
\label{tab:hit_types}}
\footnotesize
\begin{tabular}{@{}lrrrrr@{}}\hline
 & Decile 1 & Decile 10 & Deciles 1--3 & Deciles 8--10 & Difference\\
\hline
\multicolumn{6}{@{}l}{\emph{Papers}} \\
\quad Citations & 5.88 & 2.45 & 6.11 & 3.43 & $-2.68$\ensuremath{^{***}} \\
\quad Foundation & 4.61 & 5.75 & 4.71 & 5.46 & $+0.75$\ensuremath{^{***}} \\
\quad Extension & 4.44 & 6.45 & 4.49 & 5.80 & $+1.31$\ensuremath{^{***}} \\
\quad Generalization & 4.21 & 9.51 & 3.99 & 7.13 & $+3.14$\ensuremath{^{***}} \\
\multicolumn{6}{@{}l}{\emph{Patents}} \\
\quad Citations & 4.69 & 5.99 & 4.68 & 5.59 & $+0.91$\ensuremath{^{***}} \\
\quad Foundation & 4.84 & 5.23 & 4.90 & 5.17 & $+0.28$\ensuremath{^{***}} \\
\quad Extension & 5.02 & 4.86 & 5.01 & 4.94 & $-0.07$\ensuremath{^{***}} \\
\quad Generalization & 5.02 & 4.89 & 5.05 & 4.90 & $-0.15$\ensuremath{^{***}} \\
\hline
\end{tabular}
\end{table}

\subsection{Citation types at five and at ten years}\label{si:feg_windows}
The citation types of Figures~2--4 are measured over five years, whereas Figure~\ref{fig:SI_citation_timing} shows that Foundation citations arrive
late: by year five, 13\% of the twenty-year Foundation citations of papers and 9\%
of those of patents have arrived. A five-year window could therefore misplace documents on Foundation. Three results show
that it does not: a document that stands high on a citation type at five years stands high at ten. They use the
25,050,842 articles of 1980--2015 and the 1,822,652 patents filed in 1980--2008, the cohorts whose ten-year window is
complete (section~\ref{si:filing_windows}), with a
citer within three years and so in every window compared, with each share ranked within publication year $\times$ field or filing year $\times$ CPC section
(Table~\ref{tab:feg_windows}).

\begin{figure}[!htbp]
\centering
\includegraphics[width=\textwidth]{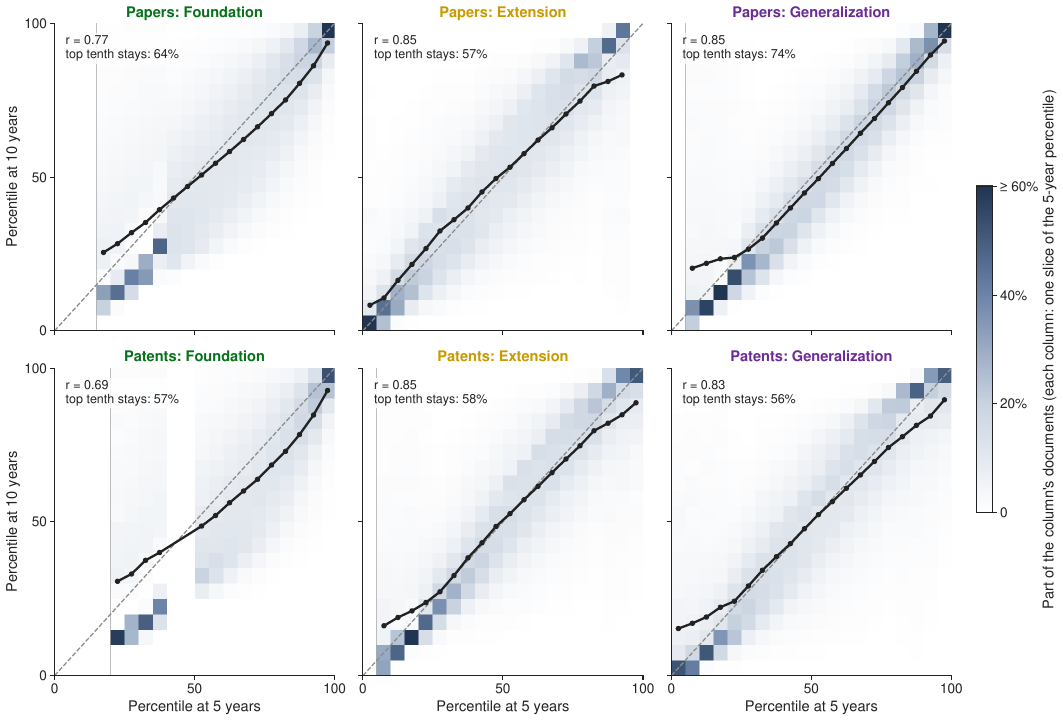}
{\small\caption{\textbf{From five years to ten.} For each citation type, the distribution of a document's percentile at ten years
(rows) given its percentile at five years (columns; each column sums to one), and the mean percentile at ten years (line);
dashed: no change. Printed in each panel: the rank correlation and the share of the top tenth at five years that is in the
top tenth at ten.}
\label{fig:SI_FEG_transitions}}
\end{figure}

\emph{Ranks.} The percentile of a document's Foundation share at five years correlates at 0.77 (papers) and
0.69 (patents) with its percentile at ten years; for Extension and Generalization the correlations are
0.83--0.85 (Fig.~\ref{fig:SI_FEG_transitions}).

\emph{The top of the distribution.} Of the documents in the top tenth of the Foundation share at five years,
64\% of the papers and 57\% of the patents are still in the top tenth at ten years,
94\% and 94\% are in the top three tenths, and fewer than 1\% fall to the lower half.

\emph{The later citers alone.} The ten-year share contains the citers of the first five years, so part of this agreement is
built in. Setting the citers that arrive in years 6--10 against those of years 0--5 removes that part: the Foundation share
among the later citers still rises with the share among the earlier ones (Spearman's $\rho=0.58$ for papers and
$0.50$ for patents, over the documents with a citer in both periods). A document whose first citers treat it
as a foundation is treated as one by its later citers as well.

What a longer window changes is the level, not the order. As the late Foundation citations accumulate, the mean Foundation
share rises from 9.6\% at five years to 17.5\% at ten among papers, and from
11.5\% to 21.9\% among patents, while the Extension share falls. Foundation is the least
settled of the three types, as its late arrival implies, and the agreement is weaker between three and ten years
(0.58 and 0.47 for Foundation). The five-year outcomes of the main text therefore understate how
large a part Foundation takes in a document's eventual citations, but they order documents on Foundation much as a ten-year
window does, and the analyses of the main text use only that order: percentile ranks within cohort and field.

\begin{table}[!htbp]
\centering
{\small\caption{\textbf{The citation types at five and at ten years.} Documents with a complete ten-year window (articles of
1980--2015; patents filed in 1980--2008) and a citer within three years, so in every
window compared. Mean share of the type among a document's citers at each window (percent). $r$: Spearman's correlation, within
cells, of the percentile of the share at five years with its percentile at ten. Top tenth: of the documents in the top tenth
of the share at five years, the percentage in the top tenth, in the top three tenths, and in the lower half at ten years.
$\rho$, later citers: Spearman's correlation between the share among the citers of years 0--5 and the share among the citers
that arrive in years 6--10.}
\label{tab:feg_windows}}
\footnotesize
\setlength{\tabcolsep}{4pt}
\begin{tabular}{@{}lrrrrrrrr@{}}\hline
 & & \multicolumn{2}{c}{Mean share (\%)} & & \multicolumn{3}{c}{Top tenth at five years, at ten (\%)} & $\rho$, later\\
\cline{3-4}\cline{6-8}
 & Documents & 5 years & 10 years & $r$ & top tenth & top three & lower half & citers\\
\hline
Papers, Foundation & 25,050,842 & 9.6 & 17.5 & 0.77 & 64 & 94 & 0.6 & 0.58 \\
Papers, Extension & 25,050,842 & 65.0 & 57.8 & 0.85 & 57 & 81 & 9.4 & 0.60 \\
Papers, Generalization & 25,050,842 & 25.4 & 24.7 & 0.85 & 74 & 97 & 0.5 & 0.55 \\
Patents, Foundation & 1,822,652 & 11.5 & 21.9 & 0.69 & 57 & 94 & 0.6 & 0.50 \\
Patents, Extension & 1,822,652 & 39.7 & 34.3 & 0.85 & 58 & 85 & 5.0 & 0.62 \\
Patents, Generalization & 1,822,652 & 48.8 & 43.8 & 0.83 & 56 & 84 & 5.7 & 0.58 \\
\hline
\end{tabular}
\end{table}

\subsection{Documents published after the base encoder}\label{si:post_bert}
\begin{figure}[!htbp]
\centering
\includegraphics[width=\textwidth,height=0.72\textheight,keepaspectratio]{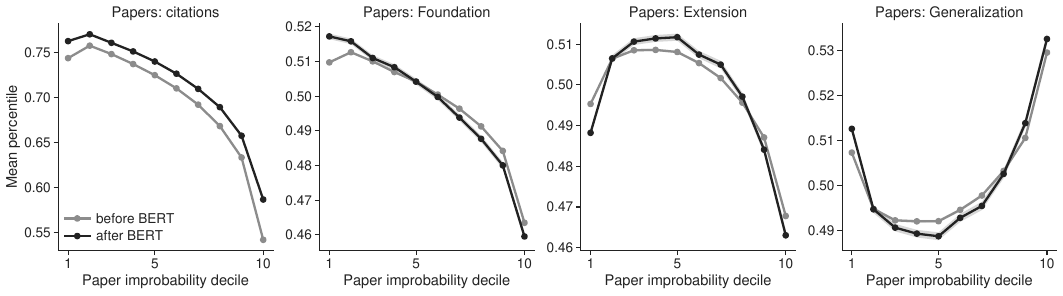}
{\small\caption{\textbf{Papers: Figure~2C--F before and after the release of BERT-base.} The papers of 2019 and 2020 against those of
the scored cohorts before 2019, on the population, deciles and outcomes of Figure~2: the mean percentile of each outcome by
improbability decile in each period (bands: 95\% intervals).}
\label{fig:SI_post_BERT_papers}}
\end{figure}

\begin{figure}[!htbp]
\centering
\includegraphics[width=\textwidth,height=0.72\textheight,keepaspectratio]{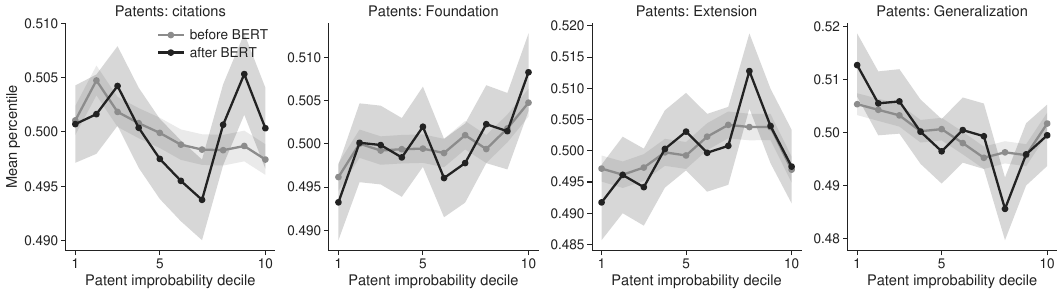}
{\small\caption{\textbf{Patents: Figure~2G--J before and after the release of BERT-base.} Patents granted within three years of filing,
filed in 2019 against 2010--2018, with outcomes over the three years after grant (the grant clock is complete through 2025):
the percentile of the citation count and of the citation-type shares, ranked within filing year $\times$ CPC section: the
mean percentile of each outcome by improbability decile in each period (bands: 95\% intervals).}
\label{fig:SI_post_BERT_patents}}
\end{figure}

Documents published after the release of BERT-base cannot be in its pretraining text, and their pooled contrasts have the
same sign as those of earlier documents. Fig.~\ref{fig:SI_post_BERT_papers} compares the papers of 2019--2020 with those
of the scored cohorts before 2019: the pooled contrasts also keep their size ($-12.0$ against $-13.6$ points for citations),
35 of the forty field-level contrasts keep their sign (the others are citation-type contrasts of Mathematics,
GeoScience and Physics), and Chemistry's citation contrast is negative in both periods ($-5.8$ points before 2019 and $-4.5$ after). Fig.~\ref{fig:SI_post_BERT_patents} compares the patents filed in 2019 with those of
2010--2018 on citations within three years of grant, where the citation contrast is close to zero in both periods.

\subsection{Words: which parts of a text are unfamiliar}\label{si:words}
\begin{figure}[!htbp]
\centering
\includegraphics[width=\textwidth,height=0.78\textheight,keepaspectratio]{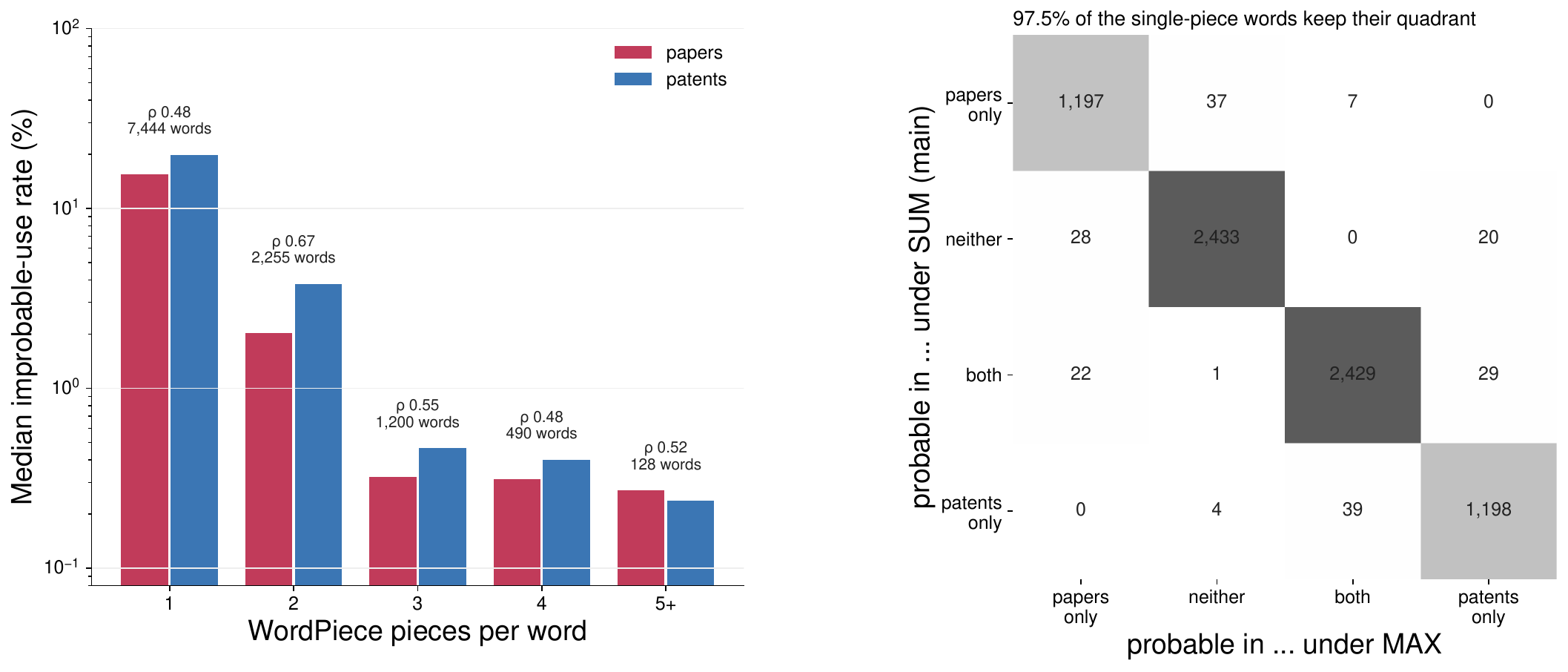}
{\small\caption{\textbf{Why the word panels draw single-piece words.} Left, the median improbable-use rate of the shared words by number
of WordPiece pieces in papers and patents, with each stratum's paper--patent rank correlation: a word cut into pieces is rarely
improbable, because its pieces predict each other, so the piece count drives much of the agreement over every word. Right,
the single-piece words' quadrants under the summed (main) and the maximum piece score.}
\label{fig:SI_Figure2_word_pieces}}
\end{figure}

Across the 7,444 single-WordPiece words of Figure~2B,K, the improbable-use rates of papers and patents correlate at
$\rho=0.48$: familiarity is partly shared and partly specific to a community.
Fig.~\ref{fig:SI_Figure2_word_pieces} shows why the panels draw single-piece words: a word cut into several
pieces is rarely improbable, so the number of pieces would drive much of the agreement between the domains. The examples
named in Figure~2B were selected by hand.

\subsection{The two abstracts of a pair, word by word}\label{si:word_examples}

\begin{figure}[!htbp]
\centering
\includegraphics[width=\textwidth,height=0.78\textheight,keepaspectratio]{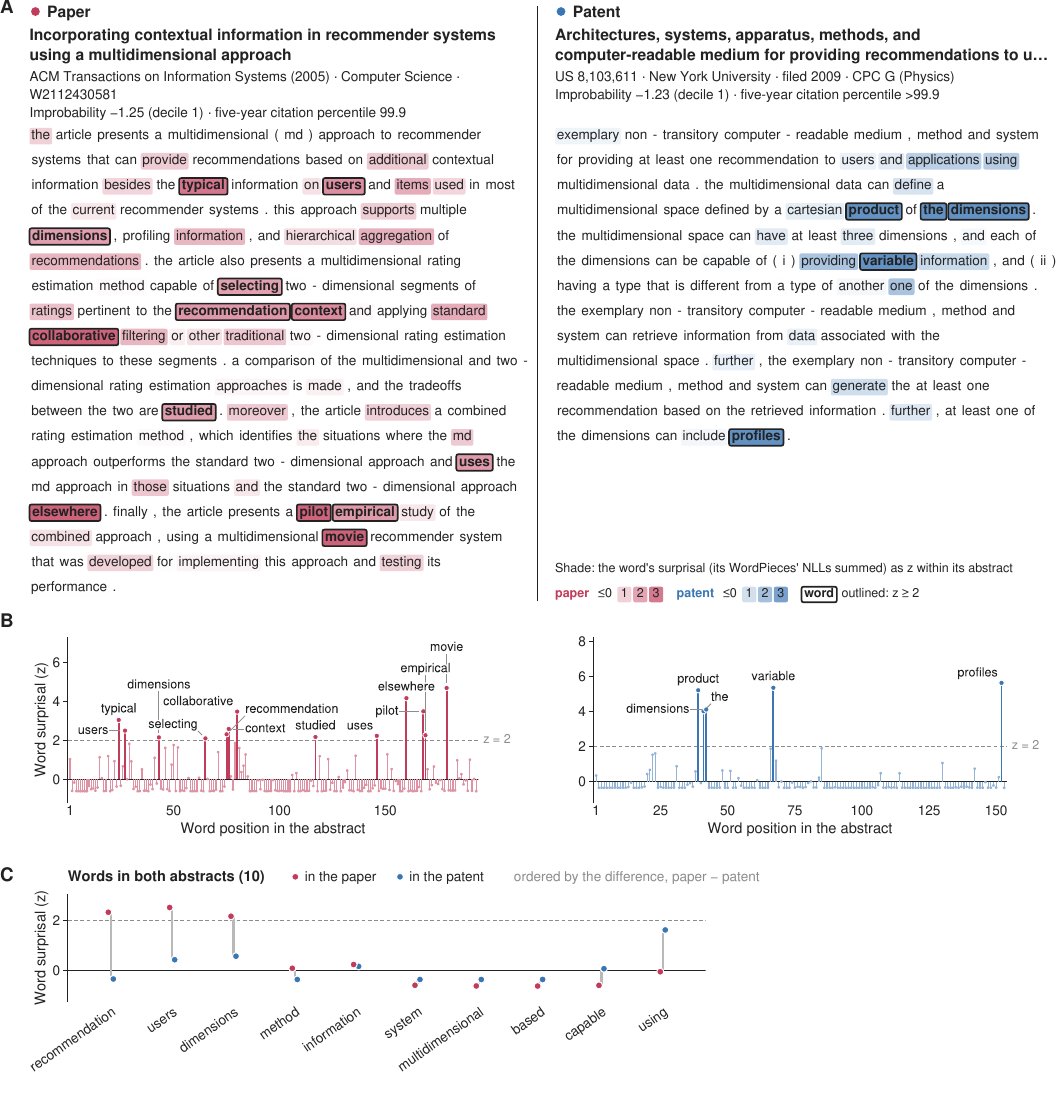}
{\small\caption{\textbf{A pair in which both documents are probable.}
Recommender systems, first-ranked pair in this corner of Table~\ref{tab:ppp_examples}. The paper~\cite{adomavicius2005} was published in 2005 and U.S.\ Patent 8,103,611 was filed in 2009. Checkpoints were 2004 and 2008, respectively.}
\label{fig:SI_PPP_word_examples_2_both_conventional}}
\end{figure}

\begin{figure}[!htbp]
\centering
\includegraphics[width=\textwidth,height=0.78\textheight,keepaspectratio]{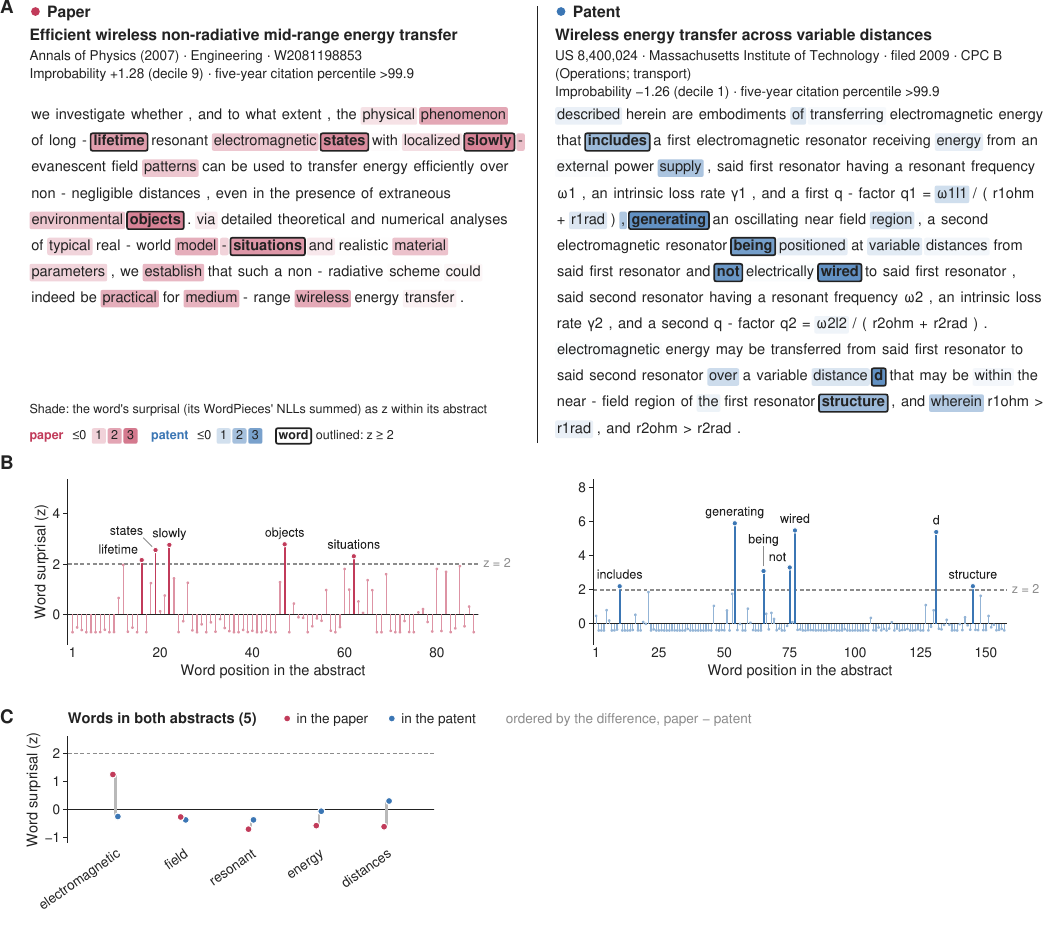}
{\small\caption{\textbf{A pair with an improbable paper and a probable patent.}
Wireless energy transfer, first-ranked pair in this corner. The 2007 paper~\cite{karalis2007} (2008 in the 2024 OpenAlex release, its scoring cohort) was scored on its training-corpus abstract with the 2007 checkpoint. U.S.\ Patent 8,400,024, filed in 2009, was scored with the 2008 checkpoint.}
\label{fig:SI_PPP_word_examples_3_paper_atypical}}
\end{figure}

\begin{figure}[!htbp]
\centering
\includegraphics[width=\textwidth,height=0.78\textheight,keepaspectratio]{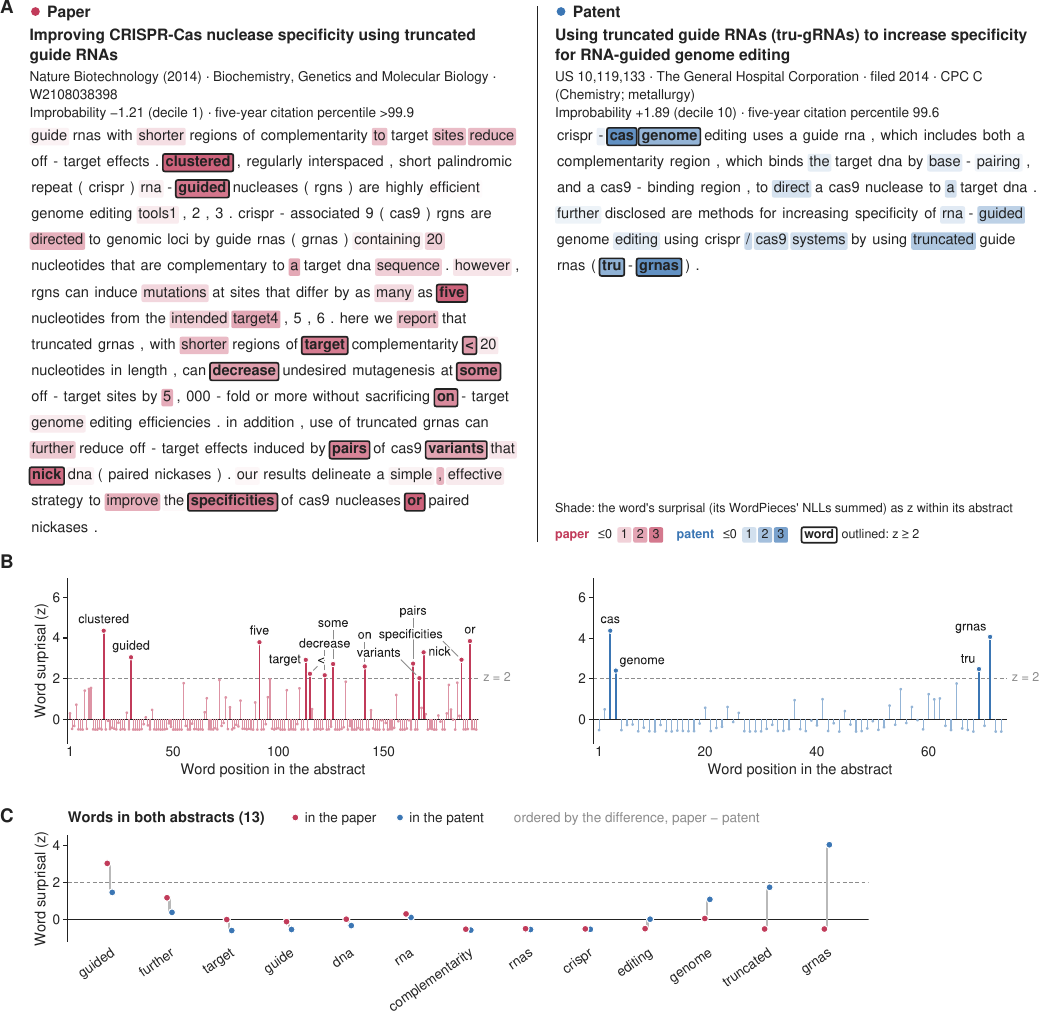}
{\small\caption{\textbf{A pair with a probable paper and an improbable patent.}
First-ranked pair in this corner. The paper~\cite{fu2014} was published and U.S.\ Patent 10,119,133 filed in 2014. Both were scored with their respective 2013 checkpoints.}
\label{fig:SI_PPP_word_examples_4_patent_atypical}}
\end{figure}

\begin{figure}[!htbp]
\centering
\includegraphics[width=\textwidth,height=0.78\textheight,keepaspectratio]{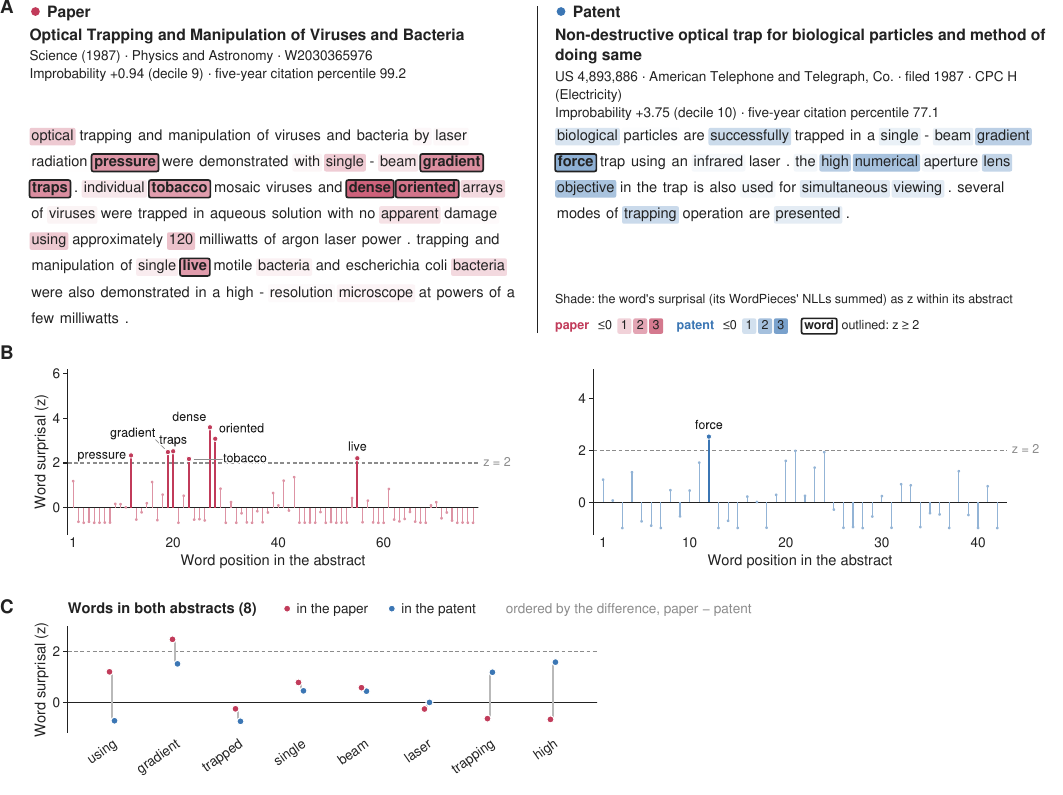}
{\small\caption{\textbf{A pair in which both documents are improbable.}
Ashkin and Dziedzic's optical-trapping paper~\cite{ashkin1987} and U.S.\ Patent 4,893,886, both dated 1987 and scored with 1986 checkpoints. The paper is in the ninth and the patent in the tenth improbability decile.}
\label{fig:SI_PPP_word_examples_5_both_atypical}}
\end{figure}

Figs.~\ref{fig:SI_PPP_word_examples_2_both_conventional}--\ref{fig:SI_PPP_word_examples_5_both_atypical} illustrate four combinations of paper and patent improbability. Before inspecting individual words, we selected the eligible pair with the highest summed five-year citation percentiles in each of three corners of Table~\ref{tab:ppp_examples}. For the fourth (both improbable), we selected the Ashkin--Dziedzic optical-trapping pair by hand. Its patent abstract has 38 words, below the 40-word cutoff. Its paper reached the 99.2nd citation percentile, illustrating a different outcome from Haluska's.

\paragraph{How the Haluska pair was chosen.} Figure~2A pairs the 1986 journal article on tiered treatment of ventricular tachycardias with U.S.\ Patent 4,830,006, filed the same year~\cite{haluska1986,haluska1989}. We screened 335,401 pairs. Both documents had to date from 2015 or earlier, and the article, scored on its corpus abstract, had to fall in the top two improbability deciles among paired papers of its year and field. Every paper paired with the patent had to receive at most 10 citations in five years and 30 over the full record. The patent had to rank in the top 5\% of its CPC section and filing year over both windows, with at least half its full-record citations classified as Foundation. Of 101 qualifying pairs (93 patents, 76 papers), we chose the example by hand after checking that both abstracts described the same invention, that the authors appeared among the inventors, and that we could find no better-cited paper on the same work. The paper and patent are in the tenth and eighth improbability deciles, respectively.

The author--inventor crosswalk~\cite{scharfmann2025} links E.~A.~Haluska and S.~J.~Whistler across the two records. It contains no candidate for R.~J.~Calfee (paper) or R.~V.~Calfee (patent). After inspecting both records we treated the names as one person and used R.~V.~Calfee in Figure~1C.

\paragraph{Reading the figures.} The panels show the lower-case abstracts in reading order, joining WordPieces into words and treating punctuation as separate positions. Each word's surprisal is the sum of its pieces' negative log-likelihoods under the domain model. Shading begins at the abstract mean ($z=0$) and outlines at $z\geq2$. These scores compare words within an abstract. The header gives the document's improbability relative to its cohort. For example, \emph{recommendation} has $z=+2.3$ in the paper and $-0.3$ in the paired patent (Fig.~\ref{fig:SI_PPP_word_examples_2_both_conventional}).

\begin{figure}[!htbp]
\centering
\includegraphics[width=0.8\textwidth]{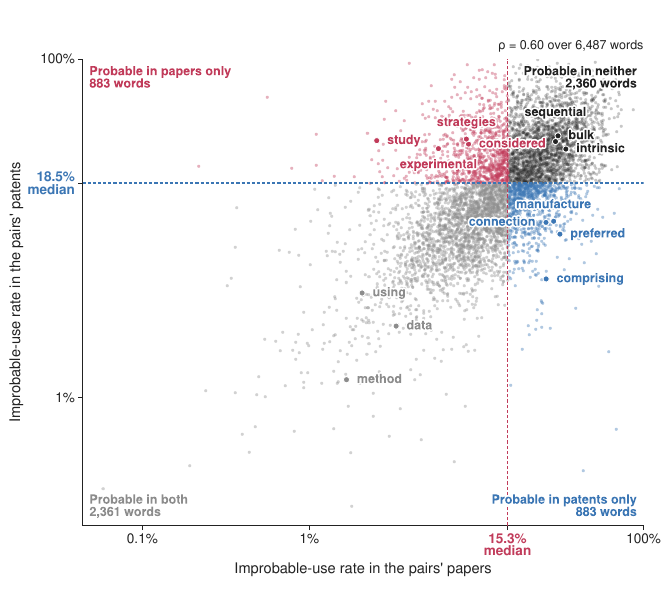}
{\small\caption{\textbf{The words of the pairs, as Figure~2K.} Improbable-use rates in 205,305 papers (horizontal) and 205,409 patents (vertical), on log scales. Each of the 6,487 single-piece words occurs at least 50 times in each corpus. An improbable use has within-abstract $z\geq2$. Dashed lines mark median rates (15.3\%, 18.5\%). Labels identify the most frequent non-function words at least 0.2 decades from both medians in each quadrant. $\rho$ denotes Spearman's correlation.}
\label{fig:SI_PPP_word_examples_overview}}
\end{figure}

Across the paired abstracts, the improbable-use rates of 6,487 shared single-piece words correlate at $\rho=0.60$, compared with $0.48$ across the full corpora (Fig.~\ref{fig:SI_PPP_word_examples_overview} and Figure~2K). Among paired documents, 883 words are probable only in papers and 883 only in patents.

\subsection{Terms: which scientific and technical terms are unfamiliar, and when they become probable}\label{si:term_trajectories}
For
10,121
scientific and technical terms (OpenAlex concept names of one or two words and
36
terms fixed in advance; those used at least once per million words of a domain in 2010--2020) in
71.0~million
paper abstracts and
7.4~million
patent abstracts of 1980--2020, we computed a \emph{standing}: the term's mean within-abstract surprisal $z$ less that of
the median term of its WordPiece count in the same domain and year (at or below zero: probable).

\begin{figure}[!htbp]
\centering
\includegraphics[width=0.913\textwidth,height=0.730\textheight,keepaspectratio]{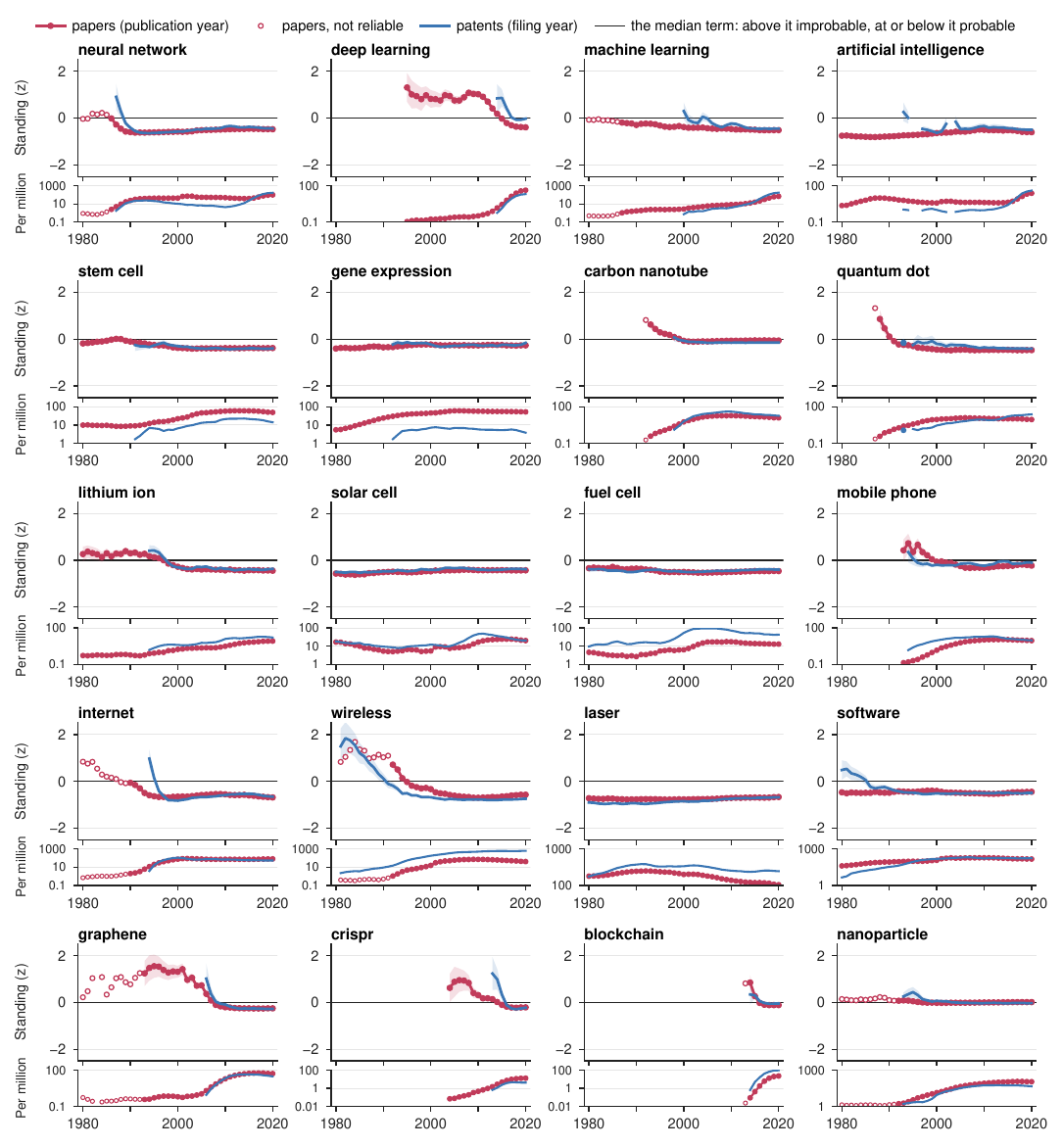}
{\small\caption{\textbf{Twenty terms through time.} Upper strip of each panel: the term's standing by year in papers (rose;
publication years 1980--2020) and in patents
(blue; filing years 1980--2020), over three-year windows with at least 50 uses, with 95\% intervals. Above the line at zero
the term is improbable, at or below it probable. Open markers: paper points where abstracts of recent papers misfiled in
the cohort could account for a fifth or more of the term's uses; they are not used. Lower strip: uses per million words
(logarithmic). Records that hold web-page text in place of an abstract
(3.9\%
of the paper records) are left out. The terms were fixed before any result was seen; the first twelve two-word terms and
the first eight words with enough uses in both domains are drawn.}
\label{fig:SI_Term_trajectories_terms}}
\end{figure}

Standing agrees only partly between the domains
($\rho=0.44$
for two-word terms,
$0.48$
for words), and a term becomes probable as it spreads: doubling a two-word term's frequency lowers its standing by
0.12
in papers and
0.06
in patents. `Neural network' became probable in the late 1980s, in papers by
1987
and in patents in
1989,
and has stayed so; `deep learning' crossed in
2015
in papers and
2018
in patents (Fig.~\ref{fig:SI_Term_trajectories_terms}, Table~\ref{tab:SI_Term_trajectories_crossings}). Of
114
terms that became probable in both domains, papers crossed first for
78
and patents for
26.

\begin{table}[!htbp]
\centering
{\small\caption{\textbf{When a term became probable.} The first year from which the term's standing stays at or below zero
(a range where a year has too few uses), with its highest standing before that year and
its standing in the last year; bold, a clear crossing (at least 0.1 from zero on both sides, beyond the 95\% intervals).
`Probable': at or below zero in every year observed, from the year given. The terms fixed in advance that are not
listed did not become probable for good in either domain during the years observed.}
\label{tab:SI_Term_trajectories_crossings}}
\footnotesize
\begin{tabular}{@{}lll@{}}\hline
\textbf{Term} & \textbf{Papers (published 1980--2020)} & \textbf{Patents (filed 1980--2020)}\\
\hline
neural network & probable (1986--) & \textbf{1989} ($+$0.91 to $-$0.45)\\
deep learning & \textbf{2015} ($+$1.31 to $-$0.40) & 2018 ($+$0.86 to $-$0.03)\\
software & probable (1980--) & \textbf{1986} ($+$0.53 to $-$0.49)\\
genome & probable (1980--) & \textbf{1990} ($+$0.75 to $-$0.39)\\
wireless & \textbf{1995} ($+$0.72 to $-$0.57) & \textbf{1991} ($+$1.85 to $-$0.74)\\
quantum dot & \textbf{1991} ($+$0.86 to $-$0.47) & probable (1993--)\\
virtual reality & \textbf{1992} ($+$0.70 to $-$0.49) & \textbf{1998} ($+$1.28 to $-$0.35)\\
internet & probable (1990--) & \textbf{1996} ($+$0.97 to $-$0.66)\\
mobile phone & \textbf{2000} ($+$0.73 to $-$0.23) & 1996 ($+$0.35 to $-$0.10)\\
artificial intelligence & probable (1980--) & 1995--1997 ($+$0.26 to $-$0.50)\\
lithium ion & \textbf{1997} ($+$0.39 to $-$0.45) & \textbf{1998} ($+$0.42 to $-$0.37)\\
carbon nanotube & 2000 ($+$0.63 to $-$0.06) & 1999 ($+$0.07 to $-$0.15)\\
nanoparticle & back and forth & 2005 ($+$0.44 to $-$0.03)\\
microrna & \textbf{2005} ($+$0.44 to $-$0.12) & back and forth\\
metamaterial & 2007 ($+$1.13 to $-$0.05) & back and forth\\
graphene & \textbf{2008} ($+$1.55 to $-$0.25) & \textbf{2009} ($+$1.02 to $-$0.27)\\
cloud computing & \textbf{2009} ($+$2.31 to $-$0.47) & 2009 ($+$0.23 to $-$0.21)\\
smartphone & \textbf{2010} ($+$1.01 to $-$0.56) & \textbf{2012} ($+$2.25 to $-$0.28)\\
social media & \textbf{2010} ($+$0.47 to $-$0.51) & 2010 ($+$0.06 to $-$0.38)\\
big data & \textbf{2013} ($+$1.27 to $-$0.40) & improbable (2012--2020)\\
crispr & \textbf{2015} ($+$0.95 to $-$0.21) & \textbf{2016} ($+$1.24 to $-$0.23)\\
blockchain & \textbf{2016} ($+$0.85 to $-$0.11) & 2017 ($+$0.34 to $-$0.04)\\
bitcoin & \textbf{2016} ($+$0.73 to $-$0.11) & improbable (2014--2019)\\
\hline
\end{tabular}
\end{table}

\section{Divergent lineages of paired discoveries (Figure~3)}\label{si:pairs}
PPP documents have higher citation percentiles and Foundation shares than non-PPP documents. Within pairs, a discovery's greater improbability in science accompanies lower citation, Foundation and Extension ranks and a higher Generalization rank for the paper. The paired patent's ranks move in the opposite direction. Cross scoring shows a larger patent citation advantage when the discovery is also more probable in light of earlier inventions. The divergence holds
within most fields and CPC sections.

\subsection{The two improbability scores of a pair (Figure~3A)}\label{si:pair_correlation}
Over the 332,819 pairs with both improbability deciles, the improbability of a paper and that of its patent correlate at 0.08,
and the association sits at the extremes: pairs in the top improbability decile on both sides are 1.32 times as common as
independence implies. Paired patents are more improbable than patents at large (mean improbability $+0.49$), while paired
papers are slightly more probable than other papers of the same cohorts ($-0.19$ against $-0.14$).
Table~\ref{tab:pair_correlation} gives the correlation by sample
and measure: it is 0.09 within both cohort cells and 0.08 on the common sample of Figure~3C,D.

\begin{table}[!htbp]
\centering
{\small\caption{\textbf{Correlation between the paper's and the patent's improbability within pairs.} Within cells: Pearson's correlation
after removing both cohort cells (publication year $\times$ field and filing year $\times$ CPC section).}
\label{tab:pair_correlation}}
\footnotesize
\begin{tabular}{@{}lrrrr@{}}\hline
Sample & Pairs & Pearson $r$ & Spearman $\rho$ & Within cells\\
\hline
Pairs with both improbability deciles & 332,819 & 0.081 & 0.080 & 0.087 \\
The sample of Figure~3C,D & 245,874 & 0.083 & 0.081 & 0.089 \\
One pair per paper (drawn at random) & 204,094 & 0.085 & 0.083 & 0.093 \\
One pair per patent (drawn at random) & 203,755 & 0.089 & 0.090 & 0.096 \\
\hline
\end{tabular}
\end{table}

\subsection{PPP and non-PPP documents (Figure~3B)}\label{si:ppp_advantage}
\begin{figure}[!htbp]
\centering
\includegraphics[width=\textwidth,height=0.78\textheight,keepaspectratio]{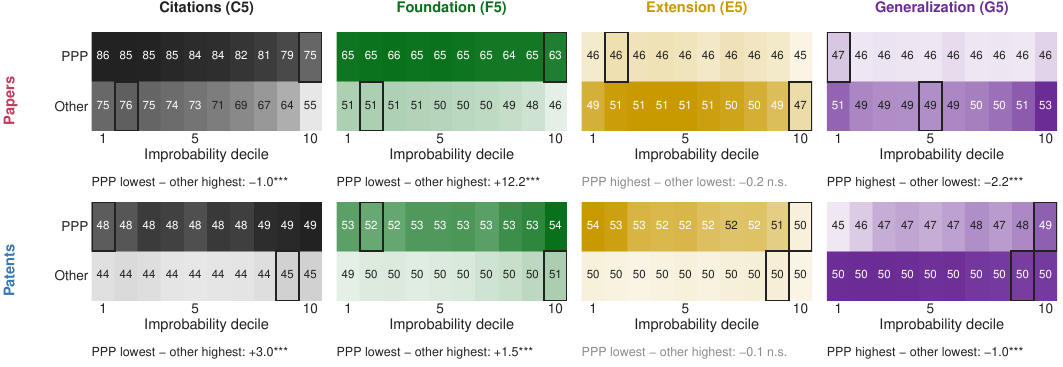}
{\small\caption{\textbf{PPP and non-PPP documents in each improbability decile.} The mean percentile (points) of the documents that belong to
a patent--paper pair (PPP, upper strip) and of all other documents (lower strip) in each decile of their own improbability, for the four
measures of Fig.~2C--J; papers above, patents below. Each panel is coloured from its lowest to
its highest mean. The two outlined cells are those of the crossing test: where PPP documents stand higher on average, their
lowest decile and the non-PPP documents' highest decile, and the reverse where they stand lower. The line under each panel
gives the difference between the two cells in points, with a two-sided test of two independent means ($^{*}P<0.05$,
$^{**}P<0.01$, $^{***}P<0.001$; n.s., not significant).}
\label{fig:SI_Figure2_ppp_deciles}}
\end{figure}

Within cohort cells PPP papers and PPP patents keep a higher Foundation share than non-PPP documents (7.6 and 2.4
percentage points) and a lower Generalization share (7.3 and 3.1 points).
Fig.~\ref{fig:SI_Figure2_ppp_deciles} compares PPP and non-PPP documents in each improbability decile: the
most improbable PPP papers are cited slightly below the best-cited decile of non-PPP papers (74.9 against 75.9 percentile
points, $P<0.001$), and no decile closes the papers' Foundation advantage or the patents' citation and Foundation advantages. The
comparison is descriptive.

\subsection{The mirrored comparisons (Figure~3C,D)}\label{si:mirror}
Across paper improbability deciles, paper citation, Foundation and Extension ranks fall and Generalization rises. The paired patent moves in the opposite direction on all four outcomes. Six of these eight endpoint contrasts remain significant after Holm adjustment across all sixteen tests (patent Extension, $P=0.051$, and Generalization, $P=0.081$; Table~\ref{tab:fig3_lines}). Ordering by patent improbability reverses the Extension and Generalization patterns. Neither Foundation endpoint contrast is significant, although the patent's own linear Foundation contrast is ($+0.6$ points, $P=0.037$).

\begin{figure}[!htbp]
\centering
\includegraphics[width=\textwidth,height=0.78\textheight,keepaspectratio]{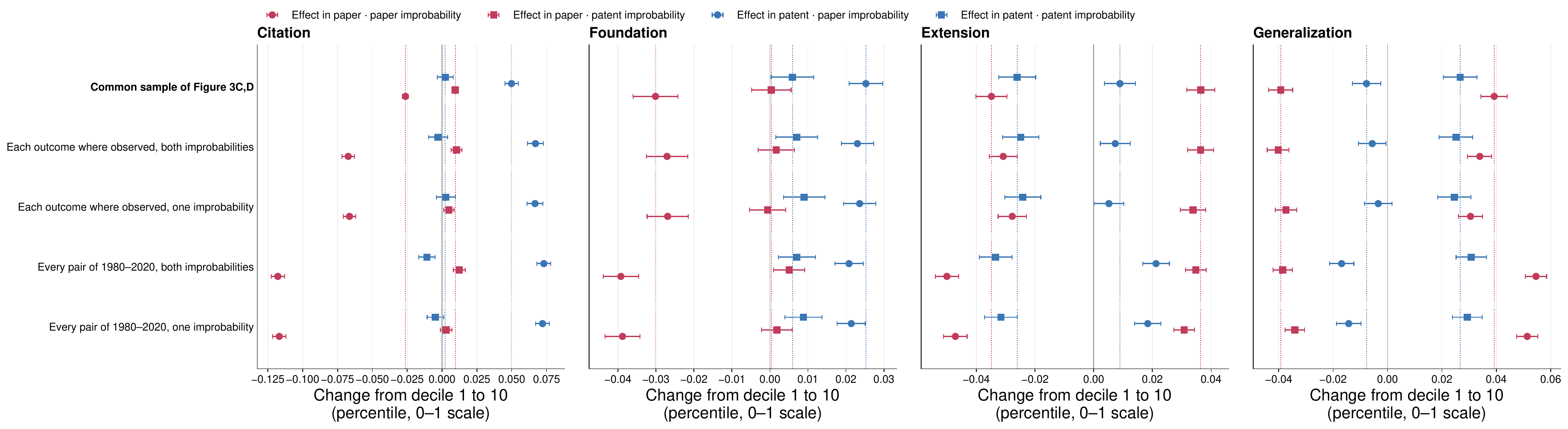}
{\small\caption{\textbf{Each line of Figure 3C, D on its largest sample.} Decile 1 to 10 contrasts in five-year citation and citation-type ranks for papers (red) and patents (blue), ordered by paper (circles) or patent improbability (squares). Rows compare the common sample (Table~\ref{tab:fig3_lines}) with outcome-specific samples, varying score availability and the reference requirement. The final row uses all 1980--2020 pairs, with deciles and percentiles defined within each population. Intervals are 95\%, clustered by paper and patent.}
\label{fig:SI_Figure3_largest_samples}}
\end{figure}

\begin{figure}[!htbp]
\centering
\includegraphics[width=\textwidth,height=0.78\textheight,keepaspectratio]{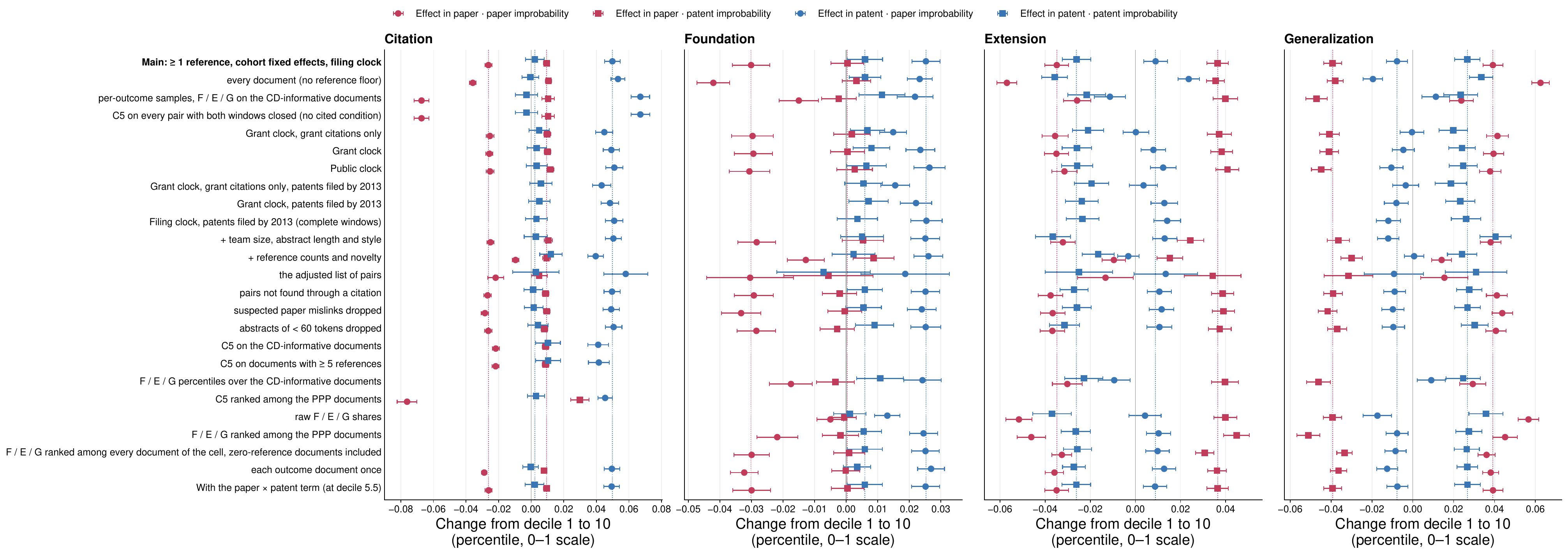}
{\small\caption{\textbf{The two evaluations under every check.} Linear decile 1 to 10 contrasts in five-year citation and citation-type ranks for papers (red) and patents (blue), along paper (circles) and patent improbability (squares). The first row uses Figure~3's filing-clock specification and both cohort fixed effects. Subsequent rows vary reference eligibility, clocks, controls, samples, definitions and weights. Interaction-model slopes are evaluated at the other document's mean decile. A plotted difference of 0.050 represents 5.0 percentile points (Table~\ref{tab:fig3_lines}). Intervals are 95\%, clustered by paper and patent.}
\label{fig:SI_Figure3_slope_checks}}
\end{figure}

\begin{figure}[!htbp]
\centering
\includegraphics[width=\textwidth,height=0.78\textheight,keepaspectratio]{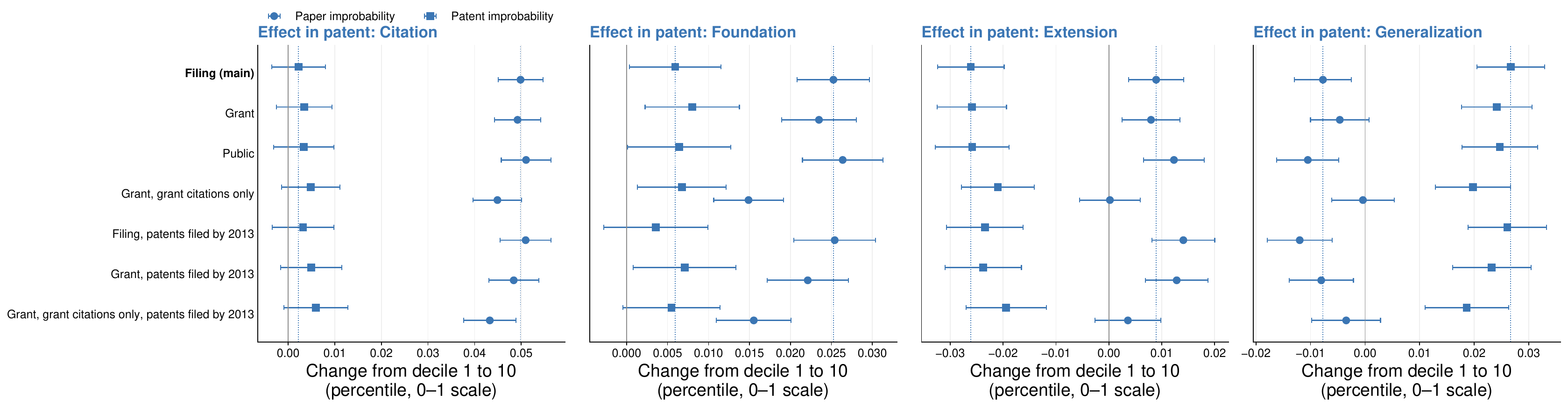}
{\small\caption{\textbf{The patent's outcomes on every clock.} The change from improbability decile 1 to 10 of the patent's percentiles along the
paper's improbability (circles) and its own (squares), on the filing clock (main), the grant and public clocks, the grant clock with grant
citations only, and the filing- and grant-date specifications also on the pairs whose patent was filed by 2013 (complete 5-year filing windows); 95\% intervals.}
\label{fig:SI_Figure3_clocks}}
\end{figure}

The common sample contains 245,874 pairs with both documents cited in five years. Significant linear contrasts retain their signs and significance on each outcome's largest sample, and including uncited documents increases the citation contrasts (Table~\ref{tab:fig3_samples}, Fig.~\ref{fig:SI_Figure3_largest_samples}). Section~\ref{si:fig3_side_samples} reports endpoint contrasts on these samples. Figs.~\ref{fig:SI_Figure3_slope_checks} and~\ref{fig:SI_Figure3_clocks} compare control sets, weights and patent clocks.

\begin{table}[!htbp]
\centering
{\small\caption{\textbf{The sixteen lines of Figure~3C,D.} Differences in percentile points on the 245,874 pairs; standard errors
clustered by paper and by patent. Decile 10 $-$ 1: the end labels of the figure, with the standard error and the $P$ value
after Holm's adjustment over the sixteen tests. Top 3 $-$ bottom 3: deciles 8--10 minus 1--3. Linear: nine times the slope of
a model with both deciles as numbers. Stars refer to unadjusted two-sided tests.}
\label{tab:fig3_lines}}
\footnotesize
\begin{tabular}{@{}lrrrrr@{}}\hline
 & Decile 10 $-$ 1 & SE & Holm $P$ & Top 3 $-$ bottom 3 & Linear\\
\hline
\multicolumn{6}{@{}l}{\emph{Ordered by paper improbability (Fig.~3C)}} \\
\quad Paper, citations & $-2.7$\ensuremath{^{***}} & 0.16 & $<$0.001 & $-2.0$\ensuremath{^{***}} & $-2.6$\ensuremath{^{***}} \\
\quad Paper, foundation & $-3.6$\ensuremath{^{***}} & 0.44 & $<$0.001 & $-2.2$\ensuremath{^{***}} & $-3.0$\ensuremath{^{***}} \\
\quad Paper, extension & $-4.1$\ensuremath{^{***}} & 0.38 & $<$0.001 & $-2.7$\ensuremath{^{***}} & $-3.5$\ensuremath{^{***}} \\
\quad Paper, generalization & $+4.6$\ensuremath{^{***}} & 0.36 & $<$0.001 & $+3.0$\ensuremath{^{***}} & $+3.9$\ensuremath{^{***}} \\
\quad Patent, citations & $+4.9$\ensuremath{^{***}} & 0.34 & $<$0.001 & $+3.9$\ensuremath{^{***}} & $+5.0$\ensuremath{^{***}} \\
\quad Patent, foundation & $+2.4$\ensuremath{^{***}} & 0.30 & $<$0.001 & $+2.0$\ensuremath{^{***}} & $+2.5$\ensuremath{^{***}} \\
\quad Patent, extension & $+0.9$\ensuremath{^{*}} & 0.37 & 0.051 & $+0.7$\ensuremath{^{**}} & $+0.9$\ensuremath{^{***}} \\
\quad Patent, generalization & $-0.9$\ensuremath{^{*}} & 0.37 & 0.081 & $-0.6$\ensuremath{^{**}} & $-0.8$\ensuremath{^{**}} \\
\hline
\multicolumn{6}{@{}l}{\emph{Ordered by patent improbability (Fig.~3D)}} \\
\quad Paper, citations & $+1.1$\ensuremath{^{***}} & 0.13 & $<$0.001 & $+0.7$\ensuremath{^{***}} & $+0.9$\ensuremath{^{***}} \\
\quad Paper, foundation & $+0.0$ & 0.36 & 1.000 & $-0.0$ & $+0.0$ \\
\quad Paper, extension & $+3.9$\ensuremath{^{***}} & 0.33 & $<$0.001 & $+2.9$\ensuremath{^{***}} & $+3.6$\ensuremath{^{***}} \\
\quad Paper, generalization & $-4.4$\ensuremath{^{***}} & 0.30 & $<$0.001 & $-3.1$\ensuremath{^{***}} & $-3.9$\ensuremath{^{***}} \\
\quad Patent, citations & $-0.1$ & 0.42 & 1.000 & $+0.1$ & $+0.2$ \\
\quad Patent, foundation & $+0.6$ & 0.41 & 0.459 & $+0.5$\ensuremath{^{*}} & $+0.6$\ensuremath{^{*}} \\
\quad Patent, extension & $-3.4$\ensuremath{^{***}} & 0.46 & $<$0.001 & $-1.9$\ensuremath{^{***}} & $-2.6$\ensuremath{^{***}} \\
\quad Patent, generalization & $+3.4$\ensuremath{^{***}} & 0.46 & $<$0.001 & $+1.9$\ensuremath{^{***}} & $+2.7$\ensuremath{^{***}} \\
\hline
\end{tabular}
\end{table}

\begin{table}[!htbp]
\centering
{\small\caption{\textbf{The sixteen lines on the common sample and on each outcome's largest sample.} Pairs: those on which the
outcome is observed, with both improbability deciles. Estimates: the linear contrast from decile 1 to decile 10 (nine times the
slope of the model with both deciles as numbers), in percentile points, on the 245,874 pairs of Figure~3C,D (common) and on
the outcome's largest sample; standard errors clustered by paper and by patent. $^{*}P<0.05$, $^{**}P<0.01$,
$^{***}P<0.001$.}
\label{tab:fig3_samples}}
\footnotesize
\begin{tabular}{@{}lrrrrr@{}}\hline
 & & \multicolumn{2}{c}{Along paper improbability} & \multicolumn{2}{c}{Along patent improbability}\\
\cline{3-4}\cline{5-6}
Outcome & Pairs, largest & Common & Largest & Common & Largest\\
\hline
\multicolumn{6}{@{}l}{\emph{The paper's outcomes}} \\
\quad Citations & 332,815 & $-2.6$\ensuremath{^{***}} & $-6.7$\ensuremath{^{***}} & $+0.9$\ensuremath{^{***}} & $+1.0$\ensuremath{^{***}} \\
\quad Foundation & 311,086 & $-3.0$\ensuremath{^{***}} & $-2.7$\ensuremath{^{***}} & $+0.0$ & $+0.2$ \\
\quad Extension & 311,086 & $-3.5$\ensuremath{^{***}} & $-3.1$\ensuremath{^{***}} & $+3.6$\ensuremath{^{***}} & $+3.6$\ensuremath{^{***}} \\
\quad Generalization & 311,086 & $+3.9$\ensuremath{^{***}} & $+3.4$\ensuremath{^{***}} & $-3.9$\ensuremath{^{***}} & $-4.0$\ensuremath{^{***}} \\
\multicolumn{6}{@{}l}{\emph{The patent's outcomes}} \\
\quad Citations & 332,819 & $+5.0$\ensuremath{^{***}} & $+6.7$\ensuremath{^{***}} & $+0.2$ & $-0.3$ \\
\quad Foundation & 264,110 & $+2.5$\ensuremath{^{***}} & $+2.3$\ensuremath{^{***}} & $+0.6$\ensuremath{^{*}} & $+0.7$\ensuremath{^{*}} \\
\quad Extension & 264,110 & $+0.9$\ensuremath{^{***}} & $+0.7$\ensuremath{^{**}} & $-2.6$\ensuremath{^{***}} & $-2.5$\ensuremath{^{***}} \\
\quad Generalization & 264,110 & $-0.8$\ensuremath{^{**}} & $-0.6$\ensuremath{^{*}} & $+2.7$\ensuremath{^{***}} & $+2.5$\ensuremath{^{***}} \\
\hline
\end{tabular}
\end{table}

\subsection{Cross scoring the same discovery against prior scientific and technological knowledge}\label{si:cross}
To assess the same discovery against both bodies of knowledge, we scored each abstract with both the paper and patent models. A document was scored by the other domain's checkpoint of the year before the earlier of its own year and the earliest year of the documents paired with it, so that the other domain's model had not been trained on a document of the same pair; for 46\% of the paired papers and 52\% of the paired patents this checkpoint is earlier than that of the year before the document, at the median 3 and 4 years before the document's year. Discoveries more improbable in light of prior science were associated with a citation advantage for the paired patent. The advantage was larger when the discovery was also more probable in light of prior technology.

\begin{figure}[!htbp]
\centering
\includegraphics[width=\textwidth]{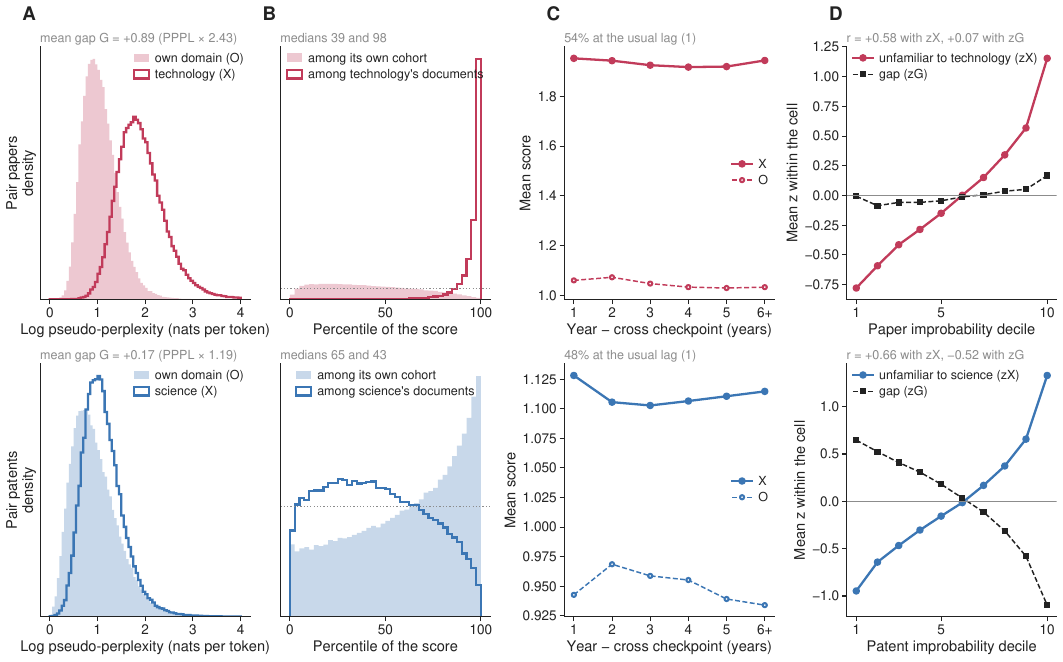}
{\small\caption{\textbf{Two readings of each pair document.} Top: pair papers; bottom: pair patents. \textbf{(A)} The log
pseudo-perplexity of the abstract under its own domain's chain ($O$) and under the other domain's ($X$). \textbf{(B)} The own
score as a percentile of the document's own cohort and the cross score as a percentile of the other domain's documents.
\textbf{(C)} Mean scores by the age of the cross checkpoint. \textbf{(D)} The standardized cross score and the standardized
gap by decile of the document's improbability.}
\label{fig:Figure3_cross_readings}}
\end{figure}

\begin{figure}[!htbp]
\centering
\includegraphics[width=\textwidth]{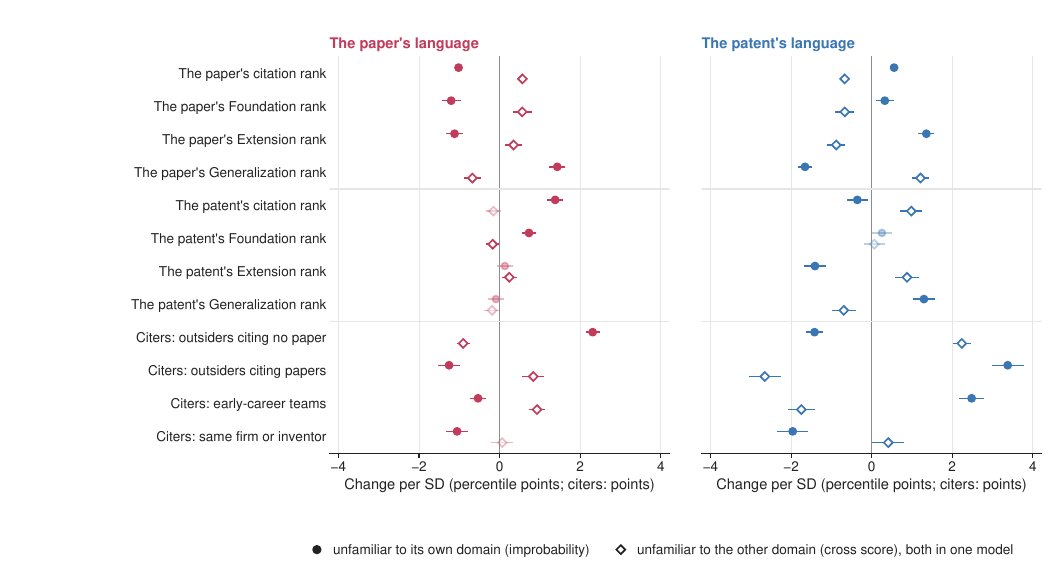}
{\small\caption{\textbf{Which unfamiliarity goes with the outcomes.} Change per standard deviation of a document's improbability
(filled circles) and of its unfamiliarity to the other domain (open diamonds), both in one model, for the paper's language
(left) and the patent's (right); 95\% intervals; pale markers: not significant. The first eight rows are the outcomes of
Figure~3C,D, in percentile points. The last four rows are shares of the patent's citing patents, in percentage points, by
citing group: other firms that cite no paper, other firms that cite papers, early-career teams, and the patent's own firm or
inventors.}
\label{fig:Figure3_cross_outcomes}}
\end{figure}

\begin{figure}[!htbp]
\centering
\includegraphics[width=\textwidth]{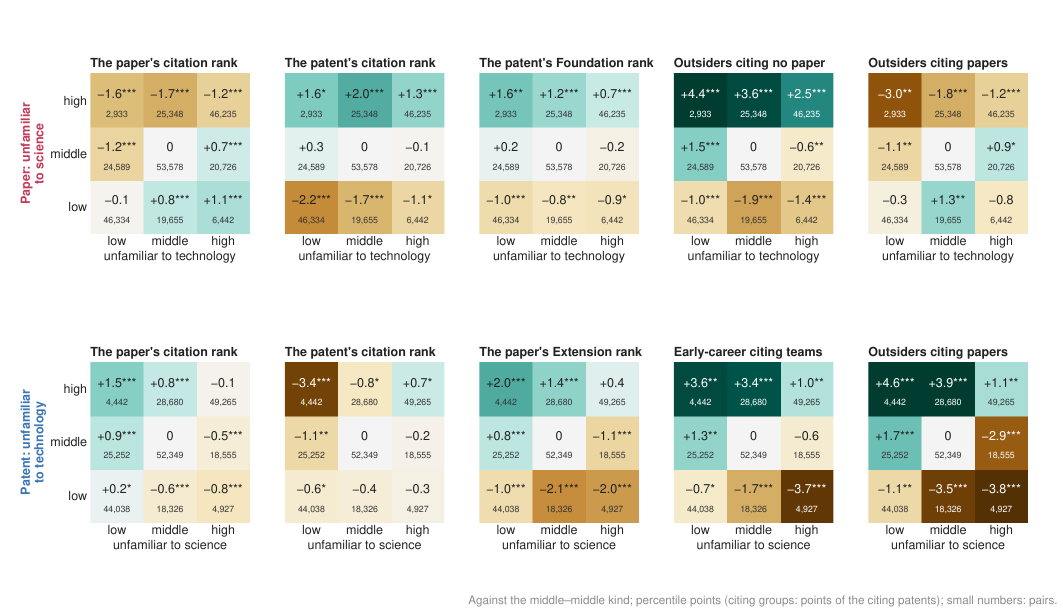}
{\small\caption{\textbf{The kinds of documents by their two readings.} Each map sets the nine kinds against the middle--middle kind,
in percentile points (citing groups: percentage points of the citing patents); The small numbers are pair counts. The nine cells sum to 245,840 pairs in each upper map and 245,834 in each lower map, compared with 245,874 pairs in Figure~3C,D. Top: the paper's
unfamiliarity to science (rows) and to technology (columns). Bottom: the patent's unfamiliarity to technology (rows) and to
science (columns). $^{*}P<0.05$, $^{**}P<0.01$, $^{***}P<0.001$.}
\label{fig:Figure3_cross_kinds}}
\end{figure}

Fig.~\ref{fig:Figure3_cross_readings} compares the two readings: a pair paper's pseudo-perplexity is 2.43 times higher
under the patent chain than under its own, a pair patent's 1.19 times higher under the paper chain (ratios of geometric means). Table~\ref{tab:cross}
and Fig.~\ref{fig:Figure3_cross_outcomes} give the changes per standard deviation with both readings in one model: the
paper's improbability goes with $+1.38$ percentile points in the paired patent's citation rank and $-1.02$ in the paper's
own, and its familiarity to technology with $+0.15$ points in the patent's (not significant). The patent's two readings
mirror the paper's.
Table~\ref{tab:cross_kinds} and Fig.~\ref{fig:Figure3_cross_kinds} show the same without assuming linearity: at every level of improbability relative to prior technology, the paired patent's citation rank rises with the improbability of the discovery relative to prior science.
The rise is steeper for papers that read as familiar to technology: within the thirds of the paper's unfamiliarity to
technology, one standard deviation of its improbability goes with $+2.08$, $+1.89$ and $+0.67$ percentile points in the paired patent's
citation rank, from the third most familiar to technology to the least (equal slopes rejected, $P=6\times10^{-12}$), and with
$+1.11$, $+0.93$ and $+0.37$ points in its Foundation rank ($P=2\times10^{-4}$).

\begin{table}[!htbp]
\centering
{\small\caption{\textbf{Own-domain improbability and unfamiliarity to the other domain.} Change in each outcome of Figure~3C,D, in
percentile points per standard deviation, using pairs from Figure~3C,D with the scores required by each specification. Alone: with the two documents' improbability scores only.
Cross fixed: with both documents' standardized cross scores added. Unfamiliar to the other domain: the coefficient of the
standardized cross score in that model. All models hold the two documents' cohort fixed effects, the lengths of the
abstracts and the age of the cross checkpoints; standard errors clustered by paper and by patent. $^{*}P<0.05$,
$^{**}P<0.01$, $^{***}P<0.001$.}
\label{tab:cross}}
\footnotesize
\setlength{\tabcolsep}{4pt}
\begin{tabular}{@{}lrrrrrr@{}}\hline
 & \multicolumn{3}{c}{The paper's language} & \multicolumn{3}{c}{The patent's language}\\
\cline{2-4}\cline{5-7}
 & \multicolumn{2}{c}{improbability} & Unfamiliar to & \multicolumn{2}{c}{improbability} & Unfamiliar to\\
Outcome & alone & cross fixed & technology & alone & cross fixed & science\\
\hline
Paper's citation rank & $-0.76$\ensuremath{^{***}} & $-1.02$\ensuremath{^{***}} & $+0.57$\ensuremath{^{***}} & $+0.18$\ensuremath{^{***}} & $+0.56$\ensuremath{^{***}} & $-0.67$\ensuremath{^{***}} \\
Paper's foundation rank & $-0.95$\ensuremath{^{***}} & $-1.20$\ensuremath{^{***}} & $+0.56$\ensuremath{^{***}} & $-0.05$ & $+0.33$\ensuremath{^{**}} & $-0.67$\ensuremath{^{***}} \\
Paper's extension rank & $-0.99$\ensuremath{^{***}} & $-1.12$\ensuremath{^{***}} & $+0.35$\ensuremath{^{**}} & $+0.84$\ensuremath{^{***}} & $+1.36$\ensuremath{^{***}} & $-0.88$\ensuremath{^{***}} \\
Paper's generalization rank & $+1.15$\ensuremath{^{***}} & $+1.43$\ensuremath{^{***}} & $-0.68$\ensuremath{^{***}} & $-0.95$\ensuremath{^{***}} & $-1.65$\ensuremath{^{***}} & $+1.21$\ensuremath{^{***}} \\
Patent's citation rank & $+1.37$\ensuremath{^{***}} & $+1.38$\ensuremath{^{***}} & $-0.15$ & $+0.23$\ensuremath{^{*}} & $-0.36$\ensuremath{^{**}} & $+0.98$\ensuremath{^{***}} \\
Patent's foundation rank & $+0.64$\ensuremath{^{***}} & $+0.73$\ensuremath{^{***}} & $-0.17$\ensuremath{^{*}} & $+0.28$\ensuremath{^{**}} & $+0.25$ & $+0.06$ \\
Patent's extension rank & $+0.32$\ensuremath{^{***}} & $+0.13$ & $+0.24$\ensuremath{^{*}} & $-0.86$\ensuremath{^{***}} & $-1.41$\ensuremath{^{***}} & $+0.88$\ensuremath{^{***}} \\
Patent's generalization rank & $-0.24$\ensuremath{^{**}} & $-0.09$ & $-0.19$ & $+0.87$\ensuremath{^{***}} & $+1.30$\ensuremath{^{***}} & $-0.69$\ensuremath{^{***}} \\
\hline
\end{tabular}
\end{table}

\begin{table}[!htbp]
\centering
{\small\caption{\textbf{Nine kinds of papers by their two readings.} The paired patent's citation and Foundation ranks and the
paper's own citation rank, in percentile points, for papers that are low (deciles 1--3), middle (4--7) or high (8--10) in
unfamiliarity to science (improbability; rows) and in unfamiliarity to technology (the cross score; columns), against the
papers in the middle of both. Fixed effects, controls and clustering as in Table~\ref{tab:cross}, with the patent's two
readings held fixed; the upper maps of Fig.~\ref{fig:Figure3_cross_kinds} give the pair counts for the nine paper groups. $^{*}P<0.05$,
$^{**}P<0.01$, $^{***}P<0.001$.}
\label{tab:cross_kinds}}
\footnotesize
\setlength{\tabcolsep}{4pt}
\begin{tabular}{@{}lrrrrrrrrr@{}}\hline
 & \multicolumn{3}{c}{Patent's citation rank} & \multicolumn{3}{c}{Patent's Foundation rank} & \multicolumn{3}{c}{Paper's citation rank}\\
\cline{2-4}\cline{5-7}\cline{8-10}
Unfamiliar to science & low & middle & high & low & middle & high & low & middle & high\\
\hline
High & $+1.6$\ensuremath{^{*}} & $+2.0$\ensuremath{^{***}} & $+1.3$\ensuremath{^{***}} & $+1.6$\ensuremath{^{**}} & $+1.2$\ensuremath{^{***}} & $+0.7$\ensuremath{^{***}} & $-1.6$\ensuremath{^{***}} & $-1.7$\ensuremath{^{***}} & $-1.2$\ensuremath{^{***}} \\
Middle & $+0.3$ & 0 & $-0.1$ & $+0.2$ & 0 & $-0.2$ & $-1.2$\ensuremath{^{***}} & 0 & $+0.7$\ensuremath{^{***}} \\
Low & $-2.2$\ensuremath{^{***}} & $-1.7$\ensuremath{^{***}} & $-1.1$\ensuremath{^{*}} & $-1.0$\ensuremath{^{***}} & $-0.8$\ensuremath{^{**}} & $-0.9$\ensuremath{^{*}} & $-0.1$ & $+0.8$\ensuremath{^{***}} & $+1.1$\ensuremath{^{***}} \\
\hline
\end{tabular}

\smallskip
{\footnotesize Columns: unfamiliarity to technology (low: the papers most familiar to technology).}
\end{table}

\subsection{Figure~3C,D by field and by CPC section}\label{si:fig3_by_field}
\begin{figure}[!htbp]
\centering
\includegraphics[width=\textwidth,height=0.80\textheight,keepaspectratio]{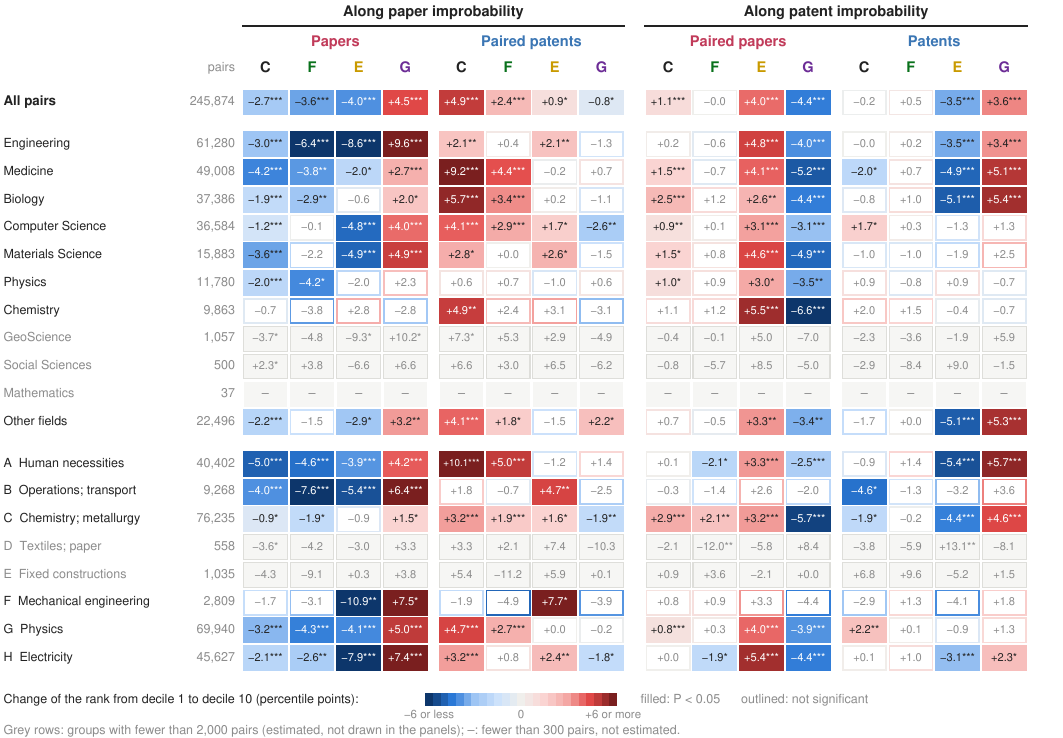}
{\small\caption{\textbf{All sixteen lines of Figure~3C,D for every field and CPC section.} Each cell is the change of a rank from
decile 1 to decile 10 (percentile points) within the pairs of the group in the row: blue, the rank falls; red, it rises;
filled, $P<0.05$; outlined, not significant. Left block: pairs ordered by paper improbability (Figure~3C); right block: by
patent improbability (Figure~3D). A row repeats the pooled pattern when its colours match the first row. Grey rows have fewer
than 2{,}000 pairs. All rows, the first included, come from the additive model.}
\label{fig:SI_Figure3_by_field_summary}}
\end{figure}

Figure~3C,D pool all pairs. Here the same lines are estimated within each field of the paper and each CPC section of the
patent, for the groups of at least 2,000 pairs
(eight fields, six sections),
with an additive specification of the Figure~3 model that stays within
0.15
percentile points of it on all pairs. Along paper improbability the paper's citation rank falls in
all 8 fields (significantly in 7)
and in
all 6 sections (significantly in 5),
and the paired patent's rises in
all 8 fields (significantly in 7)
and in
5 of the 6 sections (significantly in 4)
(Table~\ref{tab:fig3_by_field}).
The paper's decline is weakest, and not significant, for chemistry papers
($-0.7$),
and the paired patent's rank does not rise for the patents of section F
($-1.9$).
The groups differ (equal slopes are rejected for
12
of the sixteen lines by field and
14
by section, without adjustment for the sixteen tests; 9 and 13 after Holm's adjustment), but none carries the pooled result: without any one field or section, the citation and Foundation lines of
both documents along paper improbability keep their sign and significance.
Fig.~\ref{fig:SI_Figure3_by_field_summary} gives all sixteen lines for every group.

Ordered by patent improbability (Figure~3D), the groups show the pattern of the pooled lines. The paired paper's
citation rank rises in
all 8 fields (significantly in 5)
and in
5 of the 6 sections (significantly in 2),
whereas the patent's own rank falls significantly in
1 field and 2 sections
and rises significantly in
1 field and 1 section;
neither document's Foundation rank changes significantly in any field, nor the patent's in any section, and the paired
paper's does in
3 sections,
in both directions. The Extension and Generalization lines mirror each other as in Figure~3D: the paired paper's Extension
rank rises and its Generalization rank falls in every field and section (significantly in all 8 fields and in
4 of the 6 sections),
while the patent's Extension rank falls in
7 fields
and all 6 sections and its Generalization rank rises in
6 fields
and all 6 sections (
Table~\ref{tab:fig3_by_field_patent}). Without any one field or section the paired paper's citation line and the four
Extension and Generalization lines keep their sign and significance; the patent's own citation line, small on all pairs,
ranges from $-0.9$ to $+0.5$.

\begin{table}[!htbp]
\centering
{\small\caption{\textbf{The divergence of Figure~3C by field and by CPC section.} Change from decile 1 to decile 10 of paper
improbability in the percentile rank of the paper and of its paired patent (percentile points), within the pairs of each group.
A negative paper column with a positive patent column is the divergence of Figure~3C.
$^{*}P<0.05$, $^{**}P<0.01$, $^{***}P<0.001$.}
\label{tab:fig3_by_field}}
\footnotesize
\begin{tabular}{@{}lrrrrr@{}}\hline
 & & \multicolumn{2}{c}{Citations} & \multicolumn{2}{c}{Foundation}\\
\cline{3-4}\cline{5-6}
 & Pairs & Paper & Paired patent & Paper & Paired patent\\
\hline
All pairs & 245{,}874 & $-2.7^{***}$ & $+4.9^{***}$ & $-3.6^{***}$ & $+2.4^{***}$ \\
\multicolumn{6}{@{}l}{\emph{By the paper's field}}\\
\quad Engineering & 61{,}280 & $-3.0^{***}$ & $+2.1^{**}$ & $-6.4^{***}$ & $+0.4$ \\
\quad Medicine & 49{,}008 & $-4.2^{***}$ & $+9.2^{***}$ & $-3.8^{**}$ & $+4.4^{***}$ \\
\quad Biology & 37{,}386 & $-1.9^{***}$ & $+5.7^{***}$ & $-2.9^{**}$ & $+3.4^{***}$ \\
\quad Computer Science & 36{,}584 & $-1.2^{***}$ & $+4.1^{***}$ & $-0.1$ & $+2.9^{***}$ \\
\quad Materials Science & 15{,}883 & $-3.6^{***}$ & $+2.8^{*}$ & $-2.2$ & $0.0$ \\
\quad Physics & 11{,}780 & $-2.0^{***}$ & $+0.6$ & $-4.2^{*}$ & $+0.7$ \\
\quad Chemistry & 9{,}863 & $-0.7$ & $+4.9^{**}$ & $-3.8$ & $+2.4$ \\
\quad Other fields & 22{,}496 & $-2.2^{***}$ & $+4.1^{***}$ & $-1.5$ & $+1.8^{*}$ \\
\multicolumn{6}{@{}l}{\emph{By the patent's CPC section}}\\
\quad A Human necessities & 40{,}402 & $-5.0^{***}$ & $+10.1^{***}$ & $-4.6^{***}$ & $+5.0^{***}$ \\
\quad B Operations; transport & 9{,}268 & $-4.0^{***}$ & $+1.8$ & $-7.6^{***}$ & $-0.7$ \\
\quad C Chemistry; metallurgy & 76{,}235 & $-0.9^{*}$ & $+3.2^{***}$ & $-1.9^{*}$ & $+1.9^{***}$ \\
\quad F Mechanical engineering & 2{,}809 & $-1.7$ & $-1.9$ & $-3.1$ & $-4.9$ \\
\quad G Physics & 69{,}940 & $-3.2^{***}$ & $+4.7^{***}$ & $-4.3^{***}$ & $+2.7^{***}$ \\
\quad H Electricity & 45{,}627 & $-2.1^{***}$ & $+3.2^{***}$ & $-2.6^{**}$ & $+0.8$ \\
\hline
\end{tabular}
\end{table}

\begin{table}[!htbp]
\centering
{\small\caption{\textbf{Figure~3D by field and by CPC section.} Change from decile 1 to decile 10 of patent improbability in the
percentile rank of the paired paper and of the patent (percentile points), within the pairs of each group. On all pairs the
paired paper's citation rank rises a little and the patent's falls a little; neither Foundation contrast is significant.
$^{*}P<0.05$, $^{**}P<0.01$, $^{***}P<0.001$.}
\label{tab:fig3_by_field_patent}}
\footnotesize
\begin{tabular}{@{}lrrrrr@{}}\hline
 & & \multicolumn{2}{c}{Citations} & \multicolumn{2}{c}{Foundation}\\
\cline{3-4}\cline{5-6}
 & Pairs & Paired paper & Patent & Paired paper & Patent\\
\hline
All pairs & 245{,}874 & $+1.1^{***}$ & $-0.2$ & $0.0$ & $+0.5$ \\
\multicolumn{6}{@{}l}{\emph{By the paper's field}}\\
\quad Engineering & 61{,}280 & $+0.2$ & $0.0$ & $-0.6$ & $+0.2$ \\
\quad Medicine & 49{,}008 & $+1.5^{***}$ & $-2.0^{*}$ & $-0.7$ & $+0.7$ \\
\quad Biology & 37{,}386 & $+2.5^{***}$ & $-0.8$ & $+1.2$ & $+1.0$ \\
\quad Computer Science & 36{,}584 & $+0.9^{**}$ & $+1.7^{*}$ & $+0.1$ & $+0.3$ \\
\quad Materials Science & 15{,}883 & $+1.5^{*}$ & $-1.0$ & $+0.8$ & $-1.0$ \\
\quad Physics & 11{,}780 & $+1.0^{*}$ & $+0.9$ & $+0.9$ & $-0.8$ \\
\quad Chemistry & 9{,}863 & $+1.1$ & $+2.0$ & $+1.2$ & $+1.5$ \\
\quad Other fields & 22{,}496 & $+0.7$ & $-1.7$ & $-0.5$ & $0.0$ \\
\multicolumn{6}{@{}l}{\emph{By the patent's CPC section}}\\
\quad A Human necessities & 40{,}402 & $+0.1$ & $-0.9$ & $-2.1^{*}$ & $+1.4$ \\
\quad B Operations; transport & 9{,}268 & $-0.3$ & $-4.6^{*}$ & $-1.4$ & $-1.3$ \\
\quad C Chemistry; metallurgy & 76{,}235 & $+2.9^{***}$ & $-1.9^{*}$ & $+2.1^{**}$ & $-0.2$ \\
\quad F Mechanical engineering & 2{,}809 & $+0.8$ & $-2.9$ & $+0.9$ & $+1.3$ \\
\quad G Physics & 69{,}940 & $+0.8^{***}$ & $+2.2^{**}$ & $+0.3$ & $+0.1$ \\
\quad H Electricity & 45{,}627 & $0.0$ & $+0.1$ & $-1.9^{*}$ & $+1.0$ \\
\hline
\end{tabular}
\end{table}

\subsection{The timing of the pairs}\label{si:fig3_timing}
\begin{figure}[!htbp]
\centering
\includegraphics[width=0.9\textwidth,height=0.80\textheight,keepaspectratio]{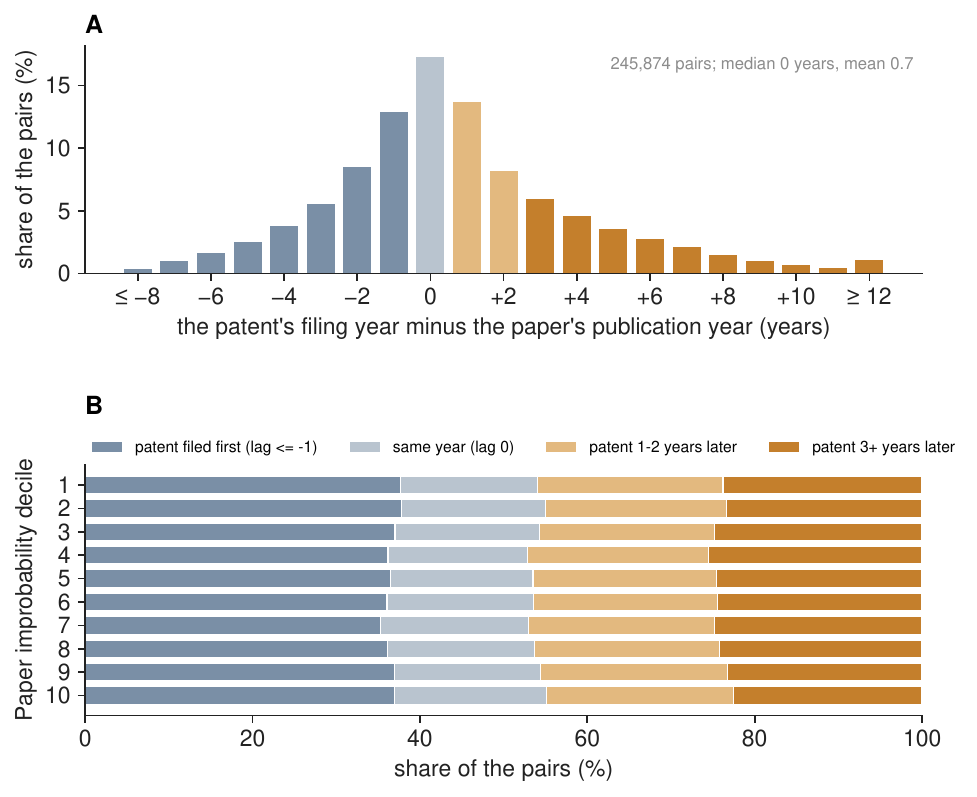}
{\small\caption{\textbf{The lag between the two documents of a pair.} (\textbf{A}) The patent's filing year minus the paper's
publication year over the pairs of Figure~3C,D, lags beyond $-8$ and $+12$ pooled at the ends; colours, the four lag groups.
(\textbf{B}) The share of each lag group in each decile of the paper's improbability.}
\label{fig:SI_Figure3_timing_lags}}
\end{figure}

The patent of a pair is dated by its filing year and the paper by its publication year, and the two need not coincide. Over
the 245{,}874
pairs of Figure~3C,D the lag, the patent's filing year minus the paper's publication year, has a median of
0 years and a mean of 0.7
(10th and 90th percentiles $-3$ and $+5$):
36.7\%
of the patents were filed at least a year before their paper appeared,
17.3\%
in the same year,
21.9\%
one or two years after and
24.1\%
three or more years after (Fig.~\ref{fig:SI_Figure3_timing_lags}A). The lag does not move with the paper's improbability: within
the paper's cohort it changes by 0.02 years from decile 1 to decile 10
($P=0.59$),
and the patents filed first are
35.3--37.8\%
of the pairs in every decile (Fig.~\ref{fig:SI_Figure3_timing_lags}B). It lengthens with the patent's improbability
($+0.28$ years, $P<0.001$).

\begin{figure}[!htbp]
\centering
\includegraphics[width=\textwidth,height=0.80\textheight,keepaspectratio]{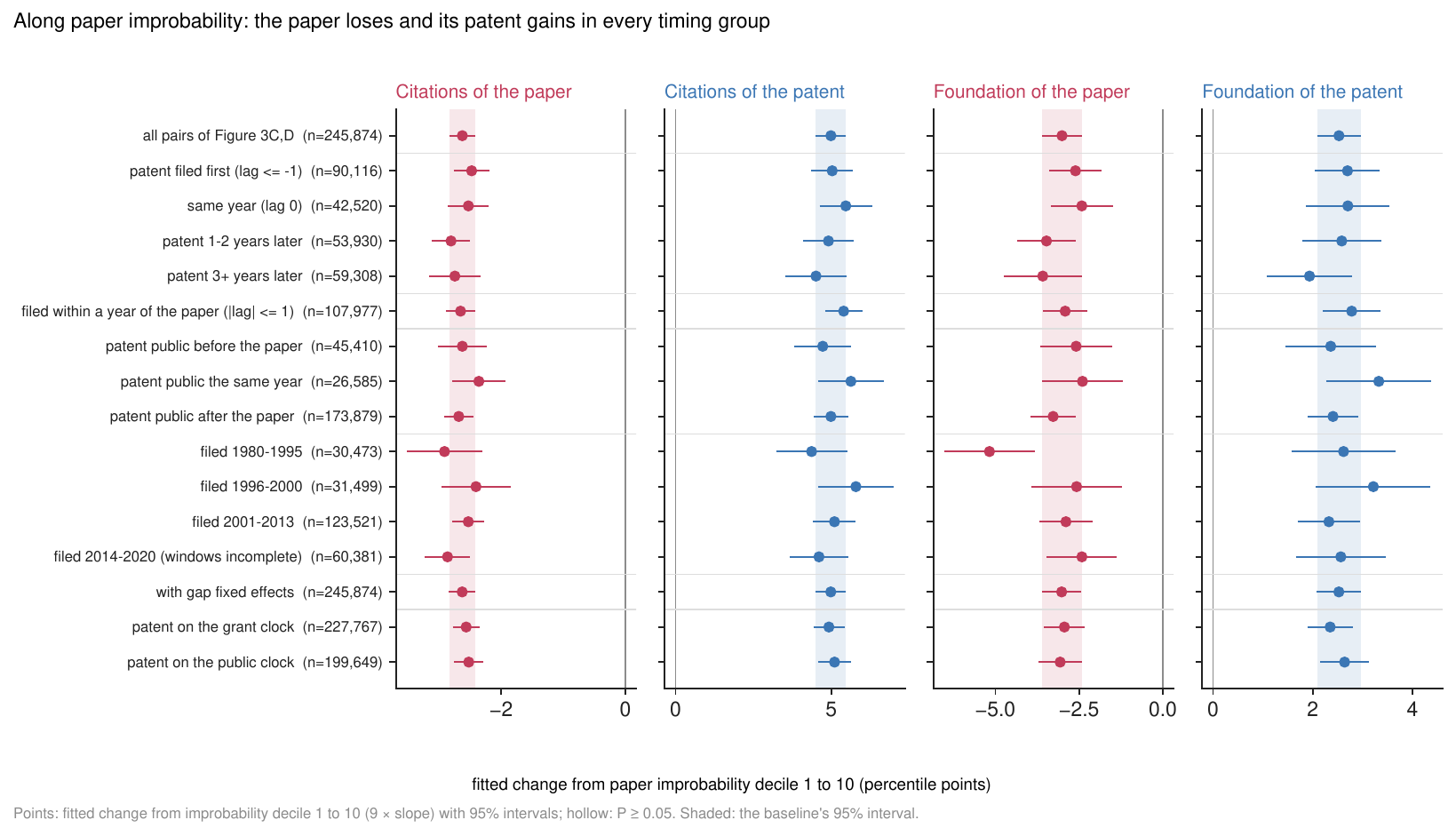}
{\small\caption{\textbf{Figure~3C's divergence within timing groups.} The fitted change from decile 1 to decile 10 of paper improbability
(nine times the slope, percentile points) in the paper's and the paired patent's citation and Foundation ranks: on all pairs
(top); within the groups of the lag; for the pairs filed within a year of the paper; by whether the patent was public before,
in the same year as or after the paper; by the period of filing; with a fixed effect for each year of lag (the gap); and
with the patent's outcomes on the grant and the public clocks. Bars, 95\% intervals; hollow, $P\ge 0.05$; shaded, the 95\%
interval on all pairs.}
\label{fig:SI_Figure3_timing_checks}}
\end{figure}

Figure~3C's divergence does not depend on the timing (Fig.~\ref{fig:SI_Figure3_timing_checks}, Table~\ref{tab:fig3_timing}). Along
paper improbability the paper's citation and Foundation ranks fall and the paired patent's rise, all four significantly, among the
90{,}116
pairs whose patent was filed first, among the
107{,}977
filed within a year of the paper, in each of the other lag groups, whether or not the patent was public before the paper,
and in every period of filing. With a fixed effect for each year of lag the four changes are those of all pairs
($-2.6$, $+5.0$, $-3.0$ and $+2.5$ points).
The size of the changes varies across the lag groups (of the twelve differences from the pairs filed first in these four lines,
one
is significant), but none changes sign.

\begin{table}[!htbp]
\centering
{\small\caption{\textbf{Figure~3C's divergence by the timing of the pair.} Fitted change from decile 1 to decile 10 of paper
improbability (nine times the slope of the line of Figure~3's model, percentile points) in the citation and Foundation ranks of the
paper and of its paired patent. Lag: the patent's filing year minus the paper's publication year. Last row: all pairs, with a
fixed effect for each year of lag. $^{*}P<0.05$, $^{**}P<0.01$, $^{***}P<0.001$.}
\label{tab:fig3_timing}}
\footnotesize
\begin{tabular}{@{}lrrrrr@{}}\hline
 & & \multicolumn{2}{c}{Citations} & \multicolumn{2}{c}{Foundation}\\
\cline{3-4}\cline{5-6}
 & Pairs & Paper & Paired patent & Paper & Paired patent\\
\hline
All pairs of Figure~3C,D & 245{,}874 & $-2.6^{***}$ & $+5.0^{***}$ & $-3.0^{***}$ & $+2.5^{***}$ \\
Patent filed first (lag $\le -1$) & 90{,}116 & $-2.5^{***}$ & $+5.0^{***}$ & $-2.6^{***}$ & $+2.7^{***}$ \\
Same year (lag 0) & 42{,}520 & $-2.5^{***}$ & $+5.5^{***}$ & $-2.4^{***}$ & $+2.7^{***}$ \\
Patent filed 1--2 years later & 53{,}930 & $-2.8^{***}$ & $+4.9^{***}$ & $-3.5^{***}$ & $+2.6^{***}$ \\
Patent filed 3 or more years later & 59{,}308 & $-2.7^{***}$ & $+4.5^{***}$ & $-3.6^{***}$ & $+1.9^{***}$ \\
Filed within a year of the paper ($|\mathrm{lag}|\le 1$) & 107{,}977 & $-2.7^{***}$ & $+5.4^{***}$ & $-2.9^{***}$ & $+2.8^{***}$ \\
Patent public before the paper & 45{,}410 & $-2.6^{***}$ & $+4.7^{***}$ & $-2.6^{***}$ & $+2.4^{***}$ \\
All pairs, a fixed effect for each year of lag & 245{,}874 & $-2.6^{***}$ & $+5.0^{***}$ & $-3.0^{***}$ & $+2.5^{***}$ \\
\hline
\end{tabular}
\end{table}

\section{Career stage and who produces and cites improbable knowledge (Figure~4A--H)}\label{si:careers}
In both papers and patents, early-career teams report more improbable knowledge than mid-career teams under every summary of the
team's career age, and the early-career share of the teams that cite a document rises with its improbability while the
mid-career share falls. Papers supported by funders with exploratory mandates report more improbable discoveries than papers supported by large agencies that fund by project review.

\subsection{Who produces improbable discoveries (Figure~4A--F)}\label{si:writers}
Relative to mid-career teams, both early-career teams ($+0.114$ and $+0.075$ standard deviations for papers and patents, respectively) and senior teams ($+0.040$ and $+0.025$) report more improbable knowledge. Among PPP papers, senior teams report less improbable discoveries than mid-career teams, and among PPP patents the difference is not significant. Improbability falls with team size in all
four groups and, among the teams with a scientist--inventor, rises with their number in all four groups (among patents up
to three).
Table~\ref{tab:writers} gives these contrasts.

\begin{table}[!htbp]
\centering
{\small\caption{\textbf{Improbability by the producing team (Figure~4A--F).} Differences in improbability (standard deviations) from
regressions within publication year $\times$ field or filing year $\times$ CPC section, standard errors clustered by cell.
$^{*}P<0.05$, $^{**}P<0.01$, $^{***}P<0.001$.}
\label{tab:writers}}
\footnotesize
\begin{tabular}{@{}lrrrr@{}}\hline
 & All papers & PPP papers & All patents & PPP patents\\
\hline
\multicolumn{5}{@{}l}{\emph{Career age (team size held fixed)}} \\
\quad Early-career ($\leq 5$ years) against mid-career teams & $+0.114$\ensuremath{^{***}} & $+0.082$\ensuremath{^{***}} & $+0.075$\ensuremath{^{***}} & $+0.155$\ensuremath{^{***}} \\
\quad Senior ($\geq 20$ years) against mid-career teams & $+0.040$\ensuremath{^{***}} & $-0.029$\ensuremath{^{***}} & $+0.025$\ensuremath{^{***}} & $-0.016$ \\
\multicolumn{5}{@{}l}{\emph{Team size}} \\
\quad Largest two bins against smallest two (panels B, E) & $-0.331$\ensuremath{^{***}} & $-0.108$\ensuremath{^{***}} & $-0.065$\ensuremath{^{***}} & $-0.142$\ensuremath{^{***}} \\
\multicolumn{5}{@{}l}{\emph{Scientist--inventors, teams with at least one (team size held fixed)}} \\
\quad Two against one & $+0.000$ & $+0.016$\ensuremath{^{***}} & $+0.077$\ensuremath{^{***}} & $+0.025$\ensuremath{^{***}} \\
\quad Three against one & $+0.021$\ensuremath{^{***}} & $+0.021$\ensuremath{^{***}} & $+0.118$\ensuremath{^{***}} & $+0.054$\ensuremath{^{***}} \\
\quad Four or more against one & $+0.044$\ensuremath{^{***}} & $+0.038$\ensuremath{^{***}} & $+0.083$\ensuremath{^{***}} & $+0.027$\ensuremath{^{*}} \\
\quad Three or more against one or two (panels C, F) & $+0.029$\ensuremath{^{***}} & $+0.022$\ensuremath{^{***}} & $+0.084$\ensuremath{^{***}} & $+0.031$\ensuremath{^{***}} \\
\hline
Documents & 44,324,554 & 245,155 & 6,471,417 & 250,093 \\
\hline
\end{tabular}
\end{table}

\subsection{Who cites improbable discoveries (Figure~4G,H)}\label{si:citing_teams}
\begin{figure}[!htbp]
\centering
\includegraphics[width=\textwidth,height=0.78\textheight,keepaspectratio]{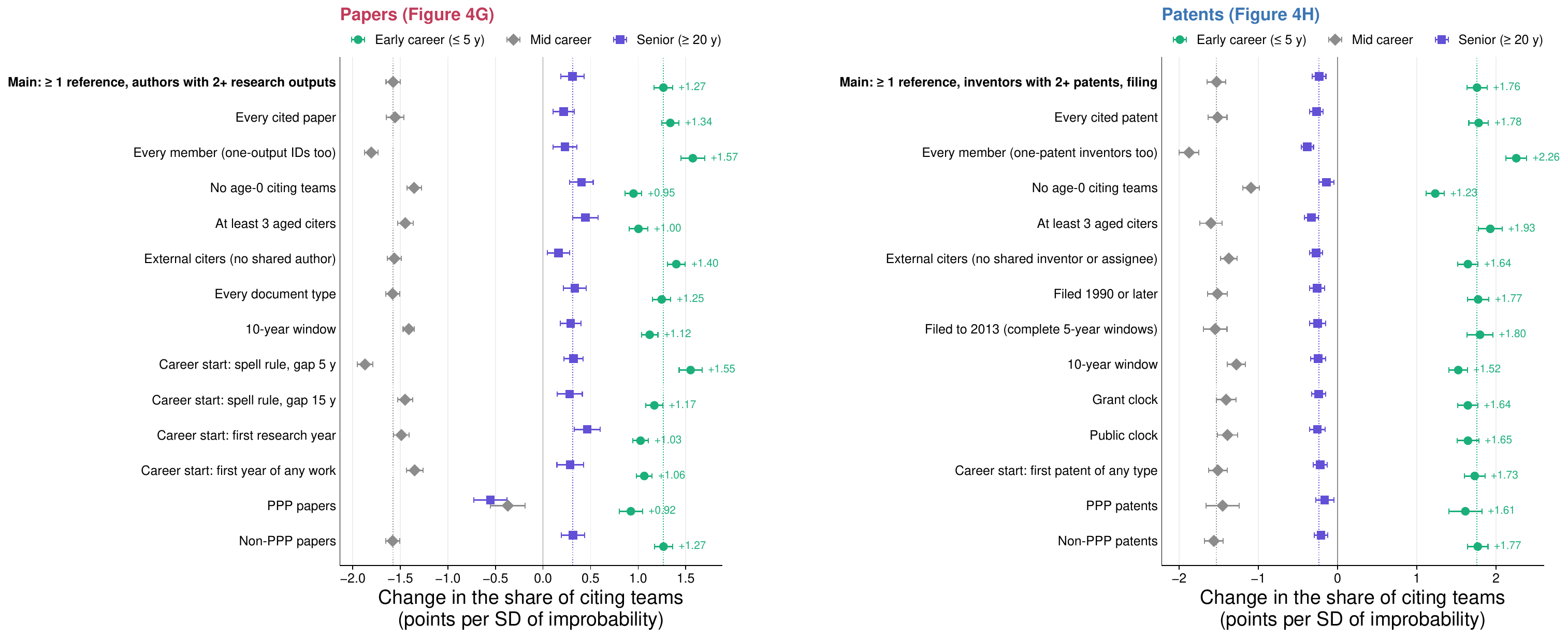}
{\small\caption{\textbf{The early-career gradient of the citing teams survives every sample and window choice.} The change per SD of
improbability in the share of a document's 5-year citing teams that are early career (median career age $\le 5$
years; circles), mid career (diamonds) and senior ($\ge 20$ years; squares), papers (left; Figure 4G) and patents (right;
Figure 4H), with 95\% intervals (cell fixed effects, clustered by cell). First row, the main estimate on the cited documents
with at least one reference (+1.27 points for papers, +1.76 for patents); then every cited
document; every member, one-output authors and one-patent inventors included;
the citing teams of age 0 left out; at least three aged citers; external citers only (no shared author, or no shared inventor
or assignee); every document type; the 10-year window; patents filed in 1990 or later; patents filed through 2013, whose
five-year windows are complete; the grant and public clocks; the other
rules for a career's start; PPP documents and the rest. The early-career slope ranges from +0.92 to
+1.57 points for papers and from +1.23 to +2.26 for patents.}
\label{fig:SI_Figure4_career_stage_checks}}
\end{figure}

\begin{figure}[!htbp]
\centering
\includegraphics[width=\textwidth,height=0.78\textheight,keepaspectratio]{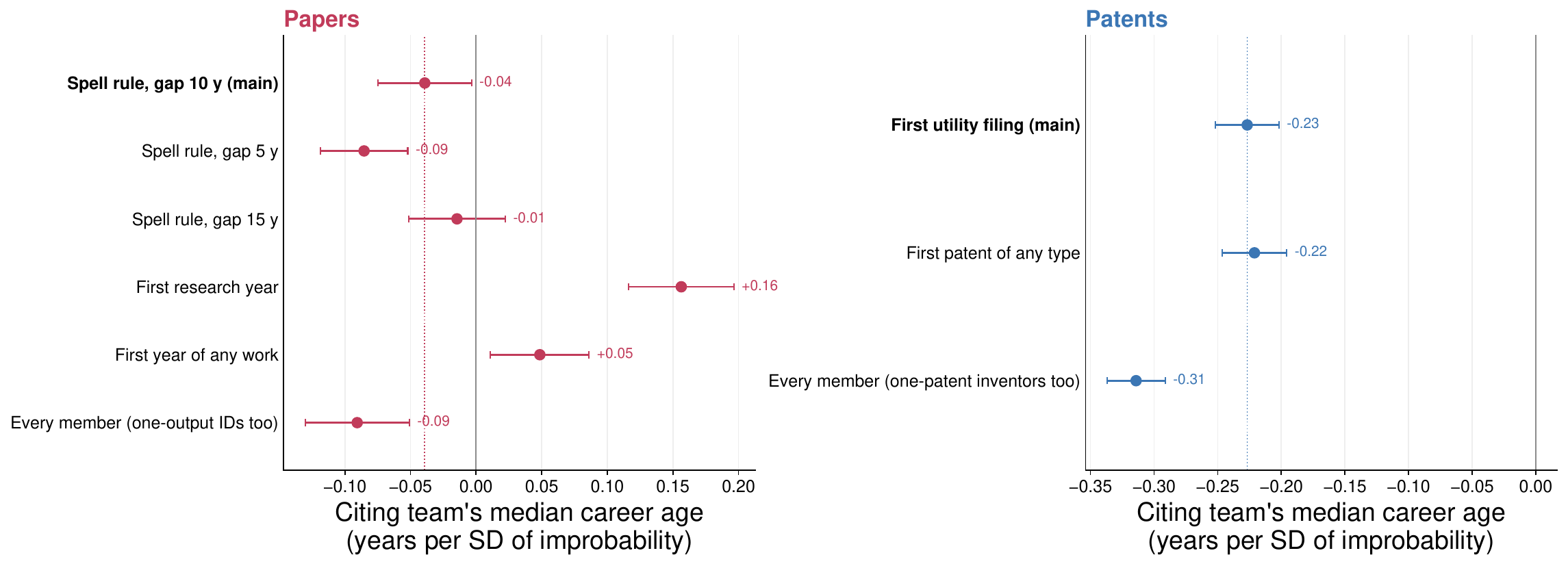}
{\small\caption{\textbf{The citing teams' median career age under each rule for a career's start.} Years per SD of improbability, with 95\% intervals. Papers: the spell rule (an author's research outputs, a gap of more than 5, 10 (main) or 15
years starting a new career), the first research year, and the first year of any work on the author's OpenAlex ID (members of
at most 80 years); every member. Patents: the inventor's first utility filing (main) or first patent of any type;
every member.}
\label{fig:SI_Figure4_career_start_rules}}
\end{figure}

In both domains the early-career share of a document's five-year citing teams rises with improbability and the mid-career
share falls. Table~\ref{tab:citing_teams} gives the shares in deciles 1 and 10 and the change per standard deviation:
$+1.27$ percentage points in the early-career share for papers and $+1.76$ for patents.
Fig.~\ref{fig:SI_Figure4_career_stage_checks} shows that the early-career gradient holds under every sample and window
choice examined, and it holds under every rule that dates a career's start (between $+1.03$ and $+1.57$ points for papers and between
$+1.73$ and $+2.26$ for patents). The citing teams' median career age falls under every rule among patents; among papers it is
close to zero and its sign depends on the rule (Fig.~\ref{fig:SI_Figure4_career_start_rules}). A falling share does not by itself mean fewer citations from a group.

\paragraph{How the shares are computed.} For focal document $d$ (a paper in Figure~4G, a patent in Figure~4H) and career
stage $g$, $s_{dg}=n_{dg}/n_{d}$, where $n_{d}$ counts the documents that cite $d$ within five years and have at least one
member of known career age, and $n_{dg}$ those of them whose team's median career age falls in $g$ (early career $\le 5$
years, senior $\ge 20$ years, mid career between). The value of decile $k$ is the mean of $s_{dg}$ over the documents of
the decile after each is centred within its cohort cell (year $\times$ field or CPC section, the overall mean added back), so
the three stages sum to 100\% in every decile and the upper panels are zero at decile 1; Figure~4G,H and
Table~\ref{tab:citing_teams} give these centred values. The lower panels use the same documents and denominators without
centring, the citing teams binned by median career age in years: in the bin of 15 years (a median of 15 up to 16), citing
teams make up 4.65\% of the citing teams of the average paper in deciles 1--3 and 4.25\% in deciles 8--10, a difference of
$-0.40$ percentage points (patents: 2.85\% and 2.60\%, $-0.25$ points). The panels describe 37,098,378 papers and 5,303,820
patents, every document with an observed five-year citation window and at least one citing team of known career age, not the pairs of
Figure~3.

\begin{table}[!htbp]
\centering
{\small\caption{\textbf{Career stage of the citing teams (Figure~4G,H).} Share of a document's five-year citing teams in each career
stage (percent; means of the documents' shares, centred within cohort cells) in improbability deciles 1 and 10, and the change per standard deviation of improbability (percentage points; cell
fixed effects, standard errors clustered by cell). Last row: years of the citing teams' median career age per standard
deviation.}
\label{tab:citing_teams}}
\footnotesize
\begin{tabular}{@{}lrrrrrr@{}}\hline
 & \multicolumn{3}{c}{Papers} & \multicolumn{3}{c}{Patents}\\
\cline{2-4}\cline{5-7}
 & Decile 1 & Decile 10 & Per SD & Decile 1 & Decile 10 & Per SD\\
\hline
Early-career teams ($\leq 5$ years) & 13.8 & 17.6 & $+1.27$\ensuremath{^{***}} & 35.3 & 41.5 & $+1.76$\ensuremath{^{***}} \\
Mid-career teams & 63.2 & 58.6 & $-1.58$\ensuremath{^{***}} & 52.2 & 46.7 & $-1.53$\ensuremath{^{***}} \\
Senior teams ($\geq 20$ years) & 23.0 & 23.8 & $+0.31$\ensuremath{^{***}} & 12.6 & 11.9 & $-0.23$\ensuremath{^{***}} \\
Median career age of the citing team (years) &  &  & $-0.04$\ensuremath{^{*}} &  &  & $-0.23$\ensuremath{^{***}} \\
\hline
\end{tabular}
\end{table}

\subsection{Who funds improbable discoveries}\label{si:funders}
\begin{figure}[!htbp]
\centering
\includegraphics[width=0.8\textwidth,height=0.80\textheight,keepaspectratio]{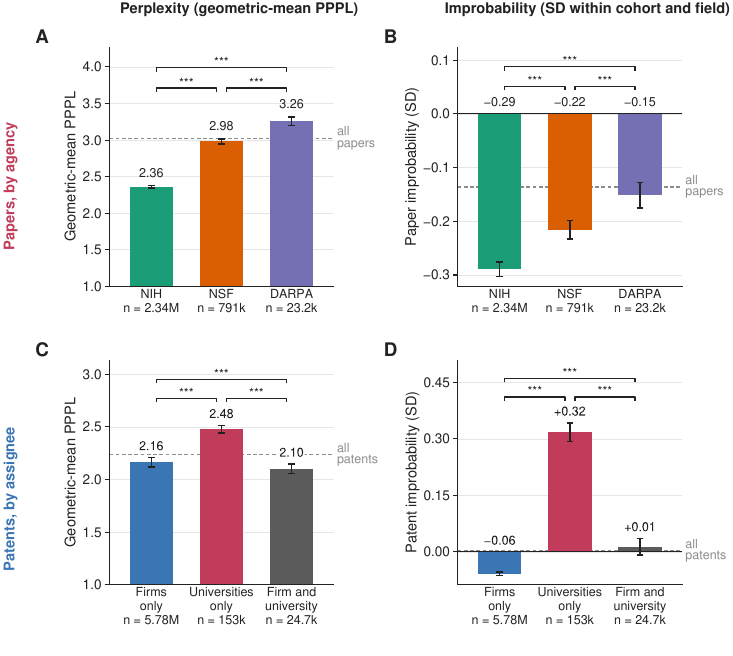}
{\small\caption{\textbf{Perplexity and improbability by funding agency and by assignee.} Geometric-mean pseudo-perplexity (left) and
mean improbability (right). \textbf{(A, B)} Papers supported by exactly one of the NIH, the NSF and DARPA.
\textbf{(C, D)} Patents by the composition of their assignees: firms only, universities only, and a firm together with
a university (patents with an assignee of another kind or without an assignee are not drawn). 95\% intervals from standard
errors clustered by cell; dashed lines: the population's mean; brackets: pairwise tests ($^{***}P<0.001$).}
\label{fig:SI_Figure2_perplexity_agencies}}
\end{figure}

\begin{figure}[!htbp]
\centering
\includegraphics[width=\textwidth]{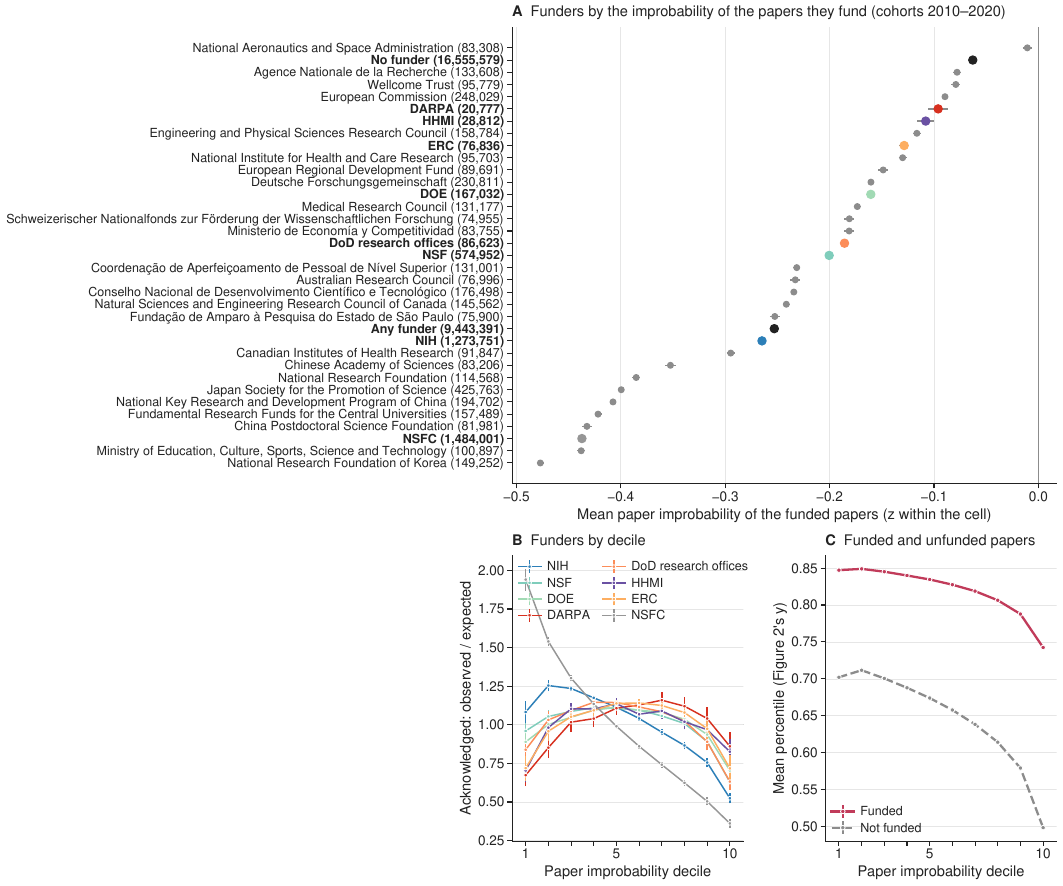}
{\small\caption{\textbf{Who funds improbable papers.} Papers of the cohorts 2010--2020. \textbf{(A)} Mean improbability of the papers
that acknowledge a group of funders or one of the 25 funders outside the groups that the most papers acknowledge (number of papers in brackets; bars: 95\% intervals); bold: the eight groups and the two
reference sets, papers with any funder and with none. \textbf{(B)} The rate of acknowledging each group by improbability decile,
observed over expected within the cell. \textbf{(C)} Mean five-year citation percentile by decile for papers with and without
a funder.}
\label{fig:SI_Figure2_risk_funders}}
\end{figure}

Papers supported by the NIH and the NSF are less improbable than the population (mean improbability $-0.29$ and $-0.22$
against $-0.14$) and those supported by DARPA report more improbable discoveries than papers supported by either agency ($-0.15$, level with the population;
$P<0.001$); the ordering does not carry
over to patents (Table~\ref{tab:funders}). Fig.~\ref{fig:SI_Figure2_perplexity_agencies} draws the papers' means and adds patents
by assignee (panels C, D): those assigned to universities alone are the most improbable ($+0.32$), those of firms alone
slightly more probable than their cells ($-0.06$), and those held jointly by a firm and a university close to the average
($+0.01$).
Fig.~\ref{fig:SI_Figure2_risk_funders} widens the comparison to the funders acknowledged by the papers of 2010--2020:
those with exploratory mandates (DARPA, the Howard Hughes Medical Institute, the European Research Council) fund less
probable papers than the large agencies that fund by project review. The comparisons are descriptive.

\begin{table}[!htbp]
\centering
{\small\caption{\textbf{Improbability by funding agency.} Documents of Figure~2's population supported by exactly one of the three
agencies: papers by the funders of their OpenAlex record, patents by their government-interest statement. PPPL: geometric
mean. Improbability: mean (standard error clustered by cell). Differences: of the means, and in brackets within cells (cell
fixed effects). $^{*}P<0.05$, $^{**}P<0.01$, $^{***}P<0.001$.}
\label{tab:funders}}
\footnotesize
\begin{tabular}{@{}lrrrrrr@{}}\hline
 & \multicolumn{3}{c}{Papers} & \multicolumn{3}{c}{Patents}\\
\cline{2-4}\cline{5-7}
 & Documents & PPPL & improbability & Documents & PPPL & improbability\\
\hline
NIH & 2,337,405 & 2.36 & $-0.29$ (0.007) & 37,548 & 2.42 & $+0.26$ (0.013) \\
NSF & 790,546 & 2.98 & $-0.22$ (0.009) & 13,144 & 2.53 & $+0.45$ (0.020) \\
DARPA & 23,224 & 3.26 & $-0.15$ (0.012) & 7,241 & 2.23 & $+0.11$ (0.021) \\
\hline
\multicolumn{7}{@{}l}{\emph{Differences in improbability (within cells in brackets)}} \\
\quad DARPA $-$ NIH &  &  & $+0.14$\ensuremath{^{***}} [$+0.34$\ensuremath{^{***}}] &  &  & $-0.14$\ensuremath{^{***}} [$-0.25$\ensuremath{^{***}}] \\
\quad DARPA $-$ NSF &  &  & $+0.06$\ensuremath{^{***}} [$+0.12$\ensuremath{^{***}}] &  &  & $-0.33$\ensuremath{^{***}} [$-0.34$\ensuremath{^{***}}] \\
\quad NSF $-$ NIH &  &  & $+0.07$\ensuremath{^{***}} [$+0.22$\ensuremath{^{***}}] &  &  & $+0.19$\ensuremath{^{***}} [$+0.09$\ensuremath{^{***}}] \\
\hline
\end{tabular}
\end{table}

\subsection{The team's career age under other summaries}\label{si:team_age}
In both papers and patents, early-career teams report more improbable knowledge than mid-career teams under each of six summaries
of the team's career age ($+0.016$ to $+0.136$ standard deviations for papers, $+0.030$ to $+0.077$ for patents). The
late-career pattern depends on whose seniority is counted: the partial recovery of Figure~4A is a property of teams whose
members are senior throughout, not of teams led by a senior scientist. Table~\ref{tab:team_age}
gives the contrasts under each summary, and Table~\ref{tab:team_age_summaries}
describes the summaries: 22\% of the papers have a senior team by the median and 62\% by the oldest member.

\begin{table}[!htbp]
\centering
{\small\caption{\textbf{Improbability by the career age of the writing team, under six summaries of that age.} Differences in
improbability (standard deviations) from regressions with publication year $\times$ field or filing year $\times$ CPC section
fixed effects, team size held fixed, standard errors clustered by cell; the first row of each block is the estimate of
Figure~4A,D. $^{*}P<0.05$, $^{**}P<0.01$, $^{***}P<0.001$.}
\label{tab:team_age}}
\footnotesize
\begin{tabular}{@{}lrrrr@{}}\hline
 & All papers & PPP papers & All patents & PPP patents\\
\hline
\multicolumn{5}{@{}l}{\emph{Early-career ($\leq 5$ years) against mid-career teams}} \\
\quad Median (Figure 4) & $+0.114$\ensuremath{^{***}} & $+0.082$\ensuremath{^{***}} & $+0.075$\ensuremath{^{***}} & $+0.155$\ensuremath{^{***}} \\
\quad Mean & $+0.136$\ensuremath{^{***}} & $+0.106$\ensuremath{^{***}} & $+0.076$\ensuremath{^{***}} & $+0.173$\ensuremath{^{***}} \\
\quad Youngest member & $+0.022$\ensuremath{^{***}} & $+0.021$\ensuremath{^{***}} & $+0.030$\ensuremath{^{***}} & $+0.084$\ensuremath{^{***}} \\
\quad Oldest member & $+0.113$\ensuremath{^{***}} & $+0.073$\ensuremath{^{***}} & $+0.077$\ensuremath{^{***}} & $+0.164$\ensuremath{^{***}} \\
\quad First author or inventor & $+0.016$\ensuremath{^{***}} & $-0.007$ & $+0.042$\ensuremath{^{***}} & $+0.103$\ensuremath{^{***}} \\
\quad Last author or inventor & $+0.117$\ensuremath{^{***}} & $+0.121$\ensuremath{^{***}} & $+0.058$\ensuremath{^{***}} & $+0.106$\ensuremath{^{***}} \\
\multicolumn{5}{@{}l}{\emph{Senior ($\geq 20$ years) against mid-career teams}} \\
\quad Median (Figure 4) & $+0.040$\ensuremath{^{***}} & $-0.029$\ensuremath{^{***}} & $+0.025$\ensuremath{^{***}} & $-0.016$ \\
\quad Mean & $+0.039$\ensuremath{^{***}} & $-0.033$\ensuremath{^{***}} & $+0.023$\ensuremath{^{***}} & $-0.021$ \\
\quad Youngest member & $+0.106$\ensuremath{^{***}} & $+0.046$\ensuremath{^{***}} & $+0.049$\ensuremath{^{***}} & $+0.049$\ensuremath{^{**}} \\
\quad Oldest member & $-0.024$\ensuremath{^{***}} & $-0.040$\ensuremath{^{***}} & $-0.004$ & $-0.060$\ensuremath{^{***}} \\
\quad First author or inventor & $+0.078$\ensuremath{^{***}} & $+0.034$\ensuremath{^{***}} & $+0.024$\ensuremath{^{***}} & $-0.023$\ensuremath{^{**}} \\
\quad Last author or inventor & $-0.010$\ensuremath{^{***}} & $-0.039$\ensuremath{^{***}} & $+0.011$\ensuremath{^{**}} & $-0.006$ \\
\hline
\end{tabular}
\end{table}

\begin{table}[!htbp]
\centering
{\small\caption{\textbf{The six summaries of a team's career age.} Mean of the summary (years), the share of teams it calls
early-career (five years or less) and senior (twenty years or more), in percent, and its rank correlation with the median,
over the documents of Figure~4A--F.}
\label{tab:team_age_summaries}}
\footnotesize
\begin{tabular}{@{}lrrrrrrrr@{}}\hline
 & \multicolumn{4}{c}{Papers} & \multicolumn{4}{c}{Patents}\\
\cline{2-5}\cline{6-9}
 & Mean & Early & Senior & $\rho$ & Mean & Early & Senior & $\rho$\\
\hline
Median (Figure 4) & 13.9 & 17 & 22 & 1.00 & 9.2 & 40 & 11 & 1.00 \\
Mean & 14.7 & 12 & 23 & 0.93 & 9.6 & 34 & 11 & 0.96 \\
Youngest member & 6.6 & 61 & 8 & 0.57 & 6.1 & 63 & 7 & 0.76 \\
Oldest member & 24.9 & 8 & 62 & 0.67 & 14.0 & 26 & 29 & 0.80 \\
First author or inventor & 12.1 & 36 & 21 & 0.57 & 9.9 & 42 & 16 & 0.80 \\
Last author or inventor & 18.4 & 18 & 42 & 0.65 & 9.6 & 44 & 16 & 0.80 \\
\hline
\end{tabular}
\end{table}

\section{Examiners and the reach of technological search (Figure~4I)}\label{si:examiners}
One standard deviation of a patent's own improbability goes with $+0.14$ examiner-added citations within five years for PPP
patents and $+0.17$ for non-PPP patents citing papers, against $+0.03$ for other patents ($P<0.001$ for each difference).
Examiner-added citations follow the unfamiliarity of the patent's own text and do not mediate the paired pattern of
Figure~3.

\begin{figure}[!htbp]
\centering
\includegraphics[width=\textwidth,height=0.78\textheight,keepaspectratio]{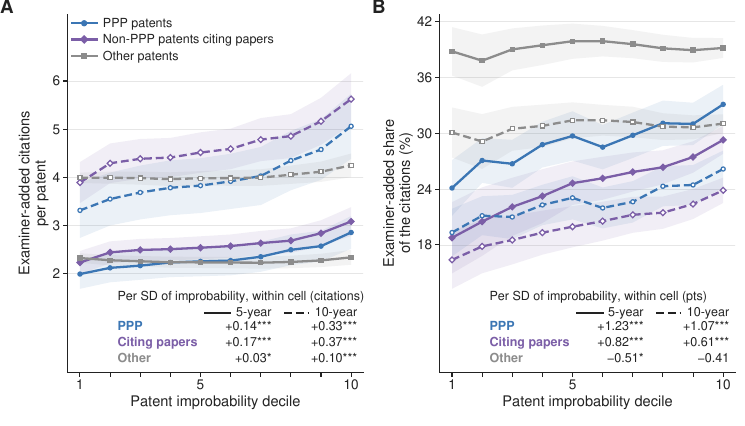}
{\small\caption{\textbf{Figure 4I on the five- and ten-year windows.} \textbf{(A)} Examiner-added citations per patent and
\textbf{(B)} the examiner-added share of the citations of recorded source, by decile of the patent's own improbability, for PPP patents, non-PPP
patents citing a paper linked by Reliance on Science, and other patents (citing no linked paper). Solid lines show the five-year
window (patents filed 2001--2020) and dashed lines the ten-year window (filed 2001--2015); bands are 95\% intervals
clustered by filing year $\times$ CPC Section. Panel A counts all patents with a window, including those never cited;
panel B weights each patent with a citation of recorded source by the number of such citations. The estimates under the lines are within-cell
differences per standard deviation of improbability from one model interacting improbability with the groups ($^{*}P<0.05$, $^{**}P<0.01$,
$^{***}P<0.001$).}
\label{fig:SI_Figure4_c_windows}}
\end{figure}

\begin{figure}[!htbp]
\centering
\includegraphics[width=\textwidth,height=0.78\textheight,keepaspectratio]{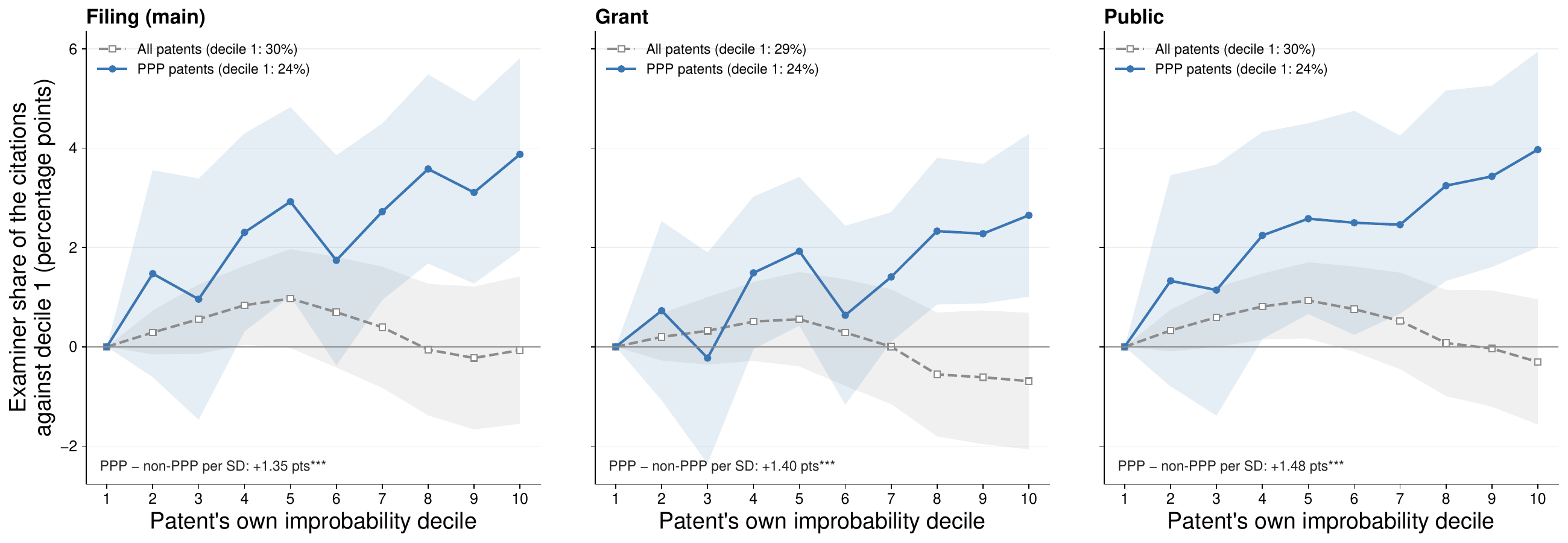}
{\small\caption{\textbf{The examiners' response on every patent clock.} Figure 4I on the filing (main), grant and public clocks: the
examiner share of a patent's coded 5-year citations by its own improbability decile, against decile 1 within year $\times$ Section,
citation-weighted (bands: 95\%, clustered by cell), PPP patents against all; in each panel, the PPP $-$ non-PPP difference of
the citation-level slope per SD of own improbability.}
\label{fig:SI_Figure4_examiner_clocks}}
\end{figure}

\begin{figure}[!htbp]
\centering
\includegraphics[width=\textwidth,height=0.78\textheight,keepaspectratio]{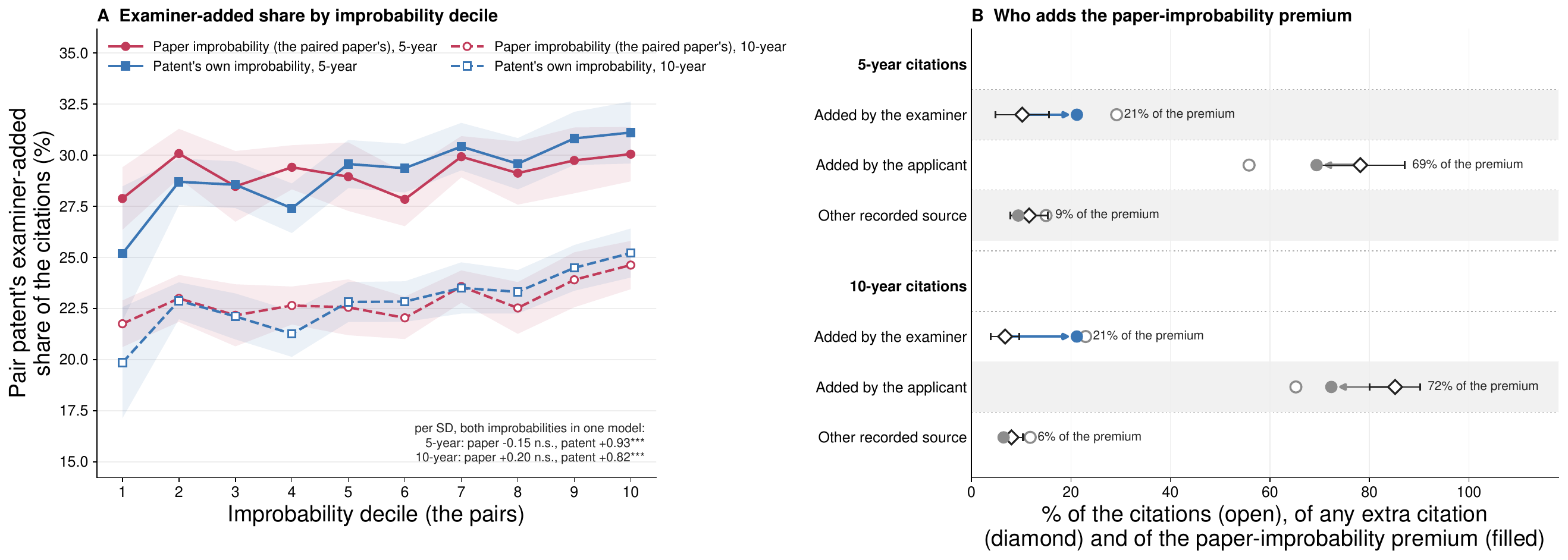}
{\small\caption{\textbf{Examiner-added citations of PPP patents along the paired paper's improbability.} (\textbf{A}) For the pairs whose
patent was filed from 2001 (through 2020 for five years, through 2015 for ten), the examiner-added share of the patent's citations of recorded source in each
decile of the paired paper's improbability (red) and of the patent's own (blue), over five (solid) and ten (dashed) years; bands,
95\%. Table~\ref{tab:examiner_science} reports the per-standard-deviation coefficients from the model that includes both improbability scores.
(\textbf{B}) The additional citations that go with the paired paper's improbability (the panel's ``premium''),
split by who added the citation: each source's share of the citations of recorded source (open), of an additional citation in general (diamond,
95\% interval) and of the additional citations (filled). Examiner-added citations make up 21.2\% of the additional citations,
less than their 29.2\% of the citations of recorded source ($P=0.007$).}
\label{fig:Figure4_c_alt_science_da}}
\end{figure}

Table~\ref{tab:examiner} gives these slopes by citation type and those of the examiner-added share, which rises by 1.2
percentage points per standard deviation for PPP patents and by 0.8 points for non-PPP patents citing papers and falls for other
patents. Table~\ref{tab:examiner_deciles} gives the levels in deciles 1 and 10: examiner-added Foundation citations grow by
46\% and 59\% in the two science-linked groups and Generalization citations by 62\% and 51\%.
Fig.~\ref{fig:SI_Figure4_c_windows} shows the same pattern on the ten-year window and
Fig.~\ref{fig:SI_Figure4_examiner_clocks} on the grant and public clocks; counted among granted patents only, with the
patents granted through 2020, the slopes of the two science-linked groups are a little more than half as large and the three
groups keep their order.
Table~\ref{tab:examiner_science} reports the regressions for PPP patents.
In separate five-year models, a one-standard-deviation increase in the patent's own improbability is associated with a 0.92 percentage point increase in the examiner-added share. The estimate for the paired paper's improbability is $-0.06$ points ($P=0.69$), or $+0.62$ points with total citations held fixed ($P<0.001$). Fig.~\ref{fig:Figure4_c_alt_science_da} shows the share by decile.

\begin{table}[!htbp]
\centering
{\small\caption{\textbf{Examiner-added citations and the patent's own improbability (Figure~4I).} Change per standard deviation of
improbability within filing year $\times$ CPC section, from one model interacting improbability with the three groups; standard
errors clustered by cell. The last two columns are differences between groups. $^{*}P<0.05$, $^{**}P<0.01$, $^{***}P<0.001$.}
\label{tab:examiner}}
\footnotesize
\begin{tabular}{@{}lrrrrr@{}}\hline
 & PPP & Non-PPP citing papers & Other & PPP $-$ citing & Citing $-$ other\\
\hline
\multicolumn{6}{@{}l}{\emph{Examiner-added citations per patent, per SD of the patent's improbability}} \\
\quad Five years, all types & $+0.144$\ensuremath{^{***}} & $+0.174$\ensuremath{^{***}} & $+0.027$\ensuremath{^{*}} & $-0.031$\ensuremath{^{*}} & $+0.148$\ensuremath{^{***}} \\
\qquad Foundation & $+0.024$\ensuremath{^{***}} & $+0.035$\ensuremath{^{***}} & $+0.009$\ensuremath{^{***}} & $-0.011$\ensuremath{^{**}} & $+0.025$\ensuremath{^{***}} \\
\qquad Extension & $+0.014$\ensuremath{^{***}} & $+0.021$\ensuremath{^{***}} & $-0.009$\ensuremath{^{**}} & $-0.007$ & $+0.031$\ensuremath{^{***}} \\
\qquad Generalization & $+0.106$\ensuremath{^{***}} & $+0.119$\ensuremath{^{***}} & $+0.027$\ensuremath{^{***}} & $-0.013$ & $+0.092$\ensuremath{^{***}} \\
\quad Ten years, all types & $+0.329$\ensuremath{^{***}} & $+0.373$\ensuremath{^{***}} & $+0.104$\ensuremath{^{***}} & $-0.044$ & $+0.269$\ensuremath{^{***}} \\
\multicolumn{6}{@{}l}{\emph{Examiner-added share of the citations of recorded source (percentage points per SD)}} \\
\quad Five years & $+1.23$\ensuremath{^{***}} & $+0.82$\ensuremath{^{***}} & $-0.51$\ensuremath{^{*}} & $+0.41$ & $+1.33$\ensuremath{^{***}} \\
\quad Ten years & $+1.07$\ensuremath{^{***}} & $+0.61$\ensuremath{^{***}} & $-0.41$ & $+0.46$\ensuremath{^{**}} & $+1.02$\ensuremath{^{***}} \\
\hline
\end{tabular}
\end{table}

\begin{table}[!htbp]
\centering
{\small\caption{\textbf{Examiner-added citations in improbability deciles 1 and 10 (five years).} Citations per patent, their relative
change from decile 1 to decile 10 in total and by citation type ($F$ Foundation, $E$ Extension, $G$ Generalization), and the
examiner-added share of the citations of recorded source (percent).}
\label{tab:examiner_deciles}}
\footnotesize
\begin{tabular}{@{}lrrrrrrrr@{}}\hline
 & \multicolumn{3}{c}{Citations per patent} & \multicolumn{3}{c}{Change by type} & \multicolumn{2}{c}{Share (\%)}\\
\cline{2-4}\cline{5-7}\cline{8-9}
 & Decile 1 & Decile 10 & Change & $F$ & $E$ & $G$ & Decile 1 & Decile 10\\
\hline
PPP patents & 1.99 & 2.85 & $+$44\% & $+$46\% & $+$13\% & $+$62\% & 24.1 & 33.1 \\
Non-PPP, citing papers & 2.23 & 3.08 & $+$38\% & $+$59\% & $+$12\% & $+$51\% & 18.8 & 29.3 \\
Other patents & 2.32 & 2.33 & $+$1\% & $+$8\% & $-$3\% & $+$1\% & 38.8 & 39.2 \\
\hline
\end{tabular}
\end{table}

\begin{table}[!htbp]
\centering
{\small\caption{\textbf{The examiner-added share of PPP patents against the patent's own and the paired paper's improbability.}
Percentage points per standard deviation; filing year $\times$ CPC section fixed effects; 196,462 pair observations over five
years and 169,927 over ten.}
\label{tab:examiner_science}}
\footnotesize
\begin{tabular}{@{}lrrrr@{}}\hline
 & Five years & $P$ & Ten years & $P$\\
\hline
Patent's own improbability alone & $+0.92$\ensuremath{^{***}} & $<$0.001 & $+0.83$\ensuremath{^{***}} & $<$0.001 \\
Paired paper's improbability alone & $-0.06$ & 0.690 & $+0.28$ & 0.071 \\
Both: patent's own & $+0.93$\ensuremath{^{***}} & $<$0.001 & $+0.82$\ensuremath{^{***}} & $<$0.001 \\
Both: paired paper's & $-0.15$ & 0.314 & $+0.20$ & 0.201 \\
Paired paper's, total citations held fixed & $+0.62$\ensuremath{^{***}} & $<$0.001 & $+0.88$\ensuremath{^{***}} & $<$0.001 \\
\hline
\end{tabular}
\end{table}

\section{Other initializations: SciBERT and BERT for Patents}\label{si:encoders}
Besides the primary chains, which start from the general-English BERT-base, the same annual chains were trained from two
domain encoders: SciBERT \cite{beltagy2019} for papers and BERT for Patents \cite{srebrovic2020} for patents. This section
compares how the chains behave around a document's own year and how far the improbability of the paired documents and the
results of Figure~3 depend on the initialization.

\subsection{Raw scores against $\Delta$}\label{si:encoders_raw}
As the checkpoint approaches the document's year, the paper scores fall under both initializations (BERT-base $-$32\%,
SciBERT $-$24\%, from $\Delta=-25$ to $-1$). The patent scores fall under the BERT-base chain ($-$15\%) and not under the
chain from BERT for Patents ($+$3\%), whose encoder already knows patent language of every period; this is the reason the
BERT-base chains are the primary specification.

\begin{figure}[!htbp]
\centering
\includegraphics[width=\textwidth]{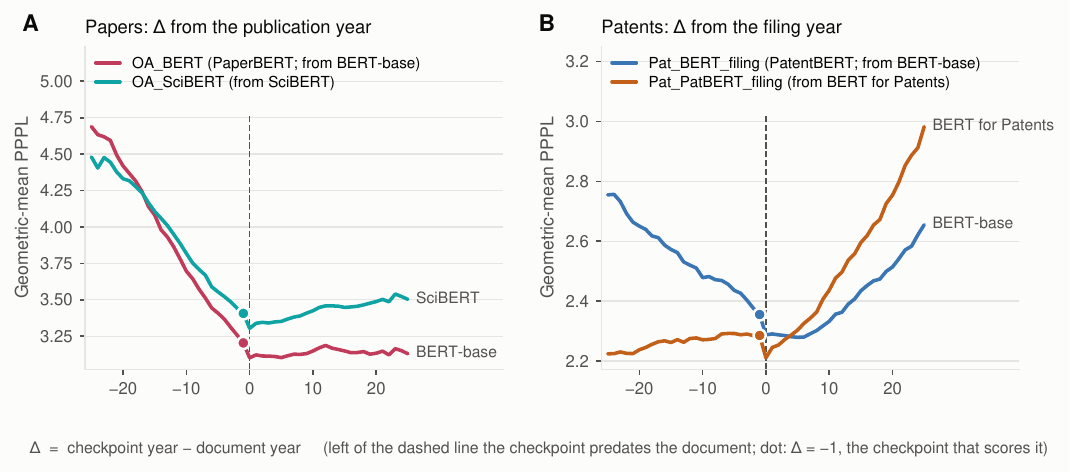}
{\small\caption{\textbf{Raw scores against $\Delta$ for the chains initialized from domain models.} As
Fig.~\ref{fig:SI_raw_scores_main}, with each domain-initialized chain beside the primary chain of the same corpus and clock:
\textbf{(A)} papers, OA\_SciBERT (from SciBERT) and OA\_BERT (PaperBERT); \textbf{(B)} patents, Pat\_PatBERT\_filing (from BERT
for Patents) and Pat\_BERT\_filing (PatentBERT). Geometric-mean PPPL of the same 1{,}000 sampled documents per domain; dots
mark $\Delta=-1$. Chains with different tokenizers are not compared in level.}
\label{fig:SI_raw_scores_domain_init}}
\end{figure}

Fig.~\ref{fig:SI_raw_scores_domain_init} and Table~\ref{tab:domain_chains} give the raw scores along $\Delta$ for the
domain-initialized chains beside the primary ones. Table~\ref{tab:si_contamination_breaks} gives the break at $\Delta=0$:
every chain's adjusted score drops by 1--3\%
of PPPL on its own training clock, following the training order and not the documents, and all focal documents in the primary analyses are
scored at $\Delta=-1$, before the break.

\begin{table}[!htbp]
\centering
{\small\caption{\textbf{Raw scores along $\Delta$ by initialization.} Geometric-mean PPPL of the sampled documents and its relative
change over three stretches of $\Delta$.}
\label{tab:domain_chains}}
\footnotesize
\begin{tabular}{@{}llrrrrrrr@{}}\hline
 & & \multicolumn{4}{c}{Geometric-mean PPPL at $\Delta$} & \multicolumn{3}{c}{Change of PPPL}\\
\cline{3-6}\cline{7-9}
Chain & Initialization & $-25$ & $-1$ & $0$ & $+25$ & $-25$ to $-1$ & $-1$ to $0$ & $0$ to $+25$\\
\hline
OA\_BERT (PaperBERT) & BERT-base & 4.69 & 3.20 & 3.10 & 3.13 & $-31.7$\% & $-3.2$\% & $+0.9$\% \\
OA\_SciBERT & SciBERT & 4.48 & 3.41 & 3.30 & 3.50 & $-24.0$\% & $-3.0$\% & $+6.0$\% \\
Pat\_BERT\_filing (PatentBERT) & BERT-base & 2.75 & 2.36 & 2.29 & 2.66 & $-14.5$\% & $-2.9$\% & $+16.1$\% \\
Pat\_PatBERT\_filing & BERT for Patents & 2.22 & 2.29 & 2.21 & 2.98 & $+2.8$\% & $-3.3$\% & $+34.9$\% \\
\hline
\end{tabular}
\end{table}

\begin{table}[!htbp]
\centering\footnotesize
{\small\caption{\textbf{The break at $\Delta=0$ in every chain.} Each chain scores a random sample of 1{,}000 documents per domain
(1980--2020) with each annual checkpoint; scores are aligned on $\Delta$ and the document and checkpoint-year effects removed.
The jump is the gap at $\Delta=0$ between local linear fits on either side (the eight years before and the nine from $\Delta=0$ on), in log PPPL. OA\_BERT and Pat\_BERT
start from BERT-base, OA\_SciBERT from SciBERT and Pat\_PatBERT from BERT for Patents; the \_filing chains are cohorted on
filing year, the other patent chains on grant year. $^\dagger$ The clock the chain was cohorted on, where a break can come
from training order. \% of SD: the jump as a share of one standard deviation of log PPPL in the scored population.}
\label{tab:si_contamination_breaks}}
\begin{tabular}{@{}lllrrrrr@{}}\hline
Documents & Chain & Clock & Jump & PPPL & \% of SD & Slope before & Slope after \\
\hline
Papers & OA\_BERT & publication$^\dagger$ & -0.0101 & -1.0\% & -1.9 & -0.0085 & +0.0059 \\
& OA\_SciBERT & publication$^\dagger$ & -0.0118 & -1.2\% & -2.2 & -0.0093 & +0.0051 \\
\hline
Patents (filing) & Pat\_BERT\_filing & filing$^\dagger$ & -0.0168 & -1.7\% & -3.8 & -0.0050 & +0.0034 \\
& Pat\_BERT\_filing & grant & +0.0062 & +0.6\% & +1.4 & -0.0055 & +0.0046 \\
& Pat\_PatBERT\_filing & filing$^\dagger$ & -0.0282 & -2.8\% & -6.4 & -0.0061 & +0.0033 \\
& Pat\_PatBERT\_filing & grant & +0.0055 & +0.5\% & +1.2 & -0.0080 & +0.0046 \\
\hline
Patents (grant) & Pat\_BERT & grant$^\dagger$ & -0.0222 & -2.2\% & -5.0 & -0.0049 & +0.0040 \\
& Pat\_BERT & filing & -0.0107 & -1.1\% & -2.4 & -0.0052 & -0.0013 \\
& Pat\_PatBERT & grant$^\dagger$ & -0.0319 & -3.1\% & -7.2 & -0.0066 & +0.0041 \\
& Pat\_PatBERT & filing & -0.0218 & -2.2\% & -4.9 & -0.0049 & -0.0023 \\
\hline
\end{tabular}
\end{table}

\subsection{The improbability of paired documents under each initialization}\label{si:encoders_ppp}
\begin{figure}[!htbp]
\centering
\includegraphics[width=\textwidth,height=0.72\textheight,keepaspectratio]{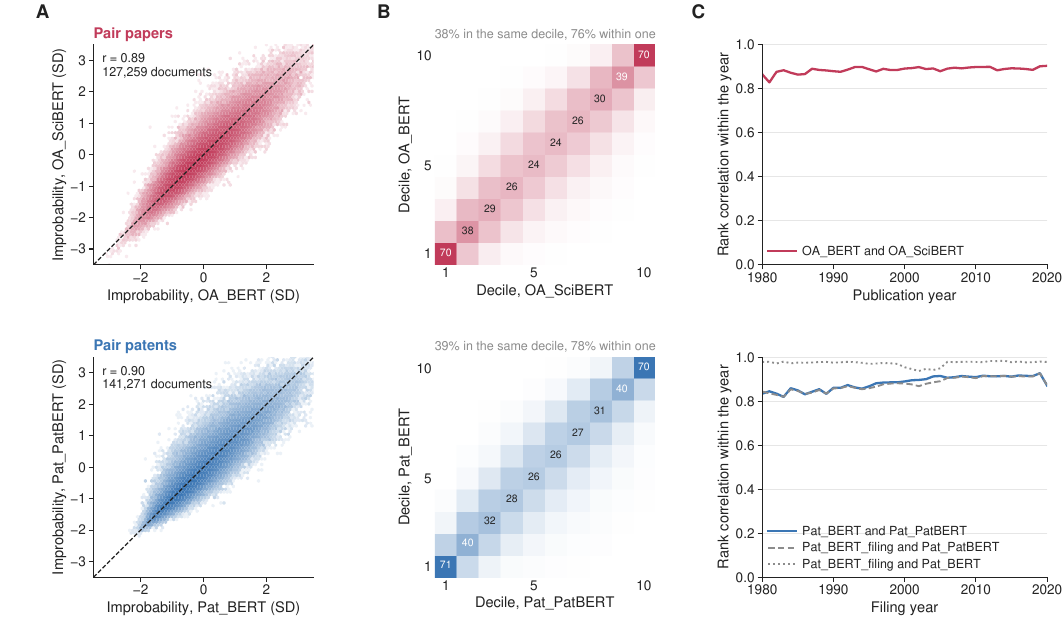}
{\small\caption{\textbf{The same paired documents under two encoders.} improbability from the chain initialized from a domain model
against improbability from the BERT-base chain, for the papers (OA\_SciBERT against OA\_BERT) and the patents (Pat\_PatBERT against
the BERT-base chains) of the scored pairs that every chain scored, with the agreement of deciles and the rank correlation
in each cohort year.}
\label{fig:SI_encoders_scores}}
\end{figure}

The pairs are placed alike under both initializations. With the papers scored by OA\_SciBERT and the patents by the
grant-year chain Pat\_PatBERT, the two improbability scores of the same documents correlate at 0.89 for papers and 0.89 for patents,
and four fifths of the documents in the top three deciles under one chain are there under the other.
Table~\ref{tab:encoder_agreement} gives the agreement for each pair of chains, and Fig.~\ref{fig:SI_encoders_scores} plots one
improbability against the other; the agreement is similar in every cohort year.

\begin{table}[!htbp]
\centering
{\small\caption{\textbf{Improbability of the paired documents under two chains.} The paired documents scored by both
chains (those of the scored pairs, a wider set than the pairs of Figure~3C,D); improbability within publication year $\times$ field or filing year $\times$ CPC section. Same and $\pm1$: share of
documents in the same decile, and within one decile (percent). Top 3: share of the documents in deciles 8--10 under the first
chain that are in deciles 8--10 under the second (percent). Last column: range of Spearman's $\rho$ over cohort years.}
\label{tab:encoder_agreement}}
\footnotesize
\begin{tabular}{@{}lrrrrrrr@{}}\hline
Chains & Documents & $r$ & $\rho$ & Same & $\pm1$ & Top 3 & $\rho$ by year\\
\hline
OA\_BERT and OA\_SciBERT & 127,259 & 0.891 & 0.890 & 38 & 76 & 80 & 0.83--0.90 \\
Pat\_BERT and Pat\_PatBERT & 141,271 & 0.896 & 0.896 & 39 & 78 & 80 & 0.82--0.93 \\
Pat\_BERT\_filing and Pat\_PatBERT & 141,271 & 0.888 & 0.888 & 38 & 77 & 80 & 0.82--0.93 \\
Pat\_BERT\_filing and Pat\_BERT & 141,271 & 0.969 & 0.969 & 61 & 95 & 90 & 0.94--0.98 \\
\hline
\end{tabular}
\end{table}

\subsection{Figure~3 under each initialization}\label{si:encoders_fig3}
\begin{figure}[!htbp]
\centering
\includegraphics[width=0.808\textwidth,height=0.646\textheight,keepaspectratio]{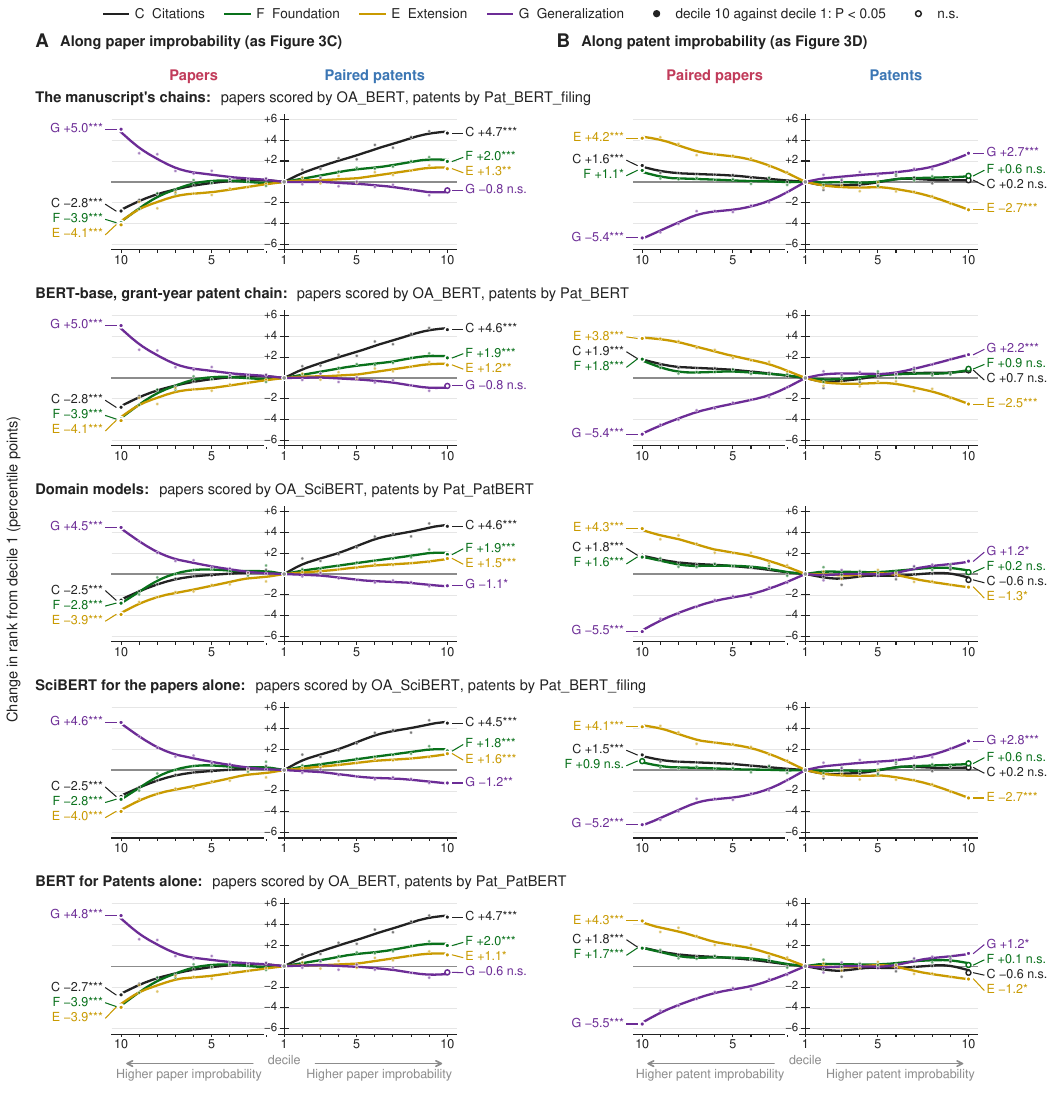}
{\small\caption{\textbf{Figure~3C,D under each encoder.} The mirrored panels of Figure~3C,D re-estimated with improbability from each
combination of chains, on the 155,484 pairs every chain scored (one row per combination; first row, the chains of the
main text). \textbf{(A)} Pairs ordered by paper improbability: the paper's ranks on the left half, the paired patent's on the
right. \textbf{(B)} Pairs ordered by patent improbability: the paired paper's ranks on the left, the patent's on the right.
Improbability increases outward from decile 1 at the centre. Lines: change from decile 1 of the citation (C), Foundation (F),
Extension (E) and Generalization (G) ranks, in percentile points; dots are the estimates of the cell model of Figure~3 and the
curves smoothing splines through them, as in Figure~3. End labels: the change at decile 10 with the test of decile 10 against
decile 1 (filled end marker, $P<0.05$; $^{*}P<0.05$, $^{**}P<0.01$, $^{***}P<0.001$). The ordinate is the same in every
panel. On this subset the first row differs slightly from Figure~3C,D, which uses all 245,874 pairs.}
\label{fig:SI_encoders_fig3}}
\end{figure}

The central result of Figure~3 does not depend on the encoder the chains start from. With the domain-initialized chains in
place of the BERT-base chains, all sixteen contrasts of Figure~3C,D keep their sign on the 155,484 pairs every chain
scored, and the two sets of estimates correlate at 0.99. Table~\ref{tab:encoder_fig3} gives this comparison for each pair of
specifications, and Fig.~\ref{fig:SI_encoders_fig3} shows the Figure~3C,D estimates for each combination of chains: along paper
improbability the paper's citation and Foundation ranks fall and the patent's rise under every combination.

\begin{table}[!htbp]
\centering
{\small\caption{\textbf{The sixteen contrasts of Figure~3C,D under different chains.} Contrasts between deciles 8--10 and 1--3 on the
pairs every chain scored unless the full sample is indicated. ``Primary'': OA\_BERT and Pat\_BERT\_filing; ``domain models'': OA\_SciBERT and Pat\_PatBERT;
``BERT-base, grant-year patent chain'': OA\_BERT and Pat\_BERT. Same sign: of the sixteen contrasts; significant: contrasts
significant with the same sign, of those significant under both; $r$: correlation of the two sets of estimates; last column:
the largest difference between two estimates, in percentile points.}
\label{tab:encoder_fig3}}
\footnotesize
\begin{tabular}{@{}p{0.27\textwidth}p{0.25\textwidth}rrrr@{}}\hline
\raggedright First specification & \raggedright Second specification & Same sign & Significant & $r$ & Largest\tabularnewline
\hline
\raggedright BERT-base, grant-year patent chain & \raggedright domain models & 16 of 16 & 14 of 14 & 0.992 & 0.54 \tabularnewline
\raggedright Primary & \raggedright domain models & 16 of 16 & 13 of 13 & 0.988 & 0.81 \tabularnewline
\raggedright Primary & \raggedright SciBERT for the papers alone & 16 of 16 & 13 of 13 & 0.997 & 0.49 \tabularnewline
\raggedright BERT-base, grant-year patent chain & \raggedright BERT for Patents alone & 16 of 16 & 14 of 14 & 0.994 & 0.52 \tabularnewline
\raggedright Primary & \raggedright BERT-base, grant-year patent chain & 16 of 16 & 13 of 13 & 0.997 & 0.43 \tabularnewline
\raggedright Primary, full sample & \raggedright Primary, common sample & 15 of 16 & 13 of 13 & 0.991 & 0.68 \tabularnewline
\hline
\end{tabular}
\end{table}

\section{Robustness: citation windows, token surprisal, hit probabilities, patent families, granted-patent citations, pair samples, and incomplete filing windows}\label{si:robustness}
The first eight subsections cut across the main figures: the observation window of citations, the statistic that summarizes an abstract's
token-level surprisal, the hit probability in place of the mean rank, the patent-side results with one patent per family and
on citations among granted patents only (complete windows for the patents granted through 2020), Figure~3C,D with each side
of a pair on its largest sample, the share of a citation window that is observed for the recent filing cohorts, and the main
results on the filing cohorts with complete windows. The eight that follow concern the patent--paper pairs and Figure~1, D
to G (sections~\ref{si:pair_checks} to~\ref{si:pair_top5_within}).

\subsection{Citation windows}\label{si:windows}
With one exception, no result that is significant on the main window changes direction on the shorter or the longer windows examined: the citation rank of the patents that cite no paper falls along their own improbability over five years and not over ten (Table~\ref{tab:windows}). The paper citation-rank contrast remains negative over all observed years.
For papers published in 1980--1991, the gap narrowed from 9.6 percentile points at five years to 7.6 after 34--45 years. The advantages
on the technology side grow with the window, the citation contrast of patents being about four times as large over all years
as over five. Table~\ref{tab:windows} lists the results re-estimated on other windows; the full set of outcomes in
Figure~3C,D is shown at five years. Selected outcomes are also estimated at three and ten years (Tables~\ref{tab:pair_windows} and~\ref{tab:pair_windows_patent}).

\begin{table}[!htbp]
\centering
{\small\caption{\textbf{The main results on other citation windows.} Estimates in the units of the main text; papers on the
publication clock and patents on the filing clock, where the windows of recent filings are incompletely observed
(section~\ref{si:filing_windows}). Sources of the rows are the sections named.}
\label{tab:windows}}
\footnotesize
\begin{tabular}{@{}p{0.44\textwidth}p{0.52\textwidth}@{}}\hline
\raggedright Result (main window) & \raggedright Other windows\tabularnewline
\hline
\raggedright Figure~\ref{fig:SI_citation_timing}B: Extension arrives before Foundation (20 years) & \raggedright 10 years: the same order in both domains
(section~\ref{si:timing_checks})\tabularnewline
\raggedright Figure~2C: citation rank of papers, deciles 8--10 minus 1--3 (5 years) & \raggedright over 3, 5 and 10 years and all years, cohorts
2010--2015: $-13.5$, $-14.2$, $-14.5$, $-14.6$; 2001--2009: $-11.3$, $-11.9$, $-12.2$, $-12.1$; 1992--2000: $-9.3$, $-9.9$, $-10.0$, $-9.1$;
1980--1991: $-9.1$, $-9.6$, $-9.5$, $-7.6$ points
(section~\ref{si:hits})\tabularnewline
\raggedright Figure~2G: citation rank of patents (5 years) & \raggedright filings 1980--2015: $+0.6$ (5 years), $+1.6$ (10), $+2.5$
(all years to 2025) points (section~\ref{si:hits})\tabularnewline
\raggedright Figure~2D--F, H--J: citation types (5 years) & \raggedright a document's Foundation, Extension and Generalization ranks on the
three-, five- and ten-year windows correlate at 0.67--0.86 between adjacent windows
(section~\ref{si:feg_windows})\tabularnewline
\raggedright Figure~3: the paired patent's citation rank along its own improbability (5 years) & \raggedright pairs: $-0.21$ (3 years) and $+0.20$ (10 years) points from decile 1 to decile 10, neither significant (section~\ref{si:pair_windows_patent}, Table~\ref{tab:pair_windows_patent}); each patent once, PPP patents: $-0.03$ points per
standard deviation over five years (not significant) and $+0.49$ over ten; patents citing papers: $+0.55$ and $+1.14$; patents citing no paper: $-0.38$ and $+0.11$ (not significant)
(section~\ref{si:mirror})\tabularnewline
\raggedright Figure~4G,H: early-career share of citing teams (5 years) & \raggedright positive on the ten-year window in both domains
(Fig.~\ref{fig:SI_Figure4_career_stage_checks}, section~\ref{si:citing_teams})\tabularnewline
\raggedright Figure~4I: examiner-added citations per standard deviation (5 years) & \raggedright 10 years, filings 2001--2015: $+0.33$ (PPP),
$+0.37$ (patents citing papers), $+0.10$ (other) (Fig.~\ref{fig:SI_Figure4_c_windows},
section~\ref{si:examiners})\tabularnewline
\hline
\end{tabular}
\end{table}

\subsection{Improbability from other summaries of token surprisal}\label{si:token_statistics}
The citation results depend little on the statistic that summarizes an abstract's token-level surprisal: even the patents'
small citation contrast of Figure~2 keeps its sign and significance under all six.
Table~\ref{tab:token_statistics} gives the main estimates with improbability formed from the mean and from five percentiles of
the token-level values: of the 27 estimates significant under the mean, 27 keep their sign and significance under the 90th
percentile, 27 under the 75th, 24 under the median, 23 under the 25th and 21 under the 10th. The estimates whose sign depends
on the statistic are small ones: the patents' Generalization contrast of Figure~2 and the senior-career share of the teams
citing papers.

\begin{table}[!htbp]
\centering
{\small\caption{\textbf{The main estimates with improbability from other summaries of the token-level surprisal.} The mean is the primary measure. Each other column forms improbability from that percentile of an abstract's token-level negative
log-likelihoods, standardized within the same cells. Figures~2 and~3: percentile points; Figure~4G,H: percentage points of
the citing teams per standard deviation. $^{*}P<0.05$, $^{**}P<0.01$, $^{***}P<0.001$.}\label{tab:token_statistics}}
\footnotesize\setlength{\tabcolsep}{4pt}
\begin{tabular}{@{}p{0.30\textwidth}rrrrrr@{}}\hline
 & Mean & 10th & 25th & Median & 75th & 90th\tabularnewline
\hline
\multicolumn{7}{@{}l}{\emph{Figure 2C--J: deciles 8--10 minus 1--3}} \tabularnewline
\raggedright \quad Papers: citations & $-13.4$\ensuremath{^{***}} & $-14.1$\ensuremath{^{***}} & $-14.1$\ensuremath{^{***}} & $-13.1$\ensuremath{^{***}} & $-12.1$\ensuremath{^{***}} & $-12.0$\ensuremath{^{***}} \tabularnewline
\raggedright \quad Papers: Foundation & $-3.1$\ensuremath{^{***}} & $-4.2$\ensuremath{^{***}} & $-4.0$\ensuremath{^{***}} & $-3.3$\ensuremath{^{***}} & $-2.6$\ensuremath{^{***}} & $-2.7$\ensuremath{^{***}} \tabularnewline
\raggedright \quad Papers: Extension & $-1.8$\ensuremath{^{***}} & $-3.8$\ensuremath{^{***}} & $-3.8$\ensuremath{^{***}} & $-3.3$\ensuremath{^{***}} & $-2.3$\ensuremath{^{***}} & $-1.2$\ensuremath{^{***}} \tabularnewline
\raggedright \quad Papers: Generalization & $+1.5$\ensuremath{^{***}} & $+4.0$\ensuremath{^{***}} & $+4.0$\ensuremath{^{***}} & $+3.3$\ensuremath{^{***}} & $+2.0$\ensuremath{^{***}} & $+0.9$\ensuremath{^{***}} \tabularnewline
\raggedright \quad Patents: citations & $+0.3$\ensuremath{^{***}} & $+0.2$\ensuremath{^{***}} & $+0.3$\ensuremath{^{***}} & $+0.5$\ensuremath{^{***}} & $+0.4$\ensuremath{^{***}} & $+0.5$\ensuremath{^{***}} \tabularnewline
\raggedright \quad Patents: Foundation & $+0.9$\ensuremath{^{***}} & $+0.4$\ensuremath{^{***}} & $+0.7$\ensuremath{^{***}} & $+0.9$\ensuremath{^{***}} & $+0.8$\ensuremath{^{***}} & $+0.9$\ensuremath{^{***}} \tabularnewline
\raggedright \quad Patents: Extension & $+0.1$ & $-1.0$\ensuremath{^{***}} & $-0.8$\ensuremath{^{***}} & $-0.3$\ensuremath{^{***}} & $+0.2$\ensuremath{^{***}} & $+0.0$ \tabularnewline
\raggedright \quad Patents: Generalization & $-0.4$\ensuremath{^{***}} & $+0.8$\ensuremath{^{***}} & $+0.5$\ensuremath{^{***}} & $-0.1$\ensuremath{^{**}} & $-0.5$\ensuremath{^{***}} & $-0.4$\ensuremath{^{***}} \tabularnewline
\hline
\end{tabular}
\end{table}

\begin{table}[!htbp]
\centering
\addtocounter{table}{-1}
{\small\caption{continued.}}
\footnotesize\setlength{\tabcolsep}{4pt}
\begin{tabular}{@{}p{0.30\textwidth}rrrrrr@{}}\hline
 & Mean & 10th & 25th & Median & 75th & 90th\tabularnewline
\hline
\multicolumn{7}{@{}l}{\emph{Figure 3C: linear contrast along paper improbability, decile 1 to 10}} \tabularnewline
\raggedright \quad Paper's citations & $-2.6$\ensuremath{^{***}} & $-3.3$\ensuremath{^{***}} & $-3.3$\ensuremath{^{***}} & $-3.1$\ensuremath{^{***}} &  $-2.4$\ensuremath{^{***}} & $-2.2$\ensuremath{^{***}} \tabularnewline
\raggedright \quad Paper's Foundation & $-3.0$\ensuremath{^{***}} & $-4.5$\ensuremath{^{***}} & $-4.5$\ensuremath{^{***}} & $-3.9$\ensuremath{^{***}} & $-2.7$\ensuremath{^{***}} & $-2.7$\ensuremath{^{***}} \tabularnewline
\raggedright \quad Paper's Extension & $-3.5$\ensuremath{^{***}} & $-3.0$\ensuremath{^{***}} & $-3.4$\ensuremath{^{***}} & $-3.9$\ensuremath{^{***}} & $-3.7$\ensuremath{^{***}} & $-2.8$\ensuremath{^{***}} \tabularnewline
\raggedright \quad Paper's Generalization & $+3.9$\ensuremath{^{***}} & $+4.1$\ensuremath{^{***}} & $+4.5$\ensuremath{^{***}} & $+4.9$\ensuremath{^{***}} & $+4.2$\ensuremath{^{***}} & $+3.1$\ensuremath{^{***}} \tabularnewline
\raggedright \quad Patent's citations & $+5.0$\ensuremath{^{***}} & $+2.5$\ensuremath{^{***}} & $+3.4$\ensuremath{^{***}} & $+4.9$\ensuremath{^{***}} & $+5.2$\ensuremath{^{***}} & $+4.6$\ensuremath{^{***}} \tabularnewline
\raggedright \quad Patent's Foundation & $+2.5$\ensuremath{^{***}} & $+1.2$\ensuremath{^{***}} & $+1.6$\ensuremath{^{***}} & $+2.5$\ensuremath{^{***}} & $+2.7$\ensuremath{^{***}} & $+2.3$\ensuremath{^{***}} \tabularnewline
\raggedright \quad Patent's Extension & $+0.9$\ensuremath{^{***}} & $+0.3$ & $+0.0$ & $+0.1$ & $+0.8$\ensuremath{^{**}} & $+1.0$\ensuremath{^{***}} \tabularnewline
\hline
\end{tabular}
\end{table}
\begin{table}[!htbp]
\centering
\addtocounter{table}{-1}
{\small\caption{continued.}}
\footnotesize\setlength{\tabcolsep}{4pt}
\begin{tabular}{@{}p{0.30\textwidth}rrrrrr@{}}\hline
 & Mean & 10th & 25th & Median & 75th & 90th\tabularnewline
\hline
\raggedright \quad Patent's Generalization & $-0.8$\ensuremath{^{**}} & $-0.1$ & $+0.2$ & $+0.0$ & $-0.8$\ensuremath{^{**}} & $-0.8$\ensuremath{^{**}} \tabularnewline
\multicolumn{7}{@{}l}{\emph{Figure 3D: linear contrast along patent improbability, decile 1 to 10}} \tabularnewline
\raggedright \quad Paper's citations & $+0.9$\ensuremath{^{***}} & $+0.6$\ensuremath{^{***}} & $+0.6$\ensuremath{^{***}} & $+0.8$\ensuremath{^{***}} & $+0.8$\ensuremath{^{***}} & $+0.9$\ensuremath{^{***}} \tabularnewline
\raggedright \quad Paper's Foundation & $+0.0$ & $+0.7$\ensuremath{^{**}} & $+0.6$\ensuremath{^{*}} & $+0.6$\ensuremath{^{*}} & $+0.2$ & $-0.1$ \tabularnewline
\raggedright \quad Paper's Extension & $+3.6$\ensuremath{^{***}} & $+0.4$ & $+1.0$\ensuremath{^{***}} & $+1.9$\ensuremath{^{***}} & $+2.8$\ensuremath{^{***}} & $+3.6$\ensuremath{^{***}} \tabularnewline
\raggedright \quad Paper's Generalization & $-3.9$\ensuremath{^{***}} & $-1.0$\ensuremath{^{***}} & $-1.6$\ensuremath{^{***}} & $-2.5$\ensuremath{^{***}} & $-3.1$\ensuremath{^{***}} & $-3.8$\ensuremath{^{***}} \tabularnewline
\raggedright \quad Patent's citations & $+0.2$ & $+0.3$ & $+0.9$\ensuremath{^{**}} & $+1.1$\ensuremath{^{***}} & $+1.0$\ensuremath{^{***}} & $+0.1$ \tabularnewline
\raggedright \quad Patent's Foundation & $+0.6$\ensuremath{^{*}} & $+0.4$ & $+0.8$\ensuremath{^{**}} & $+0.9$\ensuremath{^{**}} & $+0.9$\ensuremath{^{**}} & $+0.6$\ensuremath{^{*}} \tabularnewline
\raggedright \quad Patent's Extension & $-2.6$\ensuremath{^{***}} & $-1.5$\ensuremath{^{***}} & $-1.8$\ensuremath{^{***}} & $-1.7$\ensuremath{^{***}} & $-2.2$\ensuremath{^{***}} & $-2.8$\ensuremath{^{***}} \tabularnewline
\raggedright \quad Patent's Generalization & $+2.7$\ensuremath{^{***}} & $+1.3$\ensuremath{^{***}} & $+1.5$\ensuremath{^{***}} & $+1.5$\ensuremath{^{***}} & $+2.1$\ensuremath{^{***}} & $+2.9$\ensuremath{^{***}} \tabularnewline
\multicolumn{7}{@{}l}{\emph{Figure 4G,H: share of citing teams per SD (points)}} \tabularnewline
\raggedright \quad Papers: early-career teams & $+1.3$\ensuremath{^{***}} & $+0.5$\ensuremath{^{***}} & $+0.8$\ensuremath{^{***}} & $+1.4$\ensuremath{^{***}} & $+1.2$\ensuremath{^{***}} & $+1.0$\ensuremath{^{***}} \tabularnewline
\raggedright \quad Papers: mid-career teams & $-1.6$\ensuremath{^{***}} & $-0.4$\ensuremath{^{***}} & $-0.6$\ensuremath{^{***}} & $-1.4$\ensuremath{^{***}} & $-1.5$\ensuremath{^{***}} & $-1.4$\ensuremath{^{***}} \tabularnewline
\raggedright \quad Papers: senior-career teams & $+0.3$\ensuremath{^{***}} & $-0.1$\ensuremath{^{***}} & $-0.2$\ensuremath{^{***}} & $-0.0$ & $+0.3$\ensuremath{^{***}} & $+0.3$\ensuremath{^{***}} \tabularnewline
\raggedright \quad Patents: early-career teams & $+1.8$\ensuremath{^{***}} & $+0.7$\ensuremath{^{***}} & $+0.7$\ensuremath{^{***}} & $+1.1$\ensuremath{^{***}} & $+1.5$\ensuremath{^{***}} & $+1.7$\ensuremath{^{***}} \tabularnewline
\raggedright \quad Patents: mid-career teams & $-1.5$\ensuremath{^{***}} & $-0.6$\ensuremath{^{***}} & $-0.6$\ensuremath{^{***}} & $-1.0$\ensuremath{^{***}} & $-1.3$\ensuremath{^{***}} & $-1.5$\ensuremath{^{***}} \tabularnewline
\raggedright \quad Patents: senior-career teams & $-0.2$\ensuremath{^{***}} & $-0.1$\ensuremath{^{***}} & $-0.1$\ensuremath{^{**}} & $-0.1$\ensuremath{^{***}} & $-0.2$\ensuremath{^{***}} & $-0.2$\ensuremath{^{***}} \tabularnewline
\hline
\end{tabular}
\end{table}

\subsection{Hit probability in place of the mean rank}\label{si:fig3_hits}
On the hit probability (the top 5\% of the reference group) the citation results of Figure~3C,D carry over and the
citation-type results do not. Along paper improbability the paper's citation hit probability falls by 11.4 percentage points
from 46.0\% in decile 1 and the paired patent's rises by 3.2 points from 7.1\%; along patent improbability the paper's rises
($+5.7$ points) and the patent's does not change significantly. The Foundation lines along paper improbability show no
significant change and the Extension lines change sign, because a share's hit probability also depends on the number of
citers; the mean rank is therefore the summary used for the citation types.

\begin{figure}[!htbp]
\centering
\includegraphics[width=\textwidth]{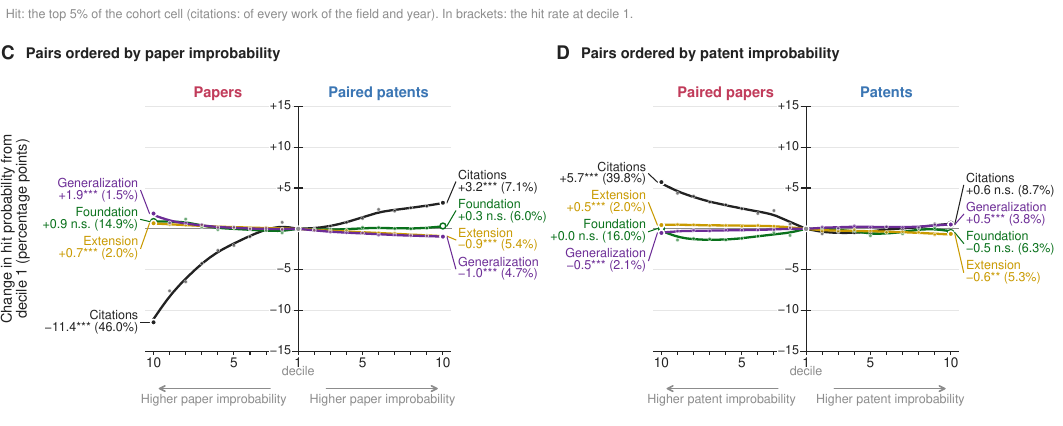}
{\small\caption{\textbf{Figure~3C,D on the hit probability.} As Figure~3C,D, with the probability of lying in the top 5\% of the
reference group in place of the percentile rank: the cell model's estimates by decile (dots), smoothing splines through them
(lines), and at the end of each line the change from decile 1 to decile 10 in percentage points with the stars of its test
and, in brackets, the hit rate at decile 1. $^{*}P<0.05$, $^{**}P<0.01$, $^{***}P<0.001$; n.s.: not significant.}
\label{fig:Figure3_hit_probability_mirror}}
\end{figure}

Fig.~\ref{fig:Figure3_hit_probability_mirror} reports the Figure~3C,D estimates with hit probability as the outcome, and Table~\ref{tab:fig3_hits}
compares the sixteen lines on both outcomes.

\begin{table}[!htbp]
\centering
{\small\caption{\textbf{The sixteen lines on the mean rank and on the hit probability.} Rank: the decile-10 minus decile-1
difference of the percentile rank (Table~\ref{tab:fig3_lines}), in percentile points. Hit rate at decile 1: the share of the
documents of decile 1 in the top 5\% of their reference group as the cell model estimates it (percent). Hit: the difference in that share between deciles 10
and 1, and between deciles 8--10 and 1--3, in percentage points. $^{*}P<0.05$, $^{**}P<0.01$, $^{***}P<0.001$.}
\label{tab:fig3_hits}}
\footnotesize
\begin{tabular}{@{}lrrrr@{}}\hline
 & Rank, & Hit rate at & Hit, & Hit, deciles\\
Line & decile $10-1$ & decile 1 (\%) & decile $10-1$ & 8--10 $-$ 1--3\\
\hline
\multicolumn{5}{@{}l}{\emph{Ordered by paper improbability}} \\
\quad Paper, citations & $-2.7$\ensuremath{^{***}} & 46.0 & $-11.4$\ensuremath{^{***}} & $-8.7$\ensuremath{^{***}} \\
\quad Paper, foundation & $-3.6$\ensuremath{^{***}} & 14.9 & $+0.9$ & $+1.2$\ensuremath{^{**}} \\
\quad Paper, extension & $-4.1$\ensuremath{^{***}} & 2.0 & $+0.7$\ensuremath{^{***}} & $+0.5$\ensuremath{^{***}} \\
\quad Paper, generalization & $+4.6$\ensuremath{^{***}} & 1.5 & $+1.9$\ensuremath{^{***}} & $+1.1$\ensuremath{^{***}} \\
\quad Patent, citations & $+4.9$\ensuremath{^{***}} & 7.1 & $+3.2$\ensuremath{^{***}} & $+2.7$\ensuremath{^{***}} \\
\quad Patent, foundation & $+2.4$\ensuremath{^{***}} & 6.0 & $+0.3$ & $+0.2$ \\
\quad Patent, extension & $+0.9$\ensuremath{^{*}} & 5.4 & $-0.9$\ensuremath{^{***}} & $-0.7$\ensuremath{^{***}} \\
\quad Patent, generalization & $-0.9$\ensuremath{^{*}} & 4.7 & $-1.0$\ensuremath{^{***}} & $-0.7$\ensuremath{^{***}} \\
\multicolumn{5}{@{}l}{\emph{Ordered by patent improbability}} \\
\quad Paper, citations & $+1.1$\ensuremath{^{***}} & 39.8 & $+5.7$\ensuremath{^{***}} & $+3.8$\ensuremath{^{***}} \\
\quad Paper, foundation & $-0.0$ & 16.0 & $-0.0$ & $-0.4$ \\
\quad Paper, extension & $+3.9$\ensuremath{^{***}} & 2.0 & $+0.5$\ensuremath{^{***}} & $+0.3$\ensuremath{^{***}} \\
\quad Paper, generalization & $-4.4$\ensuremath{^{***}} & 2.1 & $-0.5$\ensuremath{^{***}} & $-0.3$\ensuremath{^{***}} \\
\quad Patent, citations & $-0.1$ & 8.7 & $+0.6$ & $+0.7$\ensuremath{^{*}} \\
\quad Patent, foundation & $+0.6$ & 6.3 & $-0.5$ & $-0.1$ \\
\quad Patent, extension & $-3.4$\ensuremath{^{***}} & 5.3 & $-0.6$\ensuremath{^{**}} & $-0.4$\ensuremath{^{***}} \\
\quad Patent, generalization & $+3.4$\ensuremath{^{***}} & 3.8 & $+0.5$\ensuremath{^{***}} & $+0.3$\ensuremath{^{***}} \\
\hline
\end{tabular}
\end{table}

\subsection{One patent per family}\label{si:families}
Later members of a patent family are not scored as more familiar than first members, and the patent-side results hold on one
patent per family with two exceptions. Table~\ref{tab:families} gives the shares of patents that share a family with another patent (29.6\%) and
that are not its first-filed member (18.9\%). Table~\ref{tab:family_results} repeats every patent-side estimate of the main
figures on the first-filed members: 17 of the 19 estimates significant on all patents or pairs keep their sign and significance.
The citation contrast of Figure~2G ($+0.34$ percentile points on all patents) is $-0.13$ on the first members, and the
examiner-added citations of the patents that cite no paper are no longer significant.

\begin{table}[!htbp]
\centering
{\small\caption{\textbf{Patent families among the analysed patents.} The scored patents filed in 1980--2020 with at least one
reference; the last two rows divide all of them by filing year. In a family: the share of patents whose family has two or
more utility patents. Not first: the share that are not the first-filed member. Earlier year: the share whose family's first
member was filed in an earlier year, so that the checkpoint that scores the patent has been trained on the first member's
cohort (percent).}
\label{tab:families}}
\footnotesize
\begin{tabular}{@{}lrrrrr@{}}\hline
 & Patents & Families & In a family & Not first & Earlier year\\
\hline
All patents & 6,803,225 & 5,565,424 & 29.6 & 18.9 & 16.8 \\
PPP patents & 253,051 & 198,300 & 39.5 & 25.7 & 23.5 \\
Patents citing papers, not PPP & 1,699,518 & 1,253,430 & 43.2 & 29.4 & 26.1 \\
Other patents & 4,850,656 & 4,186,819 & 24.4 & 14.8 & 13.3 \\
\quad filed in 1980--2000 & 2,224,946 & 2,107,641 & 10.9 & 5.5 & 4.8 \\
\quad filed in 2001--2020 & 4,578,279 & 3,516,749 & 38.8 & 25.3 & 22.7 \\
\hline
\end{tabular}
\end{table}

\begin{table}[!htbp]
\centering
{\small\caption{\textbf{The patent-side results with one patent per family.} All: the estimates of the main figures. First
members: the same estimates on the first-filed member of each family (for Figure~3, on the pairs whose patent is the first
member). Clustered by family: all pairs, standard errors clustered by paper and by the patent's family. $^{*}P<0.05$,
$^{**}P<0.01$, $^{***}P<0.001$.}
\label{tab:family_results}}
\footnotesize
\begin{tabular}{@{}lrrr@{}}\hline
 & All & First members & Clustered by family\\
\hline
\multicolumn{4}{@{}l}{\emph{Figure 2G--J: patents, deciles 8--10 minus 1--3 (percentile points)}} \\
\quad Citations & $+0.34$\ensuremath{^{***}} & $-0.13$\ensuremath{^{***}} &  \\
\quad Foundation & $+0.91$\ensuremath{^{***}} & $+0.78$\ensuremath{^{***}} &  \\
\quad Extension & $+0.05$ & $-0.11$\ensuremath{^{*}} &  \\
\quad Generalization & $-0.41$\ensuremath{^{***}} & $-0.24$\ensuremath{^{***}} &  \\
\multicolumn{4}{@{}l}{\emph{Figure 3C: along paper improbability, decile 10 minus 1 (percentile points)}} \\
\quad Paper, citations & $-2.7$\ensuremath{^{***}} & $-2.8$\ensuremath{^{***}} & $-2.7$\ensuremath{^{***}} \\
\quad Paper, Foundation & $-3.6$\ensuremath{^{***}} & $-3.7$\ensuremath{^{***}} & $-3.6$\ensuremath{^{***}} \\
\quad Paper, Extension & $-4.1$\ensuremath{^{***}} & $-4.0$\ensuremath{^{***}} & $-4.1$\ensuremath{^{***}} \\
\quad Paper, Generalization & $+4.6$\ensuremath{^{***}} & $+4.4$\ensuremath{^{***}} & $+4.6$\ensuremath{^{***}} \\
\quad Patent, citations & $+4.9$\ensuremath{^{***}} & $+5.0$\ensuremath{^{***}} & $+4.9$\ensuremath{^{***}} \\
\quad Patent, Foundation & $+2.4$\ensuremath{^{***}} & $+2.4$\ensuremath{^{***}} & $+2.4$\ensuremath{^{***}} \\
\quad Patent, Extension & $+0.9$\ensuremath{^{*}} & $+1.4$\ensuremath{^{***}} & $+0.9$\ensuremath{^{*}} \\
\quad Patent, Generalization & $-0.9$\ensuremath{^{*}} & $-1.3$\ensuremath{^{***}} & $-0.9$\ensuremath{^{*}} \\
\multicolumn{4}{@{}l}{\emph{Figure 3D: along patent improbability, decile 10 minus 1 (percentile points)}} \\
\quad Paper, citations & $+1.1$\ensuremath{^{***}} & $+1.0$\ensuremath{^{***}} & $+1.1$\ensuremath{^{***}} \\
\quad Paper, Foundation & $+0.0$ & $-0.0$ & $+0.0$ \\
\quad Paper, Extension & $+3.9$\ensuremath{^{***}} & $+4.3$\ensuremath{^{***}} & $+3.9$\ensuremath{^{***}} \\
\quad Paper, Generalization & $-4.4$\ensuremath{^{***}} & $-4.5$\ensuremath{^{***}} & $-4.4$\ensuremath{^{***}} \\
\quad Patent, citations & $-0.1$ & $-0.5$ & $-0.1$ \\
\quad Patent, Foundation & $+0.6$ & $-0.1$ & $+0.6$ \\
\quad Patent, Extension & $-3.4$\ensuremath{^{***}} & $-2.5$\ensuremath{^{***}} & $-3.4$\ensuremath{^{***}} \\
\quad Patent, Generalization & $+3.4$\ensuremath{^{***}} & $+2.6$\ensuremath{^{***}} & $+3.4$\ensuremath{^{***}} \\
\multicolumn{4}{@{}l}{\emph{Figure 4I: examiner-added citations per standard deviation}} \\
\quad PPP patents & $+0.144$\ensuremath{^{***}} & $+0.129$\ensuremath{^{***}} &  \\
\quad Non-PPP patents citing papers & $+0.174$\ensuremath{^{***}} & $+0.173$\ensuremath{^{***}} &  \\
\quad Other patents & $+0.027$\ensuremath{^{*}} & $+0.017$ &  \\
\hline
\end{tabular}
\end{table}

\subsection{Citations among granted patents only}\label{si:grant_citations}
The main record observes the five-year windows of the patents filed after 2013 only in part
(section~\ref{si:filing_windows}); citations among granted patents only, dated by grant, are complete for the patents granted
through 2020 (the long range). On this record 18 of the 22 estimates in Table~\ref{tab:grant_citations} that are significant in the main analysis keep their
sign and significance and none changes sign with significance. The 4 that lose significance are the Generalization contrast
of Figure~2J, the paired patent's Extension and Generalization lines along paper improbability, and the five-year slope of the
examiner-added share for patents that cite no paper.

\begin{figure}[!htbp]
\centering
\includegraphics[width=\textwidth,height=0.78\textheight,keepaspectratio]{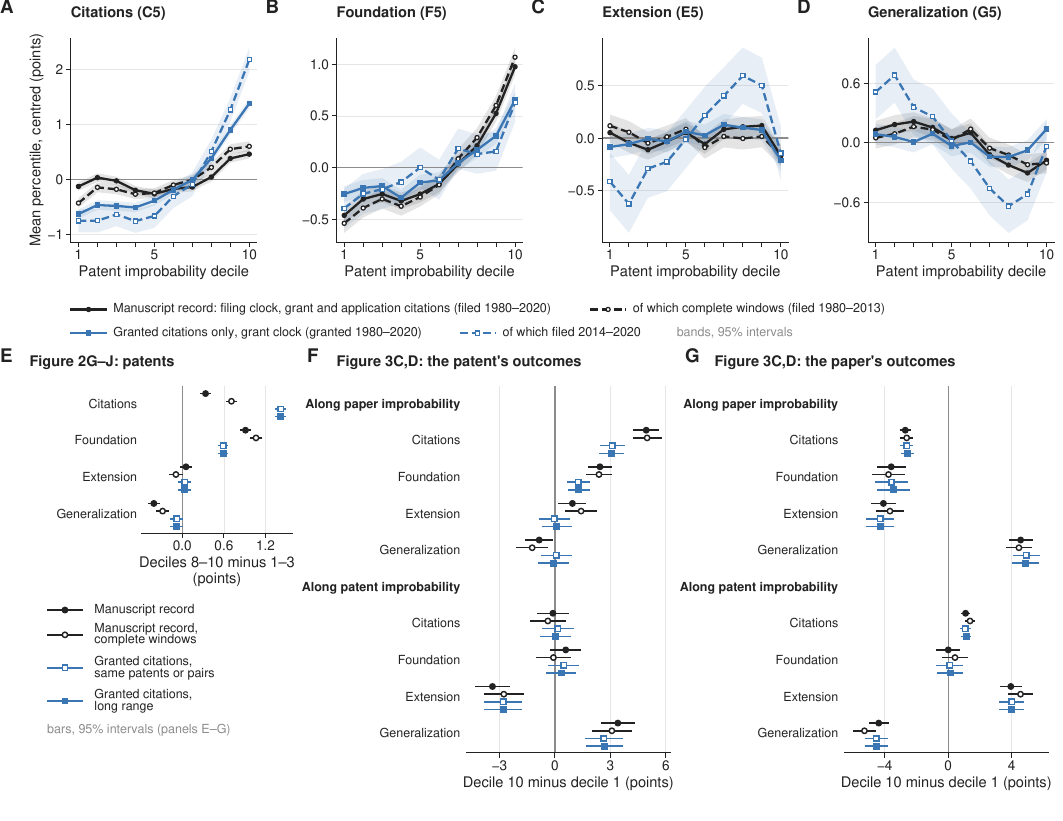}
{\small\caption{\textbf{The patent-side results on citations among granted patents only.} \textbf{A--D,} Figure~2G--J's profiles: the
mean percentile of the patents' five-year citations and of their Foundation, Extension and Generalization shares by patent
improbability decile, centred on the mean of the ten deciles, in the main analysis (black; filing clock, citations of granted
patents and pre-grant publications, patents filed in 1980--2020; dashed, those filed through 2013, whose windows are complete)
and on the granted-citation record on the grant clock (blue; patents granted in 1980--2020; dashed, those filed in
2014--2020, whose windows the filing clock observes in part); bands, 95\% intervals.
\textbf{E,} The contrasts of Figure~2G--J (deciles 8--10 minus 1--3). \textbf{F, G,} The sixteen lines of Figure~3C,D (decile 10
minus decile 1): the paired patent's outcomes (F) and the paper's (G) along paper and patent improbability. In E--G: the main
analysis (black circles; open, its patents or pairs with complete windows), the granted-citation record on the same patents or
pairs (open squares) and on the long range (filled squares); bars, 95\% intervals.}
\label{fig:SI_Robustness_grant_citations}}
\end{figure}

Table~\ref{tab:grant_citations} lists and Fig.~\ref{fig:SI_Robustness_grant_citations} draws the estimates on both records:
the patents' citation and Foundation contrasts stay positive and significant ($+1.42^{***}$ and $+0.59^{***}$ on the long
range), and for the cohorts filed in 2014--2020 the citation contrast, negative on the main record ($-0.65^{***}$), is
positive on the granted record ($+2.04^{***}$). The paired patent's citation and Foundation ranks still rise along paper
improbability, at about half of the main estimates ($+3.1^{***}$ and $+1.3^{***}$ points on the long range).
On the grant-only record, examiner-added citations
still rise with improbability, with the same order of the three groups.

\begin{table}[!htbp]
\centering
{\small\caption{\textbf{The patent-side results on citations among granted patents only.} Main analysis: filing clock, citations of
granted patents and of pre-grant publications, patents filed in 1980--2020 (Figure~4I: 2001--2020). Complete windows: the
same record for the patents filed through 2013. Granted, same: the granted-citation record on the grant clock for the patents
or pairs of the main analysis. Granted, long range: every patent granted through 2020. Figure~2: deciles 8--10 minus 1--3;
Figure~3: decile 10 minus decile 1 (percentile points). Figure~4I: examiner-added citations per patent and their share of the
citations (points), per standard deviation of improbability, five-year window. $^{*}P<0.05$, $^{**}P<0.01$, $^{***}P<0.001$.}
\label{tab:grant_citations}}
\footnotesize
\begin{tabular}{@{}lrrrr@{}}\hline
 & Main & Main, complete & Granted, & Granted,\\
& analysis & windows & same & long range\\
\hline
\multicolumn{5}{@{}l}{\emph{Figure 2G--J: patents}}\\
\quad Citations & $+0.34^{***}$ & $+0.71^{***}$ & $+1.42^{***}$ & $+1.42^{***}$ \\
\quad Foundation & $+0.91^{***}$ & $+1.06^{***}$ & $+0.59^{***}$ & $+0.59^{***}$ \\
\quad Extension & $+0.05$ & $-0.09^{*}$ & $+0.04$ & $+0.04$ \\
\quad Generalization & $-0.41^{***}$ & $-0.28^{***}$ & $-0.08$ & $-0.08$ \\
\quad Patents (citations) & 6{,}803{,}225 & 4{,}931{,}208 & 6{,}083{,}531 & 6{,}083{,}531 \\
\multicolumn{5}{@{}l}{\emph{Figure 3: along paper improbability, the patent}}\\
\quad Citations & $+4.9^{***}$ & $+5.0^{***}$ & $+3.1^{***}$ & $+3.1^{***}$ \\
\quad Foundation & $+2.4^{***}$ & $+2.4^{***}$ & $+1.3^{***}$ & $+1.3^{***}$ \\
\quad Extension & $+0.9^{*}$ & $+1.4^{***}$ & $-0.0$ & $+0.1$ \\
\quad Generalization & $-0.9^{*}$ & $-1.2^{**}$ & $+0.1$ & $-0.1$ \\
\multicolumn{5}{@{}l}{\emph{Figure 3: along paper improbability, the paper}}\\
\quad Citations & $-2.7^{***}$ & $-2.6^{***}$ & $-2.6^{***}$ & $-2.6^{***}$ \\
\quad Foundation & $-3.6^{***}$ & $-3.8^{***}$ & $-3.6^{***}$ & $-3.5^{***}$ \\
\quad Extension & $-4.1^{***}$ & $-3.7^{***}$ & $-4.3^{***}$ & $-4.3^{***}$ \\
\quad Generalization & $+4.6^{***}$ & $+4.5^{***}$ & $+4.9^{***}$ & $+4.9^{***}$ \\
\multicolumn{5}{@{}l}{\emph{Figure 3: along patent improbability, the patent}}\\
\quad Citations & $-0.1$ & $-0.4$ & $+0.2$ & $+0.0$ \\
\hline
\end{tabular}
\end{table}

\begin{table}[!htbp]
\centering
\addtocounter{table}{-1}
{\small\caption{continued.}}
\footnotesize
\begin{tabular}{@{}lrrrr@{}}\hline
 & Main & Main, complete & Granted, & Granted,\\
& analysis & windows & same & long range\\
\hline
\quad Foundation & $+0.6$ & $-0.1$ & $+0.5$ & $+0.3$ \\
\quad Extension & $-3.4^{***}$ & $-2.8^{***}$ & $-2.8^{***}$ & $-2.8^{***}$ \\
\quad Generalization & $+3.4^{***}$ & $+3.1^{***}$ & $+2.6^{***}$ & $+2.7^{***}$ \\
\multicolumn{5}{@{}l}{\emph{Figure 3: along patent improbability, the paper}}\\
\quad Citations & $+1.1^{***}$ & $+1.4^{***}$ & $+1.1^{***}$ & $+1.1^{***}$ \\
\quad Foundation & $+0.0$ & $+0.4$ & $+0.1$ & $+0.1$ \\
\quad Extension & $+3.9^{***}$ & $+4.6^{***}$ & $+4.0^{***}$ & $+4.0^{***}$ \\
\quad Generalization & $-4.4^{***}$ & $-5.3^{***}$ & $-4.5^{***}$ & $-4.5^{***}$ \\
\quad Pairs & 245{,}874 & 185{,}493 & 182{,}608 & 189{,}280 \\
\multicolumn{5}{@{}l}{\emph{Figure 4I: examiner-added citations per SD}}\\
\quad PPP patents & $+0.144^{***}$ & $+0.185^{***}$ & $+0.058^{***}$ & $+0.078^{***}$ \\
\quad Patents citing papers, not PPP & $+0.174^{***}$ & $+0.218^{***}$ & $+0.076^{***}$ & $+0.104^{***}$ \\
\quad Other patents & $+0.027^{*}$ & $+0.044^{**}$ & $+0.031^{***}$ & $+0.044^{***}$ \\
\multicolumn{5}{@{}l}{\emph{Figure 4I: examiner-added share per SD (points)}}\\
\quad PPP patents & $+1.23^{***}$ & $+1.52^{***}$ & $+1.37^{***}$ & $+1.44^{***}$ \\
\quad Patents citing papers, not PPP & $+0.82^{***}$ & $+0.84^{***}$ & $+0.74^{***}$ & $+0.86^{***}$ \\
\quad Other patents & $-0.51^{*}$ & $-0.47$ & $+0.09$ & $+0.11$ \\
\quad Patents & 4{,}578{,}279 & 2{,}706{,}262 & 3{,}857{,}111 & 4{,}121{,}306 \\
\hline
\end{tabular}
\end{table}

\subsection{Figure~3 on the largest paper-side and patent-side samples}\label{si:fig3_side_samples}
\begin{figure}[!htbp]
\centering
\includegraphics[width=\textwidth,height=0.80\textheight,keepaspectratio]{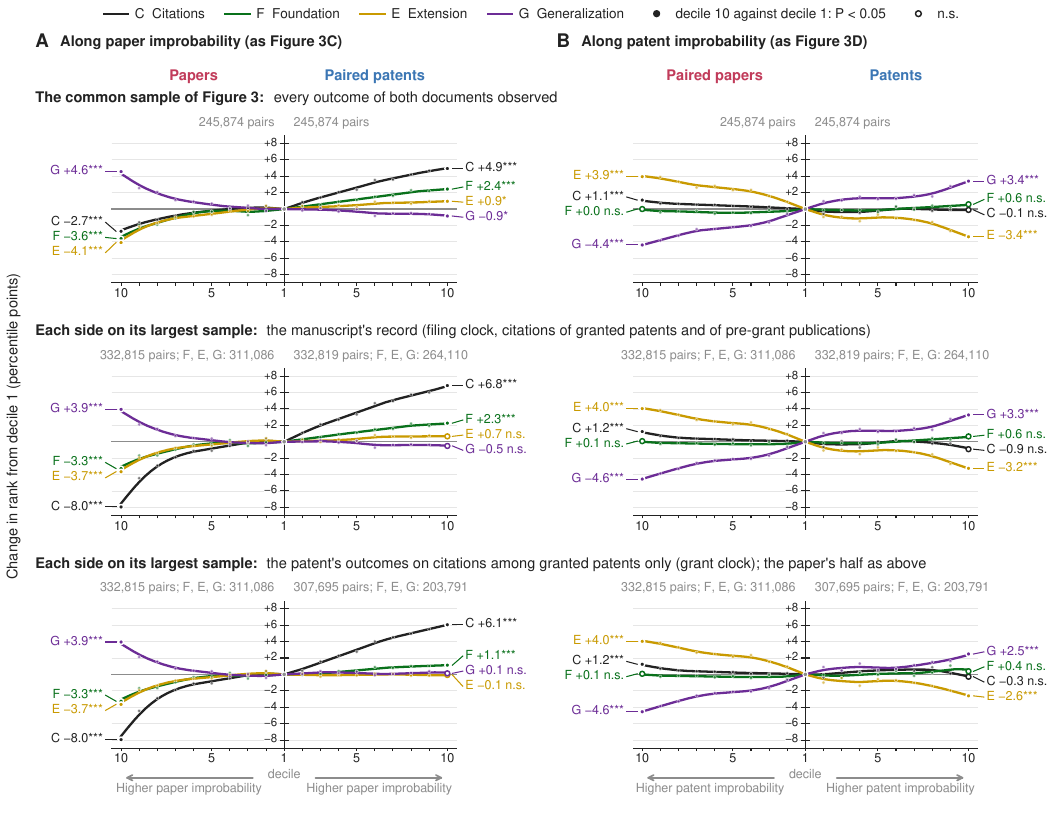}
{\small\caption{\textbf{Figure~3C,D with each half on the largest sample of its side.} The mirrored panels of Figure~3C,D:
\textbf{(A)} pairs ordered by paper improbability, the paper's ranks on the left half and the paired patent's on the right;
\textbf{(B)} pairs ordered by patent improbability, the paired paper's ranks on the left and the patent's on the right.
Improbability increases outward from decile 1 at the centre. Top row: the common sample of Figure~3. Middle row: each half on
the largest sample of its own side, on the record of the main analysis. Bottom row: the same with the patent's outcomes
on citations among granted patents only; its paper half repeats the middle row. Above each half, the number of pairs behind
the citation line and behind the Foundation, Extension and Generalization lines. Lines: change from decile 1 of the citation
(C), Foundation (F), Extension (E) and Generalization (G) ranks in percentile points; dots, the estimates of the cell model;
curves, smoothing splines through them. End labels: the change at decile 10 with the test against decile 1 (filled end marker,
$P<0.05$; $^{*}P<0.05$, $^{**}P<0.01$, $^{***}P<0.001$).}
\label{fig:SI_Robustness_figure3_side_samples}}
\end{figure}

Using each outcome's largest sample increases the decile 10 minus decile 1 contrast in five-year citation rank from $-2.7$ to $-8.0$ points for papers and from $+4.9$ to $+6.8$ for paired patents (Table~\ref{tab:fig3_side_samples}, Fig.~\ref{fig:SI_Robustness_figure3_side_samples}). All thirteen endpoint contrasts significant on the common sample keep their sign in the main citation record. The paired patent's Extension and Generalization contrasts lose significance on its largest sample and with grant-only citations (section~\ref{si:grant_citations}). The citation and Foundation contrasts along paper improbability persist across records and samples.

\begin{table}[!htbp]
\centering
{\small\caption{\textbf{The sixteen lines of Figure~3C,D on each side's largest sample.} The change from decile 1 to decile 10 of the
percentile rank, in percentile points. Common sample: the pairs of Figure~3C,D. Largest sample: every pair on which the line's
outcome is observed, on the record of the main analysis and, for the patent's outcomes, on citations among granted patents
only (the paper's outcomes do not depend on the patent record). $^{*}P<0.05$, $^{**}P<0.01$, $^{***}P<0.001$.}
\label{tab:fig3_side_samples}}
\footnotesize
\begin{tabular}{@{}lrrr@{}}\hline
 & Common & Largest sample, & Largest sample,\\
& sample & main record & granted citations\\
\hline
\multicolumn{4}{@{}l}{\emph{Along paper improbability: the paper}} \\
\quad Citations & $-2.7$\ensuremath{^{***}} & $-8.0$\ensuremath{^{***}} & --- \\
\quad Foundation & $-3.6$\ensuremath{^{***}} & $-3.3$\ensuremath{^{***}} & --- \\
\quad Extension & $-4.1$\ensuremath{^{***}} & $-3.7$\ensuremath{^{***}} & --- \\
\quad Generalization & $+4.6$\ensuremath{^{***}} & $+3.9$\ensuremath{^{***}} & --- \\
\quad Pairs (citations; citation types) & 245,874 & 332,815; 311,086 & --- \\
\multicolumn{4}{@{}l}{\emph{Along paper improbability: the paired patent}} \\
\quad Citations & $+4.9$\ensuremath{^{***}} & $+6.8$\ensuremath{^{***}} & $+6.1$\ensuremath{^{***}} \\
\quad Foundation & $+2.4$\ensuremath{^{***}} & $+2.3$\ensuremath{^{***}} & $+1.1$\ensuremath{^{***}} \\
\quad Extension & $+0.9$\ensuremath{^{*}} & $+0.7$ & $-0.1$ \\
\quad Generalization & $-0.9$\ensuremath{^{*}} & $-0.5$ & $+0.1$ \\
\quad Pairs (citations; citation types) & 245,874 & 332,819; 264,110 & 307,695; 203,791 \\
\multicolumn{4}{@{}l}{\emph{Along patent improbability: the paired paper}} \\
\quad Citations & $+1.1$\ensuremath{^{***}} & $+1.2$\ensuremath{^{***}} & --- \\
\quad Foundation & $+0.0$ & $+0.1$ & --- \\
\quad Extension & $+3.9$\ensuremath{^{***}} & $+4.0$\ensuremath{^{***}} & --- \\
\quad Generalization & $-4.4$\ensuremath{^{***}} & $-4.6$\ensuremath{^{***}} & --- \\
\quad Pairs (citations; citation types) & 245,874 & 332,815; 311,086 & --- \\
\multicolumn{4}{@{}l}{\emph{Along patent improbability: the patent}} \\
\quad Citations & $-0.1$ & $-0.9$ & $-0.3$ \\
\quad Foundation & $+0.6$ & $+0.6$ & $+0.4$ \\
\quad Extension & $-3.4$\ensuremath{^{***}} & $-3.2$\ensuremath{^{***}} & $-2.6$\ensuremath{^{***}} \\
\quad Generalization & $+3.4$\ensuremath{^{***}} & $+3.3$\ensuremath{^{***}} & $+2.5$\ensuremath{^{***}} \\
\quad Pairs (citations; citation types) & 245,874 & 332,819; 264,110 & 307,695; 203,791 \\
\hline
\end{tabular}
\end{table}

\subsection{Citation windows of the recent filing cohorts}\label{si:filing_windows}
\begin{figure}[!htbp]
\centering
\includegraphics[width=\textwidth]{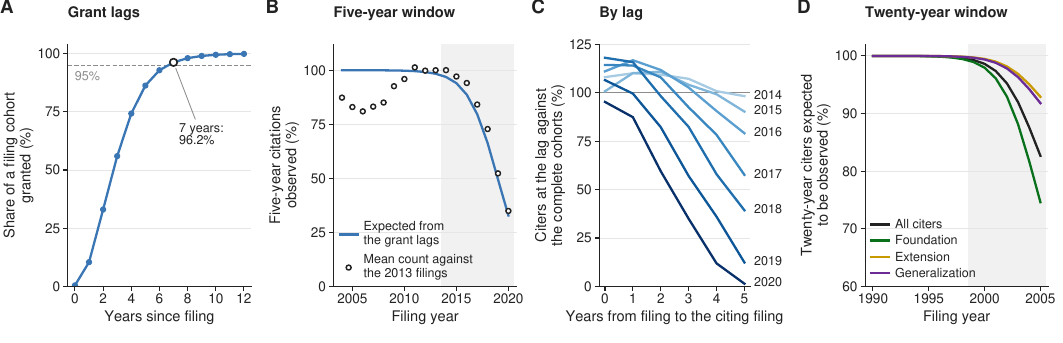}
{\small\caption{\textbf{How much of a citation window is observed.} \textbf{A}, Cumulative grant share by years since filing, 2000--2010 cohorts (dashed, 95\%). \textbf{B}, Five-year citation coverage predicted from grant lags (line) and mean counts relative to 2013 filings (markers). Pre-2010 cohorts differ in level despite complete windows. \textbf{C}, Citers per patent at each lag for 2014--2020 filings relative to 2008--2013. \textbf{D}, Expected twenty-year coverage, overall and by citation type. Grey bands indicate incomplete windows.}
\label{fig:SI_Robustness_filing_windows_observed}}
\end{figure}

Of the patents in a filing cohort, 96.2\% are granted within seven years, the first lag to exceed 95\%. With grants observed through 2025, we treat citing cohorts through 2018 as complete. Five-year windows are therefore complete for focal filings through 2013 and twenty-year windows through 1998 (Fig.~\ref{fig:SI_Robustness_filing_windows_observed}). Expected five-year citation coverage falls from 97\% for 2014 filings to 33\% for 2020 filings. For 2005 filings, estimated twenty-year coverage is 83\% overall and 75\% for the later-arriving Foundation citations (Table~\ref{tab:filing_windows_observed}, Fig.~\ref{fig:SI_Robustness_filing_windows_observed}D).

\begin{figure}[!htbp]
\centering
\includegraphics[width=\textwidth]{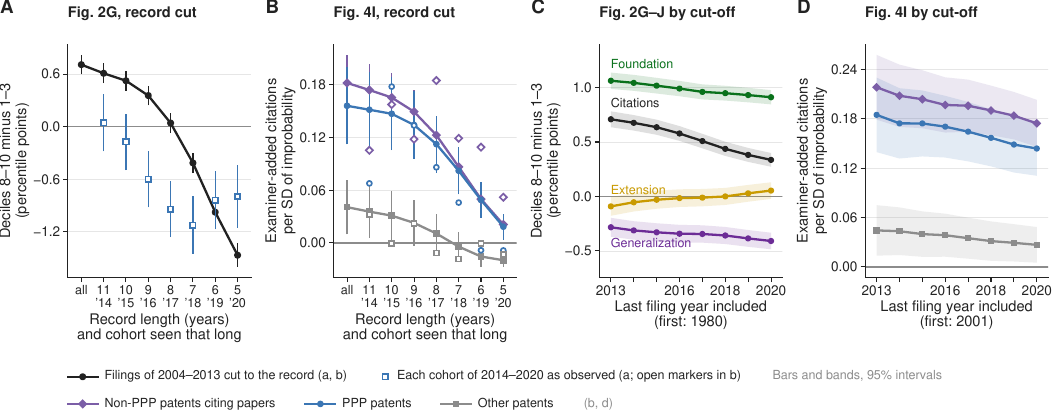}
{\small\caption{\textbf{What the incomplete record does to the estimates.} \textbf{A}, Figure~2G's citation-rank contrast (deciles 8--10 minus 1--3) for 2004--2013 filings after restricting focal and citing patents to grants within $T$ years of filing (filled), and for 2014--2020 filings at their observed record lengths (open). \textbf{B}, Corresponding examiner-added citations per SD of improbability by group (Figure~4I). \textbf{C,D}, Contrasts from Figure~2G--J and slopes from Figure~4I as the final filing cohort advances from 2013 to 2020. Bars and bands show 95\% intervals.}
\label{fig:SI_Robustness_filing_windows_truncation}}
\end{figure}

Artificially truncating complete 2004--2013 cohorts reduces the citation-rank contrast between deciles 8--10 and 1--3 from $+0.80$ points to $-0.36$ with seven years of records and $-1.44$ with five. Examiner-added citation estimates also shrink (Fig.~\ref{fig:SI_Robustness_filing_windows_truncation}). Some decline across cohorts may be genuine: even with complete records, the citation contrast fell from $+1.2$ points for 2006--2008 filings to $+0.3$ for 2013.

\begin{table}[!htbp]
\centering
{\small\caption{\textbf{How much of a citation window is observed, by filing year.} \emph{Top}: five-year windows. Record, the years
from filing to the end of the data; granted, the share of the cohort itself expected to be granted by then; expected, the
share of the five-year citations expected to be observed, from the grant lags; count, the mean five-year count against that
of the 2013 filings; lags 3--5, the citers at that lag against the complete cohorts (2008--2013); contrast, Figure~2G's
citation contrast of the cohort as observed (deciles 8--10 minus 1--3, percentile points); cut, the same contrast of the
complete cohorts (2004--2013) cut to a record of that length. \emph{Bottom}: twenty-year windows (Figure~\ref{fig:SI_citation_timing}), the share
of the twenty-year citers expected to be observed, by citation type. All utility patents on the filing clock; the contrasts,
the analysis population. $^{*}P<0.05$, $^{**}P<0.01$, $^{***}P<0.001$.}
\label{tab:filing_windows_observed}}
\footnotesize
\begin{tabular}{@{}lrrrrrrrrrr@{}}\hline
Filed & Record & Patents & Granted & Expected & Count & Lag 3 & Lag 4 & Lag 5 & Contrast & Cut\\
\hline
2012 & 13 & 266{,}172 & 99.9\% & 99\% & 100\% & 104\% & 103\% & 102\% & $+0.35^{*}$ &  \\
2013 & 12 & 282{,}300 & 99.9\% & 98\% & 100\% & 107\% & 104\% & 98\% & $+0.14$ &  \\
2014 & 11 & 292{,}710 & 99.8\% & 97\% & 100\% & 107\% & 101\% & 98\% & $+0.04$ & $+0.61^{***}$ \\
2015 & 10 & 303{,}404 & 99.5\% & 94\% & 97\% & 104\% & 99\% & 90\% & $-0.18$ & $+0.52^{***}$ \\
2016 & 9 & 313{,}172 & 99.0\% & 89\% & 94\% & 103\% & 91\% & 79\% & $-0.60^{***}$ & $+0.35^{***}$ \\
2017 & 8 & 326{,}925 & 98.0\% & 80\% & 84\% & 92\% & 78\% & 58\% & $-0.94^{***}$ & $+0.04$ \\
2018 & 7 & 331{,}518 & 96.2\% & 66\% & 73\% & 82\% & 58\% & 39\% & $-1.13^{***}$ & $-0.42^{***}$ \\
2019 & 6 & 351{,}015 & 92.9\% & 49\% & 52\% & 57\% & 36\% & 12\% & $-0.84^{***}$ & $-0.98^{***}$ \\
2020 & 5 & 329{,}036 & 86.3\% & 33\% & 35\% & 35\% & 12\% & 1\% & $-0.80^{***}$ & $-1.47^{***}$ \\
\hline
\end{tabular}

\vspace{6pt}
\begin{tabular}{@{}lrrrrrrrrr@{}}\hline
Filed & 1997 & 1998 & 1999 & 2000 & 2001 & 2002 & 2003 & 2004 & 2005\\
\hline
Record (years) & 28 & 27 & 26 & 25 & 24 & 23 & 22 & 21 & 20\\
All citers & 100\% & 100\% & 99\% & 99\% & 97\% & 95\% & 92\% & 88\% & 83\% \\
Foundation & 100\% & 99\% & 99\% & 98\% & 96\% & 93\% & 88\% & 82\% & 75\% \\
Extension & 100\% & 100\% & 100\% & 99\% & 99\% & 98\% & 97\% & 95\% & 93\% \\
Generalization & 100\% & 100\% & 100\% & 99\% & 99\% & 98\% & 96\% & 94\% & 92\% \\
\hline
\end{tabular}
\end{table}

\subsection{The main results on the filing cohorts with complete windows}\label{si:complete_windows}
We repeated the patent-side analyses on filing cohorts with complete windows, retaining the original deciles and ranks (Table~\ref{tab:complete_windows}). All 24 individual estimates significant in the full sample retained their direction and significance. The separate between-group contrast for Figure~4I was similar in size but less precise ($-0.031$, $P=0.045$, versus $-0.033$, $P=0.089$). With complete windows, the citation contrast in Figure~2G rose from $+0.34$ to $+0.71$ percentile points. One small estimate reached significance only in the complete cohorts, for patent Extension in Figure~2I.

\begin{table}[!htbp]
\centering
{\small\caption{\textbf{The patent-side estimates of the main figures on all filing cohorts and on those with complete windows.}
All cohorts: filed 1980--2020 (Table~\ref{tab:gamma_rho}: 1980--2005; Figure~4I: 2001--2020). Complete windows: filed through 2013
(Table~\ref{tab:gamma_rho}: through 1998). The correlations pool ten paper fields and eight patent sections. The Figure~3 paper and patent outcomes use the same
pairs. Last rows of Figure~4I: the examiner-added share of the citations at deciles 1 and 10 (levels, \%).
$n$: patents (Table~\ref{tab:gamma_rho}: the patents followed over twenty years) or pairs (Figure~3). $^{*}P<0.05$, $^{**}P<0.01$, $^{***}P<0.001$.}
\label{tab:complete_windows}}
\footnotesize
\setlength{\tabcolsep}{4.5pt}
\begin{tabular}{@{}lrrrr@{}}\hline
 & All cohorts & Complete windows & $n$, all & $n$, complete\\
\hline
\multicolumn{5}{@{}l}{\emph{Table~\ref{tab:gamma_rho}: rank correlation of size and curvature across the 18 fields and sections}}\\
\quad Foundation & $-0.41$ & $-0.44$ & 3{,}227{,}736 & 1{,}857{,}262 \\
\quad Extension & $-0.50^{*}$ & $-0.53^{*}$ & 3{,}227{,}736 & 1{,}857{,}262 \\
\quad Generalization & $-0.57^{*}$ & $-0.57^{*}$ & 3{,}227{,}736 & 1{,}857{,}262 \\
\multicolumn{5}{@{}l}{\emph{Figure~2G--J: deciles 8--10 minus 1--3 (percentile points)}}\\
\quad Citations & $+0.34^{***}$ & $+0.71^{***}$ & 6{,}803{,}225 & 4{,}931{,}208 \\
\quad Foundation & $+0.91^{***}$ & $+1.06^{***}$ & 3{,}527{,}855 & 2{,}754{,}064 \\
\quad Extension & $+0.05$ & $-0.09^{*}$ & 3{,}527{,}855 & 2{,}754{,}064 \\
\quad Generalization & $-0.41^{***}$ & $-0.28^{***}$ & 3{,}527{,}855 & 2{,}754{,}064 \\
\multicolumn{5}{@{}l}{\emph{Figure~3C: along paper improbability, papers (decile 10 minus 1, points)}}\\
\quad Citations & $-2.71^{***}$ & $-2.62^{***}$ & 245{,}874 & 185{,}493 \\
\quad Foundation & $-3.59^{***}$ & $-3.76^{***}$ & 245{,}874 & 185{,}493 \\
\quad Extension & $-4.08^{***}$ & $-3.67^{***}$ & 245{,}874 & 185{,}493 \\
\quad Generalization & $+4.57^{***}$ & $+4.46^{***}$ & 245{,}874 & 185{,}493 \\
\multicolumn{5}{@{}l}{\emph{Figure~3C: along paper improbability, paired patents (decile 10 minus 1, points)}}\\
\quad Citations & $+4.94^{***}$ & $+4.99^{***}$ & 245{,}874 & 185{,}493 \\
\quad Foundation & $+2.44^{***}$ & $+2.38^{***}$ & 245{,}874 & 185{,}493 \\
\quad Extension & $+0.95^{*}$ & $+1.42^{***}$ & 245{,}874 & 185{,}493 \\
\quad Generalization & $-0.85^{*}$ & $-1.23^{**}$ & 245{,}874 & 185{,}493 \\
\multicolumn{5}{@{}l}{\emph{Figure~3D: along patent improbability, paired papers (decile 10 minus 1, points)}}\\
\quad Citations & $+1.09^{***}$ & $+1.37^{***}$ & 245{,}874 & 185{,}493 \\
\quad Foundation & $+0.00$ & $+0.43$ & 245{,}874 & 185{,}493 \\
\hline
\end{tabular}
\end{table}

\begin{table}[!htbp]
\centering
\addtocounter{table}{-1}
{\small\caption{continued.}}
\footnotesize\setlength{\tabcolsep}{4.5pt}
\begin{tabular}{@{}lrrrr@{}}\hline
 & All cohorts & Complete windows & $n$, all & $n$, complete\\
\hline
\quad Extension & $+3.95^{***}$ & $+4.56^{***}$ & 245{,}874 & 185{,}493 \\
\quad Generalization & $-4.38^{***}$ & $-5.28^{***}$ & 245{,}874 & 185{,}493 \\
\multicolumn{5}{@{}l}{\emph{Figure~3D: along patent improbability, patents (decile 10 minus 1, points)}}\\
\quad Citations & $-0.11$ & $-0.38$ & 245{,}874 & 185{,}493 \\
\quad Foundation & $+0.59$ & $-0.08$ & 245{,}874 & 185{,}493 \\
\quad Extension & $-3.38^{***}$ & $-2.77^{***}$ & 245{,}874 & 185{,}493 \\
\quad Generalization & $+3.41^{***}$ & $+3.08^{***}$ & 245{,}874 & 185{,}493 \\
\multicolumn{5}{@{}l}{\emph{Figure~4H: share of citing teams per SD (points)}}\\
\quad Early-career & $+1.76^{***}$ & $+1.80^{***}$ & 5{,}303{,}820 & 3{,}965{,}453 \\
\quad Mid-career & $-1.53^{***}$ & $-1.54^{***}$ & 5{,}303{,}820 & 3{,}965{,}453 \\
\quad Senior & $-0.23^{***}$ & $-0.25^{***}$ & 5{,}303{,}820 & 3{,}965{,}453 \\
\multicolumn{5}{@{}l}{\emph{Figure~4I: examiner-added citations per SD}}\\
\quad Non-PPP patents citing papers & $+0.174^{***}$ & $+0.218^{***}$ & 4{,}578{,}279 & 2{,}706{,}262 \\
\quad PPP patents & $+0.144^{***}$ & $+0.185^{***}$ & 4{,}578{,}279 & 2{,}706{,}262 \\
\quad Other patents & $+0.027^{*}$ & $+0.044^{**}$ & 4{,}578{,}279 & 2{,}706{,}262 \\
\quad PPP minus non-PPP citing papers & $-0.031^{*}$ & $-0.033$ & 4{,}578{,}279 & 2{,}706{,}262 \\
\quad Share at decile 1 (\%), non-PPP patents citing papers & 18.8 & 22.1 & 96{,}046 & 58{,}662 \\
\quad Share at decile 10 (\%), non-PPP patents citing papers & 29.3 & 30.6 & 117{,}056 & 70{,}511 \\
\quad Share at decile 1 (\%), PPP patents & 24.1 & 24.3 & 7{,}749 & 5{,}313 \\
\quad Share at decile 10 (\%), PPP patents & 33.1 & 34.0 & 26{,}691 & 17{,}356 \\
\quad Share at decile 1 (\%), other patents & 38.8 & 38.8 & 259{,}174 & 161{,}295 \\
\quad Share at decile 10 (\%), other patents & 39.2 & 39.2 & 212{,}617 & 134{,}987 \\
\hline
\end{tabular}
\end{table}

\begingroup
\subsection{Self-citation, firms and inventors}\label{si:pair_checks}
We estimated the decile 10 minus decile 1 contrast for the 245,874 pairs of Figure~3C, using additive indicators for both documents' improbability deciles and fixed effects for paper publication year by field and patent filing year by CPC section. Standard errors were clustered by paper and patent. The baseline citation-rank contrasts ($-2.7$ points for papers, $+4.9$ for patents) match those of the model with interacting deciles.

\paragraph{Self-citation.} Among the 1,572,560 five-year citations received by 205,409 paired patents, 76.2\% came from patents sharing neither a disambiguated assignee nor an inventor with the cited patent. From the lowest to highest paper improbability decile, these outside citers increased from 6.1 to 8.6 per patent. Ranking patents among paired patents in the same filing year and CPC section gave a $+5.6$-point contrast for all citers and $+6.4$ for outside citers (Fig.~\ref{fig:SI_Robustness_pair_checks_self_citation}).

\paragraph{Firms and inventors.} The pairs span 17,521 first assignees and 74,672 first inventors. With first-assignee fixed effects, the patent citation-rank contrast was $+3.7$ points. With first-inventor fixed effects, it fell to $+0.8$ points, compared with $+4.9$ at baseline. Including both fixed effects and author sector gave $-1.3$ points for papers and $+0.7$ for patents (Table~\ref{tab:pair_checks}). The divergence thus persists within inventors at a smaller magnitude.

\begin{table}[!htbp]

\centering
{\small\caption{\textbf{The lines of Figure~3C without self-citations, within assignees and inventors, and at a fixed number of citers.} Entries are decile 10 minus decile 1 contrasts in percentile points of citation or Foundation rank. The additive baseline holds both cohort cells and patent improbability decile fixed. Self-citation rows rank patents among paired patents of the same filing year and CPC section. Outsiders share neither an assignee nor an inventor. Citer-count strata report paper and patent pair counts separately. Reference counts include documents cited in the classification record (U.S.\ patents for a patent). Joint-cell models use cohort, citer count (60 or more pooled) and reference count, retaining cells spanning at least two paper improbability deciles. The final block ranks Foundation counts among cited documents in the cohort. Standard errors are clustered by paper and patent. $^{*}P<0.05$, $^{**}P<0.01$, $^{***}P<0.001$.}
\label{tab:pair_checks}}
\footnotesize
\setlength{\tabcolsep}{4pt}
\begin{tabular}{@{}p{0.37\textwidth}rrrrr@{}}\hline
 & \multicolumn{2}{c}{Citation rank} & \multicolumn{2}{c}{Foundation rank} & \tabularnewline
& Paper & Paired patent & Paper & Paired patent & Pairs \tabularnewline
\hline
\multicolumn{6}{@{}l}{\emph{Base}} \tabularnewline
\raggedright \quad Both cohort cells and the patent's decile & $-2.7$\ensuremath{^{***}} & $+4.9$\ensuremath{^{***}} & $-3.6$\ensuremath{^{***}} & $+2.4$\ensuremath{^{***}} & 245,874 \tabularnewline
\multicolumn{6}{@{}l}{\emph{Self-citation: the patent's rank among paired patents}} \tabularnewline
\raggedright \quad All citers &  & $+5.6$\ensuremath{^{***}} &  &  & 245,874 \tabularnewline
\raggedright \quad Outsiders only &  & $+6.4$\ensuremath{^{***}} &  &  & 245,874 \tabularnewline
\multicolumn{6}{@{}l}{\emph{Firms and inventors}} \tabularnewline
\raggedright \quad First-assignee fixed effects & $-2.3$\ensuremath{^{***}} & $+3.7$\ensuremath{^{***}} & $-3.1$\ensuremath{^{***}} & $+1.8$\ensuremath{^{***}} & 245,874 \tabularnewline
\raggedright \quad First-inventor fixed effects & $-1.4$\ensuremath{^{***}} & $+0.8$\ensuremath{^{***}} & $-2.7$\ensuremath{^{***}} & $+0.5$\ensuremath{^{*}} & 245,874 \tabularnewline
\raggedright \quad Author sector and kind of assignee as controls & $-2.4$\ensuremath{^{***}} & $+4.6$\ensuremath{^{***}} & $-3.2$\ensuremath{^{***}} & $+2.4$\ensuremath{^{***}} & 245,874 \tabularnewline
\raggedright \quad Assignee and inventor fixed effects, author sector & $-1.3$\ensuremath{^{***}} & $+0.7$\ensuremath{^{***}} & $-2.7$\ensuremath{^{***}} & $+0.6$\ensuremath{^{**}} & 245,874 \tabularnewline
\raggedright \quad Patents assigned to companies & $-2.4$\ensuremath{^{***}} & $+3.7$\ensuremath{^{***}} & $-3.7$\ensuremath{^{***}} & $+2.1$\ensuremath{^{***}} & 130,984 \tabularnewline
\raggedright \quad Universities, institutes, hospitals, governments & $-2.7$\ensuremath{^{***}} & $+6.0$\ensuremath{^{***}} & $-2.8$\ensuremath{^{***}} & $+3.0$\ensuremath{^{***}} & 113,923 \tabularnewline
\multicolumn{6}{@{}l}{\emph{The document's own number of five-year citers}} \tabularnewline
\raggedright \quad As fixed effects &  &  & $+2.6$\ensuremath{^{***}} & $-0.8$\ensuremath{^{**}} & 245,874 \tabularnewline
\hline
\end{tabular}
\end{table}

\begin{table}[!htbp]
\centering
\addtocounter{table}{-1}
{\small\caption{continued.}}
\footnotesize\setlength{\tabcolsep}{4pt}
\begin{tabular}{@{}p{0.37\textwidth}rrrrr@{}}\hline
 & \multicolumn{2}{c}{Citation rank} & \multicolumn{2}{c}{Foundation rank} & \tabularnewline
& Paper & Paired patent & Paper & Paired patent & Pairs \tabularnewline
\hline
\raggedright \quad As fixed effects within the cohort cell &  &  & $+2.5$\ensuremath{^{***}} & $-0.8$\ensuremath{^{***}} & 245,874 \tabularnewline
\raggedright \quad 1--4 citers &  &  & $+0.3$ & $-0.3$ & 44,161; 120,583 \tabularnewline
\raggedright \quad 5--9 citers &  &  & $+3.3$\ensuremath{^{***}} & $-1.1$ & 38,062; 56,198 \tabularnewline
\raggedright \quad 10--24 citers &  &  & $+3.9$\ensuremath{^{***}} & $-0.3$ & 65,179; 47,650 \tabularnewline
\raggedright \quad 25 or more citers &  &  & $+1.3$\ensuremath{^{**}} & $+1.2$ & 98,472; 21,443 \tabularnewline
\multicolumn{6}{@{}l}{\emph{The document's own numbers of five-year citers and of references}} \tabularnewline
\raggedright \quad Citers within the cohort cell, and references &  &  & $+0.5$\ensuremath{^{*}} & $-0.1$ & 245,874 \tabularnewline
\raggedright \quad One fixed effect per cohort cell, citers and references &  &  & $-0.0$ & $-0.4$\ensuremath{^{*}} & 95,844; 207,518 \tabularnewline
\multicolumn{6}{@{}l}{\emph{The number of Foundation citations in place of the share}} \tabularnewline
\raggedright \quad Base model &  &  & $-5.9$\ensuremath{^{***}} & $+3.1$\ensuremath{^{***}} & 245,874 \tabularnewline
\raggedright \quad Citers within the cohort cell &  &  & $+1.7$\ensuremath{^{***}} & $-0.5$\ensuremath{^{**}} & 245,874 \tabularnewline
\raggedright \quad Citers within the cohort cell, and references &  &  & $+0.3$ & $+0.0$ & 245,874 \tabularnewline
\raggedright \quad One fixed effect per cohort cell, citers and references &  &  & $+0.0$ & $-0.3$\ensuremath{^{*}} & 95,844; 207,518 \tabularnewline
\hline
\end{tabular}
\end{table}

\begin{figure}[!htbp]

\centering
\includegraphics[width=\textwidth,height=0.80\textheight,keepaspectratio]{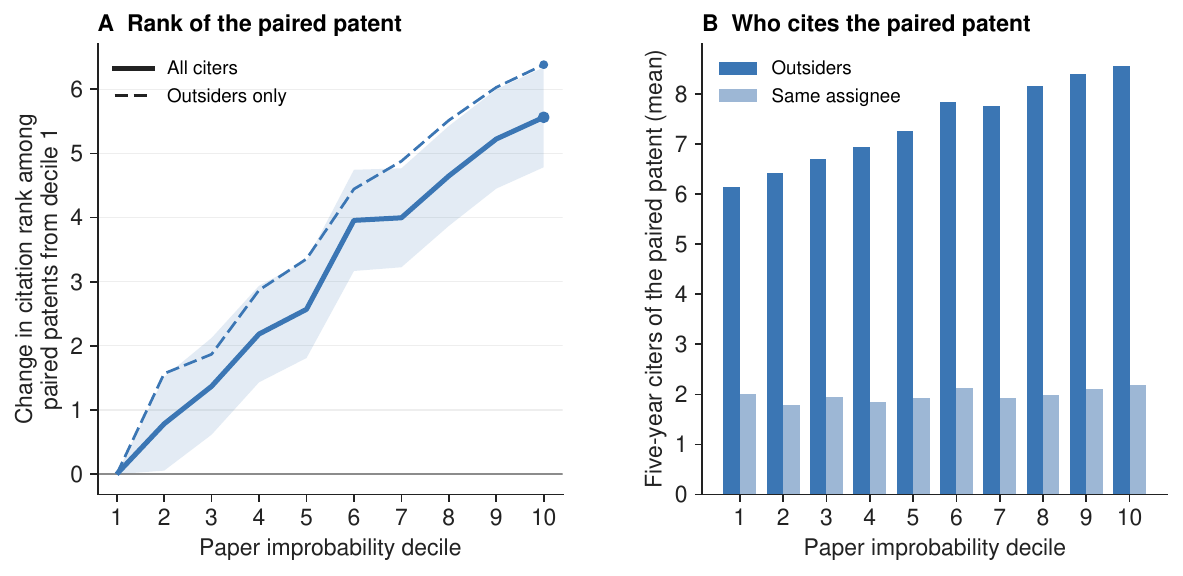}
{\small\caption{\textbf{The paired patent's rise without self-citations.} \textbf{(A)} The change from decile 1 of paper
improbability in the patent's rank among the paired patents of its filing year and CPC section, by all five-year citers
(heavy line, 95\% band) and by outsiders' citations only (dashed): citing patents that share no assignee and no inventor
with the cited patent. \textbf{(B)} The paired patent's mean number of five-year citers by decile of paper improbability:
outsiders and citers from the same assignee.}
\label{fig:SI_Robustness_pair_checks_self_citation}}
\end{figure}

\subsection{The Foundation rank at a fixed number of citers}\label{si:foundation_citers}
A Foundation citer references more of the focal document's earlier citers than of its references. Each additional citer becomes available for later co-citation. Foundation-share rank correlates with log five-year citer count at 0.68 for papers and 0.62 for patents. Across paper improbability deciles 1 to 10, mean citer counts fall from 49.3 to 43.2 for papers and rise from 8.5 to 11.1 for patents. Reference counts also change, from 28.1 to 22.1 for papers and from 16.5 to 21.3 for patents.

With fixed effects for five-year citer counts within cohorts (counts through 59 separate, 60 or more pooled), the paper's Foundation-share rank contrast changes from $-3.6$ to $+2.5$ percentile points and the patent's from $+2.4$ to $-0.8$ (Fig.~\ref{fig:SI_Robustness_pair_checks_foundation_citers}, Table~\ref{tab:pair_checks}). Adding reference-count fixed effects gives $+0.5$ for papers ($P=0.039$) and $-0.1$ for patents ($P=0.492$). With one fixed effect per joint cohort, citer-count and reference-count cell, the estimates are approximately zero for papers ($P=0.895$) and $-0.4$ for patents ($P=0.028$).

Figure~1F,G measures the accumulation of Foundation citations. The paired patents rank higher in cumulative count, while their share advantage disappears at comparable citer and reference counts. Patents ending with similar counts can still acquire citers at different times. These comparisons cannot isolate the contribution of co-citation opportunities to the observed accumulation.

\begin{figure}[!htbp]

\centering
\includegraphics[width=\textwidth,height=0.80\textheight,keepaspectratio]{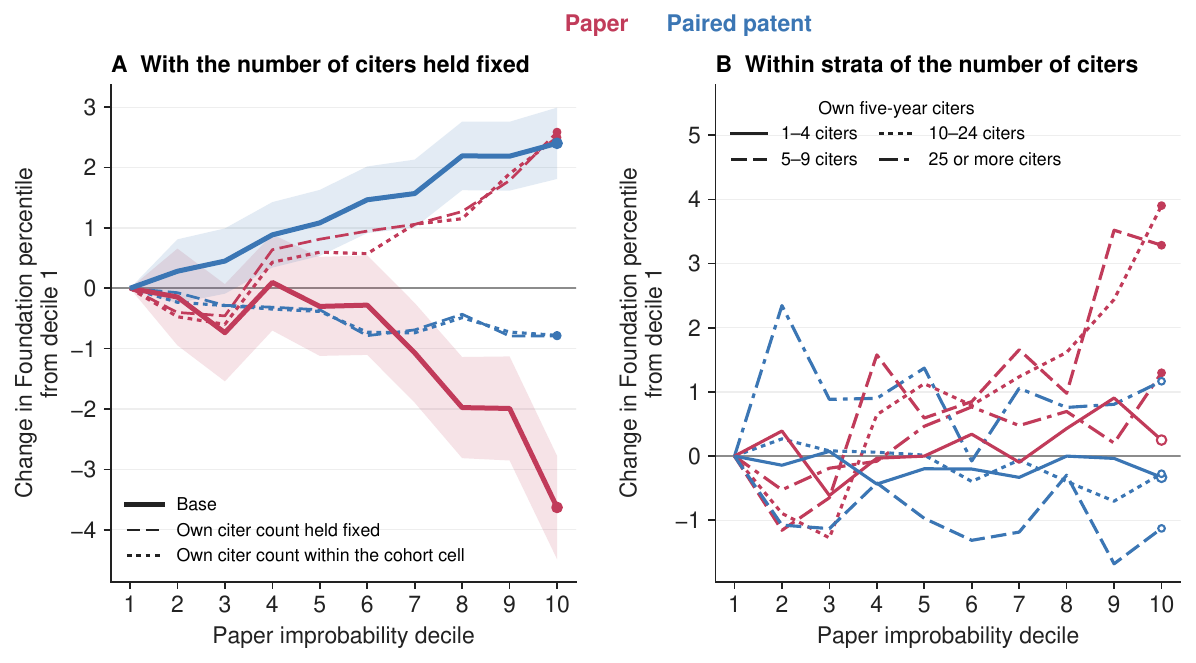}
{\small\caption{\textbf{The Foundation rank with the number of citers held fixed.} The change from decile 1 of paper improbability in
the Foundation rank of the paper (red) and of its paired patent (blue). \textbf{(A)} The base specification (heavy lines,
95\% bands) and the same with fixed effects for the document's own number of five-year citers, alone and within its cohort
cell. \textbf{(B)} The base specification within strata of the document's own number of five-year citers. Filled end
markers: $P<0.05$ at decile 10.}
\label{fig:SI_Robustness_pair_checks_foundation_citers}}
\end{figure}

\subsection{Which papers have a paired patent}\label{si:selection_pairs}
Every discovery of the pairs is one that somebody chose to patent. Among all papers, does improbability go with having a
paired patent, or with being cited by a patent at all? The population is the 45,732,326 scored papers of 1980--2020 with at
least one reference, on Figure~2C's scale (improbability among all scored papers, its deciles among those with at least one reference). 0.54\% of them
have a paired patent, and 7.2\% are cited by a U.S.\ patent (Reliance on Science, on the front page or in the
text).

Both rates fall with improbability. The share of papers with a paired patent is 0.48\% in decile 1, between
0.56\% and 0.60\% in deciles 2 to 7, and 0.39\% in decile 10 (a ratio of
0.81 to decile 1); the share cited by a patent falls from 7.9\% to 4.5\%
(0.57). Papers with a paired patent are on average less improbable than the population ($-0.20$
against $-0.14$ standard deviations), and so are the papers that patents cite ($-0.25$). The lower
rates go with the papers' lower standing in science: patents pair with and cite well-cited papers (the papers with a
paired patent have a mean five-year citation percentile of 82.9, those cited by a patent of
87.0, the population of 69.8), and improbable papers are cited less (Figure~2C). With the paper's
citation percentile held fixed, a paper of decile 10 is 0.09 percentage points more likely to have a paired
patent than one of decile 1 and 0.31 points less likely to be cited by a patent
($P<0.001$ and $P=0.006$); among the papers in the top 1\% of citations, those of deciles 8 to 10
are cited by a patent more often than those of deciles 1 to 3 (30.7\% against 27.1\%). The
results on the pairs thus describe discoveries that were patented. Across all papers an improbable paper is less likely to
reach a patent, and at a given standing in science about as likely
(Fig.~\ref{fig:Robustness_selection_into_pairs_rates}, Table~\ref{tab:selection_pairs}).

\begin{table}[!htbp]

\centering
{\small\caption{\textbf{Papers with a paired patent and papers cited by a patent, by improbability decile.} Percent of the scored
papers of 1980--2020 with at least one reference (deciles of improbability among these papers within publication year
$\times$ field). Paired patent: the paper belongs to a patent--paper pair. Cited by a patent: a U.S.\ patent cites the paper
on its front page or in its text (Reliance on Science). Last column: decile 10 against decile 1, as a ratio.}
\label{tab:selection_pairs}}
\footnotesize
\begin{tabular}{@{}lrrrrrrrrrrr@{}}\hline
Decile & 1 & 2 & 3 & 4 & 5 & 6 & 7 & 8 & 9 & 10 & 10 / 1 \\
\hline
Paired patent (\%) & 0.48 & 0.58 & 0.60 & 0.60 & 0.60 & 0.58 & 0.56 & 0.53 & 0.50 & 0.39 & 0.81 \\
Cited by a patent (\%) & 7.9 & 8.5 & 8.4 & 8.1 & 7.8 & 7.4 & 7.0 & 6.5 & 6.0 & 4.5 & 0.57 \\
\hline
\end{tabular}
\end{table}

\begin{figure}[!htbp]

\centering
\includegraphics[width=\textwidth,height=0.80\textheight,keepaspectratio]{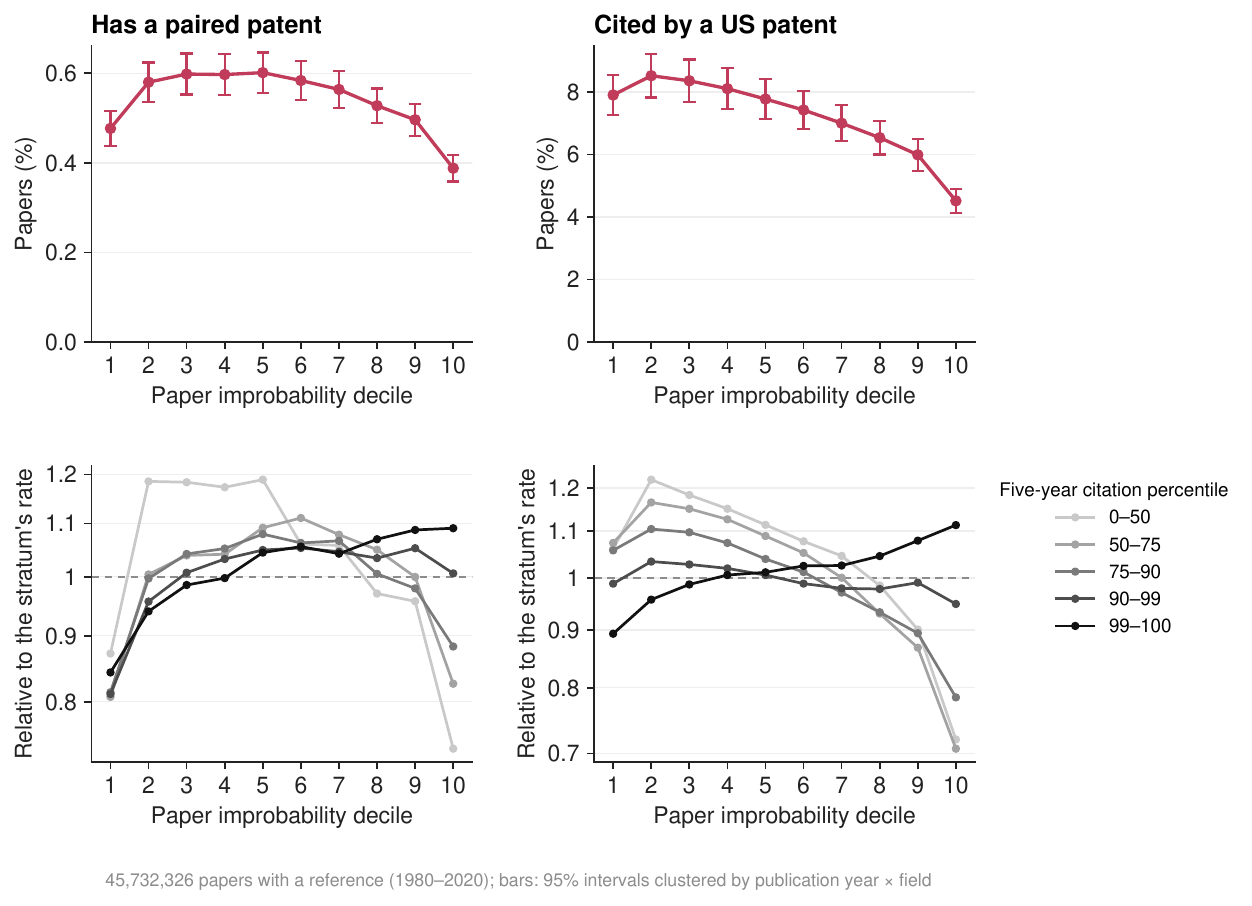}
{\small\caption{\textbf{Which papers reach a patent.} Top: the share of papers with a paired patent (left) and the share cited by
a U.S.\ patent (right) by decile of paper improbability, with 95\% intervals clustered by publication year $\times$ field.
Bottom: the same rates within strata of the paper's five-year citation percentile, each relative to the stratum's own
rate.}
\label{fig:Robustness_selection_into_pairs_rates}}
\end{figure}

\subsection{From all papers to the pairs: the citation gap step by step}\label{si:penalty_ladder}
Among all papers the five-year citation rank of improbability deciles 8 to 10 lies 13.4 points below that of deciles
1 to 3 (Figure~2C); within the pairs the paper's rank falls by 2.7 points from decile 1 to decile 10 (Figure~3C). The two
numbers differ in the contrast, in the papers and in the model. Table~\ref{tab:penalty_ladder} walks from one to the other
with both contrasts in every row.

On one contrast (deciles 8 to 10 against 1 to 3) the gap is 13.4 points among the papers of Figure~2C,
6.8 among those of them that belong to Figure~3's pairs, 5.7 on the pairs with both five-year windows closed
and 2.2 on the pairs whose two documents are both cited; from decile 1 to decile 10 it is 19.9,
11.0, 8.7 and 3.1. About half of the gap closes on entering the pairs, whose papers have a
mean citation percentile of 82.5 (the population: 69.8), where differences in percentile points are
compressed. Most of the rest closes with the requirement that both documents be cited, which removes the uncited papers and
brings the standard deviation of the percentile from 24.3 to 10.4. The scale of improbability (among all papers
or among the pair papers), the unit (papers or pairs) and the adjustment each move the gap between deciles 8 to 10 and 1 to 3 by less than a point; from decile 1 to decile 10 the scale moves it from 11.0 to 9.7 points. The
probability of a top-5\% citation count moves less than the gap in points: its ratio between deciles 8 to 10 and deciles 1
to 3 is 0.55 among the papers of Figure~2C and 0.78 to 0.81 on the pairs.

\begin{table}[!htbp]

\centering
{\small\caption{\textbf{The citation gap from all papers to the pairs.} The paper's five-year citation percentile along paper
improbability: deciles 8--10 minus deciles 1--3 and decile 10 minus decile 1, in percentile points, with the mean and standard
deviation of the percentile and the probability of a top-5\% citation count in deciles 8--10 relative to deciles 1--3. Each
row changes one thing in the row above. Rows 1--5 are papers (errors clustered by publication year $\times$ field), rows
6--10 pairs (by paper and by patent).}
\label{tab:penalty_ladder}}
\footnotesize
\setlength{\tabcolsep}{4pt}
\begin{tabular}{@{}p{0.36\textwidth}rrrrr@{}}\hline
 & $N$ & 8--10 vs.\ 1--3 & 10 vs.\ 1 & Mean (s.d.) & Top 5\% \tabularnewline
\hline
\raggedright 1\enspace Every scored paper, deciles among all papers & 71,321,324 & $-21.7$ & $-29.2$ & 52.6 (41.4) & 0.38 \tabularnewline
\raggedright 2\enspace Papers with a reference, deciles among them (Figure~2C) & 45,727,472 & $-13.4$ & $-19.9$ & 69.8 (33.7) & 0.55 \tabularnewline
\raggedright 3\enspace Of row 2: cited by a U.S.\ patent & 3,297,743 & $-4.4$ & $-7.1$ & 87.0 (19.4) & 0.83 \tabularnewline
\raggedright 4\enspace Of row 2: papers of Figure~3's pairs & 204,129 & $-6.8$ & $-11.0$ & 82.5 (25.4) & 0.73 \tabularnewline
\raggedright 5\enspace The same papers, deciles among the pair papers & 204,129 & $-6.3$ & $-9.7$ & 82.5 (25.4) & 0.75 \tabularnewline
\raggedright 6\enspace The same papers, once per pair & 333,817 & $-5.7$ & $-8.7$ & 83.7 (24.3) & 0.78 \tabularnewline
\raggedright 7\enspace Every pair of Figure~3's population (the paper's window closed) & 333,963 & $-5.7$ & $-8.7$ & 83.7 (24.3) & 0.78 \tabularnewline
\raggedright 8\enspace Both deciles, both five-year windows closed & 332,815 & $-5.7$ & $-8.7$ & 83.7 (24.3) & 0.78 \tabularnewline
\raggedright 9\enspace Both documents cited (the sample of Figure~3C) & 245,874 & $-2.2$ & $-3.1$ & 89.9 (10.4) & 0.80 \tabularnewline
\raggedright 10\enspace Adjusted: the patent's decile and both cohort cells (the additive form of Figure~3C's model) & 245,874 & $-2.1$ & $-2.7$ & 89.9 (10.4) & 0.81 \tabularnewline
\hline
\end{tabular}
\end{table}

\subsection{The pairs on three citation windows: citations and Foundation citations}\label{si:pair_windows}
Figure~1D--G follows pairs in which both documents were cited within three, five or ten years. A document's Foundation count is the sum of its citers' Foundation weights, equivalently its citer count times its Foundation share. We ranked total citations among all documents in the cohort and Foundation counts among cited documents. Paper cohorts use publication year and field. Patent cohorts use filing year and CPC section (Table~\ref{tab:pair_windows}).

From paper improbability decile 1 to 10, five-year citation ranks fell 2.7 percentile points for papers and rose 4.9 for paired patents. Foundation count ranks fell 5.8 and rose 3.1 points, respectively. Both contrasts widened from three to ten years (Fig.~\ref{fig:SI_pair_windows_unsmoothed}). The table reports ratios of observed top-tail rates. Section~\ref{si:fig3_hits} reports model-based hit probabilities. Across fifteen period, field or CPC groups with at least 9,000 pairs, the paper citation rank fell in all fifteen and the patent rank rose in all fifteen (Fig.~\ref{fig:SI_pair_windows_groups}).

Foundation count and share ranks correlate at 0.95 for papers and 0.98 for paired patents, with the same unadjusted directions across windows (Fig.~\ref{fig:SI_pair_windows_share}). Section~\ref{si:foundation_citers} examines the share contrasts conditional on citer and reference counts.

\begin{table}[!htbp]

\centering
\footnotesize
\setlength{\tabcolsep}{4pt}
{\small\caption{\textbf{The pairs along paper improbability on three citation windows.} Upper part: the change from decile 1 to
decile 10 of paper improbability under Figure~3's model, in percentile points, with 95\% intervals (errors clustered by
paper and by patent). Total citations are ranked among all documents in the same publication year and field (papers) or filing year and primary CPC section (patents). Foundation counts and
shares are ranked among cited documents in the same publication year and field or filing year and CPC section. Lower part: the probability of a top value within five
years in decile 10 relative to decile 1 (raw rates; 95\% intervals by the delta method). \ensuremath{^{*}} $P<0.05$, \ensuremath{^{**}} $P<0.01$,
\ensuremath{^{***}} $P<0.001$; n.s., not significant.}
\label{tab:pair_windows}}
\begin{tabular}{@{}llrll@{}}\hline
Outcome & Window & Pairs & Paper & Paired patent \\
\hline
Citations & 3 years & 206,856 & $-2.29$\ensuremath{^{***}} ($-2.61$ to $-1.98$) & $+3.72$\ensuremath{^{***}} ($+3.07$ to $+4.37$) \\
& 5 years & 245,874 & $-2.71$\ensuremath{^{***}} ($-3.02$ to $-2.39$) & $+4.94$\ensuremath{^{***}} ($+4.28$ to $+5.61$) \\
& 10 years & 224,895 & $-3.04$\ensuremath{^{***}} ($-3.39$ to $-2.69$) & $+6.17$\ensuremath{^{***}} ($+5.43$ to $+6.91$) \\
Foundation citations (number) & 3 years & 206,856 & $-3.35$\ensuremath{^{***}} ($-4.30$ to $-2.40$) & $+2.14$\ensuremath{^{***}} ($+1.57$ to $+2.72$) \\
& 5 years & 245,874 & $-5.82$\ensuremath{^{***}} ($-6.70$ to $-4.93$) & $+3.14$\ensuremath{^{***}} ($+2.53$ to $+3.75$) \\
& 10 years & 224,895 & $-7.26$\ensuremath{^{***}} ($-8.15$ to $-6.38$) & $+4.58$\ensuremath{^{***}} ($+3.88$ to $+5.29$) \\
Foundation share & 3 years & 206,856 & $-1.86$\ensuremath{^{***}} ($-2.77$ to $-0.95$) & $+1.81$\ensuremath{^{***}} ($+1.24$ to $+2.37$) \\
& 5 years & 245,874 & $-3.59$\ensuremath{^{***}} ($-4.46$ to $-2.73$) & $+2.44$\ensuremath{^{***}} ($+1.84$ to $+3.03$) \\
& 10 years & 224,895 & $-4.52$\ensuremath{^{***}} ($-5.40$ to $-3.64$) & $+3.06$\ensuremath{^{***}} ($+2.38$ to $+3.74$) \\
\hline
Outcome & Top & Pairs & Paper & Paired patent \\
\hline
Citations & 25\% & 245,874 & $\times$0.93\ensuremath{^{***}} (0.92 to 0.94) & $\times$1.16\ensuremath{^{***}} (1.12 to 1.20) \\
& 10\% & 245,874 & $\times$0.81\ensuremath{^{***}} (0.79 to 0.83) & $\times$1.22\ensuremath{^{***}} (1.14 to 1.30) \\
& 5\% & 245,874 & $\times$0.72\ensuremath{^{***}} (0.70 to 0.75) & $\times$1.32\ensuremath{^{***}} (1.18 to 1.46) \\
& 1\% & 245,874 & $\times$0.63\ensuremath{^{***}} (0.58 to 0.68) & $\times$1.54\ensuremath{^{**}} (1.20 to 1.89) \\
Foundation citations (number) & 25\% & 245,874 & $\times$0.82\ensuremath{^{***}} (0.80 to 0.85) & $\times$1.15\ensuremath{^{***}} (1.11 to 1.19) \\
& 10\% & 245,874 & $\times$0.78\ensuremath{^{***}} (0.74 to 0.82) & $\times$1.26\ensuremath{^{***}} (1.18 to 1.34) \\
& 5\% & 245,874 & $\times$0.76\ensuremath{^{***}} (0.71 to 0.81) & $\times$1.34\ensuremath{^{***}} (1.22 to 1.46) \\
& 1\% & 245,874 & $\times$0.75\ensuremath{^{***}} (0.66 to 0.85) & $\times$1.42\ensuremath{^{**}} (1.12 to 1.71) \\
\hline
\end{tabular}
\end{table}

\begin{figure}[!htbp]

\centering
\includegraphics[width=\textwidth,height=0.80\textheight,keepaspectratio]{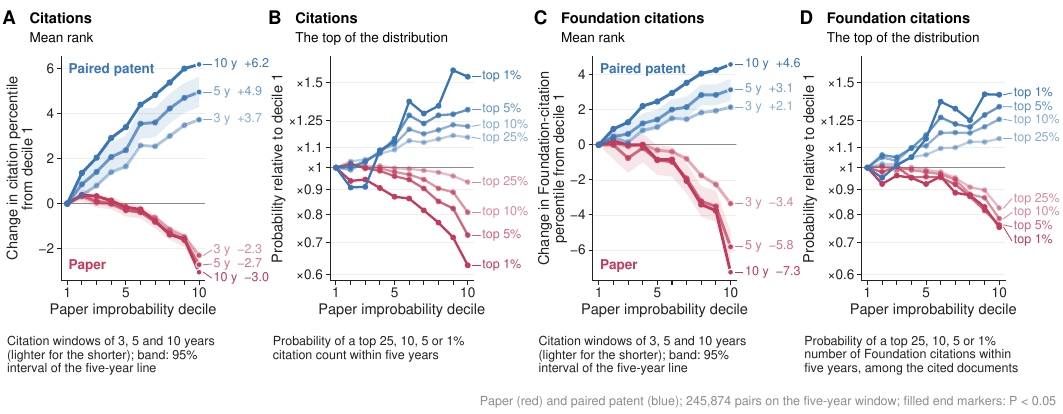}
{\small\caption{\textbf{Figure~1, D to G, without smoothing.} Lines join paper (red) and paired patent (blue) estimates by paper improbability decile. \textbf{A}, Citation-rank difference from decile 1 at three, five and ten years (95\% band for five years). \textbf{B}, Five-year top 25, 10, 5 and 1\% citation probabilities relative to decile 1. \textbf{C,D}, Corresponding ranks and probabilities for Foundation counts among documents cited within the window.}
\label{fig:SI_pair_windows_unsmoothed}}
\end{figure}

\begin{figure}[!htbp]

\centering
\includegraphics[width=\textwidth,height=0.80\textheight,keepaspectratio]{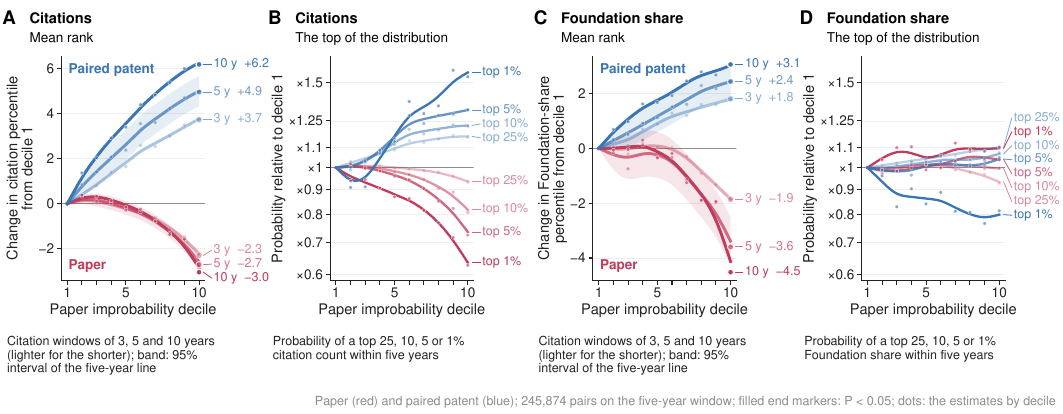}
{\small\caption{\textbf{The same pairs by the Foundation share.} As Figure~1D--G. Panels C and D show Foundation-share ranks across three windows and relative probabilities of reaching the top 25, 10, 5 or 1\% in Foundation share.}
\label{fig:SI_pair_windows_share}}
\end{figure}

\begin{figure}[!htbp]

\centering
\includegraphics[width=0.62\textwidth,height=0.60\textheight,keepaspectratio]{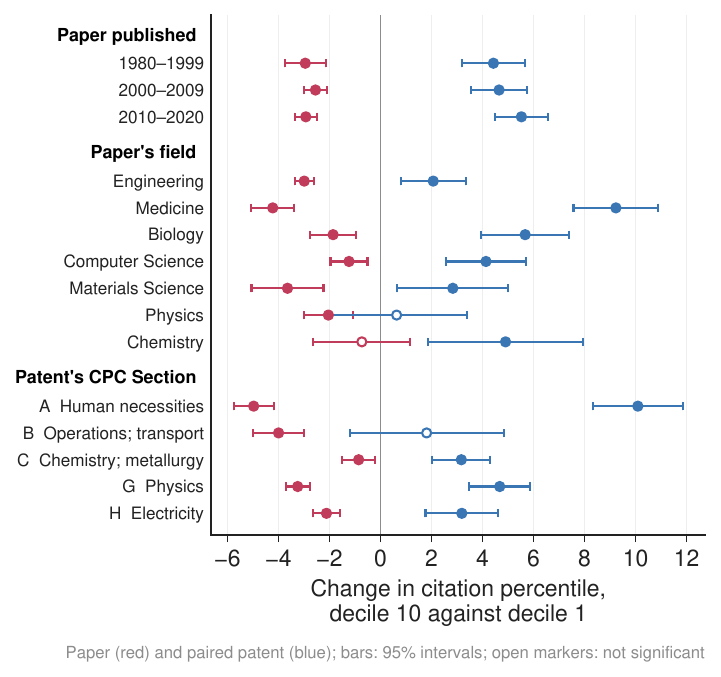}
{\small\caption{\textbf{Within periods, fields and CPC sections.} The change in the five-year citation rank from decile 1 to decile
10 of paper improbability for the paper (red) and its paired patent (blue), within each period of publication, each field
of the paper and each CPC section of the patent with at least 9,000 pairs (the two sets of decile indicators added, both
cohort cells as fixed effects; bars: 95\% intervals; open markers: not significant).}
\label{fig:SI_pair_windows_groups}}
\end{figure}

\subsection{What citing patents say about the paired patent}\label{si:backgrounds}
To test whether later patents more often describe a limitation of inventions paired with improbable papers, we linked PatentsView to the background sections in \texttt{allenai/us-patents}. Background text was available for 943,159 of 1,481,057 five-year citations to paired patents (64\%, ranging from 61\% to 65\% across paper improbability deciles). We searched for the cited patent number, then applied thirteen word patterns for limitations to the sentence containing the number and the next three sentences.

Among citations with a background, 2.3\% named the patent and 32\% of those mentioned a limitation. From decile 1 to 10, the share of available citations both naming the patent and mentioning a limitation changed by $-0.09$ percentage points (95\% CI, $-0.24$ to $+0.05$; Table~\ref{tab:backgrounds}). Adjusting for the cited patent's cohort cell, citing filing year, background length and citation source gave $-0.02$ points ($P=0.623$). Among outside citers, only the decline in naming the patent reached significance. The rule has not been validated by human readers, misses discussions outside the background or without a patent number, and primarily captures passages from patents filed before 2005.

\begin{table}[!htbp]

\centering
\small
{\small\caption{\textbf{The background sections of the patents that cite a paired patent.} The mean over the pairs of the paired
patent's rate in decile 1 and decile 10 of paper improbability, with the change and its 95\% interval (percentage points;
errors clustered by paper and by cited patent). Outsiders: citing patents that share no assignee and no inventor with the
cited patent.}
\label{tab:backgrounds}}
\begin{tabular}{@{}p{0.46\textwidth}rrrr@{}}\hline
 & Decile 1 & Decile 10 & Change & 95\% interval \tabularnewline
\hline
\multicolumn{5}{@{}l}{\emph{All citing patents}} \tabularnewline
\raggedright \quad The background names the paired patent & 2.69\% & 2.57\% & $-0.13$ & $-0.41$ to $+0.15$ \tabularnewline
\raggedright \quad It names a limit where it names the patent & 0.89\% & 0.79\% & $-0.09$ & $-0.24$ to $+0.05$ \tabularnewline
\raggedright \quad A limit is named, among the backgrounds that name the patent & 33.1\% & 31.9\% & $-1.2$ & $-4.6$ to $+2.2$ \tabularnewline
\multicolumn{5}{@{}l}{\emph{Outsiders only}} \tabularnewline
\raggedright \quad The background names the paired patent & 2.45\% & 2.12\% & $-0.33$ & $-0.62$ to $-0.04$ \tabularnewline
\raggedright \quad It names a limit where it names the patent & 0.84\% & 0.71\% & $-0.13$ & $-0.29$ to $+0.03$ \tabularnewline
\raggedright \quad A limit is named, among the backgrounds that name the patent & 33.6\% & 34.2\% & $+0.6$ & $-3.5$ to $+4.7$ \tabularnewline
\hline
\end{tabular}
\end{table}

\subsection{Figure~1, D to G, along the improbability of the patent}\label{si:pair_windows_patent}
Table~\ref{tab:pair_windows_patent} repeats Figure~1D--G by the patent's improbability decile within filing year and CPC section, averaging over paper deciles. The patent's own citation rank shows no significant contrast at three, five or ten years. Its Foundation count rank rises significantly only at ten years ($+0.93$ points, 95\% CI, $+0.02$ to $+1.85$). The paper's citation rank rises across all three windows. Thus, the paired patent gains citations while the paper loses them specifically when the pairs are ordered by paper improbability.

\begin{table}[!htbp]

\centering
\footnotesize
\setlength{\tabcolsep}{4pt}
{\small\caption{\textbf{The pairs along patent improbability on three citation windows.} As Table~\ref{tab:pair_windows}, ordering by patent decile and averaging over paper deciles. Upper block, modeled rank contrasts in percentile points (95\% intervals clustered by paper and patent). Lower block, ratios of observed five-year top-tail rates (delta-method intervals). \ensuremath{^{*}} $P<0.05$, \ensuremath{^{**}} $P<0.01$, \ensuremath{^{***}} $P<0.001$.}
\label{tab:pair_windows_patent}}
\begin{tabular}{@{}llrll@{}}\hline
Outcome & Window & Pairs & Patent & Paired paper \\
\hline
Citations & 3 years & 206,856 & $-0.21$ n.s. ($-1.01$ to $+0.58$) & $+0.94$\ensuremath{^{***}} ($+0.68$ to $+1.20$) \\
& 5 years & 245,874 & $-0.11$ n.s. ($-0.92$ to $+0.71$) & $+1.09$\ensuremath{^{***}} ($+0.84$ to $+1.35$) \\
& 10 years & 224,895 & $+0.20$ n.s. ($-0.69$ to $+1.10$) & $+1.45$\ensuremath{^{***}} ($+1.18$ to $+1.73$) \\
Foundation citations (number) & 3 years & 206,856 & $+0.43$ n.s. ($-0.36$ to $+1.21$) & $+0.46$ n.s. ($-0.33$ to $+1.26$) \\
& 5 years & 245,874 & $+0.64$ n.s. ($-0.18$ to $+1.46$) & $+1.16$\ensuremath{^{**}} ($+0.43$ to $+1.89$) \\
& 10 years & 224,895 & $+0.93$\ensuremath{^{*}} ($+0.02$ to $+1.85$) & $+2.23$\ensuremath{^{***}} ($+1.50$ to $+2.97$) \\
\hline
Outcome & Top & Pairs & Patent & Paired paper \\
\hline
Citations & 25\% & 245,874 & $\times$1.04 n.s. (0.99 to 1.08) & $\times$1.02\ensuremath{^{***}} (1.01 to 1.03) \\
& 10\% & 245,874 & $\times$1.05 n.s. (0.97 to 1.13) & $\times$1.09\ensuremath{^{***}} (1.07 to 1.12) \\
& 5\% & 245,874 & $\times$1.13\ensuremath{^{*}} (1.00 to 1.27) & $\times$1.14\ensuremath{^{***}} (1.10 to 1.18) \\
& 1\% & 245,874 & $\times$1.20 n.s. (0.90 to 1.50) & $\times$1.20\ensuremath{^{***}} (1.11 to 1.28) \\
Foundation citations (number) & 25\% & 245,874 & $\times$1.08\ensuremath{^{**}} (1.03 to 1.13) & $\times$1.03\ensuremath{^{*}} (1.00 to 1.06) \\
& 10\% & 245,874 & $\times$1.08 n.s. (0.99 to 1.16) & $\times$1.09\ensuremath{^{***}} (1.04 to 1.13) \\
& 5\% & 245,874 & $\times$1.01 n.s. (0.90 to 1.13) & $\times$1.13\ensuremath{^{***}} (1.07 to 1.20) \\
& 1\% & 245,874 & $\times$1.12 n.s. (0.84 to 1.40) & $\times$1.21\ensuremath{^{**}} (1.07 to 1.34) \\
\hline
\end{tabular}
\end{table}

\subsection{The top 5\% taken among paired documents}\label{si:pair_top5_within}
In 42.6\% of the analyzed pairs, the paper is among the top 5\% of all papers in its field and year. The corresponding share for patents in their CPC section and filing year is 8.7\%. Table~\ref{tab:pair_top5_within} applies the model of Table~\ref{tab:fig3_hits} to a different threshold, the top 5\% among paired documents in each paper year--field or patent filing year--CPC cell. Ties receive fractional weight.

From paper improbability decile 1 to 10, the model-based probability of meeting the paired-document threshold falls from 8.6\% to 6.3\% for papers and rises from 5.1\% to 7.9\% for paired patents (Fig.~\ref{fig:SI_pair_top5_within}). Papers with several paired patents enter the model several times, so 5\% of documents can represent more than 5\% of pairs. The paper citation-rank contrast widens from $-2.7$ to $-8.0$ points when ranked among paired papers, which cluster near the top of the all-paper distribution. The patent citation and both Foundation count contrasts change little.

\begin{table}[!htbp]

\centering
\footnotesize
\setlength{\tabcolsep}{4pt}
{\small\caption{\textbf{The probability of a top-5\% citation percentile along paper improbability, by the population in which the
top 5\% is taken.} The pairs, deciles and model of Table~\ref{tab:fig3_hits}. Decile 1: the probability in decile 1 of paper
improbability (percent). Change: its difference between deciles 10 and 1 (percentage points; errors clustered by paper and
by patent) and the same relative to decile 1. A document tied at the cut counts in expectation, so that the top documents of
a population are 5\% of it. \ensuremath{^{*}} $P<0.05$, \ensuremath{^{**}} $P<0.01$, \ensuremath{^{***}} $P<0.001$.}
\label{tab:pair_top5_within}}
\begin{tabular}{@{}lrlrrlr@{}}\hline
 & \multicolumn{3}{c}{Paper} & \multicolumn{3}{c}{Paired patent} \\
\cline{2-4}\cline{5-7}
The top 5\% of & Decile 1 & Change & Relative & Decile 1 & Change & Relative \\
\hline
All documents of the field or CPC section and year (Table~\ref{tab:fig3_hits}) & 46.0 & $-11.4$\ensuremath{^{***}} & $-25$\% & 7.1 & $+3.2$\ensuremath{^{***}} & $+45$\% \\
Paired documents of the cell & 8.6 & $-2.3$\ensuremath{^{***}} & $-27$\% & 5.1 & $+2.8$\ensuremath{^{***}} & $+55$\% \\
All paired documents of the domain & 8.3 & $-2.2$\ensuremath{^{***}} & $-27$\% & 5.3 & $+2.4$\ensuremath{^{***}} & $+44$\% \\
Paired documents of the analyzed pairs, by cell & 7.5 & $-1.9$\ensuremath{^{***}} & $-26$\% & 4.0 & $+2.3$\ensuremath{^{***}} & $+58$\% \\
Analyzed pairs of the cell, each pair once & 5.6 & $-1.2$\ensuremath{^{**}} & $-22$\% & 3.8 & $+2.4$\ensuremath{^{***}} & $+62$\% \\
Paired documents of the cell, by five-year citers & 8.6 & $-2.3$\ensuremath{^{***}} & $-27$\% & 5.1 & $+2.8$\ensuremath{^{***}} & $+55$\% \\
\hline
\end{tabular}
\end{table}

\begin{figure}[!htbp]

\centering
\includegraphics[width=0.78\textwidth]{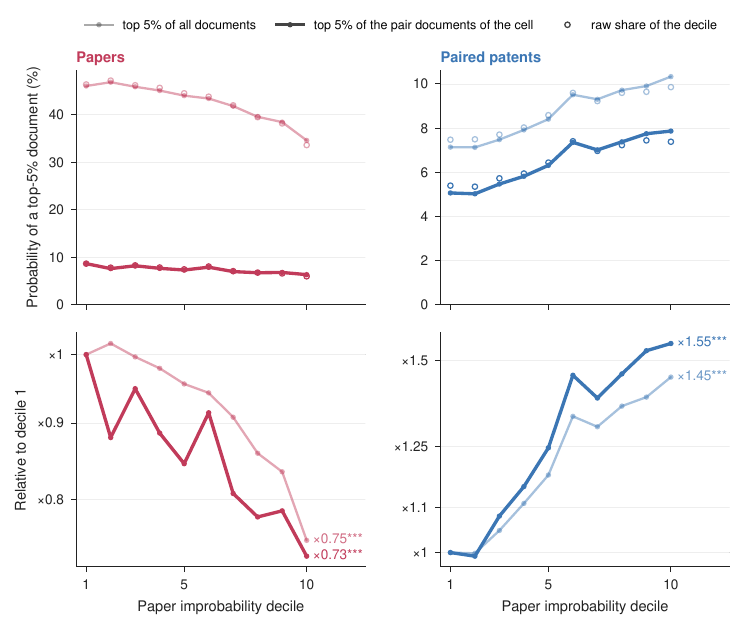}
{\small\caption{\textbf{The probability of a top-5\% citation percentile by decile of paper improbability, among all documents and among paired documents.} Papers (red) and patents (blue) ranked among all cohort documents (light lines, Table~\ref{tab:fig3_hits}) or paired documents of their cell (solid lines, Table~\ref{tab:pair_top5_within}). Top, modeled probabilities and observed proportions (open dots). Bottom, probabilities relative to decile 1. Stars compare deciles 10 and 1 (\ensuremath{^{***}} $P<0.001$).}
\label{fig:SI_pair_top5_within}}
\end{figure}
\endgroup

\clearpage





\end{document}